\documentclass[a4paper,11pt]{article}
\pdfoutput=1 
\usepackage{jcappub}
\usepackage{amsmath}
\usepackage{graphicx}
\usepackage{latexsym}
\usepackage{xspace}
\usepackage{color}
\usepackage{hyperref} 
\usepackage{bm}
\usepackage{relsize}
\usepackage{tabularx}
\usepackage{multirow}
\usepackage{amssymb}
\usepackage[table]{xcolor}
\usepackage{braket}
\usepackage[utf8]{inputenc}
\usepackage{slashed}
\usepackage{empheq}
\usepackage{cancel}
\usepackage{soul}
\usepackage{pdfpages}
\usepackage[most]{tcolorbox}
\usepackage{capt-of}
\usepackage{xfrac} 
\usepackage{graphicx}
\usepackage{subcaption}
\usepackage[normalem]{ulem}
\usepackage{booktabs}

\makeatletter
\gdef\@fpheader{}
\g@addto@macro\bfseries{\boldmath}
\makeatother

\usepackage{savesym}

\savesymbol{Ref}
\savesymbol{erf}

\newcommand{\dd}{\mathrm{d}}
\newcommand{\fnl}{f_{\rm NL}}

\newcommand{\bfk}{\textbf{k}}

\newcommand{\beq}{\begin{equation}}
\newcommand{\eeq}{\end{equation}}
\newcommand{\bea}{\begin{equation}\begin{aligned}}
\newcommand{\eea}{\end{aligned}\end{equation}}
\newlength{\wsingfig}
\newlength{\wdblefig}
\newlength{\wquadfig}
\newlength{\wtriplefig}
\newcommand{\Eq}[1]{Eq.~(\ref{#1})}
\newcommand{\Eqs}[1]{Eqs.~(\ref{#1})}

\newcommand{\Sec}[1]{Sec.~\ref{#1}}

\newcommand{\App}[1]{Appendix~\ref{#1}}

\newcommand{\fignew}[1]{ \vcenter{\hbox{\includegraphics{Figures/#1.pdf}}} }

\restoresymbol{phys}{Ref}
\restoresymbol{phys}{erf}

\usepackage{upgreek}

\newlength{\plotH}

\usepackage[english]{babel}
\usepackage{numprint}
\usepackage{indentfirst}
\usepackage[T1]{fontenc}
\usepackage{lmodern}
\usepackage{eurosym}
\usepackage{lipsum}
\usepackage{textcomp}
\usepackage{wasysym}
\usepackage{textgreek}
\usepackage{listings}
\usepackage{url}
\usepackage[margin=1in,includefoot]{geometry}

\usepackage{xfrac} %Allows for slanted fractions
\usepackage{amsbsy}
\usepackage{amsmath}
\usepackage{adjustbox}
\usepackage{mathtools}
\usepackage{gensymb}
\usepackage{breqn}
\usepackage{cancel}
\usepackage{multirow}
\usepackage{amssymb}
\usepackage{physics}
\numberwithin{equation}{section}

\usepackage{amstext} % for \text macro
\usepackage{array}   % for \newcolumntype macro
\newcolumntype{L}{>{$}l<{$}} % math-mode version of "l" column type

\newcommand{\ex}[1]{\langle #1 \rangle}

\newcommand{\fpi}{f_{\pi}}
\newcommand{\pir}{\pi_{r}}
\newcommand{\pia}{\pi_{a}}
\newcommand{\dpir}{\dot{\pi}_{r}}
\newcommand{\dpia}{\dot{\pi}_{a}}

\newcommand{\minititle}[1]{%
  \par\medskip
  \noindent\textbf{#1}\par\nobreak\smallskip
  \noindent
}

\usepackage{latexsym}
\usepackage{graphicx}  % Allows to import images
\usepackage{float} % Allows for control of float positions
\usepackage{ifoddpage}
\graphicspath{ {images/} }

\usepackage{tikz}	
\subheader{}

\begin{document}

\title{Primordial Non-Gaussianity from the Open EFT of Inflation: from Theory to Observations
}

\author[a,b]{Santiago Ag\"u\'i Salcedo,}

\author[b,c]{Thomas Colas,}
\author[b]{Petar Suman,}
\author[b]{Bowei Zhang,}
\author[b]{and E. Paul S. Shellard}

\affiliation[a]{Kavli Institute for Cosmological Physics, University of Chicago,
5640 South Ellis Ave., Chicago, IL 60637, USA}
\affiliation[b]{Department of Applied Mathematics and Theoretical Physics, University of Cambridge, Wilberforce Road, Cambridge, CB3 0WA, UK}
\affiliation[c]{AstroParticule et Cosmologie, Université Paris Diderot, 10 rue Alice Domon et Léonie Duquet, 75205 Paris Cedex 13, France}

\abstract{
Primordial non-Gaussianities offer a unique window into the
dynamics of inflation. Interactions with additional fields can induce dissipation and noise, leaving distinctive imprints
on the primordial bispectrum.
Even weak dissipation can produce a pronounced enhancement near folded triangle configurations.
We develop a numerical pipeline that accurately resolves this
enhancement and use it to characterise the bispectrum shapes and
amplitudes predicted by the Open Effective Field Theory of Inflation.
A principal component analysis reveals that three combinations of
the fifteen cubic interactions capture most of the observational
sensitivity of the Cosmic Microwave Background (CMB).
Applying our pipeline to \textit{Planck 2018} data, we find no statistically significant evidence for dissipative non-Gaussianities.
We further perform a joint power spectrum and bispectrum analysis
of a concrete model of dissipative inflation via scalar production.
We find that current bispectrum measurements tighten
the constraints on the microscopic mass scales, partially lifting
the degeneracies left by the power spectrum alone. Our framework
lays the groundwork for targeted searches for dissipative
signatures in future CMB and galaxy surveys.

} 

\maketitle

\section{Introduction}

Inflation provides a framework in which microscopic physics operating at energies far beyond those accessible to terrestrial experiments is imprinted in cosmological correlations \cite{Guth:1980zm,Linde:1981mu}. Measurements of the primordial scalar power spectrum have established the approximate scale invariance of the initial fluctuations, but leave a large degeneracy among possible inflationary dynamics \cite{Planck:2018jri}. Primordial non-Gaussianities (PNGs) can help lift this degeneracy by probing the interactions, particle content and quantum state of the degrees of freedom active during inflation. They are therefore an increasingly important target for both Cosmic Microwave Background (CMB) observations and Large-Scale-Structure (LSS) surveys.

The leading statistic sensitive to primordial non-Gaussianity is the bispectrum of the curvature perturbation,
\begin{align}
    \left\langle
    \zeta_{\mathbf{k}_1}\zeta_{\mathbf{k}_2}\zeta_{\mathbf{k}_3}
    \right\rangle
    =
    \left(2\pi\right)^3
    \delta^{(3)}\!\left(\mathbf{k}_1+\mathbf{k}_2+\mathbf{k}_3\right)
    B_\zeta\!\left(k_1,k_2,k_3\right)\,.
    \label{eq:intro_bispectrum_definition}
\end{align}
Its overall amplitude measures the strength of the interactions relative to the Gaussian fluctuations, conventionally through $f_{\mathrm{NL}}$, while its dependence on the momentum triangle encodes when and how these interactions took place. This dependence is contained in the shape function $S\left(x_{1},x_{2}\right)$: 

\begin{equation}\label{eq:shape_definition}
    B_\zeta\!\left(k_1,k_2,k_3\right)=\frac{18}{5}\fnl P_{\zeta}^2 \frac{S\left(x_{1},x_{2}\right)}{k_{1}^{2}k_{2}^{2}k_{3}^{2}}\quad,\quad x_{1,2}=\frac{k_{1,2}}{k_{3}}
\end{equation}

In canonical single-field slow-roll inflation, non-Gaussianities are suppressed by slow-roll parameters \cite{Maldacena:2002vr}. Larger signals can arise in several ways. A reduced sound speed enhances the derivative self-interactions of the adiabatic mode and generates the family of shapes conventionally searched for using the equilateral and orthogonal templates \cite{Cheung:2007st,Planck:2019kim}. Additional light fields can instead generate local non-Gaussianity, whereas fields with masses near the Hubble scale leave non-analytic and potentially oscillatory signatures in squeezed configurations, providing the basis of cosmological-collider spectroscopy \cite{Chen:2009zp,Chen:2009we,Chen:2010xka,Arkani-Hamed:2015bza,Arkani-Hamed:2018kmz,Baumann:2021fxj,Colas:2025ind, Yu:2026lid}. Excited initial states provide another distinct possibility and typically enhance flattened or folded momentum configurations \cite{Holman:2007na,Chen:2006nt,Meerburg:2009ys,Agullo:2010ws,Agarwal:2012mq,Green:2020whw}. The local, equilateral, and orthogonal templates therefore provide useful observational benchmarks, but they do not span the full space of physically motivated primordial bispectra.

\paragraph{Dissipative inflation.} In this work we focus on scenarios in which the inflationary clock exchanges energy and information with additional, unobserved degrees of freedom. After coarse graining, this sector acts as an environment for the adiabatic fluctuation \cite{Colas:2023wxa,Colas:2024lse}. It generally induces dissipation, while its fluctuations provide stochastic noise. The environment need not be in thermal equilibrium. Warm inflation provides an important thermal realization \cite{Berera:1995ie,Berera:1999ws,Bastero-Gil:2014raa,Bastero-Gil:2019gao,Mirbabayi:2022cbt, Yu:2026lid}, whereas non-adiabatic particle production can create a highly occupied but non-thermal environment \cite{Anber:2009ua,Peloso:2022ovc,Creminelli:2023aly}.

An effective description involving the clock alone is local only when the environmental correlation lengths and memory times are sufficiently short compared with the scales resolved by the inflationary perturbations~\cite{Colas:2022hlq,Cespedes:2026fdp}. This condition is non-trivial. For example, integrating out light gauge fields produced close to horizon crossing generally leaves non-local dynamics. Yet, in the presence of a hierarchy of scales such as in the scalar-production model of Ref.~\cite{Creminelli:2023aly}, heavy particles can be amplified during a short sub-Hubble instability. Under these conditions reviewed below, their coarse-grained influence on the clock becomes approximately local in space and time and universal properties that do not depend on the microphysical details of the models emerge. 

The appropriate framework for organizing such local dynamics is the Open Effective Field Theory of Inflation \cite{LopezNacir:2011kk,Salcedo:2024smn}. In the standard EFT of Inflation, the Goldstone boson associated with the spontaneous breaking of time translations evolves through a local, unitary action \cite{Cheung:2007st}. Once environmental degrees of freedom have been traced out, its reduced dynamics must instead be formulated in terms of a non-equilibrium EFT on a Schwinger--Keldysh contour. The resulting influence functional contains dissipative cross-contour interactions constrained by unitarity, locality and the non-linearly realized inflationary symmetries. 

At quadratic order these operators describe propagation and dissipation of the curvature perturbation $\zeta$, together with an environmental Gaussian noise sourcing its statistics. At cubic order, they capture a substantially richer set of effects: ordinary nonlinearities of the deterministic dynamics, nonlinear dissipative response, multiplicative noise, and intrinsically non-Gaussian noise. This separation is particularly useful observationally because these mechanisms can produce different amplitudes and momentum dependences even when they lead to the same Gaussian power spectrum.

\paragraph{Primordial non-Gaussianities from dissipation.} Dissipative bispectra display a characteristic dependence on the strength of dissipation. In the weakly dissipative regime, fluctuations sourced deep inside the Hubble radius retain a sufficiently long memory to enhance flattened folded configurations. The resulting shape is smooth and finite, since dissipation displaces the folded singularity away from the physical momentum domain, but it need not be well represented by the usual equilateral and orthogonal templates. In the strongly dissipative regime, the system becomes overdamped and the dominant signal is generated closer to freeze-out, yielding a shape more strongly correlated with the equilateral template \cite{LopezNacir:2011kk, Turiaci:2013dka, Salcedo:2024smn, Colas:2024lse, Salcedo:2026sdn}.

Once all cubic Open-EFT operators are included, both the relative amplitudes of these contributions and their combined shape vary across parameter space. A likelihood based on a fixed template, or only on the value of $f_{\mathrm{NL}}$ in a reference configuration, can therefore discard relevant information. This also motivates searches for folded non-Gaussianity in both CMB and LSS data \cite{Salcedo:2026sdn,Yang:2026mip}. 

\paragraph{Scope of this work.}

Our aim is to confront local dissipative inflation with \textit{Planck 2018} data while retaining the full parameter dependence of the bispectrum amplitude and shape. To overcome the computational cost of projecting general primordial bispectra onto the CMB, we employ the \textit{Modal} pipeline, which expands primordial shapes in a separable basis and propagates the corresponding modes to CMB multipole space \cite{Fergusson:2009nv,Fergusson:2010dm,Liguori:2010hx,Fergusson:2014gea,Zhang:2025nyb}.

This paper extends the analysis of Ref.~\cite{Salcedo:2026sdn},
which constrained the minimal bispectrum generated by the
cubic interactions fixed by the dissipation rate and the
sound speed through symmetry. Here we include the complete
set of cubic operators of the Open EFT of Inflation at
leading order in the derivative expansion and compute their
primordial bispectra. Using their \textit{Modal} CMB
representations, we identify the combinations of interactions
best constrained by observations through a principal component
analysis. We further investigate the robustness of the
constraints derived in Ref.~\cite{Salcedo:2026sdn} to the
inclusion of additional cubic interactions. Finally, we
match the EFT to the scalar-production model of
Ref.~\cite{Creminelli:2023aly} and propagate its microscopic
parameter dependence through the same pipeline.

Beyond presenting new observational constraints, this work
is intended to serve as a field guide to primordial
non-Gaussianities from dissipative inflation. We bring together
the theoretical foundations, analytical and numerical methods,
and observational tools required to follow dissipative signatures
from their microscopic origin to their imprint on the CMB.
We explore both the model-independent constraints on the Open EFT
and their implications for the parameter space and scale hierarchies
of a concrete microscopic realization.

The scalar power spectrum and bispectrum probe complementary
combinations of parameters. While the former constrains a
combination of the Gaussian noise amplitude, the symmetry-breaking
scale and the dissipative response, the latter is directly
sensitive to non-linear response coefficients and higher noise
cumulants. In a microscopic model, these coefficients are related
through the underlying dynamics. The bispectrum can therefore
distinguish between microscopic theories that predict the same
scalar power spectrum. A central question of our joint analysis
is how much of this additional information is already accessible
with current observations.

We restrict attention to local, approximately Markovian single-clock dynamics in the decoupling limit, assuming a sufficient separation between the Hubble and environmental scales. We truncate the Open EFT at leading order in the derivative expansion and at cubic order in fluctuations, and evaluate primordial correlators at tree level in the approximately scale-invariant limit.

\paragraph{Main results.}
We present a systematic search for dissipative primordial
non-Gaussianities using \textit{Planck 2018} data, encompassing
all fifteen cubic interactions of the Open EFT of Inflation at
the derivative order considered in this work. Our main findings
are fourfold.

\begin{itemize}

    \item \textit{Observational constraints on the Open EFT.}
Despite the diversity of primordial shapes generated by the
fifteen cubic interactions, we find that three principal
components account for more than $99\%$ of the trace of the
CMB Fisher matrix at each of the dissipation rates examined.
At strong dissipation, these components capture three
characteristic features of the dissipative bispectrum:
an approximately equilateral shape, a folded enhancement
and a ridge-like structure. Their joint analysis reveals
no compelling evidence for a departure from primordial
Gaussianity. We further show that extending the minimal
bispectrum of Ref.~\cite{Salcedo:2026sdn} with additional
cubic interactions can relax the constraints on the sound
speed and dissipation rate, while preserving the characteristic
degeneracy between these two parameters.

    \item \textit{Joint constraints on dissipative inflation.}
    We perform a joint power spectrum and bispectrum analysis of
    a microscopic model of dissipative inflation via scalar
    production \cite{Creminelli:2023aly}. At fixed dissipation,
    the scalar amplitude tightly constrains the combination
    $M^7/m^{13}$, while leaving a broad range of individual
    masses compatible with observations. The bispectrum provides
    additional sensitivity to the particle-production parameter
    $\xi$ through nonlinear dissipation and multiplicative noise.
    We find that including the \textit{Planck} bispectrum tightens the constraints on both mass parameters
    $m$ and $M$, as well as on the background parameter
    $\rho=\dot{\phi}_0/f$. In particular, the bispectrum suppresses
    the high-mass tails of the posterior distributions, partially
    lifting the degeneracies left by the power spectrum alone.

    \item \textit{Precision computation of dissipative correlators.}
    We develop a numerical method to evaluate the full momentum
    dependence of the tree-level bispectrum across the cubic
    operator basis. A definite-frequency decomposition of the
    Schwinger--Keldysh propagators allows us to deform the
    integration contours separately for each frequency component.
    This resolves the rapidly oscillating early-time contributions
    responsible for the folded enhancement at weak dissipation.

    \item \textit{Phenomenology of dissipative non-Gaussianities.}
    We characterise the dependence of the bispectrum shape and
    amplitude on the EFT parameters. We explain the transition
    from folded to approximately equilateral shapes as dissipation
    increases, and identify additional structures generated by
    nonlinear noise interactions. We further derive the squeezed
    scaling of the bispectrum, tracing its dependence on dissipation
    to the competition between early- and late-time contributions,
    and validate our analytical estimates against numerical
    calculations.

\end{itemize}

\paragraph{A reader's guide.}
The paper is organised as follows.
In \Sec{sec:dissipative_inflation}, we introduce dissipative
inflation from two complementary perspectives, presenting the
Open EFT of Inflation \cite{Salcedo:2024smn} and one of its microscopic realisations through
scalar production \cite{Creminelli:2023aly}.
In \Sec{sec:comput}, we derive the power spectrum and tree-level
bispectra using the Schwinger--Keldysh formalism and develop a
numerical strategy for their precise evaluation, with particular
attention to the computational challenges of weak dissipation.
In \Sec{sec:pheno}, we explore the phenomenology of dissipative
bispectra, characterising their shapes and amplitudes across
the EFT parameter space. We pay particular attention to the
origin of the folded enhancement and the fate of the single-clock
consistency relation in the squeezed limit.
The second part of the paper is devoted to confronting these
predictions with observations.
In \Sec{sec:cmb_bispectrum}, we review the CMB bispectrum
likelihood and the \textit{Modal} estimator used to efficiently
compare primordial predictions with CMB data.

Readers primarily interested in the observational results
may proceed directly to the following two sections.
In \Sec{sec:EFT_constraints}, we confront the Open EFT of
Inflation with \textit{Planck 2018} data, identify the
principal components of the dissipative bispectrum best
constrained by observations and investigate how additional
cubic interactions modify the constraints on the dissipation
rate and sound speed.
In \Sec{sec:Paolo_constraints}, we perform a joint analysis
of the power spectrum and bispectrum for dissipative inflation
via scalar production, discussing the interplay between
observational constraints and theoretical consistency conditions.
We summarise our findings and discuss future directions
in \Sec{sec:conclusions}.

Several technical developments are collected in the appendices.
Appendix~\ref{app:powercounting} introduces a power counting
for the Open EFT of Inflation and discusses the relative
importance of classical and quantum fluctuations.
Appendix~\ref{app:propagators} derives the retarded and Keldysh
propagators and the scalar power spectrum from the path integral,
while Appendix~\ref{app:unitary} discusses the recovery of the
unitary limit through a suitable $i\epsilon$ prescription.
Appendix~\ref{app:fnl} collects the expressions for the bispectrum
amplitudes generated by each cubic operator.
Appendix~\ref{app:numerics} details the numerical evaluation
of the Schwinger--Keldysh integrals, classified according to
the number of retarded propagators.
Appendix~\ref{app:squeezed} extends the squeezed-limit
analysis to the full cubic operator basis and examines the
convergence of the corresponding time integrals. Finally, Appendix~\ref{app:bispectrum_convergence} establishes the
convergence conditions for the bispectrum time integrals at fixed
external momenta as a function of the dissipation rate.

%%%%%%%%%%%%%%%%%%%%%%%%%%%%%%%%%%%%%%%%%%%%%%%%%%%%%%%%%%%%%%%%%%%%%%%%%%%%%%%%%%%%%%%%%%%%%%%%%%%%%%%%%%%%%%%%%%%%%%%%%%%%%%%%

\section{Dissipative inflation}\label{sec:dissipative_inflation}

The vanilla scenario of inflation correspond to a single scalar degree of freedom, the clock, driving the inflationary background, with the other relevant degree of freedom being the massless spin-2 gravitons, with a tensor power spectrum that is slow-roll suppressed relative to the power spectrum of curvature perturbations.

There are plenty of scenarios of inflation where we can find additional degrees of freedom, let it be scalars, such as multi-field inflation \cite{Colas:2021llj,Colas:2022hlq}, vectors, such as gauge inflation \cite{Anber:2009ua,Anber_2010}, or higher spin particles, such as the cosmological collider scenario \cite{Chen:2009we,Chen:2009zp,Arkani-Hamed:2015bza}. These additional degrees of freedom are not directly inaccessible through primordial correlator and its presence can only be inferred through the non-Gaussianities left in primordial perturbations. This is possible as the clock exchanges energy and information with these additional degrees of freedom. Once these degrees of freedom are not observed explicitly, they act as an environment for the adiabatic fluctuation \cite{LopezNacir:2011kk, Salcedo:2024smn}. The coupling between the clock and the additional degrees of freedom may change the state of the clock, from a pure state to a mixed state \cite{Colas:2022hlq,Colas:2022kfu,Colas:2024xjy,
Burgess:2024eng}. This is, in the presence of additional degrees of freedom, the evolution of the state of the clock becomes non-Hamiltonian. 

In some of these scenarios this deviation of Hamiltonian time evolution is neglible, due to the small population of the additional degrees of freedom \cite{Burgess:2024heo}. An example of this suppression is the cosmological collider scenario with the thermal suppression $e^{-\frac{\pi m}{H}}$. However, there are other scenarios where the deviations from Hamiltonian time evolution cannot be neglected, for example when a complex scalar develops an instability leading to a large population. The effect of the environment is twofold: the response of the environment modifies the deterministic evolution of the inflaton via dissipation, while fluctuations of the environment provide a stochastic source via noise 
\cite{Salcedo:2024smn,Colas:2025app,Cespedes:2026fdp}. 

In general, neither thermality nor detailed balance is implied by this terminology. Warm inflation \cite{Berera:1995ie, berghaus2025} provides an important thermal realization, whereas particle production can generate a highly occupied but non-thermal environment \cite{Anber:2009ua, Peloso:2022ovc, Creminelli:2023aly}. In this work we focus on the latter possibility and assume that the environmental response is sufficiently local in time and space to admit a derivative expansion around the Hubble scale.

This section first introduces the open effective field theory that captures such local single-clock dynamics. We then discuss the scalar-production model of Ref.~\cite{Creminelli:2023aly}, which provides a concrete microscopic realization and predicts a particular subspace of the EFT coefficients.\\

\subsection{The Open EFT of Inflation}\label{subsec:open_efti}

The standard EFT of Inflation organizes the dynamics of the pseudo-Goldstone boson $\pi$ of time-translation symmetry breaking in a local action \cite{Cheung:2007st}. This construction describes a conservative and unitary evolution which is appropriate when the inflaton field evolves in isolation. Once unobserved degrees of freedom are populated and affect the evolution of the clock, the natural generalization is instead an open effective functional defined on a Schwinger--Keldysh contour \cite{Salcedo:2024smn}. The field is doubled into \(\pi_+\) and \(\pi_-\), associated respectively with the forward and backward branches of the contour. The effective functional can be decomposed as
\begin{align}
    S_{\mathrm{eff}}\left[\pi_+\,,\pi_-\right]
    =S_\pi\left[\pi_+\right]-S_\pi\left[\pi_-\right]
    +S_{\mathrm{IF}}\left[\pi_+\,,\pi_-\right]\,.
    \label{eq:open_influence_functional}
\end{align}
The influence functional \(S_{\mathrm{IF}}\) contains the cross-branch interactions generated by tracing over the environment \cite{Colas:2025app,Fumagalli:2026ebh}. It encodes dissipative and stochastic effects generated by the presence of a medium and vanishes in the closed/conservative limit.

\paragraph{Unitarity and symmetries.} Even when the microphysics is unknown, constraints can still be placed on the effective dynamics using unitarity, symmetries and locality. The existence of an underlying unitary evolution accounting for both the dynamics of the system and the bath imposes the non-equilibrium constraints \cite{Glorioso:2016gsa,Liu:2018kfw}
\begin{align}
    S_{\mathrm{eff}}\left[\pi\,,\pi\right]&=0\,,\qquad
    S_{\mathrm{eff}}\left[\pi_+\,,\pi_-\right]
    =-S_{\mathrm{eff}}^*\left[\pi_-\,,\pi_+\right]\,,\qquad
    \operatorname{Im}S_{\mathrm{eff}}\left[\pi_+\,,\pi_-\right]\geq0\,.
    \label{eq:open_constraints}
\end{align}
It is convenient to introduce the retarded $\pir$ and advanced combinations $\pia$
\begin{align}
    \pi_r&=\frac{\pi_++\pi_-}{2}\,,
    \qquad \pi_a=\pi_+-\pi_-\,.
    \label{eq:ra_basis_section_two}
\end{align}
In this basis every term contains at least one advanced field. Terms with an odd number of advanced fields have real coefficients, whereas terms with an even number have purely imaginary coefficients. Positivity further constrains the imaginary part of the functional \cite{Colas:2025app}.

The inflationary dynamics also determines the relevant symmetry breaking pattern. In the conservative/closed EFT of Inflation \cite{Cheung:2007st}, the absence of an environment makes that there is no term mixing the branches of the Schwinger-Keldysh contour. The two branches of the path integral hence carry independent copies of the shift symmetries experienced by $\pi$ under time translation and boosts: this is the \textit{strong} version of the symmetry \cite{Firat:2025upx}. Dissipative and stochastic effects induced by the presence of a bath generate mixing between the branches of the Schwinger-Keldysh contour such that the open dynamics preserve only their diagonal subgroup: this is the \textit{weak} version of the symmetry. This type of \textit{strong-to-weak} spontaneous symmetry breaking 
\begin{align}
    \text{shift}_+ \times \text{shift}_- \, \rightarrow \, \text{shift}_r 
\end{align}
plays a key role in the understanding of global symmetries in dissipative systems and the emergence of fluctuating hydrodynamics \cite{2016RPPh...79i6001S}.
Explicitly, if \(\uppi\) denotes the Goldstone field before canonical normalization, diagonal time translation $t \rightarrow t + \epsilon$ acts as
\begin{align}
    \uppi_r\left(t\,,\mathbf{x}\right)
    &\longrightarrow
    \uppi_r\left(t+\epsilon\,,\mathbf{x}\right)-\epsilon\,
    &
    \uppi_a\left(t\,,\mathbf{x}\right)
    &\longrightarrow
    \uppi_a\left(t+\epsilon\,,\mathbf{x}\right)\,,
    \label{eq:diagonal_time_translations_section_two}
\end{align}
such that $\uppi_r$ non-linearly transforms under time-translation and boosts while $\uppi_a$ transforms as a regular scalar \cite{Hongo:2018ant, Salcedo:2024smn}. This is the symmetry we will impose on our effective functional. 

\paragraph{Open functional.}
We define canonically normalized fields by \(\pi_r=f_\pi^2\uppi_r\) and \(\pi_a=f_\pi^2\uppi_a\) where $f_\pi$ is the symmetry breaking scale \cite{Salcedo:2024smn}. At leading order in slow-roll, their relation to the curvature perturbation is
\begin{align}
    \zeta=-\frac{H}{f_\pi^2}\pi_r\,.
    \label{eq:zeta_pi_section_two}
\end{align}
We work in the decoupling limit \cite{Salcedo:2025ezu} and retain the leading local operators with at most one derivative per field. The quadratic functional is 
\begin{align}
    S_{\mathrm{eff}}^{(2)}
    =\int \mathrm{d}^4x\,
    \Big[
    a^2\pi_r'\pi_a'
    -c_s^2a^2\partial_i\pi_r\partial^i\pi_a
    -a^3\gamma\pi_r'\pi_a
    +i\beta_1a^4\pi_a^2
    \Big]\,.
    \label{eq:quadratic_open_efti_section_two}
\end{align}
Here \(c_s\) is the propagation speed of the adiabatic mode, \(\gamma\) is the additional friction coefficient, and \(\beta_1\) controls the amplitude of the environmental fluctuations. More general quadratic noise kernels contain derivatives acting on \(\pi_a\) \cite{Salcedo:2024smn}; they are consistently omitted in the minimal parameter spaces considered in this work, the corrections $(\partial_i \pi_a)^2$ and $\dot{\pi}_a^2$ being suppressed in derivatives.

As we will now see, this symmetry fixes nonlinear completions of several quadratic operators. Among the whole set of cubic operators with at most one derivative acting on the fields, 
\begin{align}\label{eq:canonormcub}
S_{\mathrm{eff}}^{(3)} =   \frac{1}{f_\pi^2} \int & \dd^4 x \Big\{\Big[4 \alpha_2 -  \frac{3}{2} (c^2_s-1) \Big]  a \pir^{\prime2} \pi'_{a} +\frac{1}{2} (c^2_s-1) a \left[\left(\partial_i \pir \right)^2 \pi'_a + 2 \pi'_{r}	\partial_i \pir  \partial^i \pia \right] \\
& \qquad \quad + \left(4 \gamma_2 - \frac{\gamma}{2}\right)  a^2\pir^{\prime2} \pia	+ \frac{\gamma}{2} a^2	\left(\partial_i \pir \right)^2 \pia \nonumber \Big. \\
&+ i \Big[\left(2\beta_7-\beta_3\right) a^2 \pi'_{r} \pi'_{a} \pia + \beta_3 a^2 \partial_i \pir  \partial^i \pia \pia + 2(\beta_6 - \beta_8) a \pi'_{r} \pia^{\prime2} \Big. \nonumber \\
& \qquad \quad - 2\beta_5 a^3 \pir^{\prime} \pia^2  - 2 \beta_6 a \pir^{\prime} (\partial_i\pia)^2 \Big]  \Big. \nonumber\\
&+\delta_1 a^4 \pia^3 + (\delta_5- \delta_2) a^2 \pia^{\prime2} \pia  + \delta_2 a^2 (\partial_i \pia)^2 \pia - \delta_4 a  (\partial_i \pia)^2 \pi'_a + (\delta_4-\delta_6) a \pia^{\prime3} \Big\}\,,  \nonumber
\end{align}
the first two lines of Eq.~\eqref{eq:canonormcub} are essentially controlled by the coefficients appearing in Eq.~\eqref{eq:quadratic_open_efti_section_two}. In the analysis below, we have dropped the term $- 2 \beta_4  a \partial_i \pir  \partial^i \pia \pi'_{a}$ present in \cite{Salcedo:2024smn}. This is due to the fact that its presence is related via the underlying retarded symmetry \eqref{eq:diagonal_time_translations_section_two} to a term of the form $\dpia^{2}$ in the quadratic influence functional \eqref{eq:quadratic_open_efti_section_two}. The presence of this term would change the Keldysh propagator, and hence introduce an extra dependence of the shape function \eqref{eq:shape_definition} that lies beyond the scope of this work. 

Notice the presence of $c_s$ and $\gamma$ in \Eq{eq:canonormcub}, already present in $S_{\mathrm{eff}}^{(2)}$. It makes that the generation of primordial non-Gaussianities become inevitable whenever $c_s \neq 1$ or $\gamma \neq 0$. The two-parameter Open-EFT analysis considered in \cite{Salcedo:2026sdn} is obtained by retaining only the symmetry completions controlled by \(c_s\) and \(\gamma\).
In Eq.~\eqref{eq:canonormcub}, the vertices linear in \(\pi_a\) modify the deterministic equation of motion through classical non-linearities. 
The vertices proportional to \(\pi_a^2\) describes multiplicative noise, namely a noise amplitude that depends on the state of the system. Finally, \(\mathcal{O}(\pi_a^3)\) controls the leading local three-point cumulant of the noise. 

\paragraph{Power counting.} The cubic functional in Eq.~\eqref{eq:canonormcub} contains nonlinear response, multiplicative noise, and non-Gaussian noise operators. Although all contribute to the bispectrum at cubic order, their derivatives make them sensitive to different physical scales. Appendix~\ref{app:powercounting} organizes these operators using the local retarded kernel deduced from \Eq{eq:quadratic_open_efti_section_two},
\begin{align}
    K_R\simeq-\omega^2+c_s^2k_{\rm phys}^2-i\gamma\omega\,.
\end{align} 
When \(\gamma\ll H\), fluctuations evolve approximately as propagating waves near freeze-out, with \(\omega\sim \pm \,c_sk_{\rm phys}\sim H\). When \(\gamma\gg H\), friction dominates over inertia: the relevant modes instead satisfy \(\omega\sim - \, i c_s^2k_{\rm phys}^2/\gamma\sim H\). A time derivative therefore costs more than a spatial derivative in the strongly dissipative regime. Among the displayed cubic structures, this local counting identifies \(\pi_a(\partial_i\pi_r)^2\) as the least irrelevant at large dissipation and explains why several vertices containing time derivatives become less important at long wavelengths. This is an ordering by derivatives, not a prediction that one operator dominates the observed bispectrum: the noise and nonlinear-response coefficients are independent in general, and their contributions must ultimately be compared using the inflationary time integrals. More details about the power counting of the Open EFToI can be found in Appendix~\ref{app:powercounting}.

\subsection{A UV model: \textit{Dissipative Inflation via Scalar Production}}\label{subsec:scalar_production_model}

A particular realisation of the Open EFT of Inflation is given by the model of Ref.~\cite{Creminelli:2023aly}. In addition to the inflaton \(\phi\), it contains a complex scalar \(\chi\) charged under a softly broken global \(U(1)\) symmetry. The microscopic action is
\begin{align}
    S=\int \mathrm{d}^4x\sqrt{-g}\,
    \Bigg[&
    \frac{M_{\mathrm{Pl}}^2}{2}R
    -\frac{1}{2}\left(\partial\phi\right)^2
    -V\left(\phi\right)
    -\left\lvert\partial\chi\right\rvert^2
    +M^2\left\lvert\chi\right\rvert^2
    \nonumber\\
    &-\frac{i}{f}\partial_\mu\phi
    \left(\chi\partial^\mu\chi^*-\chi^*\partial^\mu\chi\right)
    -\frac{m^2}{2}\left(\chi^2+\chi^{*2}\right)
    \Bigg]\,.
    \label{eq:scalar_production_action_section_two}
\end{align}
The last term softly breaks the global $U\left(1\right)$ symmetry for $\chi$ and protects the hierarchy \(m\ll M\) against large radiative corrections. The derivative interaction is compatible with the approximate shift symmetry of the inflaton. 

On the quasi-de Sitter background, we define the UV parameter $\rho$ from the velocity of the inflaton background $\dot{\phi}_0 \equiv \rho f$.
The analysis assumes the schematic hierarchy
\begin{align}
    f\gg\rho\gtrsim M\gg m\gg H\,.
    \label{eq:uv_hierarchy_section_two}
\end{align}
Under this hierarchy, the model presented in \cite{Creminelli:2023aly} can be well-described within the Open EFT framework presented in Sec.~\ref{subsec:open_efti}.
The time-dependent derivative mixing in Eq.~\eqref{eq:scalar_production_action_section_two} creates a narrow instability band for one linear combination of the two modes of \(\chi\). Each comoving mode crosses this band at a physical momentum of order \(M\), well inside the Hubble radius, and is amplified by approximately \(\exp\left(\pi\xi\right)\), where $\xi$ controls the instability band. In the hierarchy \eqref{eq:uv_hierarchy_section_two}, the growth exponent is
\begin{align}
    \xi\simeq\frac{m^4}{8H\rho M^2}\,.
    \label{eq:xi_section_two}
\end{align}
Significant production requires \(\xi\gtrsim\mathcal{O}(1)\). The duration of the instability satisfies \(H\Delta t\sim m^2/M^2\ll1\). Because production takes place on parametrically short spatial and temporal scales, many independent \(\chi\) modes contribute within a Hubble patch and their coarse-grained response is approximately local. This is the essential difference from gauge-field production whose instability persists near horizon crossing. 

After coarse graining the produced particles, $\chi$ plays the role of an environmental bath on top of which the inflaton's perturbations propagate. Let \(\varphi\) denote the inflaton fluctuation in the conventions of Ref.~\cite{Creminelli:2023aly}. Neglecting slow-roll-suppressed potential terms, the local dynamics through quadratic order in fluctuations is captured by
\begin{align}
    \varphi''+\left(2H+\gamma\right)a\varphi'
    -\partial_i^2\varphi
    \simeq{}&
    \frac{\gamma}{2\rho f}
    \left[
    \left(\partial_i\varphi\right)^2
    -2\pi\xi\varphi^{\prime2}
    \right]
    -\frac{a^2m^2}{f}
    \left[
    1+2\pi\xi\frac{\varphi'}{a\rho f}
    \right]
    \delta\mathcal{O}_S\,.
    \label{eq:uv_nonlinear_langevin_section_two}
\end{align}
The additional friction is exponentially sensitive to the amount of particle production,
\begin{align}
    \gamma\simeq
    \frac{\xi m^4}{\pi M f^2}
    \exp\left(2\pi\xi\right)\,.
    \label{eq:gamma_uv_section_two}
\end{align}
Equation~\eqref{eq:uv_nonlinear_langevin_section_two} displays on its right-hand side three physically distinct sources of non-Gaussianity: non-linear dissipation, multiplicative noise through the dependence of the noise amplitude on \(\varphi'\), and an intrinsic three-point cumulant of the noise. Indeed, introducing the shorthand \(\delta\mathcal{O}_S^{[n]}\equiv\delta\mathcal{O}_S\left(\eta_n,\,\mathbf{k}_n\right)\), the stochastic component \(\delta\mathcal{O}_S\) is described through its leading local cumulants, which are
\begin{align}
    \left\langle\delta\mathcal{O}_S^{[1]}\delta\mathcal{O}_S^{[2]}\right\rangle
    &\simeq
    \left(2\pi\right)^3
    \delta^{(3)}\left(\mathbf{k}_1+\mathbf{k}_2\right)
    \delta\left(\eta_1-\eta_2\right)
    \frac{\nu_{\mathcal O}}{a^4\left(\eta_1\right)}\,
    \label{eq:uv_noise_two_point_section_two}\\
    \left\langle
    \delta\mathcal{O}_S^{[1]}
    \delta\mathcal{O}_S^{[2]}
    \delta\mathcal{O}_S^{[3]}
    \right\rangle
    &\simeq
    \left(2\pi\right)^3
    \delta^{(3)}\left(\mathbf{k}_1+\mathbf{k}_2+\mathbf{k}_3\right)
    \delta\left(\eta_1-\eta_2\right)
    \delta\left(\eta_1-\eta_3\right)
    \frac{\nu_{\mathcal O^3}}{a^4\left(\eta_1\right)a^4\left(\eta_2\right)}\,.
    \label{eq:uv_noise_three_point_section_two}
\end{align}
At leading order, their amplitudes are
\begin{align}
    \nu_{\mathcal O}
    &\simeq\frac{M}{m}\frac{\exp\left(4\pi\xi\right)}{4\pi^2}\,, \qquad
    \nu_{\mathcal O^3}
    \simeq\frac{\exp\left(6\pi\xi\right)}{\pi^2m^2}\,,
    \label{eq:uv_noise_amplitudes_section_two}
\end{align}
which controls the Gaussian and non-Gaussian statistics of the bath respectively.

The matching to the canonically normalized Open-EFT fields follows from \(\zeta=-H\varphi/(\rho f)\), which gives \(f_\pi^2=\rho f\) and identifies \(\varphi=\pi_r\). 
The subset of operators from Eq.~\eqref{eq:canonormcub} needed for the scalar-production matching is
\begin{align}
    \left.S_{\mathrm{eff}}^{(3)}\right|_{\mathrm{obs}}
    =\frac{1}{f_\pi^2}\int \mathrm{d}^4x\,
    \Bigg\{&
    \left[4\alpha_2-\frac{3}{2}\left(c_s^2-1\right)\right]
    a\pi_r^{\prime2}\pi_a'
    +\frac{c_s^2-1}{2}a
    \left[
    \left(\partial_i\pi_r\right)^2\pi_a'
    +2\pi_r'\partial_i\pi_r\partial^i\pi_a
    \right]
    \nonumber\\
    &+\left(4\gamma_2-\frac{\gamma}{2}\right)a^2\pi_r^{\prime2}\pi_a
    +\frac{\gamma}{2}a^2\left(\partial_i\pi_r\right)^2\pi_a
    -2i\beta_5a^3\pi_r'\pi_a^2
    +\delta_1a^4\pi_a^3
    \Bigg\}\,.
    \label{eq:cubic_open_efti_section_two}
\end{align}
Translating  \eqref{eq:cubic_open_efti_section_two} into a Langevin and comparing with \eqref{eq:uv_nonlinear_langevin_section_two} has been done in \cite{Salcedo:2024smn}; it yields the matching
\begin{align}
    c_s&=1\,,
    &\gamma&=\frac{\xi m^4}{\pi M f^2}\exp\left(2\pi\xi\right)\,,&
    8\gamma_2&=\left(1-2\pi\xi\right)\gamma\,,\nonumber\\
    \beta_1&=\frac{m^4}{2f^2}\nu_{\mathcal O}\,,
    &\beta_5&=-2\pi\xi\beta_1\,,&
    6\delta_1&=\frac{\rho m^6}{f^2}\nu_{\mathcal O^3}\,,
    \label{eq:uv_open_matching_section_two}
\end{align}
and a vanishing $\alpha_{2}$. Hence, the model should be viewed as a partial UV completion of the open EFT. It specifies the degrees of freedom responsible for particle production and permits a controlled matching onto local stochastic dynamics.

%%%%%%%%%%%%%%%%%%%%%%%%%%%%%%%%%%%%%%%%%%%%%%%%%%%%%%%%%%%%%%%%%%%%%%%%%%%%%%%%%%%%%%%%%%%%%%%%%%%%%

\section{Computing dissipative correlators}
\label{sec:comput}

Cosmological correlators are computed using the standard in-in, or Schwinger--Keldysh, formalism \cite{Schwinger:1960qe,Keldysh:1964ud}, which applies to both closed and open systems.\footnote{For closed systems, the wavefunction approach provides a complementary perspective, with useful connections to scattering amplitudes \cite{Baumann:2020dch,Salcedo:2022aal,AguiSalcedo:2023nds,Melville:2021lst,Goodhew:2020hob,Benincasa:2022gtd,Baumann:2021fxj}.} The observables of interest are equal-time correlators of $\pi_r$ at the late-time boundary $\eta\to0^{-}$, where the two contour branches are identified and $\pi_a=0$.

Splitting the effective functional into quadratic and interaction terms gives a perturbative expansion around the Gaussian theory.
Expanding the interaction weight as $e^{iS_{\rm int}}=1+iS_{\rm eff}^{(3)}+\cdots$ and using the vanishing of odd correlators in the Gaussian theory gives
\begin{align}
    \left\langle
        \prod_{i=1}^{3}\pi_r(0,\mathbf{k}_i)
    \right\rangle_c
    &=
    i\left\langle
        \left[\prod_{i=1}^{3}\pi_r(0,\mathbf{k}_i)\right]
        S_{\rm eff}^{(3)}
    \right\rangle_{0,c}
    +\cdots\,.
    \label{eq:bispectrum_perturbative_expansion}
\end{align}
For a generic cubic vertex
\begin{align}
    S_{\rm eff}^{(3)}
    &=
    \int\mathrm{d}^4x\,\lambda(x)
    \prod_{j=1}^{3}
    \left[\mathcal D_j\pi_{\alpha_j}(x)\right]\,,
    \qquad \alpha_j\in\{r,a\}\,,
\end{align}
where $\mathcal D_j$ denotes any derivatives acting on the corresponding field, Wick's theorem yields for a spatially homogeneous coupling $\lambda(x)=\lambda(\eta)$
\begin{align}
    \left\langle
        \prod_{i=1}^{3}\pi_r(0,\mathbf{k}_i)
    \right\rangle_c
    &=
    i(2\pi)^3
    \delta^{(3)}\left(\sum_{i=1}^{3}\mathbf{k}_i\right)
    \int_{-\infty}^{0}\mathrm{d}\eta\,\lambda(\eta)
    \left[
        \prod_{j=1}^{3}   
            \mathcal D_j
            \left\langle
                \pi_r(0,\mathbf{k}_j)
                \pi_{\alpha_j}(\eta,-\mathbf{k}_j)
            \right\rangle_0'
        +\mathrm{perm.}
    \right]\,.
\end{align}
Here $\mathcal D_j$ acts on the interaction-time argument, with spatial derivatives replaced by $-i\mathbf{k}_j$, and $\mathrm{perm.}$ denotes the remaining five assignments of external momenta to the three vertex fields.
The permutations run over the six pairings of the external fields with the three fields at the vertex, with each derivative acting on the interaction-point argument of its propagator.
Wick's theorem hence pairs each external field with one field at the cubic vertex, yielding products of three free propagators summed over the allowed contractions. Derivatives in the vertex act on the corresponding propagators at the interaction point. Spatial translation invariance then produces the momentum-conserving delta function, leaving a single conformal-time integral.

We first collect the propagators and the resulting power spectrum, then describe the Feynman rules and numerical evaluation of the bispectrum.

%%%%%%%%%%%%%%%%%%%%%%%%%%%%%%%%%%%%%%%%%%%%%%%%%%%%%%%%%%%%%%%%%%%%%%%%%%%%%%%%%%%%%%%%%%%%%%%%%%%%%%%%

\subsection{Propagators and power spectrum}
\label{subsec:propagators_power_spectrum}

The quadratic functional in Eq.~\eqref{eq:quadratic_open_efti_section_two} determines the propagators entering the perturbative calculation of cosmological correlators \cite{Salcedo:2024smn}. We work at leading order in slow roll, taking $a=-1/(H\eta)$ and treating $H$, $c_s$, $\gamma$, and $\beta_1$ as constant. We retain the noise-sourced contribution, assuming that the contribution inherited from the vacuum initial state is negligible compared to it. A path-integral derivation is given in Appendix~\ref{app:propagators}.

Stripping off the momentum-conserving factor $(2\pi)^3\delta^{(3)}(\mathbf{k}+\mathbf{k}')$, the free propagators are
\begin{align}
    \left\langle
        \pi_r(\eta,\mathbf{k})\pi_r(\eta',-\mathbf{k})
    \right\rangle'
    &=G_k^K(\eta,\eta')\,,
    &
    \left\langle
        \pi_r(\eta,\mathbf{k})\pi_a(\eta',-\mathbf{k})
    \right\rangle'
    &=-iG_k^R(\eta,\eta')\,,
    \nonumber\\
    \left\langle
        \pi_a(\eta,\mathbf{k})\pi_r(\eta',-\mathbf{k})
    \right\rangle'
    &=-iG_k^A(\eta,\eta')\,,
    &
    \left\langle
        \pi_a(\eta,\mathbf{k})\pi_a(\eta',-\mathbf{k})
    \right\rangle'
    &=0\,.
    \label{eq:free_SK_contractions}
\end{align}
Here $G_k^R$ is the retarded Green function of the dissipative equation of motion, and $G_k^A(\eta,\eta')=G_k^R(\eta',\eta)$. The bispectrum requires only propagators connecting an interaction time $\eta<0$ to the late-time boundary $\eta' \rightarrow 0$. Defining
\begin{align}
    z=-c_sk\eta\,,
    \qquad
    \nu\equiv\nu_\gamma=\frac{3}{2}+\frac{\gamma}{2H}\,,
\end{align}
the retarded propagator at the boundary is
\begin{align}
    G_k^R(0,\eta)
    &=
    \frac{H^2}{c_s^3k^3}\,
    2^{\nu-1}\Gamma(\nu)\,
    z^{3-\nu}J_\nu(z)\,.
    \label{eq:retardedbdy}
\end{align}
The Keldysh propagator follows by integrating the local white-noise kernel against two retarded propagators:
\begin{align}
    G_k^K(0,\eta)
    &=
    2\beta_1
    \int_{-\infty}^{\eta}
    \mathrm{d}\eta'\,a^4(\eta')\,
    G_k^R(0,\eta')G_k^R(\eta,\eta')\,.
    \label{eq:Keldyshbdy}
\end{align}
These two functions, together with their time derivatives, provide the building blocks for the computation of the contact bispectra below.

Using $\zeta=-H\pi_r/f_\pi^2$, the late-time scalar power spectrum is
\begin{align}
    P_\zeta
    &\equiv
    \frac{H^2k^3}{f_\pi^4}G_k^K(0,0)
    =
    \frac{\beta_1H^2}{c_s^3f_\pi^4}\,
    \mathcal{G}\left(\frac{\gamma}{H}\right)\,, \qquad \mathcal{G}\left(\frac{\gamma}{H}\right)
    &\equiv 
    2^{2\nu-3}
    \frac{
        \Gamma^2(\nu)\Gamma(\nu-1)
    }{
        \Gamma\left(\nu-\frac{1}{2}\right)
        \Gamma\left(2\nu-\frac{1}{2}\right)
    }\,.
    \label{eq:Pzeta}
\end{align}
This directly relates to the observed 
primordial power spectrum $A_s^{\rm th} \equiv\Delta_\zeta^2 = P_\zeta/(2\pi^2)$, which is scale invariant in this approximation; its tilt depends on the slow evolution of the background and EFT coefficients. For $\gamma\gg H$, its amplitude scales as $A_s^{\rm th}\propto\beta_1H^2(c_s^3f_\pi^4)^{-1}\sqrt{H/\gamma}$. At fixed $c_s$, the measured scalar amplitude therefore fixes one combination of $\beta_1$, $f_\pi$, and $\gamma/H$.

For the scalar-production model presented in \Sec{subsec:scalar_production_model}, substituting the matching relations in Eq.~\eqref{eq:uv_open_matching_section_two}, with $c_s=1$, gives
\begin{align}
    A_s^{\rm th}
    &=
    \frac{4}{\pi^2}
    \frac{H^4M^7\gamma^2}{m^{13}}\,
    \mathcal{G}\left(\frac{\gamma}{H}\right)\,.
    \label{eq:hybrid_power_spectrum_section_two}
\end{align}
This expression motivates the hybrid parametrisation
$\{m,M,\gamma,\xi\}$ used in
Sec.~\ref{subsec:Parameter_strategy}. At fixed $H$ and $\gamma$,
the scalar amplitude constrains the combination $M^7/m^{13}$,
leaving a degeneracy along $M\propto m^{13/7}$. Furthermore,
the explicit dependence on the particle-production parameter
$\xi$ cancels from the power spectrum. As we shall see below,
the bispectrum retains sensitivity to $\xi$ through the
nonlinear response and noise coefficients in
Eq.~\eqref{eq:uv_open_matching_section_two}.

%%%%%%%%%%%%%%%%%%%%%%%%%%%%%%%%%%%%%%%%%%%%%%%%%%%%%%%%%%%%%%%%%%%%%%%%%%%%%%%%%%%%%%%%%%%%%%%%%%%%%%%%

\subsection{Feynman rules and bispectrum}
\label{subsec:feynman_bispectrum}

At tree level, the cubic operators in Eq.~\eqref{eq:canonormcub} generate three classes of contact diagrams, distinguished by their field content:
\begin{align}
    \left\langle
        \prod_{i=1}^{3}\pi_r(0,\mathbf{k}_i)
    \right\rangle'
    =
    \underset{\mathcal{O}{(\pi_r^2\pi_a)}}{\fignew{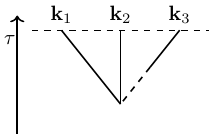}}
    +
    \underset{\mathcal{O}{(\pi_r\pi_a^2)}}{\fignew{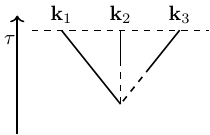}}
    +
    \underset{\mathcal{O}{(\pi_a^3)}}{\fignew{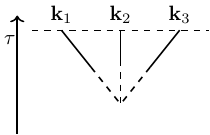}}\,.
\end{align}
These describe nonlinear response, multiplicative noise, and non-Gaussian noise, respectively. The prime removes the momentum-conserving factor $(2\pi)^3\delta^{(3)}(\mathbf{k}_1+\mathbf{k}_2+\mathbf{k}_3)$.

\begin{tcolorbox}[title=\textbf{Feynman rules.},colback=black!4,
colframe=black!55,
colbacktitle=black!12,
coltitle=black,
breakable]
The contact bispectrum follows from the Wick contractions described above, using the following rules:
\begin{itemize}
    \item Multiply the coefficient of the interaction in $S_{\rm eff}^{(3)}$ by $i$, retaining its normalization and powers of the scale factor.
    \item Contract each $\pi_r$ at the vertex with an external field through the Keldysh propagator, and each $\pi_a$ through the retarded propagator:
    \begin{align}
        \left\langle
            \pi_r(0,\mathbf{k})\pi_r(\eta,-\mathbf{k})
        \right\rangle'
        &=G_k^{K}(0,\eta)\,,
        &
        \left\langle
            \pi_r(0,\mathbf{k})\pi_a(\eta,-\mathbf{k})
        \right\rangle'
        &=-iG_k^{R}(0,\eta)\,.
    \end{align}
    \item A conformal-time derivative acts on the interaction-time argument of the corresponding propagator. A contracted pair of spatial derivatives contributes $-\mathbf{k}_i\cdot\mathbf{k}_j$.
    \item Sum over the Wick contractions, including the multiplicities from identical fields, and integrate over the interaction time. The powers of $a$ are read directly from the conformal-time action in Eq.~\eqref{eq:canonormcub}.
\end{itemize}
\end{tcolorbox}

\paragraph{Representative vertices.}
To illustrate these rules, consider the four interactions
\begin{align}
    S_{\rm eff}^{(3)}
    \supset
    \frac{1}{f_\pi^2}
    \int\mathrm{d}^4x\,
    \Bigg[
        &
        \left(4\gamma_2-\frac{\gamma}{2}\right)
        a^2\pi_r^{\prime2}\pi_a
        +\frac{\gamma}{2}
        a^2(\partial_i\pi_r)^2\pi_a
        -2i\beta_5a^3\pi_r'\pi_a^2
        +\delta_1a^4\pi_a^3
    \Bigg]\,.
    \label{eq:bispectrum_example_vertices}
\end{align}
Defining the bispectrum of the canonically normalized field by
\begin{align}
    B_\pi(k_1,k_2,k_3)
    &\equiv
    \left\langle
        \prod_{i=1}^{3}\pi_r(0,\mathbf{k}_i)
    \right\rangle'\,,
\end{align}
their respective contributions are
\begin{align}
    B_\pi^{(t)}
    &=
    \frac{2}{f_\pi^2}
    \left(4\gamma_2-\frac{\gamma}{2}\right)
    \sum_{\rm cyc}
    \int_{-\infty}^{0}
    \mathrm{d}\eta\,a^2\,
    \left[\partial_\eta G^{K}(k_1,0,\eta)\right]
    \left[\partial_\eta G^{K}(k_2,0,\eta)\right]
    G^{R}(k_3,0,\eta)\,,
    \label{eq:bispectrum_time_response}\\
    B_\pi^{(s)}
    &=
    -\frac{\gamma}{f_\pi^2}
    \sum_{\rm cyc}
    \left(\mathbf{k}_1\cdot\mathbf{k}_2\right)
    \int_{-\infty}^{0}
    \mathrm{d}\eta\,a^2\,
    G^{K}(k_1,0,\eta)
    G^{K}(k_2,0,\eta)
    G^{R}(k_3,0,\eta)\,,
    \label{eq:bispectrum_spatial_response}\\
    B_\pi^{(\beta_5)}
    &=
    -\frac{4\beta_5}{f_\pi^2}
    \sum_{\rm cyc}
    \int_{-\infty}^{0}
    \mathrm{d}\eta\,a^3\,
    \left[\partial_\eta G^{K}(k_1,0,\eta)\right]
    G^{R}(k_2,0,\eta)
    G^{R}(k_3,0,\eta)\,,
    \label{eq:bispectrum_multiplicative_noise}\\
    B_\pi^{(\delta_1)}
    &=
    -\frac{6\delta_1}{f_\pi^2}
    \int_{-\infty}^{0}
    \mathrm{d}\eta\,a^4\,
    G^{R}(k_1,0,\eta)
    G^{R}(k_2,0,\eta)
    G^{R}(k_3,0,\eta)\,.
    \label{eq:bispectrum_nongaussian_noise}
\end{align}
Time derivatives act on the interaction-time argument $\eta$. The cyclic sum runs over $(1,2,3)$, $(2,3,1)$, and $(3,1,2)$. The first three expressions include a factor of two from exchanging the identical fields at the vertex; the last includes all $3!=6$ contractions. The signs follow from the vertex factor $i$ and one factor of $-i$ for each retarded contraction.

Momentum conservation expresses the spatial factor entirely in terms of the momentum magnitudes:
\begin{align}
    \mathbf{k}_1\cdot\mathbf{k}_2
    &=
    \frac{k_3^2-k_1^2-k_2^2}{2}\,,
\end{align}
with analogous relations for the other cyclic assignments. The remaining cubic operators are treated in the same way. Finally, the curvature bispectrum follows from
\begin{align}
    B_\zeta(k_1,k_2,k_3)
    &=
    -\frac{H^3}{f_\pi^6}\,
    B_\pi(k_1,k_2,k_3)\,.
\end{align}

%%%%%%%%%%%%%%%%%%%%%%%%%%%%%%%%%%%%%%%%%%%%%%%%%%%%%%%%%%%%%%%%%%%%%%%%%%%%%%%%%%%%%%%%%%%%%%%%%%%%%%%%%

\subsection{Numerical integrals}\label{subsec:Numericalintegrals}

Comparison with observational data requires the repeated evaluation of the open EFT bispectrum over a large number of momentum configurations and EFT parameters. Direct integration along the real conformal-time axis is inefficient in the weakly dissipative regime. The early-time integrands combine power-law envelopes with rapid oscillations, so large cancellations must be resolved over a long integration interval.

To handle these oscillations, we evaluate the early-time contributions along suitable contours in the complex conformal-time plane, chosen to produce exponential damping. The late-time contributions are evaluated along the real axis. We first illustrate this method for integrals containing three retarded propagators, then extend it to those involving Keldysh propagators.

\subsubsection{Integrals with three retarded propagators}\label{subsubsec:Num_R3}

The cubic operators containing only $\pi_a$, including its derivatives, generate contact bispectra with three retarded propagators. This follows directly from the contraction rules of Sec.~\ref{subsec:feynman_bispectrum}, as illustrated by the $\pi_a^3$ contribution in Eq.~\eqref{eq:bispectrum_nongaussian_noise}.
After extracting the vertex coefficients, spatial-momentum factors, and Wick multiplicities, the time integrals take the form
\begin{align}
    \mathcal I^{RRR}
    &=
    \int_{-\infty}^{0}
    \mathrm{d}\eta\,a^{4-n_{\rm d}}(\eta)
    \prod_{i=1}^{3}
    \left[
        \partial_\eta^{p_i}G^{R}(k_i,0,\eta)
    \right]\,,
    \label{eqn: RRR_int}
\end{align}
where $n_{\rm d}$ counts all derivatives in the vertex and $p_i\in\{0,1\}$ specifies whether a conformal-time derivative acts on the $i$th propagator. The scale-factor dependence follows from Eq.~\eqref{eq:canonormcub}.

\paragraph{Early-time convergence and contour deformation.}
To motivate the contour prescription, consider first a $\dot\pi^3$ interaction in the closed EFT of Inflation. In the usual mode-function representation, the Bunch--Davies solution is $u_k(\eta)\propto(1+ic_sk\eta)e^{-ic_sk\eta}$. Since the conformal-time interaction is proportional to $a\pi^{\prime3}$, one branch of the in-in expression contains the integral
\begin{align}
    \mathcal I_{\rm BD}
    &=
    \lim_{\delta\to0^+}
    \int_{-\infty(1-i\delta)}^{0}
    \mathrm{d}\eta\,\eta^2e^{ic_sk_t\eta}\,,
    \qquad
    k_t=k_1+k_2+k_3\,.
    \label{eqn: BD_integral}
\end{align}
The infinitesimal contour tilt implements the Bunch--Davies prescription and regulates the early-time limit. For numerical evaluation, the contour can be further deformed to $\eta=i\varepsilon$, giving
\begin{align}
    \mathcal I_{\rm BD}
    &=
    i\int_0^\infty
    \mathrm{d}\varepsilon\,
    \varepsilon^2e^{-c_sk_t\varepsilon}\,.
\end{align}
This deformation evaluates the same prescribed integral while replacing rapid oscillations by exponential damping \cite{Chen:2009zp}. The complex-conjugate branch uses the opposite deformation.

The same strategy applies to the retarded-propagator representation, provided its frequency components are separated first. The $G^{R}G^{R}G^{R}$ sector is the simplest setting because it involves only one time integral, without the additional noise convolutions entering the Keldysh propagator in Eq.~\eqref{eq:Keldyshbdy}. For example, the $\pi_a^3$ contribution contains
\begin{align}
    \mathcal I_{\pi_a^3}
    &\propto
    \int_{-\infty}^{0}
    \mathrm{d}\eta\,(-\eta)^{5-3\nu}
    \prod_{i=1}^{3}J_\nu(z_i)\,,
    \qquad
    z_i=-c_sk_i\eta\,,
\end{align}
where $\nu\equiv\nu_\gamma=3/2+\gamma/(2H)$.
The two early-time frequencies can be separated using the exact Hankel decomposition,
\begin{align}
    J_\nu(z)
    &=
    \frac{1}{2}
    \left[
        H_\nu^{(1)}(z)+H_\nu^{(2)}(z)
    \right]
    \sim
    \frac{
        e^{i(z-\varphi_\nu)}
        +e^{-i(z-\varphi_\nu)}
    }{\sqrt{2\pi z}}\,,
    \qquad
    \varphi_\nu=\frac{\pi\nu}{2}+\frac{\pi}{4}\,.
\end{align}
The $\pi_a^3$ integrand therefore has a power-law envelope proportional to $(-\eta)^{7/2-3\nu}$, approaching $(-\eta)^{-1}$ as $\gamma/H\to0$. This slow decay makes direct real-time integration inefficient.

We write
\begin{align}
    G^{R}(k,0,\eta)
    &=
    G^{R}_1(k,\eta)+G^{R}_2(k,\eta)\,,
\end{align}
where the two components contain $H_\nu^{(1)}$ and $H_\nu^{(2)}$, respectively, and decompose their time derivatives in the same way. Choosing one component from each of the three propagators produces $2^3=8$ terms, labelled by their three Hankel indices. For example,
\begin{align}
    111:\quad &e^{-ic_s(k_1+k_2+k_3)\eta}\,,
    &
    112:\quad &e^{-ic_s(k_1+k_2-k_3)\eta}
\end{align}
are their respective early-time phases. For nondegenerate momentum triangles, both are damped in the lower half-plane, since $k_1+k_2>k_3$. The same holds for $121$ and $211$. The remaining four components are their complex conjugates and are damped in the upper half-plane. A single contour therefore cannot damp all eight terms simultaneously.

\paragraph{Late-time convergence.}
The separated Hankel components cannot be integrated individually to $\eta=0$. Their small-argument behaviour gives
\begin{align}
    G^{R}(k,0,\eta)
    &\propto(-\eta)^3\,,
    &
    G^{R}_{1,2}(k,\eta)
    &\propto(-\eta)^{3-2\nu}\,.
\end{align}
The terms responsible for the singular behaviour of the separated integrands cancel when the Hankel components are recombined into the full propagator. For the $\pi_a^3$ interaction, the complete integrand behaves as
\begin{align}
    a^4(\eta)
    \prod_{i=1}^{3}G^{R}(k_i,0,\eta)
    &\propto(-\eta)^5\,,
\end{align}
and is integrable at the late-time boundary, whereas its individual frequency components are not.
We therefore introduce a matching time $\eta_0<0$ and split the time integral into
\begin{align}
    \mathcal I^{RRR}
    &=
    \mathcal I^{RRR,<}(\eta_0)
    +\mathcal I^{RRR,>}(\eta_0)\,.
    \label{eq:RRR_interval_split}
\end{align}
On $(-\infty,\eta_0]$, we use the separated Hankel components and deform their contours according to their early-time frequencies. On $[\eta_0,0]$, we evaluate the full propagators along the real axis, preserving the cancellations responsible for late-time convergence.

\paragraph{Numerical evaluation.}
For the four components damped in the lower half-plane, we choose
\begin{align}
    \eta&=\eta_0-i\varepsilon\,,
    \qquad \varepsilon\geq0\,.
\end{align}
For example, the phase of the $112$ component becomes
\begin{align}
    e^{-ic_s(k_1+k_2-k_3)\eta}
    &=
    e^{-ic_s(k_1+k_2-k_3)\eta_0}
    e^{-c_s(k_1+k_2-k_3)\varepsilon}\,.
\end{align}
Note that the triangle inequality guarantees $k_{1}+k_{2}\geq k_{3}$ and for the other two permutations $211$ and $121$. Pairing complex-conjugate components, the complete integral is reconstructed as
\begin{align}
    \mathcal I^{RRR}
    &=
    2\,\operatorname{Re}
    \left[
        \mathcal I_{111}^{RRR,<}
        +\mathcal I_{112}^{RRR,<}
        +\mathcal I_{121}^{RRR,<}
        +\mathcal I_{211}^{RRR,<}
    \right]
    +\mathcal I^{RRR,>}\,.
    \label{eq:RRR_time_split}
\end{align}
Here the indices specify the Hankel component chosen for each propagator, including any time derivative acting on it. The superscript $<$ denotes a deformed early-time integral, while $>$ denotes the late-time integral of the full propagators.

The deformed integrals are truncated at a finite numerical cutoff,
whose adequacy must be assessed from the omitted tails. For a
component with early-time phase $e^{i\Omega\eta}$, where
$\Omega=c_s(\pm k_1\pm k_2\pm k_3)$, the contour deformation
produces an exponential damping factor $e^{-|\Omega|\varepsilon}$.
In practice, we adopt a capped prescription for the integration
cutoff,
\[
    \varepsilon_{\max}
    =
    \frac{\Lambda}{|\Omega|+\epsilon_{\mathrm{num}}}
    +\varepsilon_{\mathrm{buf}}\,,
\]
where $\Lambda$ is a dimensionless parameter controlling the
exponential suppression at the endpoint. The numerical parameter
$\epsilon_{\mathrm{num}}>0$ prevents the integration range from
becoming arbitrarily large as $|\Omega|\to0$, while
$\varepsilon_{\mathrm{buf}}>0$ provides an additional integration
interval to ensure a minimum contour length at large frequencies.
The explicit component formulas and cutoff prescriptions are given in Appendices~\ref{app:RRR_numerics} and~\ref{app:RKK_numerics}.

% %%%%%%%%%%%%%%%%%%%%%%%%%%%%%%%%%%%%%%%%%%%%%%%%%%%%%%%%%%%%%%%%%%%%%%%%%%%%%%%%%%%%%%%%%%%%%%%%%%%%%%%%%

\subsubsection{Integrals with two retarded propagators}\label{subsubsec:Num_R2}

The cubic operators containing one $\pi_r$ and two $\pi_a$ fields generate contact bispectra with one Keldysh and two retarded propagators, as illustrated by Eq.~\eqref{eq:bispectrum_multiplicative_noise}. After extracting the vertex coefficients, spatial-momentum factors, and Wick multiplicities, the time integrals take the form
\begin{align}
    \mathcal I^{RRK}
    &=
    \int_{-\infty}^{0}
    \mathrm{d}\eta\,a^{4-n_{\rm d}}(\eta)
    \left[\partial_\eta^{p_1}G^R(k_1,0,\eta)\right]
    \left[\partial_\eta^{p_2}G^R(k_2,0,\eta)\right]
    \left[\partial_\eta^{p_3}G^K(k_3,0,\eta)\right]\,,
    \label{eq:RRK_integral}
\end{align}
where $n_{\rm d}$ and $p_i$ have the same meaning as in the preceding subsection.

\paragraph{Frequency decomposition of the Keldysh propagator.}
The additional complication comes from the noise convolution contained in $G^K$. For the local white-noise kernel considered here, the boundary propagator can be written as
\begin{align}
    G^K(k,0,\eta)
    &=
    \frac{\pi\beta_1\Gamma(\nu)}{2c_s^3k^3}
    (2z)^\nu
    \left[
        J_\nu(z)B_\nu^{(1)}(z)
        -Y_\nu(z)A_\nu^{(1)}(z)
    \right]\,,
    \qquad z=-c_sk\eta\,,
    \label{eq:RRK_Keldysh_AB}
\end{align}
with
\begin{align}
    A_\nu^{(1)}(z)
    &=
    \int_z^\infty
    \mathrm{d}u\,u^{2-2\nu}J_\nu^2(u)\,,
    &
    B_\nu^{(1)}(z)
    &=
    \int_z^\infty
    \mathrm{d}u\,u^{2-2\nu}J_\nu(u)Y_\nu(u)\,.
    \label{eq:RRK_AB_integrals}
\end{align}
The integrals featured in \Eq{eq:RRK_AB_integrals} have hypergeometric representations which unfortunately mix different early-time frequencies, so splitting only the outer Bessel functions is insufficient to select a damped contour.

We also resolve the frequencies inside the noise convolution by introducing
\begin{align}
    h_\nu^{ab}(z)
    &=
    \frac{1}{4}
    \int_z^\infty
    \mathrm{d}u\,u^{2-2\nu}
    H_\nu^{(a)}(u)H_\nu^{(b)}(u)\,,
    \qquad a,b\in\{1,2\}\,.
    \label{eq:RRK_h_definition}
\end{align}
The functions $h_\nu^{11}$ and $h_\nu^{22}$ carry early-time phases $e^{2iz}$ and $e^{-2iz}$, respectively, while $h_\nu^{12}$ has an algebraic asymptotic expansion without a leading oscillatory exponential. The contour must therefore be selected from the phase of the complete integrand, including both the outer propagators and the inner noise integral.

After expressing $A_\nu^{(1)}$ and $B_\nu^{(1)}$ in this basis and combining their contributions, the Keldysh propagator admits the exact decomposition
\begin{align}
    G^K(k,0,\eta)
    &=
    G_1^K(k,\eta)+G_2^K(k,\eta)\,,
    \label{eq:RRK_frequency_split}
\end{align}
where $G_1^K$ and $G_2^K$ have early-time phases $e^{-ic_sk\eta}$ and $e^{ic_sk\eta}$, up to algebraic factors. Their explicit expressions and time derivatives are given in Appendix~\ref{app:RRK_numerics}. In particular, the apparent phases $e^{\pm3iz}$ that arise in separately expanded $A$ and $B$ contributions cancel before the contour is chosen.

\paragraph{Contour prescription and numerical evaluation.}
With this regrouping, the frequency classification follows the same pattern as in the $G^RG^RG^R$ sector. Expanding the two retarded propagators and the Keldysh propagator gives eight components with phases $e^{ic_s(\pm k_1\pm k_2\pm k_3)\eta}$. For example, the $112$ component contains
\begin{align}
    G_1^R(k_1,\eta)
    G_1^R(k_2,\eta)
    G_2^K(k_3,\eta)
    &\propto
    e^{-ic_s(k_1+k_2-k_3)\eta}
\end{align}
at early times. For a nondegenerate momentum triangle, this phase is damped along $\eta=\eta_0-i\varepsilon$, with $\varepsilon\geq0$. The same lower contour applies to $111$, $121$, and $211$; the other four components follow by complex conjugation.

As before, the decomposition is used only on $(-\infty,\eta_0]$. The late-time contribution is evaluated using the full propagators, so that cancellations between separated components of each propagator are preserved. The complete result is
\begin{align}
    \mathcal I^{RRK}
    &=
    2\,\operatorname{Re}
    \left[
        \mathcal I_{111}^{RRK,<}
        +\mathcal I_{112}^{RRK,<}
        +\mathcal I_{121}^{RRK,<}
        +\mathcal I_{211}^{RRK,<}
    \right]
    +\mathcal I^{RRK,>}\,.
    \label{eq:RRK_reconstruction}
\end{align}
The indices specify the components chosen for the two retarded propagators and the Keldysh propagator, respectively, including any derivatives acting on them.

Numerical evaluation additionally requires stable values of $h_\nu^{ab}$ at complex arguments. Their closed forms can involve cancellations between large hypergeometric terms. When this causes a loss of precision, their integral representations provide an alternative that can be evaluated and tabulated for each required value of $\nu$. The continuation, derivative formulas, and cutoff checks are described in Appendix~\ref{app:RRK_numerics}.

\subsubsection{Integrals with one retarded propagator}
\label{subsubsec:Num_R1}

The cubic operators containing two $\pi_r$ fields and one $\pi_a$ field generate contact bispectra with one retarded and two Keldysh propagators, as illustrated by the examples Eqs.~\eqref{eq:bispectrum_time_response} and \eqref{eq:bispectrum_spatial_response}. Their time integrals take the form
\begin{align}
    \mathcal I^{RKK}(k_1,k_2,k_3)
    &=
    \int_{-\infty}^{0}
    \mathrm{d}\eta\,a^{4-n_{\rm d}}(\eta)
    \left[\partial_\eta^{p_1}G^R(k_1,0,\eta)\right]
    \left[\partial_\eta^{p_2}G^K(k_2,0,\eta)\right]
    \left[\partial_\eta^{p_3}G^K(k_3,0,\eta)\right]\,,
    \label{eq:RKK-integral}
\end{align}
with the same derivative-counting conventions as in the preceding subsections. Both Keldysh propagators now contain an inner noise integral, making their stable evaluation more demanding.

\paragraph{Frequency decomposition and contour choice.}
We apply the decomposition of Eq.~\eqref{eq:RRK_frequency_split} independently to the two Keldysh legs. Each component $G_1^K$ or $G_2^K$ retains the combinations of outer Hankel functions and inner integrals that share the same early-time phase. These combinations already incorporate the cancellations between the separately expanded $A$ and $B$ contributions. Consequently, the additional inner integrals do not introduce new frequency combinations beyond those encountered in the preceding sectors.

Expanding each of the three propagators into its two frequency components gives eight terms, labelled by triplets such as $111$ or $112$. The first entry specifies the retarded component at $k_1$, while the second and third specify the Keldysh components at $k_2$ and $k_3$. An entry $1$ contributes a phase $e^{-ic_sk_i\eta}$, whereas an entry $2$ contributes $e^{ic_sk_i\eta}$. For example,
\begin{align}
    G_1^R(k_1,\eta)
    G_1^K(k_2,\eta)
    G_2^K(k_3,\eta)
    &\propto
    e^{-ic_s(k_1+k_2-k_3)\eta}
\end{align}
at early times, up to algebraic factors. Time derivatives preserve these frequency assignments. By the triangle inequalities, this component is damped along the lower contour $\eta=\eta_0-i\varepsilon$, with $\varepsilon\geq0$. The same contour applies to $111$, $121$, and $211$ for nondegenerate triangles. The other four components are their complex conjugates and use the upper contour.

As before, the frequency decomposition is restricted to the early-time interval. On $[\eta_0,0]$, we evaluate the complete propagators along the real axis, preserving the cancellations between separated components near the late-time boundary. The result is assembled as
\begin{align}
    \mathcal I^{RKK}
    &=
    2\,\operatorname{Re}
    \left[
        \mathcal I_{111}^{RKK,<}
        +\mathcal I_{112}^{RKK,<}
        +\mathcal I_{121}^{RKK,<}
        +\mathcal I_{211}^{RKK,<}
    \right]
    +\mathcal I^{RKK,>}\,,
    \label{eq:RKK-assembled}
\end{align}
where $<$ denotes the deformed early-time contributions and $>$ denotes the late-time integral of the full propagators.

\paragraph{Stable evaluation of the inner functions.}
The remaining numerical difficulty is evaluating products of inner functions at different complex arguments. The same functions $h_\nu^{11}$, $h_\nu^{12}$, and $h_\nu^{22}$ enter both Keldysh legs, so their values can be precomputed at fixed $\nu$ and reused across momentum configurations.

The closed-form expressions for the inner functions can require subtracting exponentially large terms to obtain a much smaller result, leading to a loss of numerical precision. When this occurs, we instead evaluate their defining integrals and tabulate the results for reuse across momentum configurations. The choice of representation is made separately for each Keldysh leg, since their complex arguments can differ substantially.

For each momentum configuration, all early-time contributions are joined to the late-time real-axis integral at a common matching time $\eta_0$. One possible choice is
$\eta_0=-\bar z/[c_s\max(k_2,k_3)]$, where $\bar z>0$ is a
dimensionless matching parameter. If a tabulated contour ends at
a different time, the integral of the same frequency component
along the real axis from that endpoint to $\eta_0$ is referred
to as the \emph{bridge integral}, $\mathcal{I}_{\mathrm{bridge}}$, as defined in
Eq.~\eqref{eq:RKK-bridge}. The construction of the interpolation tables, the corrections needed when tabulated contours end at different times, and the associated accuracy checks are described in Appendix~\ref{app:RKK_numerics}.

\subsubsection{Numerical stability and consistency checks}
\label{subsubsec:numerical-checks}

The contour prescription contains several numerical choices, including
the matching parameter $\bar z$, the cutoff parameter $\Lambda$, the
regulator $\epsilon_{\mathrm{num}}$, the interpolation grid, and the
criterion used to switch between closed and integral representations.
These quantities are not physical. A reliable result must therefore be
insensitive to their variation within an appropriate range.

\paragraph{Matching-time independence.}
The matching time should be varied while keeping the sum of the
early-time, bridge, and late-time contributions fixed. The individual
terms generally depend on $\eta_{0}$, but their sum should not.
This test checks both the contour deformation and the orientation of the
real-axis bridge integrals.
More explicitly, one should verify that
\begin{equation}
\mathcal{I}_{\mathrm{total}}(\bar z)
=
\mathcal{I}_{\mathrm{UV}}(\bar z)
+
\mathcal{I}_{\mathrm{bridge}}(\bar z)
+
\mathcal{I}_{\mathrm{IR}}(\bar z)\,,
\label{eq:matching-decomposition}
\end{equation}
is stable under variations of $\bar z$ within a region where both the
frequency-split and unsplit representations are numerically reliable.

\paragraph{Early-time truncation.}

The integration cutoff for the early-time integrals should be increased until the result becomes insensitive to $\Lambda$ and $\varepsilon_{\mathrm{buf}}$. This check is especially
important near folded configurations, where one of the frequencies
$\Omega$ approaches zero and the exponential suppression becomes weak. The parameter $\epsilon_{\mathrm{num}}$ regulates the numerical
definition of $\varepsilon_{\max}$ but does not regularise the physical integral. The final answer must therefore also be stable under a reduction of $\epsilon_{\mathrm{num}}$, accompanied by a corresponding increase in the integration range where necessary.

\paragraph{Interpolation accuracy.}

The interpolated inner functions should be compared with direct evaluations of their integral representations at points that are not
included in the interpolation grid. Increasing the grid density,
precision, and integration range should leave the final bispectrum
unchanged within the desired numerical tolerance.
The interpolation domain must extend beyond every value of $z_j=-c_s k_j\eta$
encountered in the outer integrations. Extrapolation outside the
precomputed domain should be avoided because the relevant functions can
change rapidly near slowly damped kinematic configurations.

\paragraph{Reality and permutation symmetries.}

The complete bispectrum must satisfy the expected reality and
permutation properties. The explicitly evaluated frequency components
should reproduce their complex-conjugate partners, and the final permutation sum should satisfy the symmetries of the corresponding
interaction.
In regions where direct real-axis integration is sufficiently well
behaved, the contour-deformed result should also be compared with a
direct calculation. Such a comparison provides an independent check of
the contour Jacobians, the interpolation procedure, the matching terms,
and the final normalisation.
When a frequency combination $\pm k_1\pm k_2\pm k_3$ vanishes, the corresponding term receives no exponential suppression from the contour deformation. Its remaining power-law tail must then be resolved by extending the numerical integration range or evaluated analytically using its early-time asymptotic expansion.

%%%%%%%%%%%%%%%%%%%%%%%%%%%%%%%%%%%%%%%%%%%%%%%%%%%%%%%%%%%%%%%%%%%%%%%%%%%%%%%%%%%%%%%%%%%%%%%%%%%%%%%%%

\subsection{Hybrid analytic--numerical treatment of the ultraviolet tail}
\label{subsec:hybrid_uv_ir}

The contour-deformation method presented above can become inefficient when the effective
oscillation frequency of an individual contribution is small. This occurs,
in particular, in the squeezed and folded limits, where one or more linear
combinations
\begin{equation}
    q_{\boldsymbol{\sigma}}
    =
    \sigma_1 k_1+\sigma_2 k_2+\sigma_3 k_3,
    \qquad
    \sigma_i=\pm1,
\end{equation}
approach zero. The exponential suppression produced by the Wick rotation is
then proportional to $\exp(-|q_{\boldsymbol{\sigma}}|x)$, so the required
contour length grows approximately as $|q_{\boldsymbol{\sigma}}|^{-1}$.
This problem is most pronounced in the weak-dissipation regime, where the
early-time power-law envelope also decays slowly.

An alternative is to divide the time integral at a matching time
$\eta_\star<0$:
\begin{equation}
    \int_{-\infty}^{0}d\eta\,\mathcal K(\eta)
    =
    \int_{-\infty}^{\eta_\star}d\eta\,
    \mathcal K_{\mathrm{UV}}(\eta)
    +
    \int_{\eta_\star}^{0}d\eta\,
    \mathcal K_{\mathrm{exact}}(\eta).
    \label{eq:hybrid_split}
\end{equation}
In the first term, the exact propagators are replaced by their ultraviolet
asymptotic expansions, allowing the early-time contribution to be evaluated
analytically. The second term covers only a finite time interval and is
evaluated numerically using the exact propagators. We refer to this
construction as the hybrid approach.

The matching time must lie sufficiently far inside the ultraviolet regime
for all three external momenta:
\begin{equation}
    z_{i\star}\equiv-k_i\eta_\star\gg1,
    \qquad
    z_{\min,\star}
    \equiv
    \min_i(-k_i\eta_\star)\gg1.
    \label{eq:hybrid_matching_condition}
\end{equation}
The softest external momentum therefore determines how early the matching
can be performed. A practical starting point is
$z_{\min,\star}\sim10$--$30$, although the appropriate value depends on the
desired accuracy and on the order at which the ultraviolet expansion is
truncated. The result must be verified to be insensitive to moderate
variations of $\eta_\star$.

\paragraph{Sub-Hubble expansion.}
Explicitly, the construction goes as follow. 
The retarded propagator connecting the interaction time to the late-time
boundary is
\begin{equation}
    G_k^R(0,\eta)
    =
    \frac{2^{{\nu_{\gamma}}-1}\Gamma({\nu_{\gamma}})}{k^3}
    z^{3-{\nu_{\gamma}}}J_{\nu_{\gamma}}(z), \qquad z\equiv - k \eta.
    \label{eq:GR_exact_hybrid}
\end{equation}
Using the large-argument expansion of the Bessel function gives
\begin{align}
    G_k^R(0,\eta)
    \sim&
    \frac{2^{{\nu_{\gamma}}-\frac12}\Gamma({\nu_{\gamma}})}
         {\sqrt{\pi}\,k^3}
    z^{\frac52-{\nu_{\gamma}}}
    \bigg[
        \cos\chi_{\nu_{\gamma}}(z)
        -\frac{4{\nu_{\gamma}}^2-1}{8z}\sin\chi_{\nu_{\gamma}}(z)
        \nonumber\\
        &\hspace{4.2cm}
        -\frac{(4{\nu_{\gamma}}^2-1)(4{\nu_{\gamma}}^2-9)}
               {2!(8z)^2}
         \cos\chi_{\nu_{\gamma}}(z)
        +\mathcal O(z^{-3})
    \bigg].
    \label{eq:GR_uv_expansion}
\end{align}
where $\chi_{\nu_{\gamma}}(z)     \equiv     z-\frac{\pi}{4}(1+2{\nu_{\gamma}})$.
At leading order, the propagators and their time derivatives become
\begin{align}
    G_k^R(0,\eta)
    &=
    \frac{2^{{\nu_{\gamma}}-\frac12}\Gamma({\nu_{\gamma}})}
         {\sqrt{\pi}\,k^3}
    z^{\frac52-{\nu_{\gamma}}}
    \cos\chi_{\nu_{\gamma}}(z)
    +
    \mathcal O\!\left(z^{\frac32-{\nu_{\gamma}}}\right),
    \label{eq:GR_uv_leading}
    \\
    G_k^K(0,\eta)
    &=
    -\frac{\beta_1\,2^{{\nu_{\gamma}}-\frac32}\Gamma({\nu_{\gamma}}-1)}
          {\sqrt{\pi}\,k^3}
    z^{\frac32-{\nu_{\gamma}}}
    \sin\chi_{\nu_{\gamma}}(z)
    +
    \mathcal O\!\left(z^{\frac12-{\nu_{\gamma}}}\right),
    \label{eq:GK_uv_leading}
\end{align}
and
\begin{align}
    \partial_\eta G_k^R(0,\eta)
    &=
    \frac{2^{{\nu_{\gamma}}-\frac12}\Gamma({\nu_{\gamma}})}
         {\sqrt{\pi}\,k^2}
    z^{\frac52-{\nu_{\gamma}}}
    \sin\chi_{\nu_{\gamma}}(z)
    +
    \mathcal O\!\left(z^{\frac32-{\nu_{\gamma}}}\right),
    \label{eq:dGR_uv_leading}
    \\
    \partial_\eta G_k^K(0,\eta)
    &=
    \frac{\beta_1\,2^{{\nu_{\gamma}}-\frac32}\Gamma({\nu_{\gamma}}-1)}
         {\sqrt{\pi}\,k^2}
    z^{\frac32-{\nu_{\gamma}}}
    \cos\chi_{\nu_{\gamma}}(z)
    +
    \mathcal O\!\left(z^{\frac12-{\nu_{\gamma}}}\right).
    \label{eq:dGK_uv_leading}
\end{align}
These expressions reduce the
ultraviolet kernel to a finite sum of terms proportional to
$(-\eta)^p e^{-iq_{\boldsymbol{\sigma}}\eta}$. Their time integrals can be
written in terms of incomplete gamma functions or generalized exponential
integrals. Higher-order terms in the $1/z$ expansion may be included
systematically if a later matching time or higher numerical precision is
required.

\paragraph{Example: the $\pi_a^3$ operator.}

As a concrete example, consider the contribution generated by the
$\pi_a^3$ operator. Up to the overall interaction coefficient and the common
normalization of the shape function, its symmetrized time integral can be
written as
\begin{equation}
    \mathcal S_{a^3}(k_1,k_2,k_3)
    =
    6
    \int_{-\infty}^{0}d\eta\,
    \frac{(k_1k_2k_3)^2}{(-\eta)^4}
    \prod_{i=1}^{3}G_{k_i}^R(0,\eta).
    \label{eq:pia3_full_integral}
\end{equation}
The factor of six accounts for the equivalent contractions. The hybrid
representation is $\mathcal S_{a^3}
    =
    6[
        I_{\mathrm{UV}}^{a^3}(\eta_\star)
        +
        I_{\mathrm{IR}}^{a^3}(\eta_\star)
    ]$, 
where the late-time contribution is
\begin{equation}
    I_{\mathrm{IR}}^{a^3}(\eta_\star)
    =
    \int_{\eta_\star}^{0}d\eta\,
    \frac{(k_1k_2k_3)^2}{(-\eta)^4}
    \prod_{i=1}^{3}G_{k_i}^R(0,\eta).
    \label{eq:pia3_ir_integral}
\end{equation}
This integral is evaluated directly using the exact retarded propagators.

For the ultraviolet contribution, 
introduce for convenience $\eta\equiv -\eta,
    \,
    \eta_\star \equiv -\eta_\star>0$ and $\phi_{\nu_{\gamma}}\equiv\frac{\pi}{4}(1+2{\nu_{\gamma}})$ and 
define
\begin{equation}
    A_{\nu_{\gamma}}
    \equiv
    \frac{2^{{\nu_{\gamma}}-\frac12}\Gamma({\nu_{\gamma}})}{\sqrt{\pi}},
    \qquad
    p\equiv\frac72-3{\nu_{\gamma}}.
    \label{eq:pia3_uv_parameters}
\end{equation}
Substituting the leading ultraviolet expansion
\eqref{eq:GR_uv_leading} into the early-time kernel gives
\begin{equation}
    I_{\mathrm{UV}}^{a^3}
    =
    A_{\nu_{\gamma}}^3
    (k_1k_2k_3)^{\frac32-{\nu_{\gamma}}}
    \int_{\eta_\star}^{\infty}d\eta\,
    \eta^p
    \prod_{i=1}^{3}
    \cos(k_i\eta-\phi_{\nu_{\gamma}}).
    \label{eq:pia3_uv_cosine_integral}
\end{equation}
The product of the three oscillatory factors can be decomposed as
\begin{align}
    \prod_{i=1}^{3}\cos(k_i\eta-\phi_{\nu_{\gamma}})
    =
    \frac14\big[
        &\cos(K\eta-3\phi_{\nu_{\gamma}})
        +\cos(q_1\eta-\phi_{\nu_{\gamma}})
        +\cos(q_2\eta-\phi_{\nu_{\gamma}})
        +\cos(q_3\eta-\phi_{\nu_{\gamma}})
    \big],
    \label{eq:triple_cosine_decomposition}
\end{align}
where $K=k_1+k_2+k_3$ and $ q_1=-k_1+k_2+k_3,
    \,
    q_2=k_1-k_2+k_3,
    \,
    q_3=k_1+k_2-k_3$.
It follows that
\begin{equation}
    \boxed{
    I_{\mathrm{UV}}^{a^3}
    =
    \frac{A_{\nu_{\gamma}}^3}{4}
    (k_1k_2k_3)^{\frac32-{\nu_{\gamma}}}
    \left[
        \mathcal J_p(K,3\phi_{\nu_{\gamma}})
        +
        \sum_{i=1}^{3}\mathcal J_p(q_i,\phi_{\nu_{\gamma}})
    \right]
    }
    \label{eq:pia3_uv_analytic}
\end{equation}
with
\begin{equation}
    \mathcal J_p(q,\alpha)
    \equiv
    \lim_{\epsilon\to0^+}
    \operatorname{Re}
    \left[
        e^{-i\alpha}
        \int_{\eta_\star}^{\infty}d\eta\,
        \eta^p e^{(iq-\epsilon)\eta}
    \right].
    \label{eq:Jp_definition}
\end{equation}

For the dissipative solutions considered here where $ p=\frac72-3{\nu_{\gamma}}$, as long as ${\nu_{\gamma}}>3/2$, one has $p<-1$, and the ultraviolet tail is convergent even for the softest modes when $q=0$. In particular,
\begin{equation}
    \mathcal J_p(0,\alpha)
    =
    \frac{\eta_\star^{p+1}\cos\alpha}{-p-1},
    \qquad
    p<-1.
    \label{eq:Jp_zero_frequency}
\end{equation}
Thus, for finite dissipation, a regulator is not generally required to
produce numerical convergence. Yet, it can be useful to retain one in order to specify the analytic
continuation, fix the branch of the special functions, and connect the
result continuously to the standard early-time prescription. We describe this procedure below, which should not
be interpreted as an additional physical or fitting parameter. 

\paragraph{Early-time $\boldsymbol{i\epsilon}$ prescription.}

The infinitesimal parameter $\epsilon>0$ is a regulator implementing
the usual early-time $i\epsilon$ prescription. It has the same dimensions
as $q$ and is unrelated to the physical dissipation coefficient. In the
original conformal-time variable, the prescription reads 
\begin{equation}
    e^{-iq\eta}
    \longrightarrow
    e^{-iq\eta+\epsilon\eta},
    \qquad
    \epsilon>0.
    \label{eq:iepsilon_eta}
\end{equation}
Since $\eta\rightarrow-\infty$ at the early-time boundary, the factor
$e^{\epsilon\eta}$ suppresses the integrand exponentially. After changing
variables to $\eta=-\eta$, the same prescription becomes
\begin{equation}
    e^{iq\eta}
    \longrightarrow
    e^{(iq-\epsilon)\eta}
    =
    e^{iq\eta}e^{-\epsilon\eta}.
    \label{eq:iepsilon_tau}
\end{equation}
Equivalently, the frequency is continued according to
$q\rightarrow q+i0^+$. The regulated integral is evaluated first, and the
limit $\epsilon\to0^+$ is taken only after the boundary contribution has
been determined:
\begin{equation}
    \int_{\eta_\star}^{\infty}d\eta\,
    \eta^p e^{iq\eta}
    \equiv
    \lim_{\epsilon\to0^+}
    \int_{\eta_\star}^{\infty}d\eta\,
    \eta^p e^{(iq-\epsilon)\eta}.
    \label{eq:abel_definition}
\end{equation}
The regulated calculation is equivalent to evaluating an indefinite
integral and retaining its value at the finite matching boundary, provided
that the primitive is normalized to vanish at the regulated early-time
boundary. If $ \dd F_\epsilon /\dd \eta
    =
    f(\eta)e^{\epsilon\eta}$,
then
\begin{align}
    \int_{-\infty}^{\eta_\star}d\eta\,
    f(\eta)e^{\epsilon\eta}
    &=
    F_\epsilon(\eta_\star)
    -
    \lim_{\eta\to-\infty}F_\epsilon(\eta)=
    F_\epsilon(\eta_\star).
    \label{eq:regulated_primitive}
\end{align}
The second term vanishes because the regulator is kept finite while the
early-time limit is taken.

Introduce the generalized exponential integral
\begin{equation}
    E_s(z)
    \equiv
    \int_1^\infty dt\,\frac{e^{-zt}}{t^s}
    =
    z^{s-1}\Gamma(1-s,z),
    \qquad
    \operatorname{Re}(z)>0,
    \label{eq:generalized_exponential_integral}
\end{equation}
with its values elsewhere defined by analytic continuation. The regulated
tail is then
\begin{equation}
    \int_{\eta_\star}^{\infty}d\eta\,
    \eta^p e^{(iq-\epsilon)\eta}
    =
    \eta_\star^{p+1}
    E_{-p}\!\left[(\epsilon-iq)\eta_\star\right].
    \label{eq:regulated_tail_E}
\end{equation}
Because $-p=3{\nu_{\gamma}}-\frac72$, Eq.~\eqref{eq:Jp_definition} becomes
\begin{equation}
    \boxed{
    \mathcal J_p(q,\alpha)
    =
    \eta_\star^{p+1}
    \lim_{\epsilon\to0^+}
    \operatorname{Re}
    \left[
        e^{-i\alpha}
        E_{\,3{\nu_{\gamma}}-\frac72}
        \!\left((\epsilon-iq)\eta_\star\right)
    \right].
    }
    \label{eq:Jp_exponential_integral}
\end{equation}
When the primitive is expressed in terms of functions such
as $\operatorname{Ei}$, care is required because their principal branches may contain
nonzero constants at infinity. For example, for $q>0$,
\begin{equation}
    \int_{\eta_\star}^{\infty}
    \frac{e^{iq\eta}}{\eta}\,d\eta
    =
    E_1(-iq\eta_\star+0^+)
    =
    i\pi-\operatorname{Ei}(iq\eta_\star).
    \label{eq:Ei_boundary_constant}
\end{equation}
The $i\pi$ term is the regulated contribution from the boundary at infinity.
It cancels the constant part of the large-argument expansion of
$\operatorname{Ei}(iq\eta_\star)$, leaving only the appropriate oscillatory
ultraviolet tail. Therefore, an arbitrary indefinite primitive cannot be
evaluated at $\eta_\star$ alone unless its branch and boundary constant have
first been fixed. The representation in
Eq.~\eqref{eq:Jp_exponential_integral} incorporates this information
automatically.

\minititle{Numerical advantage and domain of applicability}

In the squeezed configuration $k_1\ll k_2\simeq k_3$, two of the frequencies
$q_i$ become small. In the folded limit, one of the $q_i$ vanishes. These
are precisely the configurations in which the exponential suppression
generated by Wick rotation becomes weak. The analytic expression
\eqref{eq:pia3_uv_analytic} retains the complete dependence on the small
frequencies and therefore avoids the need to integrate along an
exceptionally long complex contour.

\begin{figure}[t]
    \centering
    \includegraphics[width=1\linewidth]{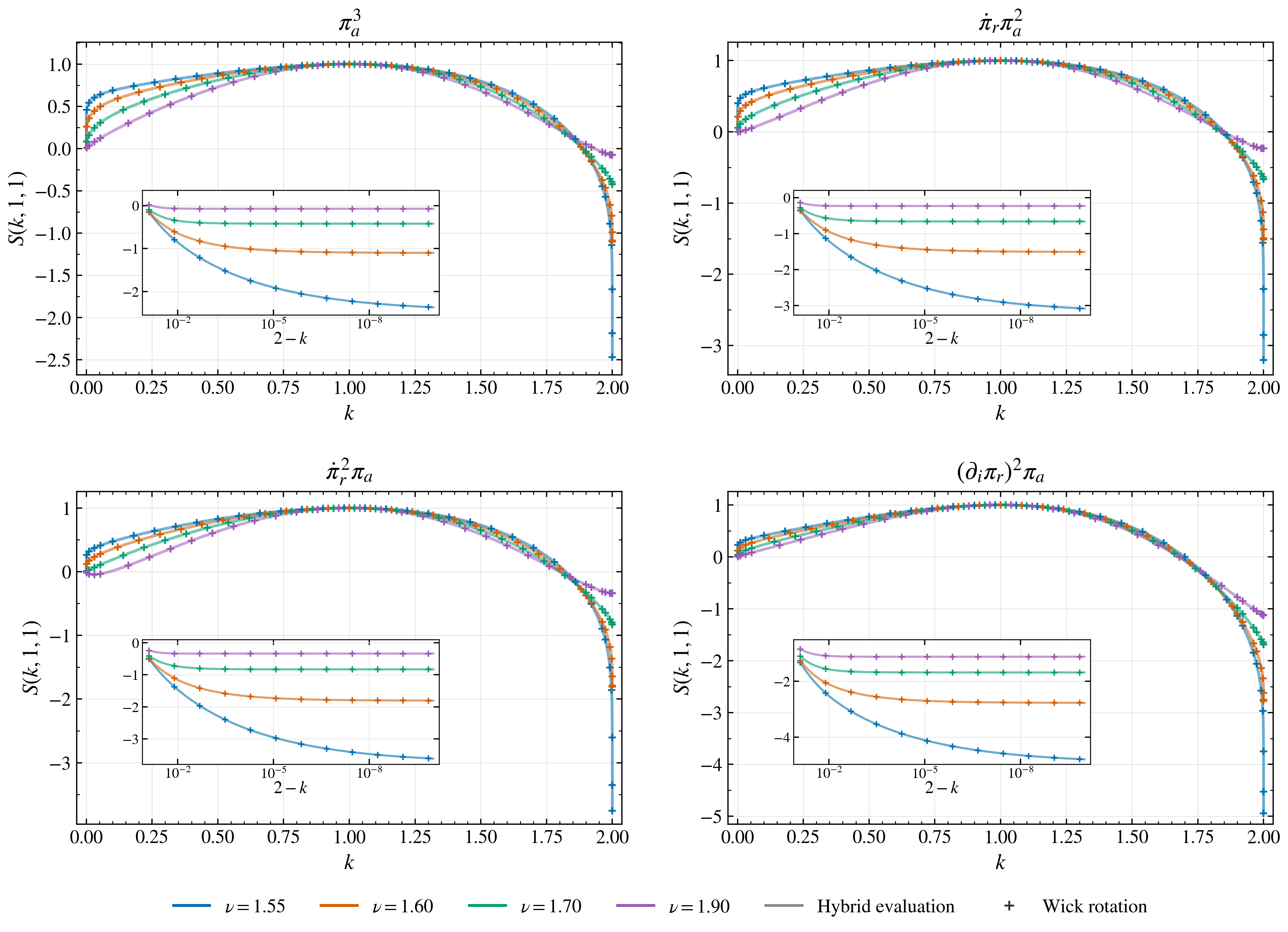}
    \caption{
        Comparison of the equilateral-normalised isosceles shapes for four open-EFT operators at different dissipation strengths. Solid lines show the hybrid evaluation, with direct numerical integration in the IR and analytic integration of the UV expansion, matched at $\eta_\ast=-50/\min(k_1,k_2,k_3)$. Crosses denote the Wick-rotation results. Insets highlight the agreement near the folded limit.}
    \label{fig:hybrid_wick_comparison}
\end{figure}

To cross-validate the two numerical approaches, we compare the results obtained using Wick rotation and the hybrid approach along the isosceles slice $(k_1,k_2,k_3)=(k,1,1)$, which interpolates between the squeezed and folded limits. As shown in Fig.~\ref{fig:hybrid_wick_comparison}, we consider four representative cubic operators and several values of $\nu_\gamma$ in the weak-dissipation regime. For the hybrid evaluation, we choose $\eta_\star=-50/\min(k_1,k_2,k_3)$, ensuring that all three modes are well inside the Hubble radius at the matching time. The two methods exhibit excellent agreement across the entire kinematic range,
with a maximum absolute difference of $2.64\times10^{-8}$ in the equilateral-normalised shape functions.\footnote{Both numerical
methods were originally proposed and implemented by the authors. AI-assisted refinement of the numerical algorithms and their implementation helped us achieve the level of numerical precision reported here.}

The hybrid construction is mainly useful in the weak-dissipation regime.
As the dissipation strength increases, ${\nu_{\gamma}}$ increases and the early-time
envelope $\eta^{\frac72-3{\nu_{\gamma}}}$ becomes more strongly suppressed. The original real-time integral then
converges rapidly without contour deformation or analytic subtraction. In
this regime, direct numerical evaluation using the exact propagators is
generally the most accurate and economical procedure, and no specialized
treatment of the ultraviolet tail is required.

%%%%%%%%%%%%%%%%%%%%%%%%%%%%%%%%%%%%%%%%%%%%%%%%%%%%%%%%%%%%%%%%%%%%%%%%%%%%%%%%%%%%%%%%%%%%%%%%%%%%%%%%%%%%%%%%%%%%%%%%%%%%%%%%%%%%%%%%%%%%%%%%%%%%%%%

\section{Phenomenology of the dissipative bispectrum}\label{sec:pheno}

We are now in position to efficiently evaluate the dissipative bispectrum, which is the central object of this work. 
The bispectrum of the primordial scalar fluctuation $\zeta$ is related to the calculated bispectrum for $\pi$ by the relation:
\begin{equation}
    \zeta=-\frac{H}{\fpi^{2}}\pi_{c}+\mathcal{O}\left(\pi^{2}_c\right),
\end{equation}
where the non-linear terms are suppressed in a slowly rolling background\cite{Maldacena:2002vr}. The parametrization of the bispectrum for $\zeta$ separates the amplitudes $\fnl$ from the kinematic dependence in the shape function $S\left(x_{1},x_{2}\right)$:
\begin{equation}
    \langle\hat{\zeta}_{\bfk_{1}}\hat{\zeta}_{\bfk_{2}}\hat{\zeta}_{\bfk_{3}}\rangle'= B_{\zeta}\left(k_{1},k_{2},k_{3}\right)=\frac{18}{5}\fnl P_{\zeta}^{2}\frac{S\left(x_{1},x_{2}\right)}{k_{1}^{2}k_{2}^{2}k_{3}^{2}}\,,\quad x_{1,2}=\frac{k_{1,2}}{k_{3}}.
\end{equation}
The bispectrum is constrained by the underlying symmetries of the theory, as any observable. Homogeneity implies spatial momentum conservation which enforces that the momenta $\bfk_{a}$ form a triangle. The overall denominator $k_{1}^{2}k_{2}^{2}k_{3}^{2}$ is there to reflect the perfect scale invariance that is assumed:
\begin{equation}
   B_{\zeta}\left(\lambda k_{1},\lambda k_{2},\lambda k_{3}\right) = \frac{1}{\lambda^{6}}B_{\zeta}\left(k_{1},k_{2},k_{3}\right),
\end{equation}
The amplitude $\fnl$ quantifies the bispectrum signal at the equilateral configuration $k_{1,2,3}=k$:
\begin{equation}
    \fnl=\frac{5}{18}\frac{k^{6}B\left(k,k,k\right)}{P_{\zeta}^{2}},
\end{equation}
while the shape function $S\left(x_{1},x_{2}\right)$ encodes how the bispectrum changes as we scan over the different configurations allowed by momentum conservation. In particular, if we choose an ordering such that $k_{1}\leq k_{2}\leq k_{3}$ then the ratios $x_{1,2}$ satisfy:
\begin{equation}\label{eq:kinematic_triangle}
    0\leq x_{1}\leq 1\quad,\quad \frac{1}{2}+\left|\frac{1}{2}-x_{1}\right|\leq x_{2}\leq 1, 
\end{equation}
as a consequence of the triangle inequalities $k_{a}\leq k_{b}+k_{c}$. There are three main kinematic configurations of interest that lie at the corners of this region: the equilateral configuration, the squeezed configuration and the folded configuration:
\begin{align}
    \text{Equilateral:}&\;k_{1}=k_{2}=k_{3}\,,\quad x_{1}=x_{2}=1 \\
    \text{Squeezed:}&\;k_{1}\ll k_{2}=k_{3}\,,\quad x_{1}\ll x_{2}=1 \\
    \text{Folded:}&\;2k_{1}=2k_{2}=k_{3}\,,\quad x_{1}= x_{2}=1/2.
\end{align}
Particular behaviours on the later two configurations are the smoking gun of inflationary dynamics beyond the conservative single clock scenario. A large signal in the squeezed limit is often associated to the presence of multiple light fields with mass $m\ll H$, while oscillatory behaviour is a signal of the presence of heavier fields in the early universe with masses $m\gtrsim H$. A large signal in the folded limit is associated with particle production in inflation beyond Bunch-Davies vacuum, for example through modified initial states or, as shown in this work and past results \cite{Salcedo:2024smn}, to dissipative dynamics. 

The sensitivity of the bispectrum to the microscopic details of inflation is captured in the EFT coefficients controlling the cubic operators of the theory. In an EFT description, the bispectrum is a sum over several cubic vertices:
\begin{equation}
    B_{\zeta}\left(k_{1},k_{2},k_{3}\right)=\sum_{a\in S^{\left(3\right)}}B^{a}_{\zeta}\left(k_{1},k_{2},k_{3}\right),
\end{equation}
where each individual bispectrum carries the same decomposition:
\begin{equation}
    B^{a}_{\zeta}\left(k_{1},k_{2},k_{3}\right)=\frac{18}{5}\fnl^{a} P_{\zeta}^{2}\frac{S^{a}\left(x_{1},x_{2}\right)}{k_{1}^{2}k_{2}^{2}k_{3}^{2}}\,.
\end{equation}
In a general EFT of inflation, like the those developed for closed systems \cite{Cheung:2007st} or open systems \cite{Salcedo:2024smn}, the dependence of the amplitude and the shape function of each vertex is different. In this work, we consider only contact bispectra, where the cubic vertices directly generate primordial non-Gaussianities. It follows that the individual amplitude are proportional to the Wilson coefficient $c_{a}$ of that particular vertex and depend on the parameters that control the propagators of the quadratic theory (denoted $\{\lambda_{2}\}$) through some function $\mathcal{F}_a\left(\left\{\lambda_{2}\right\}\right)$:
\begin{equation}
    \fnl^{a} = c_{a}\times \mathcal{F}_{a}\left(\left\{\lambda_{2}\right\}\right),
\end{equation}
meanwhile the individual shape function depends only on the the parameters that control the propagators of the quadratic theory:
\begin{equation}
    S^{a}\left(x_{1},x_{2}\right)=S^{a}\left(x_{1},x_{2};\left\{\lambda_{2}\right\}\right).
\end{equation}
This separation of the dependence on the quadratic and cubic sectors of the theory is only present at the level of the individual contributions from each vertex. When these are summed over, such separation disappears:
\begin{equation}
    B_{\zeta}\left(k_{1},k_{2},k_{3}\right)=\sum_{a\in S^{\left(3\right)}}\frac{18}{5}\fnl^{a} P_{\zeta}^{2}\frac{S^{a}\left(x_{1},x_{2}\right)}{k_{1}^{2}k_{2}^{2}k_{3}^{2}}
\end{equation}
such that:
\begin{align}
    \fnl\left(\{c_{a}\},\left\{\lambda_{2}\right\}\right)&=\sum_{a\in S^{\left(3\right)}} c_{a}\times \mathcal{F}_{a}\left(\left\{\lambda_{2}\right\}\right)\\
    S\left(x_{1},x_{2};\{c_{a}\},\left\{\lambda_{2}\right\}\right)& = \sum_{a}\frac{c_{a}\times \mathcal{F}_{a}\left(\left\{\lambda_{2}\right\}\right)}{\fnl\left(\{c_{a}\},\left\{\lambda_{2}\right\}\right)}S\left(x_{1},x_{2};\left\{\lambda_{2}\right\}\right).
\end{align}

In this section we discuss in detail how the behaviour of the shape of the dissipative bispectrum as we change the dissipation scale $\gamma$ from the low dissipation limit $\gamma\ll H$ to the large dissipation limit $\gamma\gg H$. We will also explore how the predicted amplitude $\fnl$ changes and which operators dominate in the different dissipation regimes. The technical details associated with this section can be found in App.~\ref{app:fnl}. The integrals required to compute the dissipative bispectrum are not always convergent on the whole kinematic triangle \eqref{eq:kinematic_triangle}, specially as we lower dissipation. There is a convergence threshold $\gamma_{\ast}$  for every operator in \eqref{eq:canonormcub} such that for $\gamma\leq\gamma_{\ast}$ the shape is ill-defined as it diverges on some region of the kinematic triangle \eqref{eq:kinematic_triangle}. A prediction for the bispectrum is only valid, and can only be compared with observations, if it converges on the whole domain of \eqref{eq:kinematic_triangle}. Therefore, an understanding of the convergence thresholds of each operator in \eqref{eq:canonormcub} is instrumental to the results discussed later in this work. App.~\ref{app:bispectrum_convergence} contains an analysis of the convergence of each operator.

\subsection{Shape dependence}\label{subsec:shapedependence}

The dissipative shapes interpolate between two characteristic regimes \cite{LopezNacir:2011kk,Salcedo:2024smn}. When \(\gamma\ll H\), sub-Hubble fluctuations sourced by the environment retain a long memory and the bispectrum is enhanced near folded configurations. A non-zero dissipation rate moves the associated folded singularity away from the physical region, leaving a finite and smooth peak which distinguishes it from non-Bunch Davies initial conditions \cite{Green:2020whw, Holman:2007na, Chen:2006nt, Meerburg:2009ys, Agullo:2010ws, Agarwal:2012mq}. 
When \(\gamma\gg H\), the system is over-damped and the dominant contribution is generated closer to freeze-out. The shape then becomes strongly correlated with the equilateral template. 

\minititle{From folded enhancement to equilateral shapes}
The origin of the folded enhancement can be understood from the
oscillatory structure of the propagators presented in \Eqs{eq:GR_uv_leading} and \eqref{eq:GK_uv_leading}. 
Their products contain both the total frequency $c_s(k_1+k_2+k_3)$ and mixed-frequency combinations, as can be seen in \Eq{eq:triple_cosine_decomposition}. With our ordering $k_1\leq k_2\leq k_3$, the relevant folded combination is $k_1+k_2-k_3 = 0$. Near the folded boundary, this frequency becomes small even when the individual modes remain well inside the sound horizon. The corresponding
phase varies slowly, reducing cancellations between contributions
generated at different interaction times. Weak dissipation allows these contributions to accumulate over a long interval, enhancing the bispectrum near folded configurations.

A flat-space toy integral illustrates how dissipation limits this
accumulation \cite{Salcedo:2024smn}. Holding the scale factor fixed at $a_*$, the envelope of an underdamped propagator decays as
$e^{-\gamma(t_*-t)/2}$. Approximating the oscillation frequencies by $c_s k_i/a_*$, a representative mixed-frequency contribution from three propagators therefore takes the form
\begin{equation}
    \int_{-\infty}^{t_*}\mathrm{d}t\,
    e^{-\frac{3\gamma}{2}(t_*-t)}
    e^{\,i\frac{c_s (k_1+k_2-k_3)}{a_*}(t-t_*)}
    =
    \frac{1}{
        \frac{3\gamma}{2}
        +i\frac{c_s}{a_*}(k_1+k_2-k_3)
    }.
    \label{eq:folded_flat_space_toy}
\end{equation}
The factor $3\gamma/2$ arises from the product of the three damping
mode functions. At nonzero $\gamma$, the pole is displaced away from the real frequency axis, and the integral remains finite as $k_1+k_2-k_3\to0$. Increasing dissipation shortens the interval over which the fluctuations remain correlated and suppresses the accumulated folded contribution. 

In de Sitter space, exponential damping in cosmic time becomes
power-law damping in conformal time. For constant $H$ and $\gamma$,
the relations $a(\eta)=-1/(H\eta)$ and $\mathrm{d}t=a\,\mathrm{d}\eta$
give
\begin{equation}
    t_*-t
    =
    \frac{1}{H}
    \ln\!\left(\frac{-\eta}{-\eta_*}\right),
    \qquad
    e^{-\frac{\gamma}{2}(t_*-t)}
    =
    \left(\frac{-\eta}{-\eta_*}\right)^{-\frac{\gamma}{2H}},
    \qquad \eta<\eta_*<0.
    \label{eq:dissipation_cosmic_conformal}
\end{equation}
Thus, the dissipative factor carried by each propagator suppresses
earlier interaction times by a power of $-\eta$, with an exponent
controlled by $\gamma/H$ \cite{Salcedo:2024smn, Yang:2026mip}. 
The remaining time dependence follows from the expansion of the
background and the scale factors in the interaction vertex.
For the $\pi_a^3$ operator, this can be seen directly from the
large-argument expansion of Eq.~\eqref{eq:retardedbdy}.
Omitting time-independent prefactors, the leading ultraviolet
behaviour is
\begin{equation}
    G_k^R(0,\eta)
    \propto
    (-\eta)^{1-\frac{\gamma}{2H}}
    \cos\!\left[
        -c_s k\eta-\frac{\pi}{4}(2{\nu_{\gamma}}+1)
    \right],
    \qquad
    {\nu_{\gamma}}=\frac32+\frac{\gamma}{2H}.
\end{equation}
Combining three such propagators with the factor $a^4$ from the
vertex gives the envelope
\begin{equation}
    a^4(\eta)\prod_{i=1}^{3}G_{k_i}^R(0,\eta)
    \propto
    (-\eta)^{-1-\frac{3\gamma}{2H}}
    \times \text{oscillatory factors}.
    \label{eq:pia3_uv_damping_envelope}
\end{equation}
The factor $(-\eta)^{-1}$ is the residual weight from the
de Sitter propagators and the interaction measure, while
$(-\eta)^{-3\gamma/(2H)}$ accounts for dissipation.

As shown in Eq.~\eqref{eq:triple_cosine_decomposition}, the product
of oscillatory factors contains a contribution with frequency
$c_s(k_1+k_2-k_3)$. Near the folded boundary this phase varies slowly. The corresponding
early-time envelope then integrates to
\begin{equation}
    \int_{-\infty}^{\eta_*}\mathrm{d}\eta\,
    (-\eta)^{-1-\frac{3\gamma}{2H}}
    =
    \frac{2H}{3\gamma}
    (-\eta_*)^{-\frac{3\gamma}{2H}},
    \qquad \gamma>0.
    \label{eq:pia3_folded_uv_weight}
\end{equation}
Without dissipation, this envelope gives equal weight to each
logarithmic interval of $-\eta$, producing a logarithmic
accumulation towards the infinite past when the folded phase
does not oscillate. A positive $\gamma$ suppresses successive
early-time intervals and makes this contribution convergent.
For $\gamma/H\ll1$, the suppression per e-fold is weak, allowing
contributions to accumulate over many e-folds and producing the
enhanced folded signal.

\begin{figure}[t]
    \centering
    \includegraphics[width=1\linewidth]{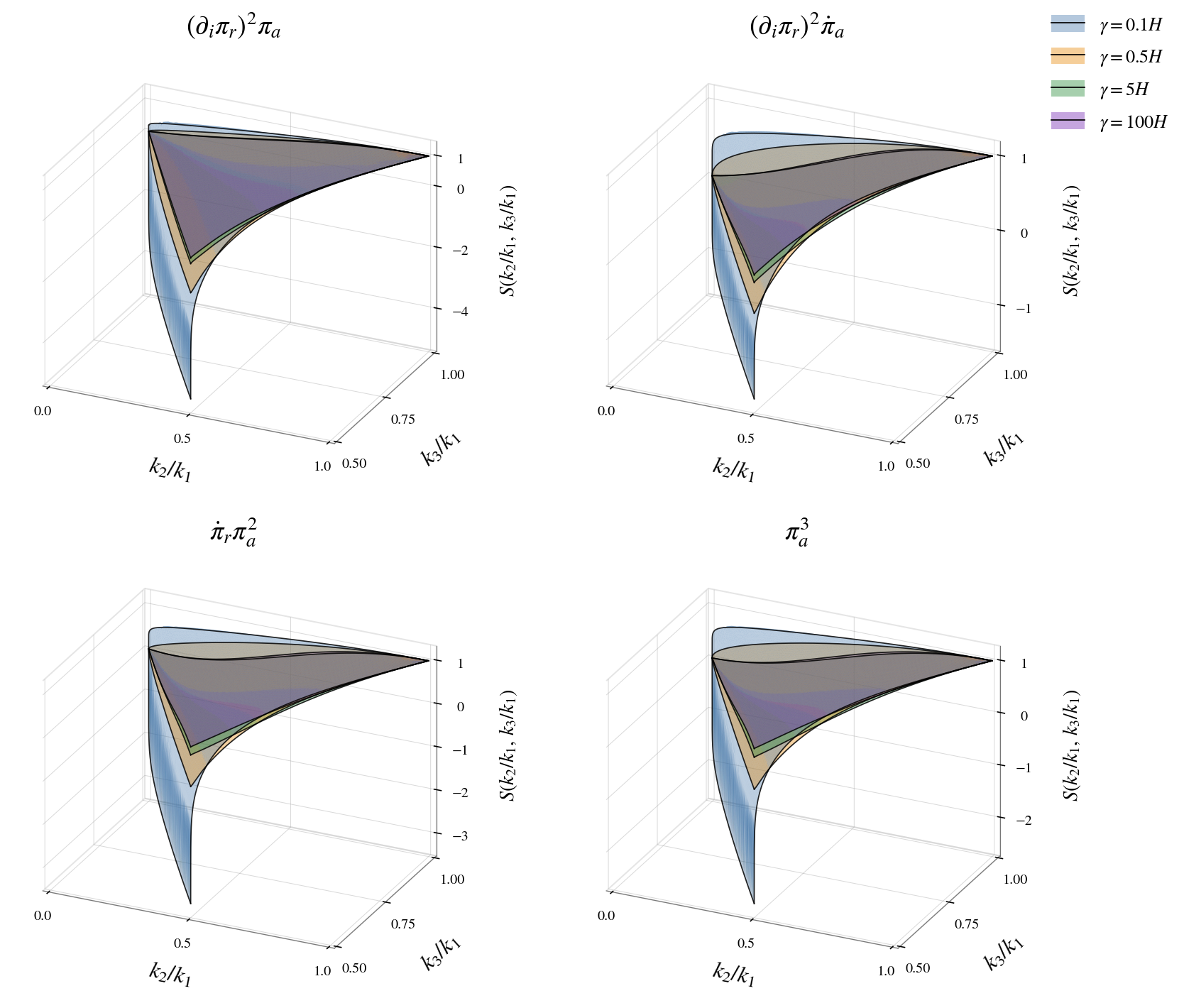}
    \caption{Evolution of the bispectrum shapes with dissipation.
    The four panels show the contributions from
    $(\partial_i\pi_r)^2\pi_a$,
    $(\partial_i\pi_r)^2\dot{\pi}_a$,
    $\dot{\pi}_r\pi_a^2$ and $\pi_a^3$,
    for $\gamma/H\simeq0.1~(\text{\textit{blue}}),\ 0.5~(\text{\textit{orange}}),\ 5~(\text{\textit{green}})$ and $100~(\text{\textit{purple}})$.
    Each contribution is normalised by its equilateral value.
    Weak dissipation (\textit{blue} surface) produces a pronounced negative folded feature.
    As dissipation increases, the profiles become more
    equilateral-like (\textit{purple} surface).}
    \label{fig:shapes_vs_gamma}
\end{figure}

In the strongly dissipative regime, the fluctuations become overdamped before freeze-out. Their slow relaxation rate is parametrically $c_s^2k^2/(a^2\gamma)$, so comparison with the expansion rate gives $c_sk_{\mathrm{phys,*}}\equiv c_s k/a_*\sim\sqrt{\gamma H}$ for $\gamma\gg H$ \cite{LopezNacir:2011kk,Salcedo:2024smn}. Freeze-out therefore occurs at sub-sound-horizon wavelengths. The early oscillatory contribution is increasingly suppressed, while interactions among modes with comparable freeze-out times become more important. This accounts for the transition towards equilateral configurations illustrated in Figure~\ref{fig:shapes_vs_gamma}.

\minititle{Ridge-like shapes from non-Gaussian noise}

The folded-to-equilateral transition presented above appears across most of the
operators studied in this work. Nevertheless, particular operators
can generate additional momentum dependence and lead to other
non-trivial phenomenology. The derivative interactions in the
non-Gaussian noise sector provide an illustrative example.

\begin{figure}[t]
    \centering
    \includegraphics[width=\linewidth]
    {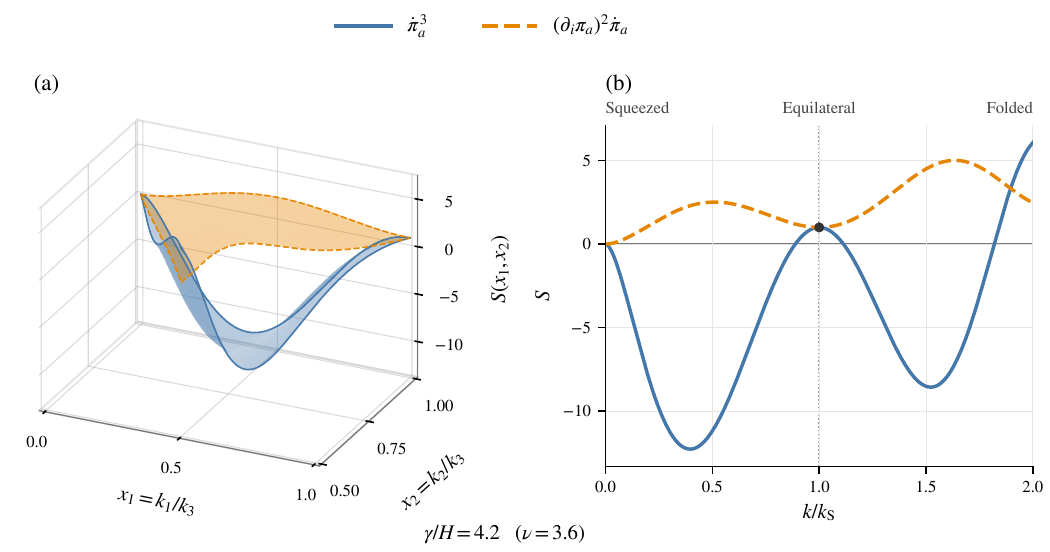}
    \caption{
    Ridge-like structures generated by derivative non-Gaussian noise
    at $\gamma/H=4.2$, or $\nu_\gamma=3.6$.
    Blue surfaces and solid curves show the contribution from
    $\dot{\pi}_a^3$, while orange surfaces and dashed curves show
    $(\partial_i\pi_a)^2\dot{\pi}_a$.
    Each contribution is normalised by its own equilateral value.
    \textbf{(a)} Shape surfaces across all momentum triangles.
    \textbf{(b)} Isosceles cuts through
    $x_1 = x_2$. The squeezed, equilateral and symmetric folded configurations correspond to $k/k_{\mathrm S}\to0$, $1$ and $2$, respectively.}
    \label{fig:noise_ridges}
\end{figure}

Interactions cubic in $\pi_a$ encode the leading non-Gaussian noise
cumulant \cite{Salcedo:2024smn}. Among these interactions, we consider $\dot{\pi}_a^3$ and $(\partial_i\pi_a)^2\dot{\pi}_a$, corresponding to the conformal-time vertices $(\delta_4-\delta_6)a\pi_a^{\prime3}$ and 
$-\delta_4a(\partial_i\pi_a)^2\pi_a'$ in
Eq.~\eqref{eq:canonormcub}. Their bispectra contain three retarded propagators with different derivative assignments. The resulting weighting and cancellations in the time integrals can produce extended ridges and troughs across the momentum triangle.
Figure~\ref{fig:noise_ridges} illustrates these features at
$\gamma/H=4.2$, corresponding to $\nu_\gamma=3.6$.
The surface panel displays the full momentum dependence, while the
one-dimensional cuts follow the isosceles family
from the squeezed limit through the equilateral configuration to the symmetric folded configuration. The $\dot{\pi}_a^3$ contribution changes sign and develops enhanced troughs on both sides of the equilateral configuration. The $(\partial_i\pi_a)^2\dot{\pi}_a$ contribution instead remains
positive along this cut and exhibits two off-equilateral maxima.
These are finite features of the integrated response, whose detailed profiles are determined by the complete time integrals.

These structures enrich the non-Gaussian phenomenology of the open
EFT beyond the folded-to-equilateral transition. They introduce sign changes and off-equilateral/folded extrema that are not characterised by the amplitudes at the standard limiting configurations alone. Their observable importance depends on the coefficients multiplying the individual contributions. This enriched phenomenology motivates a comprehensive bispectrum
analysis encompassing all operators, the full domain of momentum
triangles, and the parameter space of the open EFT.

\subsection{Squeezed limit}\label{subsec:squeezed}

Momentum conservation requires the three wavevectors entering the bispectrum to form a closed triangle. Different triangle shapes, such as squeezed, equilateral, and folded configurations, probe distinct aspects of inflationary dynamics and can help distinguish between models.
We have devoted most of this work to bispectra with a large signal in the folded limit. However, there is another corner of the kinematic space that deserves as much attention due to its rich phenomenology. 
This corresponds to the squeezed limit, characterised by $k_{1}\ll k_{2}\approx k_{3}$. The behaviour of the bispectrum in such limit is an instrumental probe of the particle content of an underlying theory of inflation. 
Logarithmic oscillations as $k_{1}\to0^{+}$ are the smoking gun of the presence of additional fields in the early universe with masses around $m\sim H$, with the frequency set by its mass ~\cite{Chen:2009zp, Noumi:2012vr, Arkani-Hamed:2015bza, Lee:2016vti}. 
A power law growth as $k_{1}\to0^{+}$ is a sign of the presence of very light fields in the early universe with masses $m\ll H$ \cite{Chen:2009zp,Assassi:2012zq}. 

These examples motivate a systematic study of the squeezed limit within the OEFToI. The squeezed bispectrum can probe how dissipation and noise affect the coupling between long- and short-wavelength curvature perturbations. Characterising its scaling across the EFT parameter space would complement our analysis of folded configurations and provide a basis for comparison with specific microscopic models.
Characterising the squeezed limit of the dissipative bispectrum
would help identify its signatures in large-scale structure.
The squeezed scaling is particularly relevant to scale-dependent
galaxy bias~\cite{Sefusatti:2012ye}. The matter power spectrum
and bispectrum~\cite{Assassi:2015jqa} and weak-lensing
statistics~\cite{Hilbert:2012gr} provide complementary probes
of primordial non-Gaussianity. Here we discuss the squeezed
limit of the operators that appear for the model in Ref.\cite{Creminelli:2023aly}, and leave a systematic analysis of all
operators to App.~\ref{app:squeezed}.

We study the squeezed limit of the shape function $S(x_1,x_2)$
along the isosceles slice $k_1=k_L\ll k_2=k_3=k_S$, with
$x=k_L/k_S$. For adiabatic single-clock inflation, the leading
squeezed bispectrum is proportional to the scalar tilt $n_s-1$
by Maldacena's consistency relation~\cite{Maldacena:2002vr}.
In the scale-invariant approximation $n_s=1$, the shape therefore
vanishes at least linearly,
\begin{equation}
    S(x,1)=\mathcal{O}(x)
    \qquad \text{as } x\to0^+ .
    \label{eq:Maldacena}
\end{equation}
To determine the squeezed scaling in the dissipative theory, we
expand the bispectrum integrands using the early- and late-time
asymptotics of the retarded and Keldysh propagators. These correspond
to $z\gg1$ ($\eta\to-\infty$) and $z\ll1$ ($\eta\to0^-$)
respectively, using the notations of the previous sections. This is the same distinction that helps explain the
overall shape of the bispectrum. At weak dissipation, correlations
generated deep inside the horizon can survive until freeze-out.
Approximate energy conservation during their subhorizon evolution
accounts for the folded enhancement. At strong dissipation, the
propagators suppress the contribution from earlier times, and the
signal is generated mainly around freeze-out, favouring configurations
closer to equilateral.

\begin{figure}
    \centering
    \includegraphics[width=\linewidth]{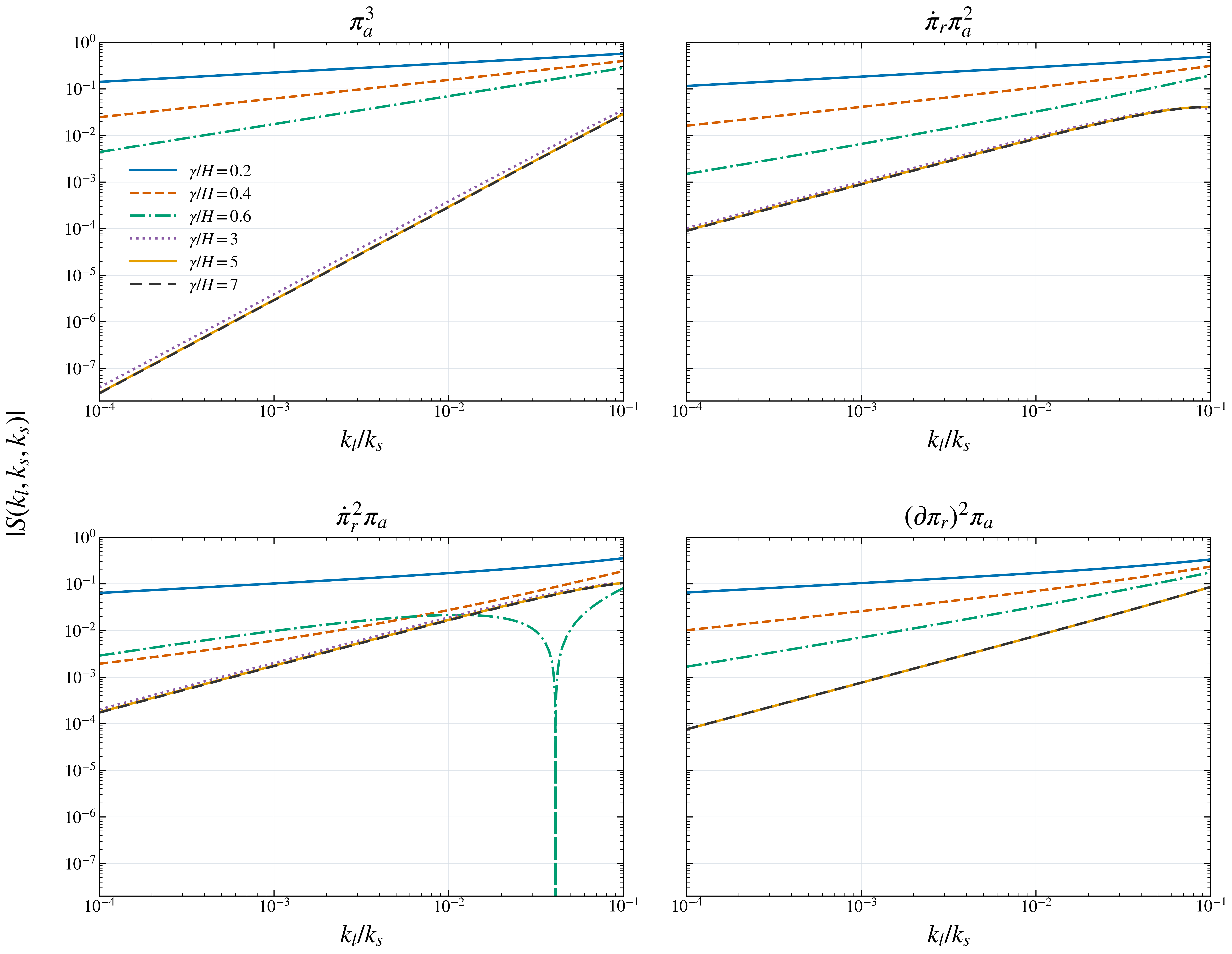}
    \caption{Isosceles configuration of the bispectra from \cite{Creminelli:2023aly}. All operators follow $S\left(x,1\right)\sim x^{\frac{\gamma}{H}}$ at low dissipation $\gamma\leq H$. The operators involving retarded fields follow $S\left(x,1\right)\sim x$ for dissipation $\gamma\geq H$, becoming the leading pieces over $\pia^{3}$ which follows the power $S\left(x,1\right)\sim x^{\frac{\gamma}{H}}$ until $\gamma=2H$ where it becomes $S\left(x,1\right)\sim x^{2}$ above the dissipation threshold.}
    \label{fig:Squeezed_Paolo}
\end{figure}

The early-time correlations that enhance the folded bispectrum at
weak dissipation also affect how the shape approaches the squeezed
limit. In the model of Ref.~\cite{Creminelli:2023aly}, the early-time
contribution is associated with a scaling $x^{\gamma/H}$ and the
late-time contribution with a scaling $x$. As $x=k_L/k_S\to0$, the
smaller power of $x$ controls the shape. For $\gamma<H$,
$x^{\gamma/H}$ vanishes more slowly than $x$, so the early-time
contribution gives a squeezed signal that falls off more slowly than
the single-clock prediction~\eqref{eq:Maldacena}. For $\gamma>H$,
the linear term vanishes more slowly and the late-time contribution
sets the squeezed scaling, in agreement with Eq.~\eqref{eq:Maldacena}. Figure~\ref{fig:Squeezed_Paolo} summarises this behaviour,
\begin{equation}
    S(x,1)=
    \begin{cases}
        \mathcal{O}(x^{\gamma/H}), & \gamma<H, \\[2pt]
        \mathcal{O}(x), & \gamma\geq H,
    \end{cases}
    \qquad x\to0^+ .
\end{equation}
The coupling between long and short modes encoded in the squeezed
bispectrum can leave an imprint on galaxy clustering through
scale-dependent bias~\cite{Sefusatti:2012ye, Assassi:2015fma}.
The dependence of the squeezed exponent on $\gamma/H$ therefore
provides a target for large-scale structure searches that would
complement the analysis of folded configurations presented here.

The same asymptotic analysis identifies the regions of parameter
space in which the time integrals for individual cubic operators
converge. Here we focus on the operators in
Eq.~\eqref{eq:cubic_open_efti_section_two} and defer the systematic
analysis of the full basis in Eq.~\eqref{eq:canonormcub} to \App{app:squeezed}.

\subsubsection{With three retarded propagators}\label{subsubsec:squeezed_R3}

We start by considering the operator $\pia^{3}$ as an illustrative example of all the operators that depend solely on the advanced field. We choose this operator as it converges for any value of the dissipation under consideration $\gamma>0$ and is present in certain partial UV completions of the OEFToI such as \cite{Creminelli:2023aly}. In this discussion, we reproduce the low dissipation limit first explored in \cite{Yang:2026mip} and extend the result to the higher dissipation regime. For this, we consider the integral for the shape function which follows from \Eq{eq:bispectrum_nongaussian_noise}, that is
\begin{equation}
    S\left(x_{1},x_{2}\right)\sim x_{1}^{2-\nu}x_{2}^{2-\nu} \int_{0}^{+\infty}dz z^{5-3\nu}J_{\nu}\left(x_{1}z\right)J_{\nu}\left(x_{2}z\right)J_{\nu}\left(z\right) \,.
\end{equation}
In the isosceles configuration, it becomes
\begin{equation}\label{eq:Shape_iso_pia3}
    S\left(x,1\right)\sim x^{2-\nu} \int_{0}^{+\infty}dz z^{5-3\nu}J_{\nu}\left(x z\right)J_{\nu}^{2}\left(z\right).
\end{equation}
The $x$-dependence of the integral in \eqref{eq:Shape_iso_pia3} is set by which regime of the $z$-integrand dominates the computation, which is itself a function of the dissipation. To study this, we expand the integrand in the late time $z\ll1$ and early time $z\gg1$ limits and compare its contribution as a function of $\nu$. In the late-time limit, the Bessel functions scale as $J_{\nu}\left(y\right)\sim y^{\nu}$ for $y\ll1$, which leaves an integrand for \Eq{eq:Shape_iso_pia3} of the form
\begin{equation}\label{eq:pia3_late}
    z^{5-3\nu}J_{\nu}\left(x z\right)J_{\nu}^{2}\left(z\right) \sim x^{\nu}z^{5}.
\end{equation}
It follows that the integral defined in \Eq{eq:Shape_iso_pia3} always convergent at late times. 
%This is in contrast with $\phi^{3}$ for a massless scalar in de Sitter, which is not late time convergent. 
The factor $x^\nu$ from $J_\nu(xz)$ combines with the prefactor
$x^{2-\nu}$, and the convergent $z$ integral over a fixed late-time
interval leaves the resulting $x^2$ scaling unchanged.
This implies that the late-time contribution to the squeezed limit \eqref{eq:Shape_iso_pia3} is given by
\begin{equation}
    S\left(x,1\right)\Big|_{z\ll1}\sim x^{2}.
\end{equation}

We can now focus on the early time, $z\gg1$, limit of \Eq{eq:Shape_iso_pia3}. For this, we have to consider the large argument expansion of Bessel functions,
\begin{equation}
    J_{\nu}\left(y\right)\sim \frac{\sin\left(y\right)}{\sqrt{y}}\,,\quad \text{for}\quad y\gg1\,,
\end{equation}
which leaves an integrand for \eqref{eq:Shape_iso_pia3} of the form
\begin{equation}\label{eq:pia3_early}
    z^{5-3\nu}J_{\nu}\left(x z\right)J_{\nu}^{2}\left(z\right) \sim z^{4-3\nu}J_{\nu}\left(x z\right),
\end{equation}
where we averaged $\sin\left(y\right)^{2}\sim 1$. 
The decay of \Eq{eq:pia3_early}, accounting for the approximate $z^{-\frac{1}{2}}$ of the slowly varying $J_{\nu}\left(x z\right)$ guarantees converges for $\nu\geq\frac{3}{2}$. 
Changing variables to $u=xz$ extracts a factor $x^{2\nu-3}$.
For $3/2\leq\nu<5/2$, the rescaled integral has a finite limit
as its lower endpoint $xz_\star$ tends to zero, leaving
$x^{2\nu-3}$ as the leading early-time scaling.
Hence, the early-time contribution to the squeezed limit \eqref{eq:Shape_iso_pia3} is given by
\begin{equation}
    S\left(x,1\right)\Big|_{z\gg1}\sim x^{2\nu-3},
\end{equation} 
recovering the result from \cite{Yang:2026mip}. The convergence of both limits guarantees the overall convergence of the integral. Therefore, the competing contributions to the squeezed limit are
\begin{equation}
    S\left(x,1\right)\sim \underset{z\gg1}{\underbrace{\mathcal{O}\left(x^{2\nu-3}\right)}} + \underset{z\ll1}{\underbrace{\mathcal{O}\left(x^{2}\right)}},
\end{equation}
with the early-time contribution dominating for $\nu\leq \frac{5}{2}$ and the late time contribution dominating for $\nu\geq \frac{5}{2}$. This illustrates how the squeezed limit is dominated by the early-time contribution for low dissipation and by the late-time contribution for larger values of the dissipation. This dissipation dependent squeezed limit is a generic feature of the OEFToI and extends to other type of operators as we will see later in this section and in App.~\ref{app:squeezed}. Overall, for the operator $\pia^{3}$ we then find
\begin{align} 
    S\left(x,1\right)\Big|_{\nu\leq\frac{5}{2}}&\sim x^{2\nu-3}, \label{eq:pia3_sq_low} \\
    S\left(x,1\right)\Big|_{\nu\geq\frac{5}{2}}&\sim x^{2},\label{eq:pia3_sq_high}
\end{align}
with the violation of the consistency relation \eqref{eq:Maldacena} taking place at $\gamma\leq H$. 

\subsubsection{With two retarded propagators}\label{subsubsec:squeezed_R2}

Exploring the squeezed limit of the interactions in \cite{Creminelli:2023aly} requires the study of vertices that include the Keldysh propagator \eqref{eq:Keldyshbdy}. It is convenient to introduce the normalization
\begin{equation}
    G^{K}_k\left(k_{1},0,\eta\right)=\frac{\fpi^{4}}{H^{2}} \frac{ P_{\zeta}}{k^{3}}g_{\nu}\left(-k\eta\right),
\end{equation}
where we exploit the relation between the Keldysh propagator and the power spectrum in \Eq{eq:Pzeta}. Among the interactions involving Keldysh propagators, we consider the coupling between a system operator and the Gaussian noise, which is given by the vertex $\dot{\pi}_{r}\pia^{2}$ in \Eq{eq:cubic_open_efti_section_two}. We can start from the expression for the bispectrum \eqref{eq:bispectrum_multiplicative_noise} and write the shape function as:
\begin{equation}
    S\left(x_{1},x_{2}\right)\sim x_{2}^{2-\nu}\mathcal{I}_{\nu}^{\left(1\right)}\left(x_{1};x_{2},1\right)+x_{1}^{2-\nu}\mathcal{I}_{\nu}^{\left(1\right)}\left(x_{2};x_{1},1\right)+x_{1}^{2-\nu}x_{2}^{2-\nu}\mathcal{I}_{\nu}^{\left(1\right)}\left(1;x_{1},x_{2}\right),
\end{equation}
where
\begin{equation}\label{eq:shape_dpirpia2_integral}
\mathcal{I}^{\left(1\right)}_{\nu}\left(y_{a};y_{b},y_{c}\right)=\int_{0}^{+\infty} dz z^{3-2\nu}g'_{\nu}\left(y_{a}z\right)J_{\nu}\left(y_{b}z\right)J_{\nu}\left(y_{c}z\right).
\end{equation}
Therefore, the squeezed limit is given by the sum:
\begin{equation}
    S\left(x,1\right)\sim \mathcal{I}_{\nu}^{\left(1\right)}\left(x;1,1\right)+2x^{2-\nu}\mathcal{I}_{\nu}^{\left(1\right)}\left(1;x,1\right).
\end{equation}

As for \eqref{eq:Shape_iso_pia3} we need to consider the early and late time limits of the integral \eqref{eq:shape_dpirpia2_integral}. In particular, we need to consider the $y\ll1$ and $y\gg1$ limits of the function $g'_{\nu}\left(y\right)$:
\begin{align}
    g'_{\nu}\left(y\right)&\sim z \quad,\quad \text{for} \quad y\ll1 \label{eq:dkeldysh_late},\\ 
     g'_{\nu}\left(y\right)&\sim z^{\frac{3}{2}-\nu}\cos\left(z-\frac{\nu\pi}{2}-\frac{\pi}{4}\right) \quad,\quad \text{for} \quad y\gg1 \label{eq:dkeldysh_early}.
\end{align}
We introduce these limits into the expression for \eqref{eq:shape_dpirpia2_integral} in the configurations associated with the squeezed limit:
\begin{align}
\mathcal{I}_{\nu}^{\left(1\right)}\left(x;1,1\right)\Big|_{z\gg1}\sim x^{2\nu-3}\int z^{2-2\nu}g'_{\nu}\left(z\right) \quad&,\quad \mathcal{I}_{\nu}^{\left(1\right)}\left(1;x,1\right)\Big|_{z\gg1}\sim x^{3\nu-5}\int z^{4-3\nu}J_{\nu}\left(z\right), \\
    \mathcal{I}_{\nu}^{\left(1\right)}\left(x;1,1\right)\Big|_{z\ll1}\sim x \int z^{4}\quad&,\quad \mathcal{I}_{\nu}^{\left(1\right)}\left(1;x,1\right)\Big|_{z\ll1}\sim x^{\nu} \int z^{4}.
\end{align}
Note that all four converge for $\nu\geq\frac{3}{2}$. The early and late time dominated shapes are then given by
\begin{align}
     S\left(x,1\right)\Big|_{z\gg1}&\sim x^{2\nu-3}\int z^{\frac{7}{2}-3\nu},\label{eq:dpirpia3_sq_low}\\
     S\left(x,1\right)\Big|_{z\ll1}&\sim x,\label{eq:dpirpia3_sq_high}
\end{align}
where we can see that the early time piece dominates over the late time piece for $\nu\leq2$. Note that the scaling at low dissipation is the same as the one for \eqref{eq:pia3_sq_low}. The two operators are therefore degenerate at the level of the
leading squeezed exponent in the early-time-dominated regime.

\subsubsection{With one retarded propagator}\label{subsubsec:squeezed_R1}

At last, the bispectrum explored in previous work \cite{Salcedo:2026sdn} was built solely out of operators that involved two Keldysh propagators, with only one retarded propagator. 

\paragraph{Time derivatives.} We first focus on the interaction $\dot{\pi}_{r}^{2}\pia$ as a toy example for these interactions. Starting from the integral \eqref{eq:bispectrum_time_response}, we find that the shape function is given by the sum
\begin{equation}
S\left(x_{1},x_{2}\right)=\mathcal{I}_{\nu}^{\left(2\right)}\left(x_{1},x_{2};1\right) + x_{2}^{2-\nu}\mathcal{I}_{\nu}^{\left(2\right)}\left(1,x_{1};x_{2}\right)+ x_{1}^{2-\nu}\mathcal{I}_{\nu}^{\left(2\right)}\left(1,x_{2};x_{1}\right),
\end{equation}
where we defined
\begin{equation}
    \mathcal{I}_{\nu}^{\left(2\right)}\left(y_{a},y_{b};y_{c}\right)=\int_{0}^{+\infty}dz z^{1-\nu}g'_{\nu}\left(y_{a}z\right)g'_{\nu}\left(y_{b}z\right)J_{\nu}\left(y_{c}z\right).
\end{equation}
Hence, in the squeezed limit, the shape is then given by
\begin{equation}
    S\left(x,1\right)=2\mathcal{I}_{\nu}^{\left(2\right)}\left(x,1;1\right) +x^{2-\nu}\mathcal{I}_{\nu}^{\left(2\right)}\left(1,1;x\right)
\end{equation}
The early and late time expansions of the derivative of the Keldysh propagator given in \Eqs{eq:dkeldysh_early} and \eqref{eq:dkeldysh_late} imply that
\begin{align}
    \mathcal{I}_{\nu}^{\left(2\right)}\left(x,1;1\right)\Big|_{z\gg1}\sim x^{2\nu-3}\int z^{2-2\nu}g'_{\nu}\left(z\right) \quad&,\quad \mathcal{I}_{\nu}^{\left(2\right)}\left(1,1;x\right)\Big|_{z\gg1}\sim x^{3\nu-5}\int z^{4-3\nu}J_{\nu}\left(z\right), \\
    \mathcal{I}_{\nu}^{\left(2\right)}\left(x,1;1\right)\Big|_{z\ll1}\sim x \int z^{3}\quad&,\quad \mathcal{I}_{\nu}^{\left(2\right)}\left(1,1;x\right)\Big|_{z\ll1}\sim x^{\nu} \int z^{3},
\end{align}
such that the squeezed limit follows
\begin{align}
     S\left(x,1\right)\Big|_{z\gg1}&\sim x^{2\nu-3}\int z^{\frac{7}{2}-3\nu},\label{eq:dpir2pia_sq_low}\\
     S\left(x,1\right)\Big|_{z\ll1}&\sim x\int z^{3},\label{eq:dpir2pia_sq_high}
\end{align}
which again reproduces the same behaviour as the one we found for the single-Keldysh operator \eqref{eq:dpirpia3_sq_low} and \eqref{eq:dpirpia3_sq_high}. 

\paragraph{Spatial derivatives.} We can now conclude with the dominant operator of \cite{Creminelli:2023aly} at large dissipation, given by $\left(\partial_{i}\pir\right)^{2}\pia$. The shape function from \eqref{eq:bispectrum_spatial_response} is then given by
\begin{align}
    S\left(x_{1},x_{2}\right)\sim&\frac{1-x_{1}^{2}-x_{2}^{2}}{x_{1}x_{2}}\mathcal{I}_{\nu}^{\left(3\right)}\left(x_{1},x_{2};1\right) + \frac{x_{1}^{2-\nu}\left(x_{1}^{2}-x_{2}^{2}-1\right)}{x_{2}}\mathcal{I}_{\nu}^{\left(3\right)}\left(x_{2},1;x_{1}\right)\\
    &\qquad \quad + \frac{x_{2}^{2-\nu}\left(x_{2}^{2}-x_{1}^{2}-1\right)}{x_{1}}\mathcal{I}_{\nu}^{\left(3\right)}\left(1,x_{1};x_{2}\right),\nonumber
\end{align}
with the integral
\begin{equation}
    \mathcal{I}_{\nu}^{\left(3\right)}\left(y_{a},y_{b};y_{c}\right) = \int_{0}^{+\infty} dz z^{1-\nu} g_{\nu}\left(y_{a} z\right)g_{\nu}\left(y_{b} z\right)J_{\nu}\left(y_{c}z\right).
\end{equation}
In the squeezed limit, we focus on
\begin{align}
    S\left(x,1\right)\sim2x \mathcal{I}_{\nu}^{\left(3\right)}\left(x,1;1\right)+x^{2-\nu}\left(x^{2}-2\right)\mathcal{I}_{\nu}^{\left(3\right)}\left(1,1;x\right)\,,
\end{align}
for which the early-time and late-time limits are determined by the $z\gg1$ and $z\ll1$ limits of $g_{\nu}\left(z\right)$:
\begin{align}
    g_{\nu}\left(y\right)&\sim 1 \quad,\quad \text{for} \quad y\ll1 \label{eq:keldysh_late},\\ 
     g_{\nu}\left(y\right)&\sim z^{\frac{3}{2}-\nu}\sin\left(z-\frac{\nu\pi}{2}-\frac{\pi}{4}\right) \quad,\quad \text{for} \quad y\gg1 \label{eq:keldysh_early}.
\end{align}
The early-time contribution to the shape is then given by
\begin{equation}
    S\left(x,1\right)\Big|_{z\gg1}\sim x^{2\nu-3},
\end{equation}
while the late time contribution is follows
\begin{equation}
   S\left(x,1\right)\Big|_{z\ll1}\sim x. 
\end{equation}
These reproduce the same squeezed limit as the single Keldysh propagator and the previous double-Keldysh result. Hence, for $3/2<\nu<2$, all the operators considered here give the same
leading squeezed scaling, $S(x,1)\propto x^{2\nu-3}=x^{\gamma/H}$.
In this regime, the squeezed exponent probes the dissipation rate
and is degenerate across the different cubic interactions. For
$\nu>2$, all the shapes satisfy the single-clock bound
\eqref{eq:Maldacena}. The operators containing Keldysh propagators
generically saturate this bound, and the pure-noise vertex $\pia^3$
vanishes faster than linearly.

%%%%%%%%%%%%%%%%%%%%%%%%%%%%%%%%%%%%%%%%%%%%%%%%%%%%%%%%%%%%%%%%%%%%%%%%%%%%%%%%%%%%%%%%%%%%%%%%%%%%%%%%%%%%%%%%%%%%%%%%%%%%%%%%%%%

\subsection{$f_{\mathrm{NL}}$ dependence}
\label{subsec:fnl_dependence}

The preceding sections describe how dissipation changes the momentum
dependence of the bispectrum. We now turn to its amplitude. At tree
level, each cubic vertex contributes a bispectrum proportional to its
Wilson coefficient, with a proportionality factor set by the
propagators. We compute this factor in the equilateral configuration,
using
\begin{align}
    f_{\mathrm{NL}}^{(i)}
    &=\frac{5}{18}\frac{k^6 B_\zeta^{(i)}(k,k,k)}{P_\zeta^2}
    =-\frac{5}{18}\frac{H^3 k^6}{f_\pi^6 P_\zeta^2}
      B_\pi^{(i)}(k,k,k)\,.
    \label{eq:fnl_equilateral_vertex}
\end{align}
Here $P_\zeta$ is the scalar power-spectrum amplitude in
Eq.~\eqref{eq:Pzeta}, and the corresponding shape $S^{(i)}$ is
normalised to unity at equilateral momenta. Appendix~\ref{app:fnl}
gives the equilateral integrals for the full cubic basis in
Eq.~\eqref{eq:canonormcub}.

\paragraph{Dependence on the quadratic EFT.}
For equal momenta, it is convenient to write the boundary propagators as
\begin{align}
    G_k^R(0,\eta)
    &=\frac{H^2}{c_s^3 k^3} C_\nu R_\nu(z)\,,
    &
    G_k^K(0,\eta)
    &=\frac{f_\pi^4 P_\zeta}{H^2k^3}g_\nu(z)\,,
    \label{eq:fnl_reduced_propagators_main}
\end{align}
where $z=-c_s k\eta$, $\nu=3/2+\gamma/(2H)$,
$C_\nu=2^{\nu-1}\Gamma(\nu)$, $R_\nu(z)=z^{3-\nu}J_\nu(z)$ and
$g_\nu(0)=1$. Time derivatives on the propagators act as
$\partial_\eta=-c_s k\partial_z$. Spatial derivatives give momentum
contractions, with $\mathbf{k}_a\cdot\mathbf{k}_b=-k^2/2$ for
$a\ne b$ in the equilateral configuration.

The number $n_K$ of Keldysh propagators fixes the explicit dependence
on the Gaussian noise coefficient. For a fixed cubic Wilson
coefficient, the tree-level bispectrum carries $n_K$ powers of
$\beta_1$. Since $P_\zeta\propto\beta_1$, its reduced amplitude
$f_{\mathrm{NL}}^{(i)}$ carries $\beta_1^{n_K-2}$. The explicit
$\beta_1$ dependence therefore cancels for the response vertices
($n_K=2$). Multiplicative noise ($n_K=1$) probes ratios of noise
couplings to $\beta_1$, and non-Gaussian noise ($n_K=0$) probes cubic
noise couplings divided by $\beta_1^2$. The overall dependence on
$f_\pi$ cancels in all three cases after expressing $P_\zeta$ in terms
of the quadratic coefficients. This allows us to vary $\gamma/H$ at
fixed $\beta_1$, $c_s$ and independent cubic couplings in the EFT,
and use $f_\pi$ to keep $A_s=P_\zeta/(2\pi^2)$ fixed.

\paragraph{Dissipation and the sound speed.}
The freeze-out estimates in Appendix~\ref{app:fnl} follow from
$S^{(3)}/S^{(2)}\sim f_{\mathrm{NL}}\Delta_\zeta$,
with $\Delta_\zeta=\sqrt{P_\zeta/(2\pi^2)}$. At freeze-out, following the heuristic estimate of \cite{Salcedo:2024smn},
\begin{align}
    \frac{k}{a_*}&\sim\frac{\sqrt{H(H+\gamma)}}{c_s}\,,
    &
    \dot\pi_{r,a}&\sim H\pi_{r,a}\,,
    &
    \frac{\pi_r}{\pi_a}
    &\sim\frac{\beta_1}{H(H+\gamma)}\,.
    \label{eq:fnl_freezeout_main}
\end{align}
We illustrate the freeze-out estimate using the two nonlinear-dissipation
vertices $\dot\pi_r^2\pi_a$ and $(\partial_i\pi_r)^2\pi_a$, which show how
time and spatial derivatives enter the power counting. 
To estimate the two nonlinear-dissipation vertices, we compare
each with the leading quadratic operator given by the noise term $\beta_1\pi_a^2$. Both cubic
vertices have a coefficient of order $\gamma/f_\pi^2$ and contain
two $\pi_r$ fields and one $\pi_a$ field. Using
$\Delta_\zeta\sim H\pi_r/f_\pi^2$, we obtain
\begin{align}
    |f_{\mathrm{NL}}|
    \sim \frac{1}{\Delta_\zeta}
         \left|\frac{S^{(3)}}{S^{(2)}}\right|
    \sim \frac{\gamma}{H\beta_1}\frac{\pi_r}{\pi_a}
    \begin{cases}
        H^2, & \dot\pi_r^2\pi_a\,,\\
        (k/a_*)^2, & (\partial_i\pi_r)^2\pi_a\,.
    \end{cases}
\end{align}
The temporal vertex samples the freeze-out frequency $H$, while
the spatial vertex samples the physical momentum $k/a_*$. Inserting
Eq.~\eqref{eq:fnl_freezeout_main} gives, for the minimal EFT of
Ref.~\cite{Salcedo:2026sdn},
the two nonlinear-dissipation vertices give the parametric estimates
\begin{align}
    \bigl|f_{\mathrm{NL}}^{\dot\pi_r^2\pi_a}\bigr|
    &\sim \frac{\gamma}{H+\gamma}\,,
    &
    \bigl|f_{\mathrm{NL}}^{(\partial_i\pi_r)^2\pi_a}\bigr|
    &\sim \frac{\gamma}{Hc_s^2}\,.
    \label{eq:fnl_minimal_freezeout_main}
\end{align}
At $c_s=1$, both estimates are small for $\gamma\ll H$, even
though the momentum dependence can be strongly enhanced near folded
configurations. For $\gamma\gg H$, the larger physical momentum at
freeze-out enhances the spatial response relative to the temporal
one. A reduced sound speed also enhances the response vertices with
spatial derivatives whose coefficients are proportional to
$c_s^2-1$, giving amplitudes of order $\lvert 1-c_s^2\rvert/c_s^2$.

\paragraph{Equilateral amplitudes across the cubic basis.}

\begin{figure}[t]
    \centering
    \includegraphics[width=\linewidth]{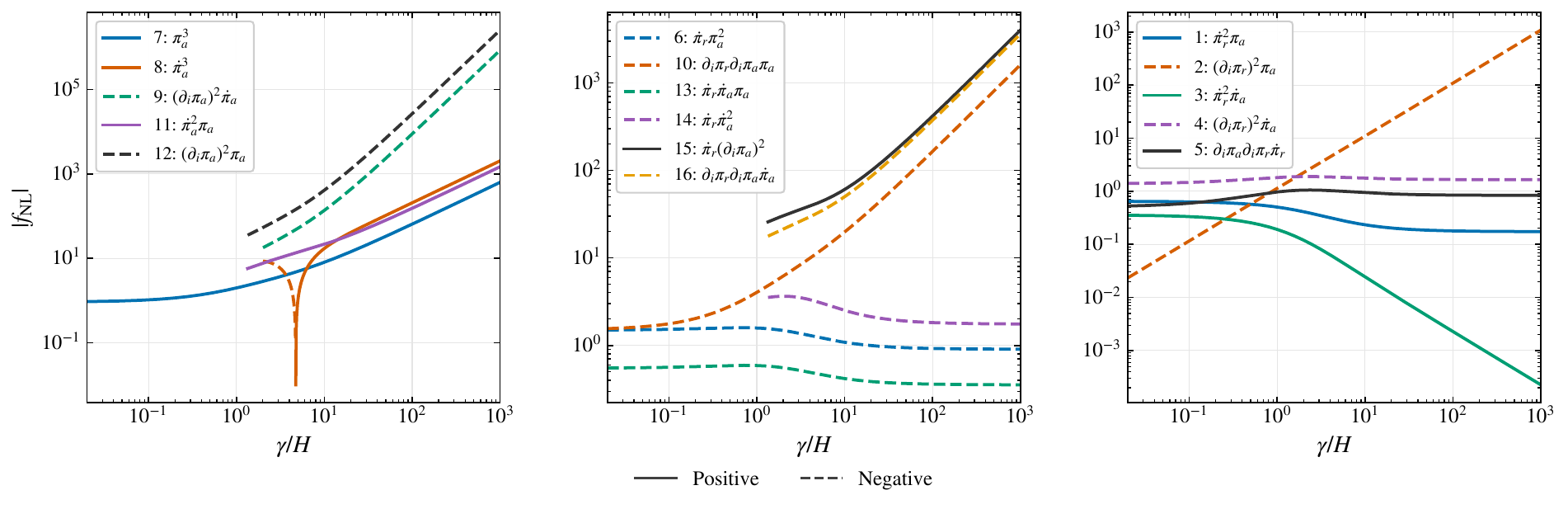}
    \caption{Equilateral amplitudes $|f_{\mathrm{NL}}^{(i)}|$ as
    functions of $\gamma/H$ for the cubic operators in
    Eq.~\eqref{eq:canonormcub}. From left to right, the panels show
    non-Gaussian noise, multiplicative noise and nonlinear response.
    Solid and dashed curves denote positive and negative values of
    $f_{\mathrm{NL}}^{(i)}$, respectively.}
    \label{fig:fnl_all}
\end{figure}

Spatial gradients also enhance the equilateral amplitudes in the
two noise sectors. For example, the freeze-out estimates in
Appendix~\ref{app:fnl} give
\begin{align}
    \bigl|f_{\mathrm{NL}}^{\partial_i\pi_r\,\partial^i\pi_a\,\pi_a}\bigr|
    &\sim \frac{|\beta_3|(H+\gamma)}{\beta_1 c_s^2}\,,
    &
    \bigl|f_{\mathrm{NL}}^{\pi_a(\partial_i\pi_a)^2}\bigr|
    &\sim \frac{|\delta_2|H(H+\gamma)^2}{\beta_1^2 c_s^2}\,.
\end{align}
At fixed noise and cubic coefficients and fixed sound speed, the
two examples predict linear and quadratic growth, respectively,
at large $\gamma/H$.
Figure~\ref{fig:fnl_all} shows that these growth rates are shared by
the other spatial-derivative vertices in the respective noise
sectors. Among vertices without spatial derivatives, the
non-Gaussian-noise amplitudes grow approximately linearly, and the
multiplicative-noise amplitudes approach constants. The response
panel also shows a suppression of the three-time-derivative vertex
$\dot\pi_r^2\dot\pi_a$, whose amplitude falls approximately as
$H/\gamma$ at strong dissipation.

The numerical integrals also resolve features beyond the
freeze-out estimates. The dip for $\dot\pi_a^3$ marks a sign change
of its equilateral amplitude near $\gamma/H\simeq 5$. At the
zero, normalising the shape by its equilateral value is ill-defined,
so the contribution is best represented by the unnormalised
bispectrum. The relative sizes of the contributions depend on
the Wilson coefficients as well as on the time integrals. In the
scalar-production model discussed below, the microscopic matching
fixes these weights.

\paragraph{Matching to scalar production.}
The scalar-production model \cite{Creminelli:2023aly} selects four of these contributions.
In the numbering used in the parameter scan of Figure~\ref{fig:fnl_all}, $(1,2)$ label the
temporal and spatial nonlinear response, $(6)$ labels multiplicative
noise and $(7)$ labels the intrinsic noise bispectrum. 
For the
EFT vertices $\dot\pi_r^2\pi_a$, $(\partial_i\pi_r)^2\pi_a$,
$\dot\pi_r\pi_a^2$ and $\pi_a^3$, respectively, the equilateral
amplitudes from Eqs.~\eqref{eq:bispectrum_time_response}--
\eqref{eq:bispectrum_nongaussian_noise} are
\begin{align}
    f_{\mathrm{NL}}^{(1)}
    &=\frac{\gamma-8\gamma_2}{2H}\mathcal F_1(\nu)\,,
    &
    f_{\mathrm{NL}}^{(2)}
    &=\frac{\gamma}{Hc_s^2}\mathcal F_2(\nu)\,,
    \nonumber\\
    f_{\mathrm{NL}}^{(6)}
    &=\frac{\beta_5}{\beta_1}\mathcal F_6(\nu)\,,
    &
    f_{\mathrm{NL}}^{(7)}
    &=\frac{H\delta_1}{\beta_1^2}\mathcal F_7(\nu)\,,
    \label{eq:eft_fnl_decomposition_section_four}
\end{align}
where, writing $\mathcal G=\mathcal G(\gamma/H)$ as in
Eq.~\eqref{eq:Pzeta}, the dimensionless kernels are
\begin{align}
    \mathcal F_1
    &=\frac{5C_\nu}{3}
      \int_0^\infty\frac{\mathrm{d}z}{z^2}\,(g_\nu')^2R_\nu\,,
    &
    \mathcal F_2
    &=-\frac{5C_\nu}{12}
      \int_0^\infty\frac{\mathrm{d}z}{z^2}\,g_\nu^2R_\nu\,,
    \nonumber\\
    \mathcal F_6
    &=-\frac{10C_\nu^2}{3\mathcal G}
      \int_0^\infty\frac{\mathrm{d}z}{z^3}\,g_\nu'R_\nu^2\,,
    &
    \mathcal F_7
    &=\frac{5C_\nu^3}{3\mathcal G^2}
      \int_0^\infty\frac{\mathrm{d}z}{z^4}\,R_\nu^3\,.
    \label{eq:fnl_amplitude_kernels_main}
\end{align}
All functions in the integrands are evaluated at $z$. Inserting the
matching relations in Eq.~\eqref{eq:uv_open_matching_section_two}
gives
\begin{align}
    f_{\mathrm{NL}}^{(1)}
    &=\pi\xi\frac{\gamma}{H}\mathcal F_1(\nu)\,,
    &
    f_{\mathrm{NL}}^{(2)}
    &=\frac{\gamma}{H}\mathcal F_2(\nu)\,,
    \nonumber\\
    f_{\mathrm{NL}}^{(6)}
    &=-2\pi\xi\,\mathcal F_6(\nu)\,,
    &
    f_{\mathrm{NL}}^{(7)}
    &=\frac{4\pi}{3}\frac{m^6}{\gamma M^5}
      \mathcal F_7(\nu)\,.
    \label{eq:uv_fnl_decomposition_section_two}
\end{align}
The matching in Eq.~\eqref{eq:uv_fnl_decomposition_section_two}
shows how the bispectrum complements the scalar power spectrum.
At fixed $H$, the latter constrains the combination
$(M^7\gamma^2/m^{13})\mathcal G(\gamma/H)$ in
Eq.~\eqref{eq:hybrid_power_spectrum_section_two}. Crucially, the bispectrum
also probes the particle-production parameter $\xi$. At fixed
$\gamma/H$, increasing $\xi$ rescales the temporal response and
multiplicative-noise contributions together, changing their weight
relative to the spatial response, whose amplitude depends only
on $\gamma/H$. The two $\xi$-dependent contributions can partially
cancel at equilateral momenta. The extent of this cancellation
across the momentum triangle depends on how closely their shapes
match.

The non-Gaussian noise contribution $f_{\rm NL}^{(7)}$
provides an additional way to lift the degeneracy between the
microscopic masses. Indeed, while the power spectrum depends
on $M^7/m^{13}$, this contribution depends on $m^6/M^5$.
In particular, at fixed scalar amplitude and dissipation,
$M\propto m^{13/7}$, so that $m^6/M^5\propto m^{-23/7}$.
The bispectrum can therefore distinguish between models with
identical power spectra even at fixed $\gamma$ and $\xi$.
We investigate the observational consequences of this
complementarity in Sec.~\ref{sec:Paolo_constraints}.\\

We conclude this section by highlighting that the prediction to be projected onto the CMB is the
weighted sum $\sum_i f_{\mathrm{NL}}^{(i)}S^{(i)}(x_1,x_2)$.
In the general EFT analysis, the individual amplitudes are fitted
to the data, accounting for correlations among the templates.
In the scalar-production model, their values and relative signs
are predicted jointly by the matching.
In this section, we have characterised how dissipation changes
the bispectrum across momentum triangles, from the folded
enhancement at weak dissipation to the more equilateral shapes
at strong dissipation. We have also examined the squeezed scaling
and determined how the EFT coefficients set the equilateral
amplitudes. These results supply the primordial templates and
their weights for the observational analysis. In
Sec.~\ref{sec:cmb_bispectrum}, we describe how the Modal framework
projects these templates onto the CMB and constructs the
bispectrum likelihood used in the subsequent Planck analysis.

%%%%%%%%%%%%%%%%%%%%%%%%%%%%%%%%%%%%%%%%%%%%%%%%%%%%%%%%%%%%%%%%%%%%%%%%%%%%

\section{The \textit{Planck} CMB bispectrum}\label{sec:cmb_bispectrum}

In this section, we give an overview of CMB bispectrum statistics, specifically outlining the Modal estimators that have been extensively validated on Planck CMB maps. We explain how to translate the $f_{\rm NL}$ constraints into parameter constraints of the Open EFT of Inflation.

We employ CMB data from the 2018 Planck release (PR3) consisting of temperature and $E$-mode polarisation maps derived from observations spanning the full mission.  Four complementary component-separation algorithms were employed to isolate the cosmological signal from multifrequency measurements contaminated by astrophysical foregrounds.  Given the consistency of the resulting maps, we adopt the canonical SMICA maps for our analysis, as was done for the key results in the final Planck Primordial non-Gaussianity paper \cite{Planck:2019kim}.   Compared with the Planck 2015 data release, the polarisation are of higher quality, particularly on large angular scales, owing to improvements in instrumental modelling and data processing. Additional foreground suppression was achieved through sky masking, retaining about 78\% of the sky in both temperature and polarization, and diffusive inpainting was used to reduce mask boundary effects. Considerable effort was invested in generating and validating a large suite of realistic Monte Carlo CMB realizations based on the FFP10 simulations, accounting for instrumental characteristics, noise, and residual systematic effects. These realizations underwent the same foreground-cleaning and masking procedures as the observations and were extensively assessed for their suitability in determining estimator variances and linear-term corrections for non-Gaussianity studies across all the Planck bispectrum estimation pipelines.  Since the release of PR3, further time-ordered data processing has taken place leading to the PR4 data products incorporating approximately 8\% more observational data and which exhibit reduced polarisation noise.  Corresponding simulated maps were also published with DR4, however, several limitations with noise modelling, incorporating beam asymmetry and ISW lensing have been identified (see e.g.\ \cite{ISWlensing}), some of which have since been corrected.  Despite apparent improvements which should enhance sensitivity to higher-order correlations, PR4 data and simulations have yet to undergo the same extensive validation as PR3 for the non-Gaussian signatures considered here.

\subsection{CMB bispectrum statistics}\label{subsec:CMB_statistics}
Inflationary models that predict PNGs are characterized by a shape function $S(k_1,k_2,k_3)$, which is related to the CMB bispectrum via the radiation transfer functions $T_\ell(k)$. The CMB bispectrum, defined as the three-point correlation function of temperature (and polarization) anisotropies $a_{\ell m}$, is given by
\begin{equation}
    B_{m_1,m_2,m_3}^{\ell_1,\ell_2,\ell_3} = \langle a_{\ell_1 m_1} a_{\ell_2 m_2} a_{\ell_3 m_3} \rangle = \mathcal{G}_{m_1,m_2,m_3}^{\ell_1,\ell_2,\ell_3} \, b_{\ell_1 \ell_2 \ell_3},
\end{equation}
where $\mathcal{G}_{m_1,m_2,m_3}^{\ell_1,\ell_2,\ell_3}$ is the Gaunt coefficient\footnote{defined through the angular integral $\mathcal{G}_{m_1,m_2,m_3}^{\ell_1,\ell_2,\ell_3} = \int \rm d^2\Omega Y_{\ell_1m_1}(\Omega)Y_{\ell_2m_2}(\Omega)Y_{\ell_3m_3}(\Omega)$.} enforcing momentum conservation, and $b_{\ell_1 \ell_2 \ell_3}$ is the reduced bispectrum containing all the physical information about inflationary dynamics:
\begin{equation}\label{eq:reduced_bispectrum}
    b_{\ell_1 \ell_2 \ell_3} = \left( \dfrac{2}{\pi} \right)^3 \int \mathrm{d}r\, r^2 \iiint \mathrm{d}k_1 \mathrm{d}k_2 \mathrm{d}k_3 \, S(k_1,k_2,k_3) \prod_{i=1}^3 \left[ j_{\ell_i}(k_i r) \, T_{\ell_i}(k_i) \right].
\end{equation}
Computing the full bispectrum requires summing over three $\ell$-indices and two $m$-indices (with $m_3$ fixed by $m_1 + m_2 + m_3 = 0$), resulting in a computational complexity of $\mathcal{O}(\ell_{\rm max}^5)$. For high-resolution experiments such as \textit{Planck} ($\ell_{\rm max} \sim 2000$) and upcoming surveys like the Simons Observatory, this becomes computationally prohibitive. In addition, the signal-to-noise ratio for individual bispectrum components is typically too low to allow model-independent detection of individual multipole components.

As a result, observational analysis proceeds by taking a theoretical prediction from a specific inflation model
\begin{equation}\label{cmb_bispectrum_th}
    B_{m_1,m_2,m_3}^{\ell_1,\ell_2,\ell_3 (\rm th)} = f_{\rm NL} \, \mathcal{G}_{m_1 m_2 m_3}^{\ell_1 \ell_2 \ell_3} \, b_{\ell_1 \ell_2 \ell_3}^{(\rm th)},
\end{equation}
and comparing it directly against the observed bispectrum
\begin{equation}
    B_{m_1,m_2,m_3}^{\ell_1,\ell_2,\ell_3 (\rm obs)} = a_{\ell_1 m_1} a_{\ell_2 m_2} a_{\ell_3 m_3} - \left(\langle a_{\ell_1 m_1} a_{\ell_2 m_2}\rangle a_{\ell_3 m_3} + 2 \text{ perms}. \right),
\end{equation}
where the second term in the brackets accounts for off diagonal correlations caused by masking effects and anisotropic sky coverage, effectively acting as a mean field subtraction. The $f_{\rm NL}$ factor in \eqref{cmb_bispectrum_th} parameterizes the overall amplitude of a bispectrum shape. To put a constraint on a particular inflationary model using the CMB precisely means to estimate this $f_{\rm NL}$ value along with its corresponding error.

Hence, using a condensed notation\footnote{We follow the short-hand notation $\boldsymbol{l}_j  \coloneqq (l_j,m_j) ,\,
    L \coloneqq (l_1,l_2,l_3) ,\,
    \boldsymbol{L} \coloneqq (\boldsymbol{l}_1,\boldsymbol{l}_2,\boldsymbol{l}_3)$ often used in the literature.}, the estimation problem reduces to a linear regression:
\begin{equation}
    B_{\boldsymbol{L}}^{(\mathrm{obs})} = B_{\boldsymbol{L}}^{(\rm th)} f_{\mathrm{NL}} + \epsilon_{\boldsymbol{L}}.
\end{equation}
The regression variables are further modified so that the resulting covariance matrix reduces to identity while keeping the estimator unbiased.
Assuming $a_{lm}$'s to be weakly non-Gaussian and noting that cosmic variance dominates over measurement errors, the variables become:
\begin{equation}
        \Tilde{B}_{\boldsymbol{L}}^{\mathrm{obs}} = \dfrac{a_{\boldsymbol{l}_1}a_{\boldsymbol{l}_2} a_{\boldsymbol{l}_3} - \langle a_{\boldsymbol{l}_1}a_{\boldsymbol{l}_2} \rangle a_{\boldsymbol{l}_3}
    - \langle a_{\boldsymbol{l}_2}a_{\boldsymbol{l}_3} \rangle a_{\boldsymbol{l}_1} -
    \langle a_{\boldsymbol{l}_1}a_{\boldsymbol{l}_2} \rangle a_{\boldsymbol{l}_2}}{\sqrt{\Delta_{\boldsymbol{l}_1\boldsymbol{l}_2\boldsymbol{l}_3}C_{l_1}C_{l_2}C_{l_3}}}
    \end{equation}
\begin{equation}
    \Tilde{B}_{\boldsymbol{L}}^{(\rm th)} = \dfrac{\mathcal{G}_{\boldsymbol{L}}b_{L}^{(\rm th)}}{\sqrt{\Delta_{\boldsymbol{l}_1\boldsymbol{l}_2\boldsymbol{l}_3}C_{l_1}C_{l_2}C_{l_3}}},
\end{equation}
where $\Delta_{\boldsymbol{l}_1\boldsymbol{l}_2\boldsymbol{l}_3}$ is a symmetry factor either equal to 6 (if $\boldsymbol{l}_1 =\boldsymbol{l}_2 = \boldsymbol{l}_3$), equal to 2 (if two $\boldsymbol{l}$'s identical) or equal to 1 (if all three different). Theoretically, we would define $C_{\boldsymbol{l}_1 \boldsymbol{l}_2} = \langle a_{\boldsymbol{l}_1} a_{\boldsymbol{l}_2} \rangle$, but in practice we either take $\langle a_{\boldsymbol{l}_1} a_{\boldsymbol{l}_2} \rangle_{\textit{MC}}$ or approximate $C_{\boldsymbol{l}_1 \boldsymbol{l}_2} \approx C_l \delta_{\boldsymbol{l}_1 \boldsymbol{l}_2}$. With these variables, the error in each $\boldsymbol{L}$-mode is independent with unit variance. These variables now satisfy the necessary conditions to perform ordinary least squares regression (or equivalently, the maximum likelihood estimate) for $f_{\rm NL}$:
\begin{equation}\label{eq:fnl_estimator}
    \hat{f}_{\mathrm{NL}}
    =
    \dfrac{1}{F} \sum_{l_jm_j} \dfrac{\mathcal{G}^{l_1l_2l_3}_{m_1m_2m_3} b_{l_1l_2l_3}}{6C_{l_1}C_{l_2}C_{l_3}}  [a_{l_1m_1}a_{l_2m_2}a_{l_3m_3} - 3\langle a_{l_1m_1}a_{l_2m_2} \rangle a_{l_3m_3}]
    = \frac{P}{F},
\end{equation}
where $F$ and $P$ are given by
\begin{equation}
\begin{split}
    F &\equiv \tilde{B}^{\rm th^2}
    = 
    \sum_{\boldsymbol{l}_1 \leq \boldsymbol{l}_2 \leq \boldsymbol{l}_3} \dfrac{\mathcal{G}_{\boldsymbol{L}}^2 b_L^{(\rm th)^2}}{\Delta_{\boldsymbol{l}_1\boldsymbol{l}_2\boldsymbol{l}_3}C_{l_1}C_{l_2}C_{l_3}}
    =
    \sum_{\boldsymbol{l}_1 \boldsymbol{l}_2 \boldsymbol{l}_3} \dfrac{\mathcal{G}_{\boldsymbol{L}}^2 b_L^{(\rm th)^2}}{6C_{l_1}C_{l_2}C_{l_3}}
    = 
    \sum_{l_1 l_2 l_3} \dfrac{h_{L}^2 b_L^{(\rm th)^2}}{6C_{l_1}C_{l_2}C_{l_3}}\\
    P &\equiv \tilde{B}^{\rm th} \cdot \tilde{B}^{\mathrm{obs}} 
    = 
    \sum_{\boldsymbol{l}_1 \boldsymbol{l}_2 \boldsymbol{l}_3} \dfrac{\mathcal{G}_{\boldsymbol{L}} b_L^{(\rm th)}}{6C_{l_1}C_{l_2}C_{l_3}}
    [a_{\boldsymbol{l}_1}a_{\boldsymbol{l}_2} a_{\boldsymbol{l}_3} - \langle a_{\boldsymbol{l}_1}a_{\boldsymbol{l}_2} \rangle a_{\boldsymbol{l}_3}
    - \langle a_{\boldsymbol{l}_2}a_{\boldsymbol{l}_3} \rangle a_{\boldsymbol{l}_1} -
    \langle a_{\boldsymbol{l}_1}a_{\boldsymbol{l}_3} \rangle a_{\boldsymbol{l}_2}].
\end{split}
\end{equation}
The estimator \eqref{eq:fnl_estimator} is unbiased and optimal. If the underlying model is true, then $\langle \hat f_{\rm NL} \rangle = f_{\rm NL}$. Furthermore, the expected variance saturates the Cramer-Rao bound so is given by the Fisher error $\text{Var}(\hat{f}_{\rm NL}) = \hat{\sigma}_{f_{\rm NL}}^{2}= F^{-1}$. The Fisher information naturally motivates the following definition of an inner product on the space of reduced bispectra:
\begin{equation}\label{eq:late-time-inner-product}
    \langle b^{(i)}, b^{(j)} \rangle
    \coloneqq
    \sum_L \dfrac{h_L^2 b_L^{(i)} b_L^{(j)}}{6C_{l_1}C_{l_2}C_{l_3}} = F_{ij}. 
\end{equation}
This enables a simple way to calculate the correlation between two CMB bispectrum shapes and their $f_{\rm NL}$ estimates
\begin{equation}\label{eqn:late_time_corr}
    \mathrm{Corr}\left( \hat f^{(i)}_{\rm NL}, \hat f^{(j)}_{\rm NL} \right) 
    =
    \mathrm{Corr}\left( b^{(i)}, b^{(j)} \right)
    =
    \dfrac{\langle b^{(i)}, b^{(j)} \rangle}{\sqrt{\langle b^{(i)}, b^{(i)} \rangle \langle b^{(j)}, b^{(j)} \rangle}}.
\end{equation}

\subsection{Modal CMB estimator}\label{subsec:Modal}
Computing the CMB bispectrum from the primordial shape function in \eqref{eq:reduced_bispectrum}, requires evaluating a four-dimensional integral over the momenta $k_i$ and the radial variable $r$. In addition to the high computational cost scaling as $\mathcal{O}(\ell_{\mathrm{max}}^5)$, the numerical evaluation of this integral is challenging due to oscillatory integrands and the coupling of variables.

Significant simplification arises if the primordial bispectrum is separable in its momentum arguments $S(k_1,k_2,k_3) = X(k_1)Y(k_2)Z(k_3)$. In this case, the triple integral over $k_i$ reduces to a product of one-dimensional integrals. The remaining radial integral over spherical Bessel functions can then be performed efficiently. This separability is the key idea behind the fast Komatsu-Spergel-Wandelt (KSW) estimator \cite{Komatsu:2003iq,Yadav:2007rk}.

Although the KSW approach is fast and optimal for separable templates, it is inherently limited to a restricted class of shapes that can be written in factorizable form. To overcome this limitation, the Modal estimator \cite{Fergusson:2009nv, Fergusson:2010dm, Liguori:2010hx, Fergusson:2014gea} generalizes the method by expanding arbitrary bispectrum shapes in a basis of separable functions
\begin{equation}\label{eqn:separable_basis_expansion}
    S(k_1,k_2,k_3) = \sum_{n=0}^{n_{\rm max}} \alpha_n  Q_n (k_1,k_2,k_3),
\end{equation}
where the $Q_n(k_1,k_2,k_3)$ are separable and symmetric products of functions by construction
\begin{equation}\label{eq:Q_primordial}
    Q_{n \leftrightarrow prs}(k_1,k_2,k_3) = \frac{1}{6} \left[ q_p(k_1) q_r(k_2) q_s(k_3) + \mathrm{ perms.} \right] \equiv q_{\{ p} q_{r} q_{s\}}.
\end{equation}
The one-to-one mapping $n \leftrightarrow \{prs\}$ between a basis element index $n$ and its symmetric product of indexed 1D functions is uniquely determined by our choice of basis. The prefactors in \eqref{eq:late-time-inner-product} motivate us to define a separable \textit{CMB shape function}
\begin{equation}
        S_{l_1l_2l_3} \equiv \sqrt{\dfrac{v^2_{l_1}v^2_{l_2}v^2_{l_3}}{C_{l_1}C_{l_2}C_{l_3}}} b_{l_1l_2l_3} = 
        \sum_{n=0}^{n_{\rm max}} \bar{\alpha}_n \bar Q_n (l_1,l_2,l_3),
\end{equation}
where the separable $\bar Q_n(l_1,l_2,l_3)$ is analogously defined via polynomials $\bar q(l_i)$ as in \eqref{eq:Q_primordial}, and the $v_l$ factors are used to separably approximate the geometrical factor $h_{\boldsymbol{L}}$\footnote{$\sqrt{h^2_{l_1l_2l_3}}  \approx v_{l_1}v_{l_2}v_{l_3} \equiv [\left( 2l_1+1 \right)\left( 2l_2+1 \right)\left( 2l_3+1 \right)]^{1/6}$}.
In order to construct separable bases, we must define an inner product $\langle,\rangle_{l/k}$ on the tetrapyd region $\mathcal{V}_{L/k}$:
\begin{equation}\label{inner_product}
\begin{split}
    \langle \Bar{f}, \Bar{g} \rangle_l &= \sum_{l_1,l_2,l_3 \in \mathcal{V}_T} \Bar{w}(l_1,l_2,l_3) \Bar{f}(l_1,l_2,l_3) \Bar{g}(l_1,l_2,l_3)\\
    \langle f, g \rangle_k &= \iiint_{\mathcal{V}_k} w(k_1,k_2,k_3) f(k_1,k_2,k_3) g (k_1,k_2,k_3)  \mathrm{d}\mathcal{V}_k,
    \end{split}
\end{equation}
where the late-time ($l$-space) and primordial ($k$-space) weights, respectively, are given by:
\begin{equation}\label{weight_l}
    \Bar{w}(l_1,l_2,l_3) = \left( \frac{h_{l_1l_2l_3}}{v_{l_1}v_{l_2}v_{l_3}}   \right)^2    
\quad \mathrm{and} \quad
     w(k_1,k_2,k_3) = \frac{1}{k_1+k_2+k_3}.
\end{equation}
The Modal code uses separability in the $k$ and $l$ space to transform the primordial modes of the expansion $\alpha$ into late-time modes $\bar\alpha$ via a projection matrix which contains all the necessary CMB projection effects in Equation \eqref{eq:reduced_bispectrum}. Same approach is applied to the $\tilde B^{(\rm obs.)}$ term in the estimator by separating the triple sum over $l$ and $m$ into a product of \textit{maps}, $\bar{M}_p(\Omega)$, again utilizing the separable mode expansion
\begin{equation}\label{map}
    \bar{M}_p(\Omega) = \sum_{l,m} \bar{q}_p(l) 
    \dfrac{a_{lm}}{v_l\sqrt{C_l}}Y_{lm}(\Omega).
\end{equation}
Integrating these cubic and linear maps over the sphere:
\begin{equation}\label{beta}
    \bar \beta_n = \int \mathrm{d}\Omega \Bar{M}_{p}(\Omega)\Bar{M}_{r}(\Omega)\Bar{M}_{s}(\Omega) 
    -
    \int \mathrm{d}\Omega 
    \langle\Bar{M}^G_{\{p}(\Omega)\Bar{M}^G_{r}(\Omega)
    \rangle
    \Bar{M}_{s\}}(\Omega),
\end{equation}
the estimator simplifies to the ratio of scalar products of vectors in the space of late-time basis functions
\begin{equation}
    \hat f_{\mathrm{NL}} = \frac
    {\bar{\boldsymbol{\alpha}} \cdot \bar{\boldsymbol{\beta}} }
    {\bar{\boldsymbol{\alpha}} \cdot \bar{\boldsymbol{\alpha}} }.
\end{equation}
The Modal expansion thus reduces the comparison with the observed CMB bispectrum to scalar products of late-time mode coefficients, making it practical to test the non-separable shapes predicted by the Open EFT.

%%%%%%%%%%%%%%%%%%%%%%%%%%%%%%%%%%%%%%%%%%%%%%%%%%%%%%%%%%%%%%%%%%%%%%%%%%%%%%%%%%%%%%%%%%%%%%%%%%%%%%%%%%%%%%%%%%%%%%%

\section{Observational signatures of the Open EFT}\label{sec:EFT_constraints}

We use Planck 2018 PR3 \texttt{SMICA} CMB data to constrain the parameters of the Open EFT of Inflation. We first identify the combination of dissipation rate, sound speed and noise amplitude constrained by the measured scalar power-spectrum amplitude. We then test the bispectra generated by the cubic operators individually and jointly, and assess whether additional interactions improve the fit of the minimal bispectrum.

\subsection{Power spectrum}\label{subsec:EFT_PowerSpec_constraints}

\begin{figure}[ht]
    \centering
    \includegraphics[width=0.8\linewidth]{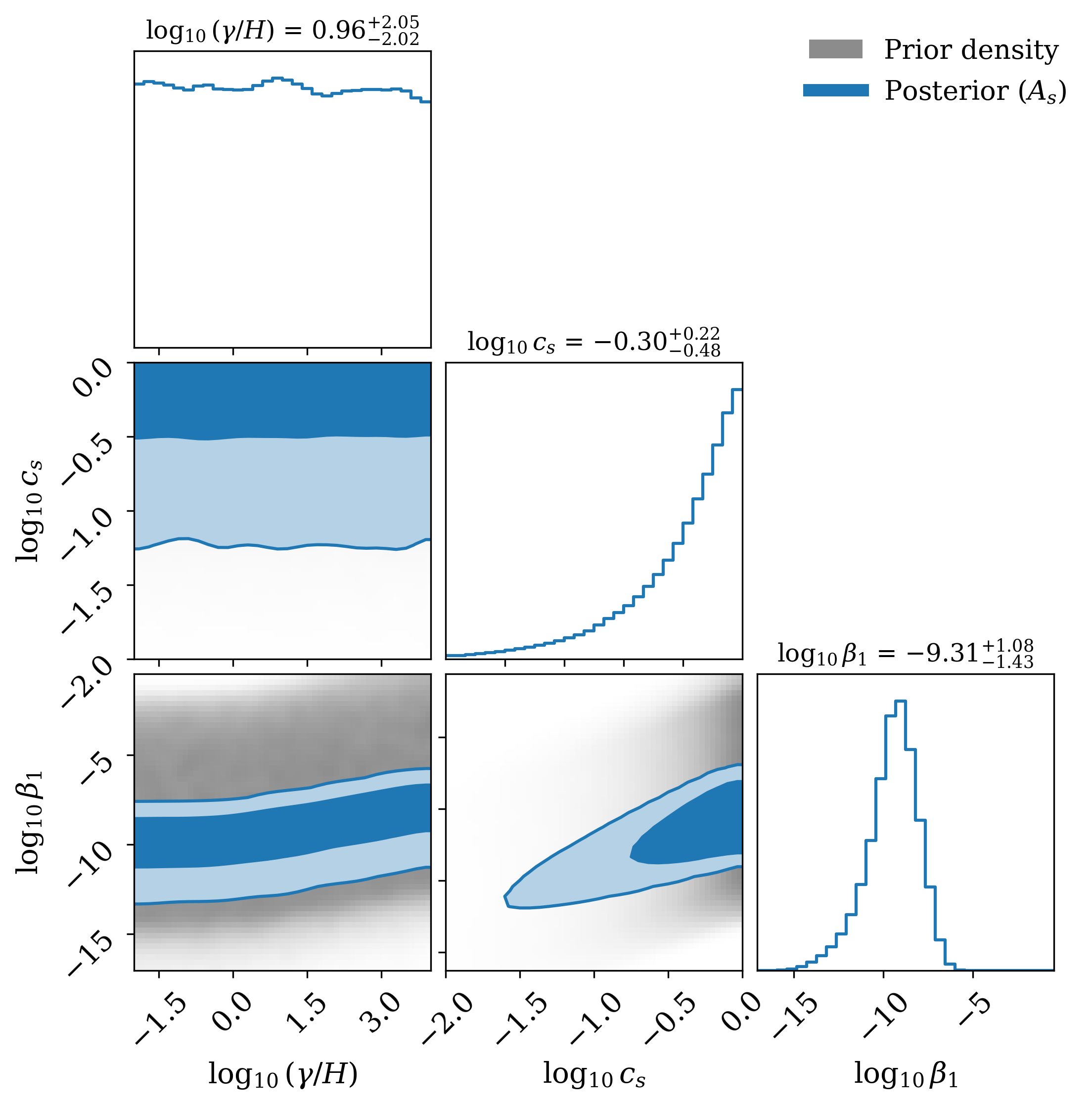}
    \caption{CMB power spectrum constraints on the subset of open EFT parameters in the quadratic action: $\gamma, c_s, \beta_1$. Note that the prior matches with the posteriors on $\gamma$ and $c_s$, as is expected from the degeneracy in the power spectrum.}
    \label{fig:openEFT_powerspectrum}
\end{figure}

At leading order in slow roll and for constant EFT coefficients, the
noise-sourced scalar spectrum derived in \Sec{subsec:propagators_power_spectrum}
is scale invariant, with dimensionless amplitude
\begin{equation}
    A_s^{\rm th} \equiv \Delta_\zeta^2
    = \frac{P_\zeta}{2\pi^2}
    = \frac{1}{2\pi^2 c_s^3}
      \left(\frac{H}{f_\pi}\right)^4
      \frac{\beta_1}{H^2}\,
      \mathcal{G}\left(\frac{\gamma}{H}\right),
\end{equation}
where $\mathcal{G}$ is defined in Eq.~\eqref{eq:Pzeta}.
In the numerical analysis we set $H=1$ and denote $\gamma/H$ and
$\beta_1/H^2$ by $\gamma$ and $\beta_1$, respectively. We compare
$A_s^{\rm th}$ with the Planck measurement
$\ln(10^{10} A_s) = 3.044 \pm 0.014$ \cite{Planck:2018jri}.
At fixed $H/f_\pi$, this measurement tightly constrains a single
combination of $\gamma$, $c_s$, and $\beta_1$. We therefore sample the
$(\gamma,c_s)$ plane by Markov chain Monte Carlo and, at each sampled
point, infer the range of $\beta_1$ compatible with the measured $A_s$.

Figure~\ref{fig:openEFT_powerspectrum} shows the resulting
parameter constraints. As expected, the power spectrum alone
leaves $c_s$ and $\gamma$ entirely degenerate, with their
marginalised posteriors reproducing the assumed priors.
Nevertheless, we obtain non-trivial constraints on the noise
amplitude $\beta_1$. Interestingly, $\beta_1$ does not appear
explicitly in the cubic Lagrangian, whereas both $c_s$ and
$\gamma$ control the amplitude and shape of the primordial
bispectrum. This observation motivates our choice of sampling
variables, which isolates the degeneracy of the power spectrum
in the two parameters that can be independently probed by
higher point statistics.

In Ref.~\cite{Salcedo:2026sdn}, we derived bispectrum
constraints on $\gamma$ and $c_s$ by retaining only the
cubic interactions fixed by non-linearly realised symmetries in
Eq.~\eqref{eq:canonormcub}. One could extend the constraints from Fig.~\ref{fig:openEFT_powerspectrum}  with our previous bispectrum results to recover tighter joint results without degeneracies. Furthermore, by invoking the thermal equilibrium and dynamical KMS symmetry, one could infer the temperature of the environment as $T = \beta_1 / (2\pi \gamma)$ \cite{Yu:2026lid}. We leave this for future work. 

In the following subsection, we go further and look at other terms in $S^{(3)}_{\rm eff}$ sourcing primordial non-Gaussianities which introduce more parameters. This complicates data analysis and inhibits such simple and direct inference of cosmological parameters. 

\subsection{Bispectrum}\label{subsec:EFT_Bispectrum_constraints}

Once all the propagators have been numerically computed (\Sec{subsec:hybrid_uv_ir}), it is straightforward to connect the obtained three-point correlation functions with the Modal code for the CMB bispectrum estimator. We evaluate each primordial bispectrum numerically on a grid of momentum triangles in the tetrapyd and use these values to compute its Modal expansion coefficients. Our work, therefore, provides a fully implemented pipeline from the numerical contour integration of the in-in correlators, through Modal decomposition of the obtained primordial bispectra, to late-time CMB projections, and ultimately confronting them with Planck data. Here we give CMB bispectrum constraints on all 15 cubic terms in $S^{(3)}_{\rm eff}$ that have been investigated in this work.

Such a large number of shapes on the limited range of $\nu$ values can easily lead to degeneracies between two contributions. This would be reflected in an ill-conditioned Fisher matrix $F_{ij}$, and inverting it to obtain estimates of $f_{\rm NL}$ can lead to unstable and unreliable results. For this reason, we approach this analysis in three steps. We first investigate each of the cubic interactions individually, then perform a joint analysis on all EFT terms by performing a principal component analysis (PCA) of shapes to break degeneracies, and ultimately investigate whether the extension of free Wilson coefficients beyond the minimal cubic theory constrained in \cite{Salcedo:2026sdn} improves the fit to the data.

\subsubsection{Individual $f_{\rm NL}$ measurements} \label{subsubsec:EFT_vertex_SNR}
Treating each of the 15 bispectrum shapes independently is a straightforward analysis. It would correspond to models that contain only one of the allowed cubic interactions. Although not natural for the EFT consideration, it is a first step towards searches for PNGs. It may also help us develop some intuition on which of the terms are favoured by the data, and at which dissipation. It also helps with consistency checks: knowing their asymptotic limits and the correlation with standard templates (such as equilateral and orthogonal) one can confirm that the results are reliable and consistent with other constraints. Furthermore, it provides a quick look-up for any phenomenologist who might want to create a UV-complete model corresponding to any one of the listed EFT terms. 

\begin{figure}[ht]
    \centering
    \begin{minipage}[c]{0.70\linewidth}
        \centering
        \includegraphics[width=\linewidth]{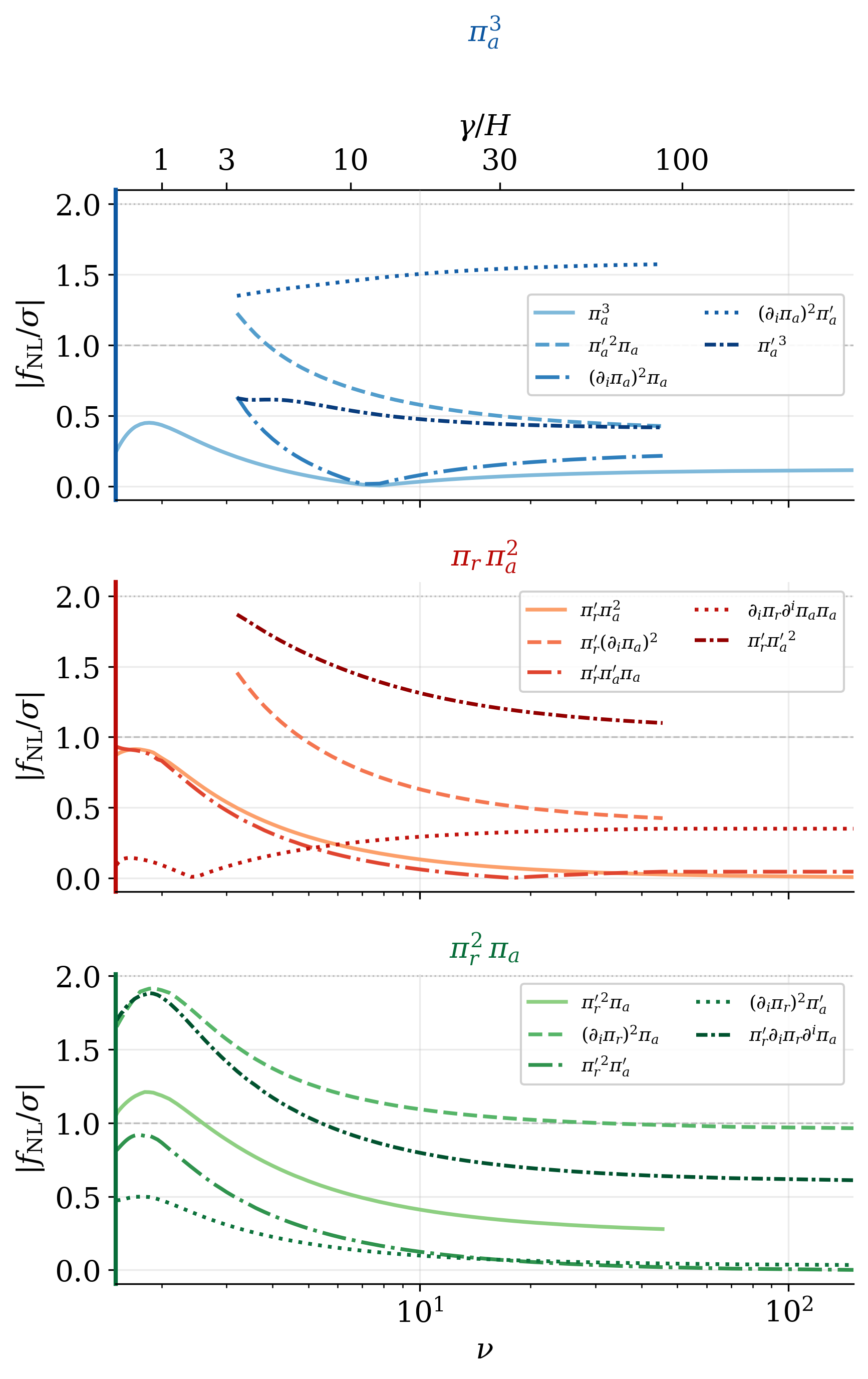}
    \end{minipage}\hfill
    \begin{minipage}[c]{0.28\linewidth}
        \caption{Individual signal-to-noise ratio plots ($\text{SNR} = |\hat{f}_{\rm NL} / \sigma_{f_{\rm NL}}|$) for each of the 15 cubic terms that source primordial non-Gaussianities. These results come from \textit{conditional constraints} in which for each vertex $i$, we set all other $f_{\rm NL}^{(j \neq i)} = 0$. They are grouped according to the number of advanced and retarded fields. As dissipation increases, the signal-to-noise ratio decreases: the folded enhancement weakens and the equilateral configuration becomes increasingly dominant. Interestingly, even at large dissipation, some shapes retain a substantially higher signal-to-noise ratio than the equilateral template.} 
        \label{fig:individual_fnl_plots}
    \end{minipage}
\end{figure}

Figure~\ref{fig:individual_fnl_plots} shows the absolute signal-to-noise ratio of the each operator as a function of $\nu$.
We group the 15 cubic operators by field content into nonlinear response ($\pi_r^2\pi_a$), multiplicative noise ($\pi_r\pi_a^2$), and non-Gaussian noise ($\pi_a^3$).
For some operators, the numerical integration becomes unstable at low dissipation. The curves in the figure therefore cover different ranges in $\nu$.
Several features of Fig.~\ref{fig:individual_fnl_plots}
are worth highlighting. First, none of the individual
operators yields a signal-to-noise ratio exceeding $2$
over the range of dissipation explored. The largest values
are attained for the nonlinear response operators
$(\partial_i\pi_r)^2\pi_a$ and
$\pi_r'\partial_i\pi_r\partial^i\pi_a$
at $\gamma\sim H$, where the folded enhancement is
particularly pronounced. As dissipation increases, the
signal-to-noise ratio of most operators decreases, in line
with the weakening of the folded signal. A notable exception
is the non-Gaussian noise operator
$(\partial_i\pi_a)^2\pi_a'$, whose signal-to-noise ratio
increases with dissipation and eventually exceeds that of
all other operators.

Interestingly, several operators exhibit remarkably similar
signal-to-noise ratios over a wide range of dissipation
rates. This raises the question of how many independent
combinations of the 15 cubic interactions can actually be
constrained by the data. To address this question, we now
relax the assumption that only one operator contributes
at a time and perform a joint analysis of the bispectrum
amplitudes.

\subsubsection{Joint $f_{\rm NL}$ constraints}\label{subsubsec:EFT_coefficient_SNR}

\paragraph{Principal component analysis.} As anticipated in the beginning of this chapter, it turns out that many of the shapes are in fact mutually highly correlated. For some cases, the overlap between two templates can exceed $95\%$ at any dissipation rate. This poses a numerical problem for the joint analysis. Since the template correlators in harmonic space correspond to (normalized) entries of the Fisher matrix, inverting it becomes an ill-posed problem. Recall for the joint analysis if the full shape can be written as a sum of different cubic contributions:
\begin{equation}
    S(k_1,k_2,k_3) = \sum_{\text{vertices }i}  f_{\rm NL}^{(i)} S_{(\pi \pi \pi)_i}(k_1,k_2,k_3),    
\end{equation}
the joint $\boldsymbol{f}_{\rm NL}$ estimate becomes
\begin{equation}
    \hat{f}_{\rm NL}^{(i)} = F^{-1}_{ij} \langle S_{\rm data}, S_{(\pi \pi \pi)}^{(j)} \rangle_{\ell},
\end{equation}
with errors 
\begin{equation}
    \text{Cov}(f_{\rm NL}^{(i)}, f_{\rm NL}^{(j)}) = F_{ij}^{-1}.
\end{equation}
The claim of high correlation can also be seen in Figure \ref{fig:individual_fnl_plots}, where some of the SNR curves show significant overlap across a wide range of dissipation values. 

\begin{figure}[ht]
    \centering
    \includegraphics[width=0.8\linewidth]{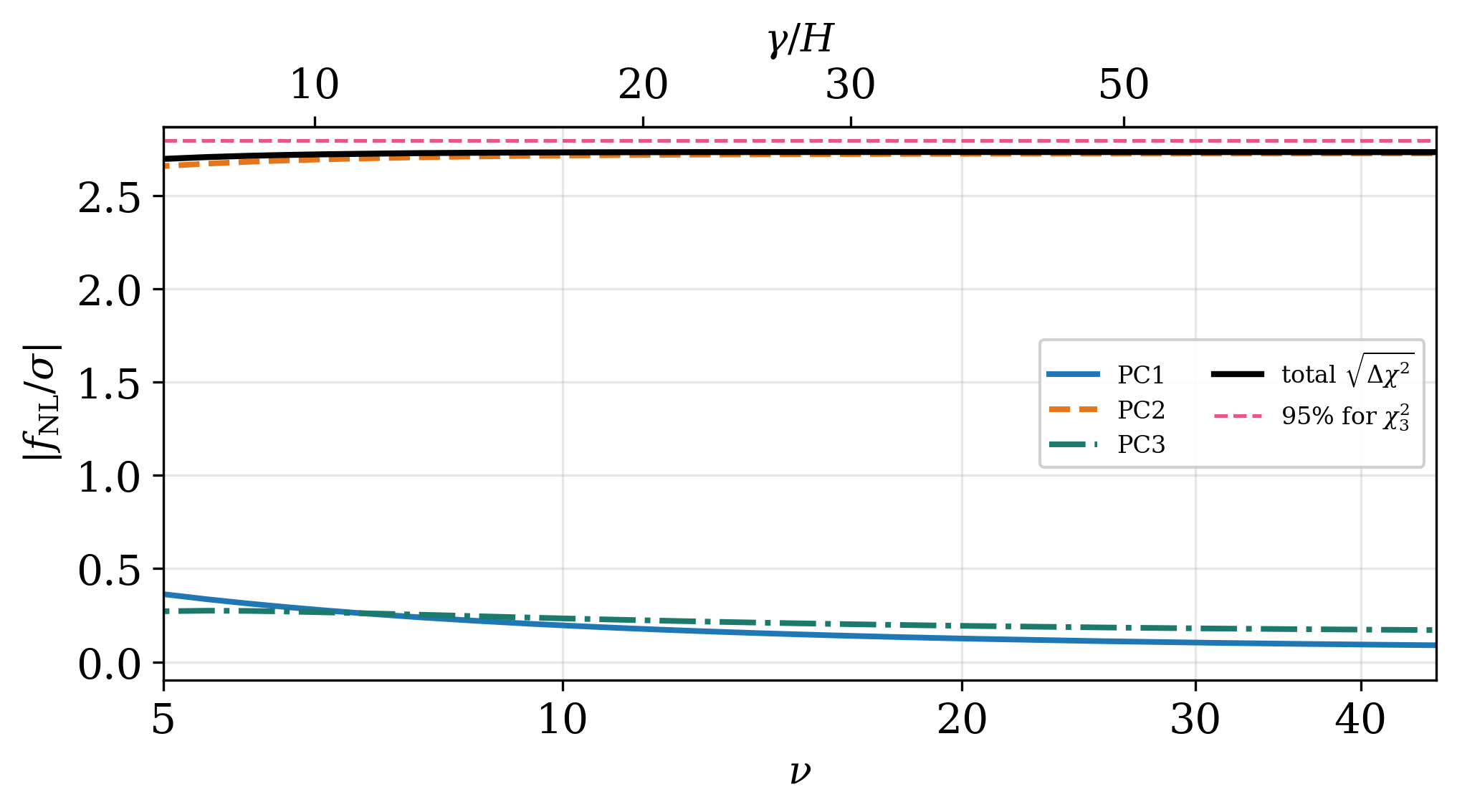}
    \caption{Absolute signal-to-noise ratios $|\hat g_{{\rm NL},i}|/\sigma_i$
of the three leading Fisher principal components as a function
of $\nu$, with $\gamma/H$ on the upper axis. The black curve
shows their quadrature sum $\sqrt{\Delta\chi^2}$. The red dashed line marks the $95\%$ confidence threshold
for three degrees of freedom at fixed dissipation
($\sqrt{\Delta\chi^2}\simeq 2.80$). Values above this
threshold indicate a statistically significant departure
from primordial Gaussianity at the $95\%$ confidence level,
while values below remain consistent with Gaussian
primordial fluctuations. The combined signal remains
close to this threshold across the dissipation range shown.}
    \label{fig:PCA_fnl}
\end{figure}

For this reason, we employ principal component analysis (PCA). It finds eigenvectors $\boldsymbol{V}$ of the Fisher matrix with their corresponding eigenvalues $\boldsymbol{\Lambda}$ in descending order, and performs decomposition $\boldsymbol{F} = \boldsymbol{V} \boldsymbol{\Lambda} \boldsymbol{V}^{T}$.
This turns our original joint estimate $\boldsymbol{F} \boldsymbol{f}_{\rm NL} = \boldsymbol{S}$
into $\boldsymbol{\Lambda} \boldsymbol{g}_{\rm NL} = \boldsymbol{P}$,
where 
\begin{equation}
    \boldsymbol{g}_{\rm NL} = \boldsymbol{V}^{T} \boldsymbol{f}_{\rm NL}
    \quad\text{and}
    \quad
    \boldsymbol{P}= \boldsymbol{V}^{T} \boldsymbol{S},
\end{equation}
so that each principal component estimate is an independent variable with 
\begin{equation}
    \hat{g}_{\rm NL}^{(k)} = \dfrac{P_k}{\lambda_k} 
    \quad
    \text{and}
    \quad
    \text{Var} \left(g_{\rm NL}^{(k)}\right) = 1 / \lambda_k.
\end{equation}
Hence, the signal-to-noise ratio of each principal component becomes $\text{SNR}_{(k)} = P_k/\sqrt{\lambda_k}$, and the full shape analysis corresponds to the chi-square distribution with 15 degrees of freedom under the null hypothesis:
\begin{equation}
    \chi^2_{N_{\rm df}} = \sum_{k=1}^{N_{\rm df}} \dfrac{P_k^2}{\lambda_k}.
\end{equation}
Crucially, in principal component basis, the joint analysis reduces identically to individual shape analysis, as the components are independent (orthonormal) of each other. 

\paragraph{Observational constraints.} Figure~\ref{fig:PCA_fnl} shows the signal-to-noise ratios
of the three leading principal components, together with
their combined signal-to-noise ratio, $\sqrt{\Delta\chi^2}$.
Interestingly, the combined signal remains close to the
$95\%$ confidence threshold across the entire range of
dissipation explored. At fixed dissipation, only $5\%$
of Gaussian realisations would exceed this threshold,
which follows from a $\chi^2$ distribution with three
degrees of freedom. Values below the threshold are therefore
consistent with Gaussian primordial fluctuations, while
values above indicate a local departure from Gaussianity
at the $95\%$ confidence level. Taking into account the
look-elsewhere effect associated with scanning over
dissipation, we find no compelling evidence for a departure
from primordial Gaussianity.

\begin{figure}
    \centering
    \includegraphics[width=0.6\linewidth]{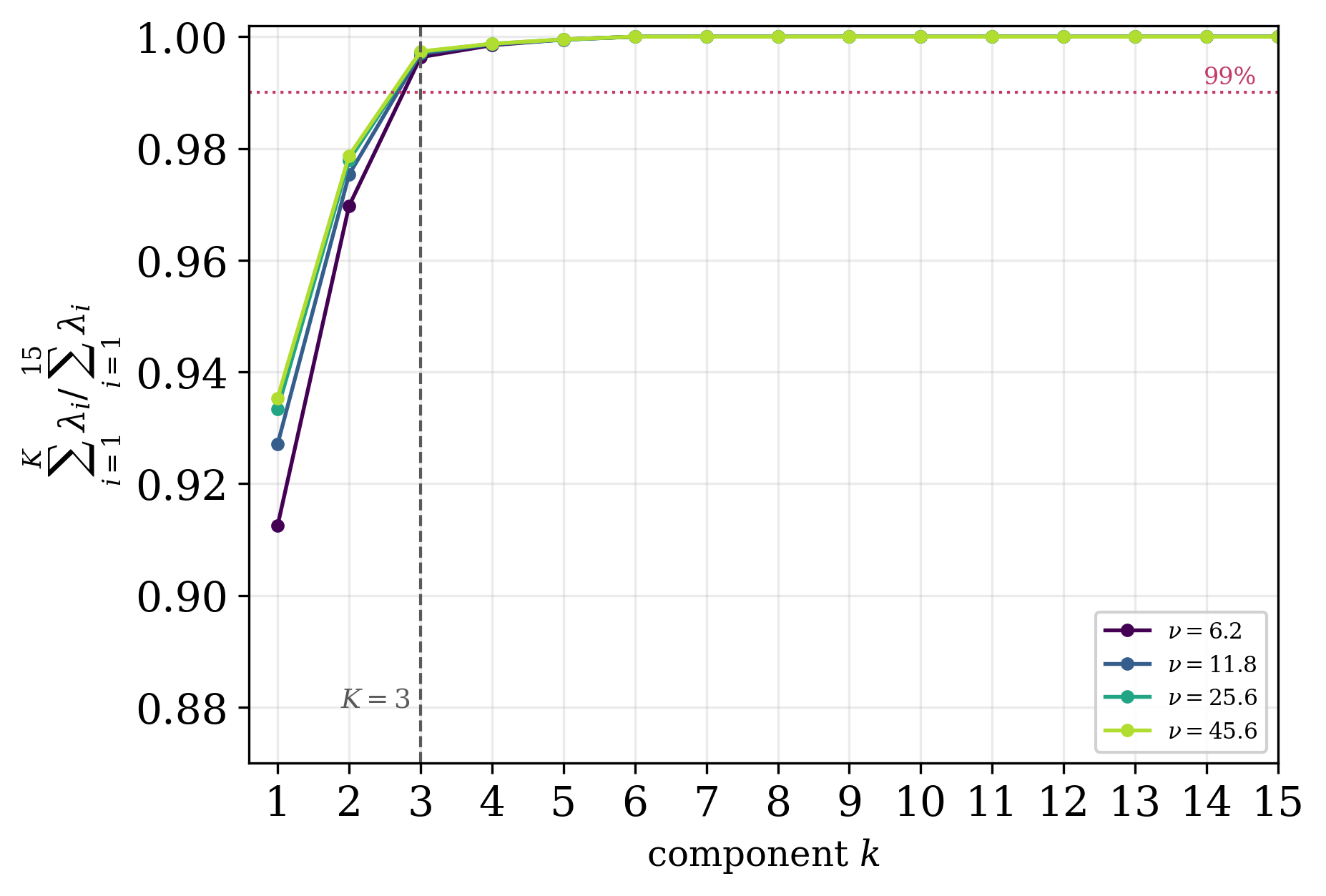}
    \caption{Cumulative fraction of the Fisher trace retained by the $K$ leading eigenmodes, $\sum_{i=1}^{K}\lambda_i/\sum_{i=1}^{15}\lambda_i$, for four dissipation rates. The first three modes account for more than $99\%$ of the shape correlations at each rate shown, motivating the truncation at $K=3$.}
    \label{fig:PCA_scree_plot}
\end{figure}

Including additional principal components necessarily
increases $\Delta\chi^2$, but we find that the corresponding
statistical significance remains approximately unchanged
once the additional degrees of freedom are accounted for.
Moreover, components associated with very small eigenvalues
are precisely those responsible for the numerical instability
of the Fisher matrix inversion. These considerations,
together with the eigenvalue spectrum shown in
Fig.~\ref{fig:PCA_scree_plot}, motivate our restriction
to the three leading principal components.

\paragraph{Physical interpretation.}
The principal component analysis is analogous to the
construction of the equilateral and orthogonal templates
in the EFT of Inflation \cite{Senatore:2009gt}, where
linear combinations of two cubic interactions are used
to construct approximately uncorrelated templates,
facilitating their joint analysis.

\begin{figure}
    \centering
    \includegraphics[width=0.8\linewidth]{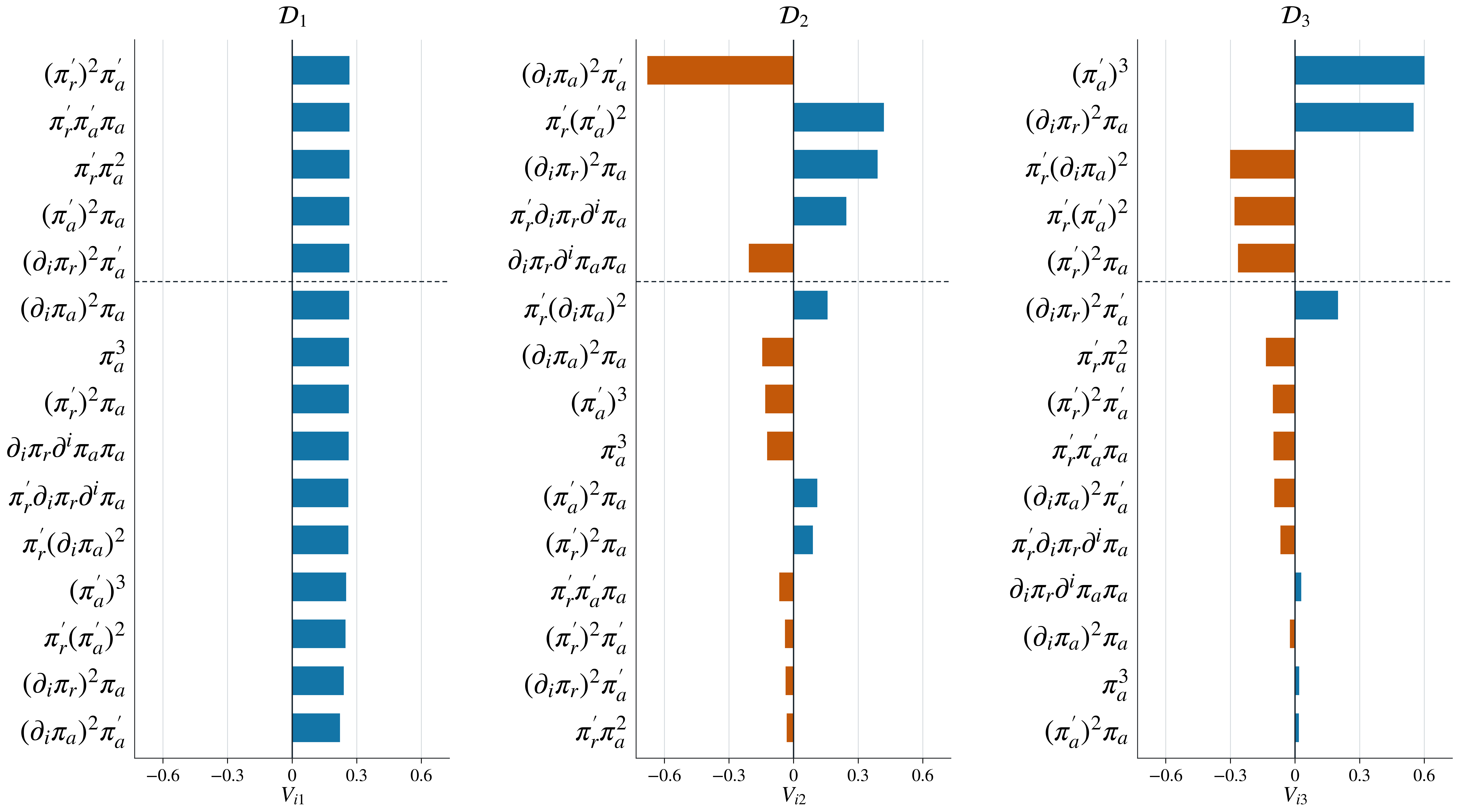}
    \caption{Decomposition of the three leading principal components $\mathcal{D}_1$, $\mathcal{D}_2$ and $\mathcal{D}_3$ into the fifteen cubic interactions of the Open EFT of Inflation at $\nu=45.6$ ($\gamma/H=88.2$). The horizontal bars represent the eigenvector coefficients of the Fisher-normalised CMB shape correlation matrix, ordered by decreasing absolute magnitude within each panel. Blue and orange indicate positive and negative coefficients, respectively. The horizontal dashed lines separate the five leading contributions from the remaining ten.}
    \label{fig:D123_table}
\end{figure}
\begin{figure}
    \centering
    \includegraphics[width=\linewidth]{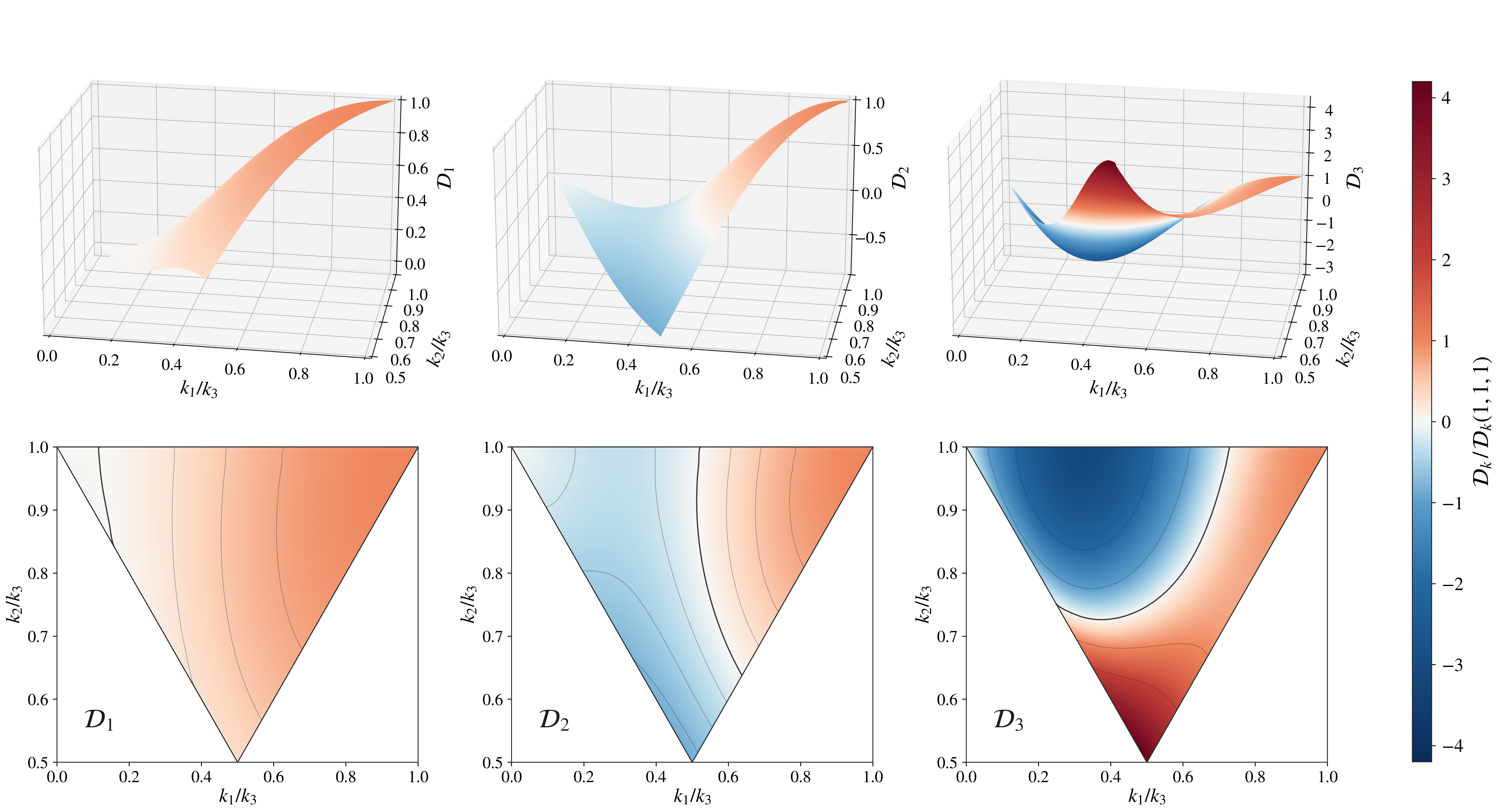}
    \caption{Momentum dependence of the three leading principal
    components of the dissipative bispectrum shown in
    Fig.~\ref{fig:PCA_fnl}, evaluated in the strong-dissipation
    regime ($\nu=45.6$). From left to right, the first component
    closely resembles the equilateral template, the second
    exhibits a pronounced folded signal, and the third captures
    the ridge-like features characteristic of some purely
    advanced operators. Each shape is normalised to unity
    in the equilateral configuration.}
    \label{fig:PCA_shapes}
\end{figure}

To illustrate the operator content of the three leading principal components in the strong-dissipation regime, we explicitly display the five terms with the largest absolute eigenvector coefficients at $\nu=45.6$. The remaining contributions are shown in Fig.~\ref{fig:D123_table}. Here, each cubic operator denotes the corresponding bispectrum template normalised to unit Fisher norm.
\begin{align}
\mathcal{D}_1
&= 0.266\,\pi_r^{\prime 2}\pi_a'
+ 0.266\,\pi_r'\pi_a'\pi_a
+ 0.266\,\pi_r'\pi_a^2
+ 0.265\,\pi_a^{\prime 2}\pi_a
+ 0.265\,(\partial_i\pi_r)^2\pi_a'
+ \cdots ,
\label{eq:D1}
\\[4pt]
\mathcal{D}_2
&= -0.679\,(\partial_i\pi_a)^2\pi_a'
+ 0.420\,\pi_r'\pi_a^{\prime 2}
+ 0.390\,(\partial_i\pi_r)^2\pi_a
+ 0.245\,\pi_r'\partial_i\pi_r\partial^i\pi_a \nonumber\\
&\quad
- 0.208\,\partial_i\pi_r\partial^i\pi_a\pi_a
+ \cdots ,
\label{eq:D2}
\\[4pt]
\mathcal{D}_3
&= 0.601\,\pi_a^{\prime 3}
+ 0.551\,(\partial_i\pi_r)^2\pi_a
- 0.302\,\pi_r'(\partial_i\pi_a)^2
- 0.281\,\pi_r'\pi_a^{\prime 2}
- 0.265\,\pi_r^{\prime 2}\pi_a
+ \cdots .
\label{eq:D3}
\end{align}
The first two components remain a valid approximation even at low dissipation, whereas the third component changes more substantially at lower $\nu$ values.
Figure~\ref{fig:PCA_shapes} shows the momentum dependence
of these three leading principal components. Interestingly,
each component isolates a distinct characteristic feature
of the dissipative bispectrum. The first (\textit{Left} panel)
closely resembles the equilateral template, while the
second (\textit{Central} panel) exhibits a pronounced folded
enhancement, a characteristic signature of dissipative
dynamics \cite{Salcedo:2026sdn}. The third (\textit{Right} panel)
captures the ridge-like features exhibited by some of
the purely advanced operators discussed in
Sec.~\ref{subsec:shapedependence}.
The shapes are evaluated at $\nu=45.6$, in the regime
where their momentum dependence becomes largely
insensitive to dissipation. The first two components retain
a correlation of $\gtrsim 95\%$ with its
large-dissipation counterpart even at low dissipation,
whereas the third undergoes more substantial changes
for $\nu\lesssim10$.

This decomposition also sheds light on the behaviour
of the individual signal-to-noise ratios in
Fig.~\ref{fig:individual_fnl_plots}. As dissipation
increases, the first principal component accounts for
an increasingly large fraction of the Fisher trace,
as shown in Fig.~\ref{fig:PCA_scree_plot}. Yet, despite
being the best-constrained component, it yields a
signal-to-noise ratio below unity. The second component,
which captures the folded enhancement, exhibits a higher
signal-to-noise ratio. The growing dominance of the
equilateral contribution is therefore consistent with
the decrease in signal-to-noise ratio observed for
most individual operators at large dissipation.

\subsubsection{The minimal bispectrum and its extensions}
\label{subsec:mininal+extensions}

So far, we have treated the amplitudes of the different
bispectrum shapes as independent parameters. In the Open EFT
of Inflation, however, the non-linearly realised symmetries
of the inflationary background relate some of the cubic
interactions to the coefficients of the quadratic action.
In particular, departures from $c_s=1$ and $\gamma=0$
necessarily generate primordial non-Gaussianities.

In Ref.~\cite{Salcedo:2026sdn}, we exploited these relations
to constrain the sound speed and dissipation rate by retaining
only the cubic interactions fixed by symmetry. We refer to
the resulting prediction as the \textit{minimal bispectrum},
denoted by $B^{(0)}$. The analysis yielded the marginalised
bounds $c_s\geq0.38$ and $\gamma/H\leq384$ at the $95\%$
confidence level. A natural question is how robust these
constraints are to the inclusion of additional interactions
allowed by the symmetries of the Open EFT of Inflation.

\paragraph{Extending the minimal bispectrum.}
An interesting property of the cubic action in
Eq.~\eqref{eq:canonormcub} is that, while the bispectrum
depends non-linearly on $\gamma$ and $c_s$, its dependence
on the remaining cubic Wilson coefficients is linear at
tree level. We can therefore write
\begin{equation}
    B(\gamma,c_s,\mathcal{W}_i)
    =
    B^{(0)}(\gamma,c_s)
    + \sum_i \mathcal{W}_i B^{(i)}(\gamma,c_s)\,,
    \label{eq:minimal_bispectrum_extensions}
\end{equation}
where $\mathcal{W}_i$ denote the additional Wilson
coefficients, or linear combinations thereof, and $B^{(i)}$
the corresponding bispectra evaluated at unit coefficient.

In the following, we extend the minimal bispectrum by
allowing one additional coefficient to vary at a time.
This provides a simple way to assess how individual
interactions modify the constraints on $\gamma$ and $c_s$,
while retaining the symmetry relations underlying the
minimal bispectrum.

\paragraph{Profile likelihood.}
The linear dependence on the additional Wilson coefficients
allows us to maximise the likelihood analytically at each
point in the $(\gamma,c_s)$ plane. In the Modal basis,
the bispectrum likelihood takes the form
\begin{equation}
    -2\ln\mathcal{L}_{\rm 3pt}
    =
    \left\|
    \boldsymbol{\beta}
    -\boldsymbol{\alpha}^{(0)}
    -\sum_i\mathcal{W}_i\boldsymbol{\alpha}^{(i)}
    \right\|^2
    +\mathrm{const.}\,,
\end{equation}
where $\boldsymbol{\beta}$ denotes the observed Modal
coefficients, $\boldsymbol{\alpha}^{(0)}$ and
$\boldsymbol{\alpha}^{(i)}$ are the theoretical Modal
coefficients associated with $B^{(0)}$ and $B^{(i)}$,
respectively, and the norm is defined by the Modal
scalar product.

Introducing the residual
$\boldsymbol{r}=\boldsymbol{\beta}
-\boldsymbol{\alpha}^{(0)}$, we obtain
\begin{equation}
    \hat{\mathcal{W}}_i
    = (F^{-1})_{ij}\,q_j\,,
    \qquad
    F_{ij}=\boldsymbol{\alpha}^{(i)}
    \cdot\boldsymbol{\alpha}^{(j)}\,,
    \qquad
    q_i=\boldsymbol{\alpha}^{(i)}
    \cdot\boldsymbol{r}\,,
\end{equation}
where repeated indices are summed over. The corresponding
profile likelihood is
\begin{equation}
    -2\ln\mathcal{L}_{\rm prof}(\gamma,c_s)
    =
    \boldsymbol{r}\cdot\boldsymbol{r}
    -q_i(F^{-1})_{ij}q_j
    +\mathrm{const.}\,
    \label{eq:profile_likelihood_extensions}
\end{equation}
The numerical exploration of the likelihood thus reduces
to a two-dimensional scan over $\gamma$ and $c_s$,
irrespective of the number of additional coefficients
being profiled over.

For a single additional interaction, the improvement
in the fit at fixed $(\gamma,c_s)$ takes the particularly
simple form
\begin{equation}
    \Delta\chi^2
    =
    \frac{
    \left[\boldsymbol{\alpha}^{(i)}
    \cdot\boldsymbol{r}\right]^2}
    {\boldsymbol{\alpha}^{(i)}
    \cdot\boldsymbol{\alpha}^{(i)}}\,,
    \qquad \text{(no sum over $i$)}.
    \label{eq:delta_chi2_single_extension}
\end{equation}
An additional interaction can therefore improve the fit
in two ways. It can compensate for an overproduction of
non-Gaussianity by the minimal bispectrum, or account for
features of the observed bispectrum that are poorly
reproduced by the minimal prediction.

\begin{figure}[htbp]
    \centering
    \includegraphics[width=0.99\linewidth]
    {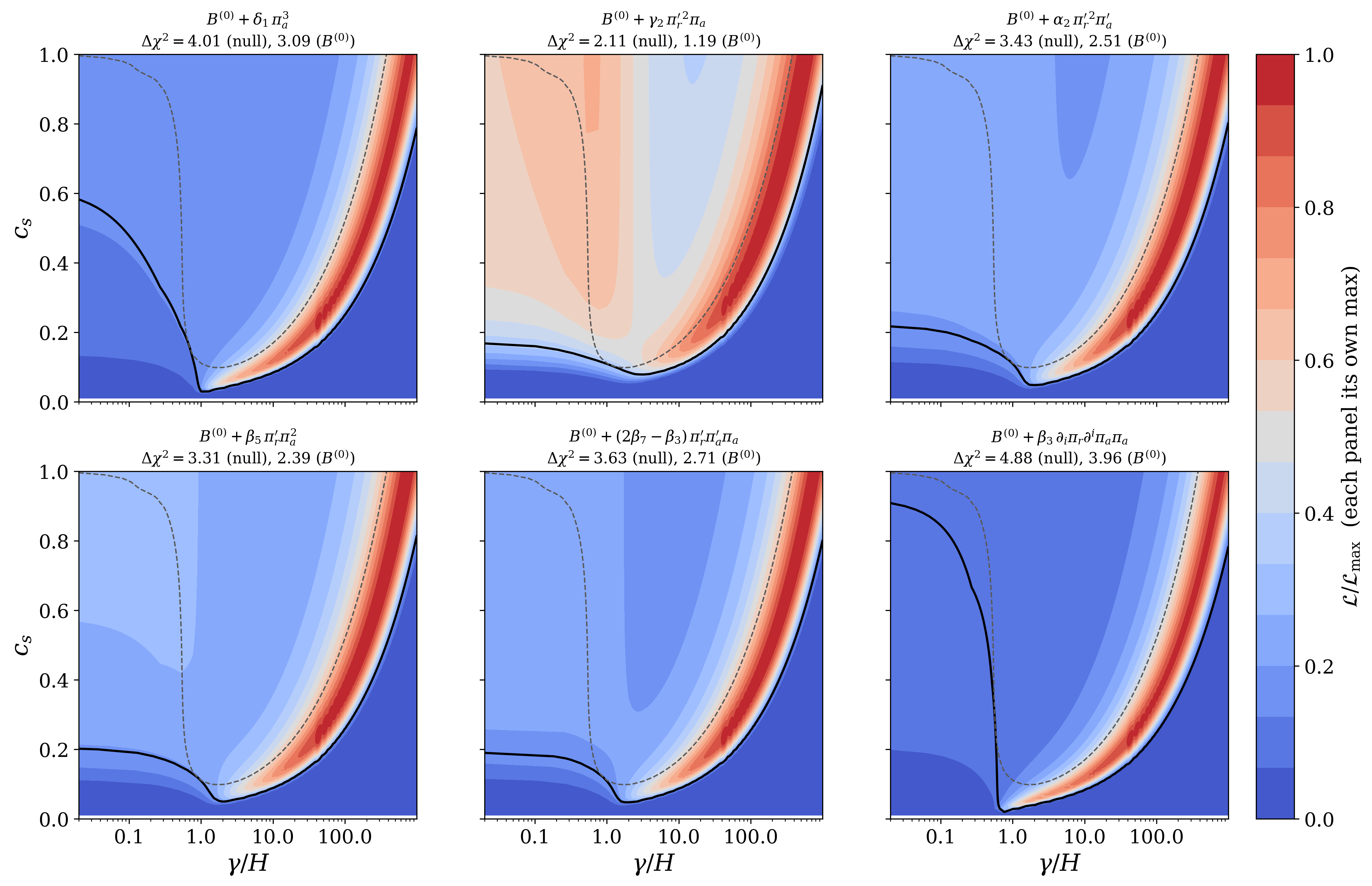}
    \caption{Profile likelihoods in the $(\gamma/H,c_s)$
    plane obtained from the \textit{Planck} 2018 bispectrum
    for six extensions of the minimal bispectrum $B^{(0)}$.
    In each panel, we maximise the likelihood over the
    coefficient of the additional cubic interaction indicated
    above the panel. The colour scale is normalised to the
    maximum likelihood of each extension. The solid black
    and dashed grey lines indicate where the likelihood
    equals that of the Gaussian null hypothesis for the
    extended and minimal bispectra, respectively.
    The values of $\Delta\chi^2$ above each panel give
    the improvement of the best fit relative to the
    Gaussian null hypothesis and the best-fitting minimal
    bispectrum, respectively.}
    \label{fig:2D-full-EFT}
\end{figure}

\paragraph{Observational constraints.}
Figure~\ref{fig:2D-full-EFT} shows the profile likelihoods
obtained by extending the minimal bispectrum with six
different cubic interactions. These include corrections
to the inflaton self-interactions and nonlinear dissipation
($\alpha_2,\gamma_2$), multiplicative noise
($\beta_5,2\beta_7-\beta_3,\beta_3$), and
non-Gaussian noise ($\delta_1$).
A first observation is that the inclusion of additional
interactions generally weakens the constraints on both
the sound speed and the dissipation rate. This can be seen
by comparing the solid black and dashed grey contours
in Fig.~\ref{fig:2D-full-EFT}. In particular, at large
dissipation, the extended models accommodate smaller
values of $c_s$ at fixed $\gamma$, or equivalently larger
values of $\gamma$ at fixed $c_s$, before becoming
disfavoured relative to the Gaussian hypothesis.

This behaviour has a simple physical interpretation.
The constraints obtained in Ref.~\cite{Salcedo:2026sdn}
are primarily driven by the overproduction of primordial
non-Gaussianity at small sound speed and large dissipation.
Additional cubic interactions can partially cancel the
minimal contribution, thereby relaxing these constraints.
The extent to which this cancellation is possible depends
on the overlap between the corresponding bispectrum shapes.

Interestingly, despite the different physical origins
of the additional interactions, all six extensions exhibit
a similar degeneracy between the sound speed and the
dissipation rate. At moderate to large dissipation, the
likelihood develops a narrow ridge along which an increase
in $\gamma$ is accompanied by an increase in $c_s$.
This extends the degeneracy already identified in the
minimal bispectrum to a much broader class of dissipative
models. Its persistence suggests that the correlation
between $\gamma$ and $c_s$ is a robust feature of the
bispectrum constraints, even when additional sources of
primordial non-Gaussianity are present.

The impact of the additional interactions is more
model-dependent at weak dissipation, where the momentum
dependence of the bispectrum is particularly sensitive
to the underlying cubic operators. For instance, allowing
for nonlinear dissipation through $\gamma_2$ leads to a
broad region of relatively high likelihood at small
$\gamma$, whereas the inclusion of non-Gaussian
noise through $\delta_1$ favours a more pronounced ridge
at moderate to large dissipation.

Finally, we quantify the improvement in the fit by
comparing the maximum likelihood of each extension
with that of the minimal bispectrum. The improvement
ranges from $\Delta\chi^2=1.19$ for nonlinear dissipation
to $\Delta\chi^2=3.96$ for the multiplicative noise
operator $\partial_i\pi_r\partial^i\pi_a\,\pi_a$.
Interestingly, the two largest improvements arise from
stochastic interactions, with the non-Gaussian noise yielding $\Delta\chi^2=3.09$.
While these results illustrate the observational relevance
of the stochastic sector of the Open EFT of Inflation,
the improvements remain modest and provide no compelling
evidence for any of the extensions considered.\\

The analysis above also illustrates a limitation of
constraining dissipative inflation at the level of the
effective theory alone. The freedom to adjust the relative
amplitudes of the different contributions allows for
cancellations that can substantially relax the bispectrum
constraints. In a microscopic model, however, dissipation,
noise and nonlinear interactions generally share a common
physical origin, which imposes additional relations between
their Wilson coefficients. In the following section,
we investigate how these relations affect the observational
constraints by considering a concrete realisation of
dissipative inflation via scalar production.

%%%%%%%%%%%%%%%%%%%%%%%%%%%%%%%%%%%%%%%%%%%%%%%%%%%%%%%%%%%%%%%%%%%%%%%%%%%%%%%%%%%%%%%%%%%%%%%%%%%%%%%%%%%%%%%%%%%%%%%%%%%%%%%%%%%%%%%%%%%%

\section{CMB constraints on the UV model}\label{sec:Paolo_constraints}

In the previous section, we used the Planck power spectrum and
bispectrum to constrain the quadratic and cubic coefficients of the
Open EFT of Inflation. In \Sec{subsec:scalar_production_model}, we have matched
these coefficients to the microscopic parameters $(m,M,\rho,f)$ of an
explicit model of dissipative inflation via scalar production \cite{Creminelli:2023aly}. We now
use the matching relations in Eq.~\eqref{eq:uv_open_matching_section_two}
and the numerical methods outlined in Sec.~\ref{sec:comput} and Sec.~\ref{sec:cmb_bispectrum} to obtain bounds on the parameters of this model.
For each point in the model's parameter space, we evaluate the joint
power-spectrum and bispectrum likelihood at the corresponding EFT
coefficients, restricting the scan to the regime in which the hierarchy
of scales and perturbativity conditions are satisfied.

\subsection{Parameter scanning strategy}\label{subsec:Parameter_strategy}

We first focus on the strategy constraining the parameters of the dissipative inflation model \cite{Creminelli:2023aly}. Readers primarily interested in the observational constraints on
the model may skip directly to Sec.~\ref{sec:UV_results}, where
we present the results of the joint analysis of the CMB power
spectrum and bispectrum. The model will be constrained using the CMB Planck PR3 public data, but this approach directly translates to other observational tests, such as the galaxy surveys. The model contains four UV parameters: $m,M,\rho,f$, which are outlined in Table \ref{tab:UV-params}, and are described in detail in \Sec{subsec:scalar_production_model}. Furthermore, it is useful to define three auxiliary parameters:
\begin{equation}
    \xi = \dfrac{m^4}{8 \rho M^2},
    \quad\quad
    \nu_{\mathcal O} = \dfrac{\exp(4\pi \xi)}{4 \pi^2} \dfrac{M}{m},
    \quad\quad
    \nu_{\mathcal O ^3} = \dfrac{\exp(6\pi \xi)}{\pi^2 m^2}. 
\end{equation}
\begin{table}[]
    \centering
    \begin{tabular}{c|c|c}
        UV parameter & physical meaning & appears in \\
        \hline
        $m$ & soft U(1)-breaking mass & $-\dfrac{1}{2}m^2 \left(\chi^2 + \chi^{*2} \right)$ \\
        $M$ & mass of the complex scalar $\chi$& $+M^2 |\chi|^2$ \\
        $f$ & derivative-coupling scale & $-i\dfrac{\partial_{\mu}\phi}{f} \left( \chi \partial^{\mu} \chi^* - \chi^* \partial^{\mu} \chi\right)$ \\
        $\rho$ & background inflaton velocity & $\dot \phi_0 = \rho f$ \\
        \hline
        \hline
        $\xi$ & mode function growth exponent & $\exp (\pi \xi) \dfrac{}{}$ \\
        $\nu_{\mathcal{O}}$ & spectral density of stochastic noise $\delta \mathcal{O}_S$ & $
\langle \delta\mathcal{O}_S(\tau, \mathbf{k}) \delta\mathcal{O}S(\tau', \mathbf{k}') \rangle' \propto  H^4 \tau^4 \nu_{\mathcal{O}} \dfrac{}{} $ \\
$\nu_{\mathcal{O}^3}$ & three-point noise spectral density & $\langle\delta\mathcal{O}_S\,\delta\mathcal{O}_S\,\delta\mathcal{O}_S\rangle' \propto H^8 \tau^8\nu_{\mathcal{O}^3}$
    \end{tabular}
    \caption{UV parameters of the dissipative inflation model \cite{Creminelli:2023aly}. The first four rows describe genuine physical parameters appearing in the Lagrangian of the model. The last three can be expressed via the first four, but they have a physically well-motivated meaning, interesting enough to include them in the discussion and build an intuition for them.}
    \label{tab:UV-params}
\end{table}
In units of $H=1$, they obey the following hierarchy:
\begin{equation}
    1 \ll m \ll M \lesssim \rho \ll f.
\end{equation} \label{eq:hierarchy}
The first inequality $1 \ll m$ follows from the requirement of
significant particle production. The second, $m \ll M$, ensures
that the instability band is narrow, a necessary condition for
locality. The complex scalar field can then respond effectively
instantaneously to inflaton perturbations on Hubble timescales.
This hierarchy is also technically natural, as the smallness of
$m^2/M^2$ is protected by the softly broken $U(1)$ symmetry.
The third condition $M \lesssim \rho$ follows from two requirements.
The complex scalar modes must enter the instability band well
inside the Hubble radius, and their squared WKB frequency
$\omega_-^2$ must become negative for the instability to develop.
Finally, requiring the EFT cutoff
$\Lambda \sim (\rho f)^{1/2}$ to lie well above the scales
$M \sim \rho$ implies the fourth constraint $\rho \ll f$. This hierarchy also naturally
ensures that the additional friction induced by particle production
is not exponentially large.

In order to apply the CMB analysis to the scalar-production model, we match its microscopic interactions onto the Open EFT operators that determine the power spectrum and bispectrum. To this end, we connect the UV parameters to the Wilson coefficients of the open EFT, which we call the IR parameters. To investigate this particular dissipative scalar production up to its three-point correlators, it is sufficient to include the following IR parameters: $\gamma, \gamma_2 , \delta_1 , \beta_1 , \beta_5 , f_{\pi}^2$ \cite{Salcedo:2024smn}. We obtain the following conversion (IR $\leftrightarrow$ UV):
\begin{equation}
    \begin{split}
        &f_{\pi}^2 = \rho f,
        \quad\quad
        \gamma = \dfrac{\xi m^4}{\pi M f^2} \exp(2 \pi \xi),
        \quad\quad\quad
        \gamma_2 = (1 - 2 \pi \xi) \gamma / 8,\\
        & \beta_1 = \dfrac{m^4}{2f^2} \nu_{\mathcal O}, 
        \quad\quad\quad
        \beta_5 = -2 \pi \xi \beta_1,
        \quad\quad\quad
        \delta_1 = \dfrac{\rho m^6}{6 f^2} \nu_{\mathcal O^3}.
    \end{split}
\end{equation}
We perform the joint likelihood $\mathcal{L}_{\rm 2pt} \times  \mathcal{L}_{\rm 3pt}$ from the CMB data, constraining the scalar power spectrum and the levels of non-Gaussianities:
\begin{equation}
\begin{split}
        \mathcal L_{2\rm pt} &= \dfrac{1}{\sqrt{2\pi \sigma^2}} \exp \left\{  - \dfrac{\left[ 
    \log \left(10^{10} A_s^{\rm obs}\right) - \log \left(10^{10} A_s^{\rm th}\right)
    \right]^2}
{2 \sigma^2} \right\}\,, 
\end{split}
\end{equation}
and
\begin{align}
     - \log \mathcal L_{3\rm pt} &\propto \sum_{\ell_1 \ell_2 \ell_3} \left(\tilde B^{\rm obs}_{\ell_1 \ell_2\ell_3} - f_{\rm NL}^{\rm th} \tilde B^{\rm th}_{\ell_1 \ell_2\ell_3} \right)^2
\end{align}
where $\log \left( 10^{10} A_s^{\rm obs} \right) = 3.044$ and $\sigma = 0.014$ are the observed values of the primordial scalar power spectrum as measured by the Planck satellite, and the bispectrum variables are rescaled by their covariance, as explained in Sec.~\ref{subsec:CMB_statistics}.

Notice that we restrict the two-point likelihood to the scalar
amplitude $A_s$, leaving aside the spectral tilt $n_s$. While the
latter provides a powerful constraint on canonical single-field
slow-roll models of inflation, its interpretation in dissipative
scenarios is complicated by the time dependence of the dissipative
and stochastic coefficients. In particular, introducing the
additional slow-roll parameters
$\epsilon_{\gamma}\equiv\dot{\gamma}/(H\gamma)$ and
$\epsilon_{\beta_1}\equiv\dot{\beta}_1/(H\beta_1)$, the spectral
tilt receives contributions of the form
\begin{equation}
    n_s-1
    \equiv \frac{d\ln\Delta_\zeta^2}{d\ln k}
    = \epsilon_{\beta_1}
    + \frac{\partial\ln\mathcal{G}(\gamma/H)}
    {\partial\ln(\gamma/H)}\epsilon_{\gamma}
    + \ldots\,,
\end{equation}
where $\mathcal{G}(\gamma/H)$ is defined in Eq.~\eqref{eq:Pzeta}
and the ellipsis denotes contributions from the remaining slow-roll
parameters, including $\epsilon$ and $\eta$. At the
level of the Open EFT, this additional freedom allows the spectral
tilt to be varied independently of the leading-order predictions
for the power spectrum amplitude and bispectrum at the pivot
scale. In the scalar-production model, however, the time evolution
of these coefficients is tied to the underlying background
dynamics. Incorporating the spectral tilt into the likelihood
would therefore require specifying the evolution of the microscopic
parameters beyond the leading-order slow-roll approximation
adopted in this work.

The scalar amplitude $A_s^{\rm th}=P_\zeta/(2\pi^2)$ follows from
Eq.~\eqref{eq:Pzeta} by setting $c_s=1$ and substituting the matched
values of $\beta_1$, $\gamma$, and $f_\pi$ from
Eq.~\eqref{eq:uv_open_matching_section_two}. At cubic order, the
scalar-production model generates four of the operators in
Eq.~\eqref{eq:canonormcub}. Their contributions to $f_{\rm NL}$ are
given by
\begin{equation}
\begin{alignedat}{2}
    f_{\rm NL}^{\rm th}\big|_{\dot{\pi}_r^2\pi_a}
    &= \frac{\gamma-8\gamma_2}{2H}\,\mathcal{F}_1(\nu),
    &\qquad
    f_{\rm NL}^{\rm th}\big|_{(\partial_i\pi_r)^2\pi_a}
    &= \gamma \mathcal{F}_2(\nu), \\
    f_{\rm NL}^{\rm th}\big|_{\dot{\pi}_r\pi_a^2}
    &= \frac{\beta_5}{\beta_1}\,\mathcal{F}_6(\nu),
    &\qquad
    f_{\rm NL}^{\rm th}\big|_{\pi_a^3}
    &= \frac{\delta_1}{\beta_1^2}\,\mathcal{F}_7(\nu).
\end{alignedat}
\end{equation}
The dimensionless kernels $\mathcal{F}_1(\nu)$, $\mathcal{F}_2(\nu)$,
$\mathcal{F}_6(\nu)$, and $\mathcal{F}_7(\nu)$ are defined in
Eq.~\eqref{eq:fnl_amplitude_kernels_main}.
Hence, the 2-pt likelihood is computed from a single variable $A_s^{\rm th}$, whereas the bispectrum contribution is calculated numerically, both its shape and its amplitude, and confronted with data across the full sum of harmonic multipoles. 

Such a multidimensional summation is enabled by the Modal separable framework (\Sec{sec:cmb_bispectrum}), allowing us to perform a full 3-pt likelihood. 
In addition to the UV-parameter hierarchy \eqref{eq:hierarchy}, further constraints that should be reflected in the prior choice of parameters are given by
\begin{equation}\label{eqn:conditions}
\begin{split}
    \xi \gtrsim \mathcal{O}(1) \quad &\text{(particle production)}\,,\\
    \gamma>10^{-2} \quad &\text{(numerical limitation)}\,,\\
    |f_{\rm NL}^{\rm th}| \sqrt{A_s^{\rm th}} < 1 \quad &\text{(perturbativity condition)}\,.
\end{split}
\end{equation}
The joint likelihood of the CMB data $\{a_{\ell m}\}$ with respect to both the 
power spectrum and the bispectrum does not in general factorise into independent 
two-point and three-point contributions. The cross-covariance between the power 
spectrum estimator $\hat{C}_\ell \propto \sum_m |a_{\ell m}|^2$ and the optimal 
bispectrum estimator $\hat{B} \propto \sum_{\ell_1\ell_2\ell_3} a_{\ell_1}a_{\ell_2}a_{\ell_3}$ 
is proportional to the connected five-point function of the temperature and polarisation 
fields. For a purely Gaussian field this vanishes identically by Wick's theorem, so 
that $\mathcal{L}_{\rm joint} = \mathcal{L}_{2\rm pt} \times \mathcal{L}_{3\rm pt}$ 
holds exactly. In the presence of primordial non-Gaussianity the two estimators 
acquire a non-zero covariance, and the exact joint likelihood receives a correction
\begin{equation}
    \ln\mathcal{L}_{\rm joint} 
    = \ln\mathcal{L}_{2\rm pt} + \ln\mathcal{L}_{3\rm pt} 
    + \mathcal{O}\!\left(f_{NL}^{\rm th}\sqrt{A_s^{\rm th}}\right),
    \label{eq:likelihood_factorisation}
\end{equation}
where the residual term arises from the five-point connected correlator sourced by 
the non-Gaussian signal. We note that the combination $f_{NL}^{\rm th}\sqrt{A_s^{\rm th}}$ 
is precisely the perturbativity criterion used to delimit the regime of validity of 
the in-in calculation underlying both the power spectrum and bispectrum 
predictions~\cite{Creminelli:2023aly}. Consequently, we impose the hard prior 
$|f_{NL}^{\rm th}|\sqrt{A_s^{\rm th}} < 1$ at every sampled point, which guarantees 
that the cross term in~\eqref{eq:likelihood_factorisation} remains a fractional 
correction below unity throughout the accepted posterior. 

We further note that the three-point likelihood implicitly depends 
on $A_s$ through the normalisation of the optimal estimator, since the signal-to-noise 
weighting involves the fiducial $C_\ell$. However, given the sub-percent constraint 
$\sigma_{\ln A_s} = 0.014$ imposed by the two-point likelihood, this dependence is 
entirely negligible at the level of precision relevant here. 

This treatment is 
consistent with the procedure adopted in the Planck non-Gaussianity 
analyses~\cite{Planck:2019kim}, where the $A_s$ measurement and the $f_{NL}$ 
measurement are obtained from independent likelihood pipelines and combined 
multiplicatively without accounting for their cross-covariance. Within this regime 
the factorised form $\mathcal{L}_{\rm joint} \approx \mathcal{L}_{2\rm pt} \times 
\mathcal{L}_{3\rm pt}$ is therefore self-consistent, and our approach of multiplying 
the two likelihoods is justified to the same order of accuracy as the perturbative 
calculation itself.

\paragraph{Parameter scan selection.}

The question becomes - \textit{how to impelement this 4D parameter scan numerically, so that it obeys the listed constraints, is computationally feasible, and gives the appropriate values for all parameters and power spectrum amplitude?}
\newline
 
\noindent One option is to generate exponential chains $u_1, u_2, u_3, u_4$, so that the inequality hierarchy is satisfied by construction:
\begin{equation}\label{eqn:chain_params}
    m = \text{e}^{u_4}, \quad
    M = \text{e}^{u_4 + u_3},\quad
    \rho = \text{e}^{u_4 + u_3 + u_2},\quad
    f = \text{e}^{u_4 + u_3 + u_2 + u_1}
\end{equation}
and then set up an appropriate range of such chains $u_i$ to iterate through the quadruple loop and only keep the results that satisfy all the conditions. However, non-linear mixing of parameters makes it difficult to track the relation between the conditions in \eqref{eqn:conditions} and the chain parameters in \eqref{eqn:chain_params}. This approach does not provide good control over the generating UV and IR parameters and may be sensitive to the prior range of $u_i$ values. Furthermore, with such non-linear relation between the parameters, it is difficult to develop an intuition behind what condition controls which parameters. A naive implementation of MCMC strategies may also fail, as the very narrow likelihood region of the power spectrum and exponential terms in $\exp(2\pi\xi)$ can easily prevent the chain from ever converging into high-likelihood regions.

\begin{figure}[!htp]
    \centering

    \setlength{\plotH}{0.30\linewidth}
    \captionsetup[subfigure]{font=footnotesize}
    \setlength{\abovecaptionskip}{4pt}
    \newcommand{\panelbox}[1]{%
        \begin{minipage}[t][\plotH][c]{\linewidth}%
            \centering
            \includegraphics[width=\linewidth,height=\plotH,keepaspectratio]{#1}%
        \end{minipage}}

    % ---------- Top row ----------
    \begin{subfigure}[t]{0.48\linewidth}
        \centering
        \panelbox{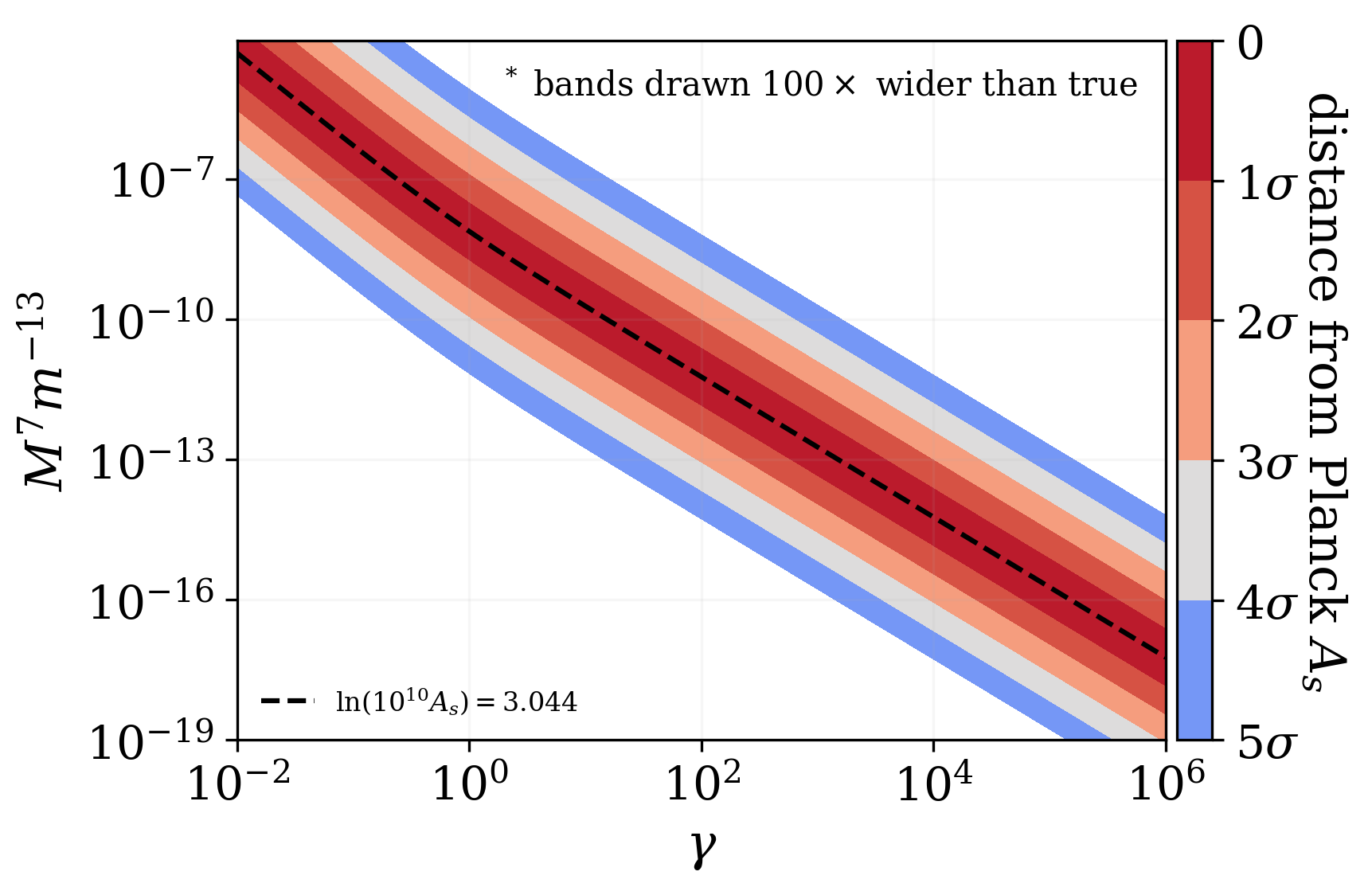}
        \caption{Narrow 2pt-likelihood region in a plane defined by $\gamma$ and degenerate $M^7/m^{13}$. For each $(\gamma, m)$, we find best-fit $M$ analytically and perturb around it with $\sigma_{\log M} = 5/7 \, \sigma_{\log A_s}$.}
        \label{fig:logL(A_s)}
    \end{subfigure}\hfill
    \begin{subfigure}[t]{0.48\linewidth}
        \centering
        \panelbox{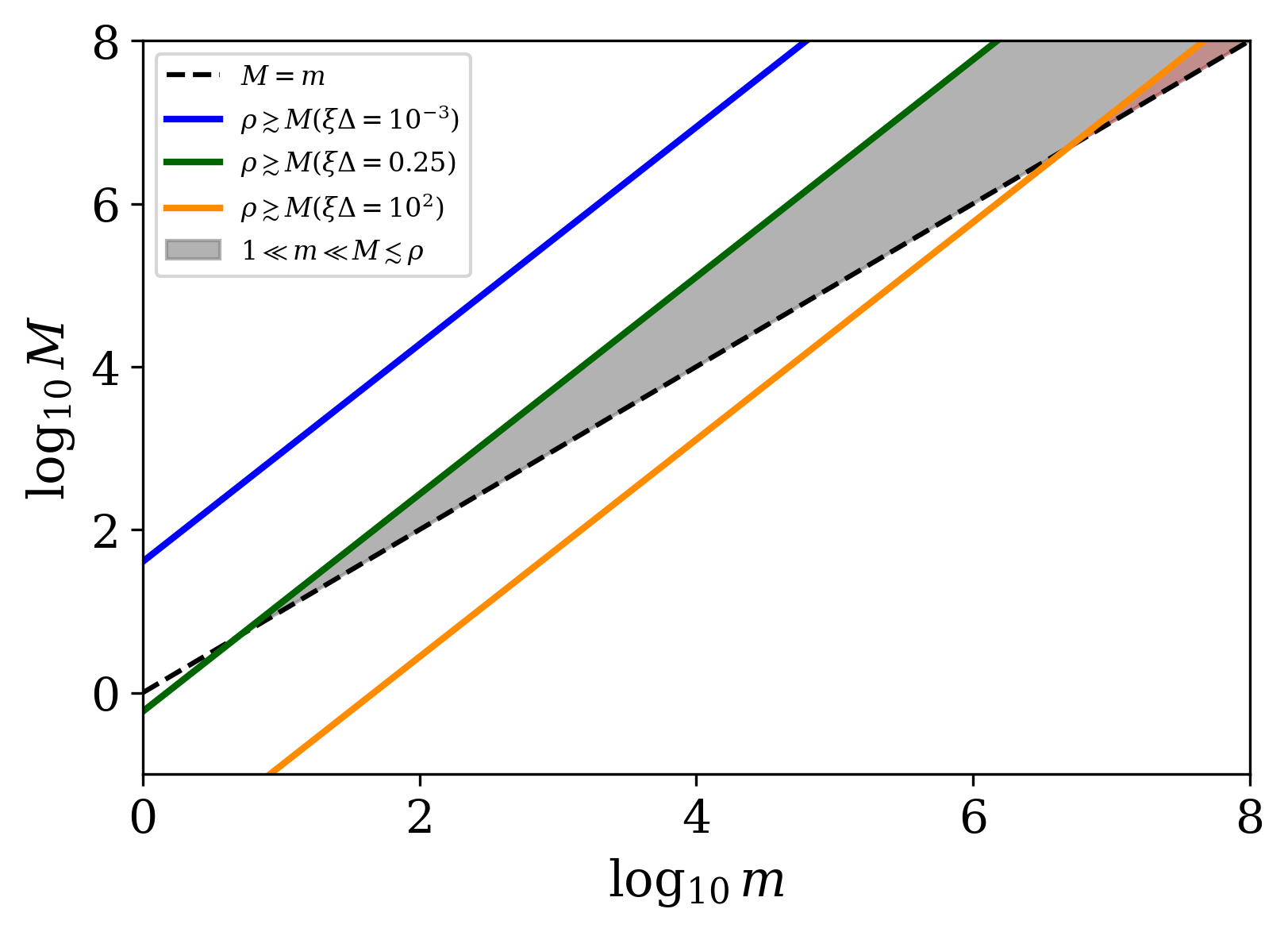}
        \caption{Allowed region $m \ll M \lesssim \rho$. Two inequalities define a narrow wedge which is parametrized by $\Delta$ \textit{(exaggerated values to illustrate the effect)}.}
        \label{fig:1_m_M_rho_ineq}
    \end{subfigure}

    \vspace{0.5em}

    % ---------- Middle row ----------
    \begin{subfigure}[t]{0.48\linewidth}
        \centering
        \panelbox{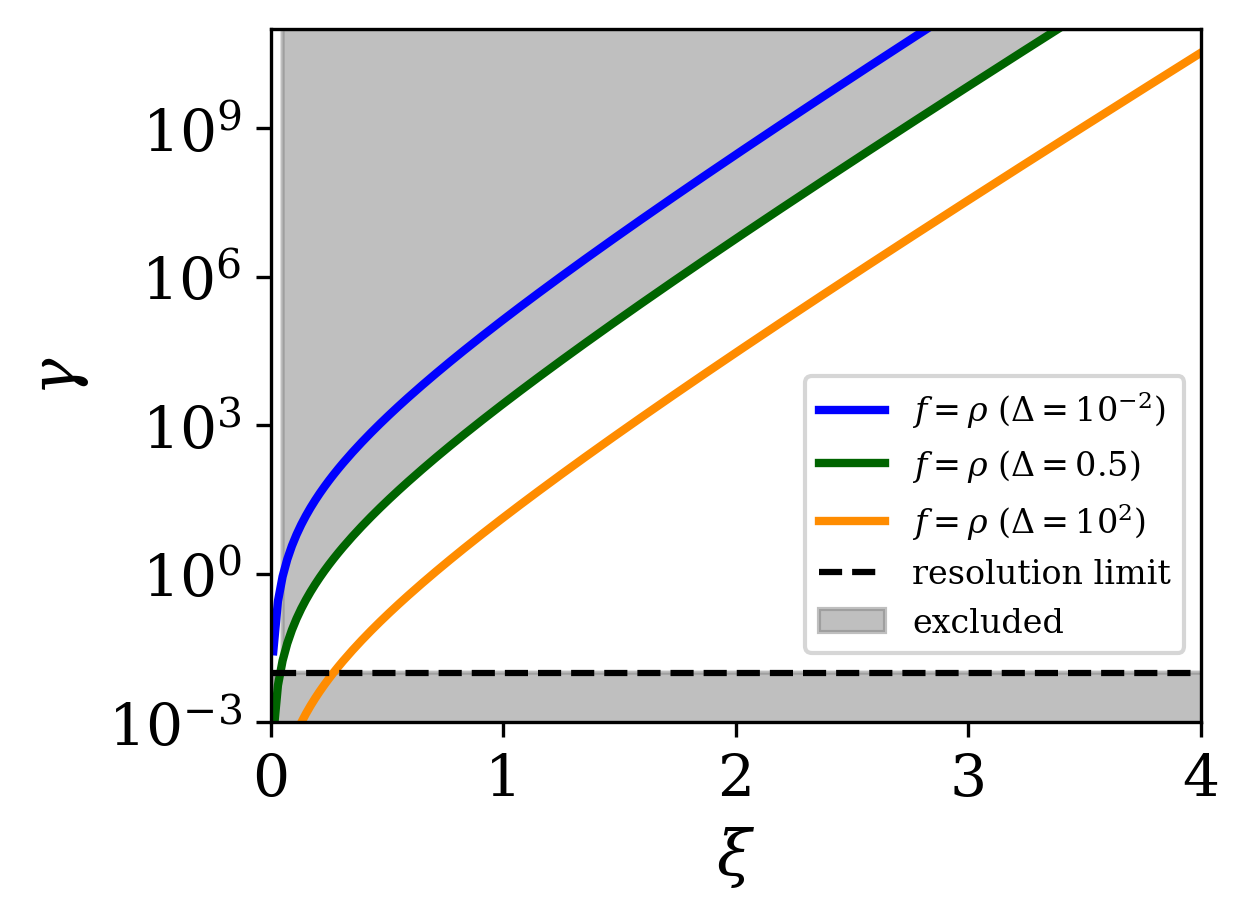}
        \caption{The $\rho \ll f$ hierarchy provides an upper half-plane exclusion expressed as $\gamma-\xi$ inequality, parametrized by $\Delta$. Lower exclusion zone comes from numerical limitations.}
        \label{fig:rho_f_ineq}
    \end{subfigure}\hfill
    \begin{subfigure}[t]{0.48\linewidth}
        \centering
        \panelbox{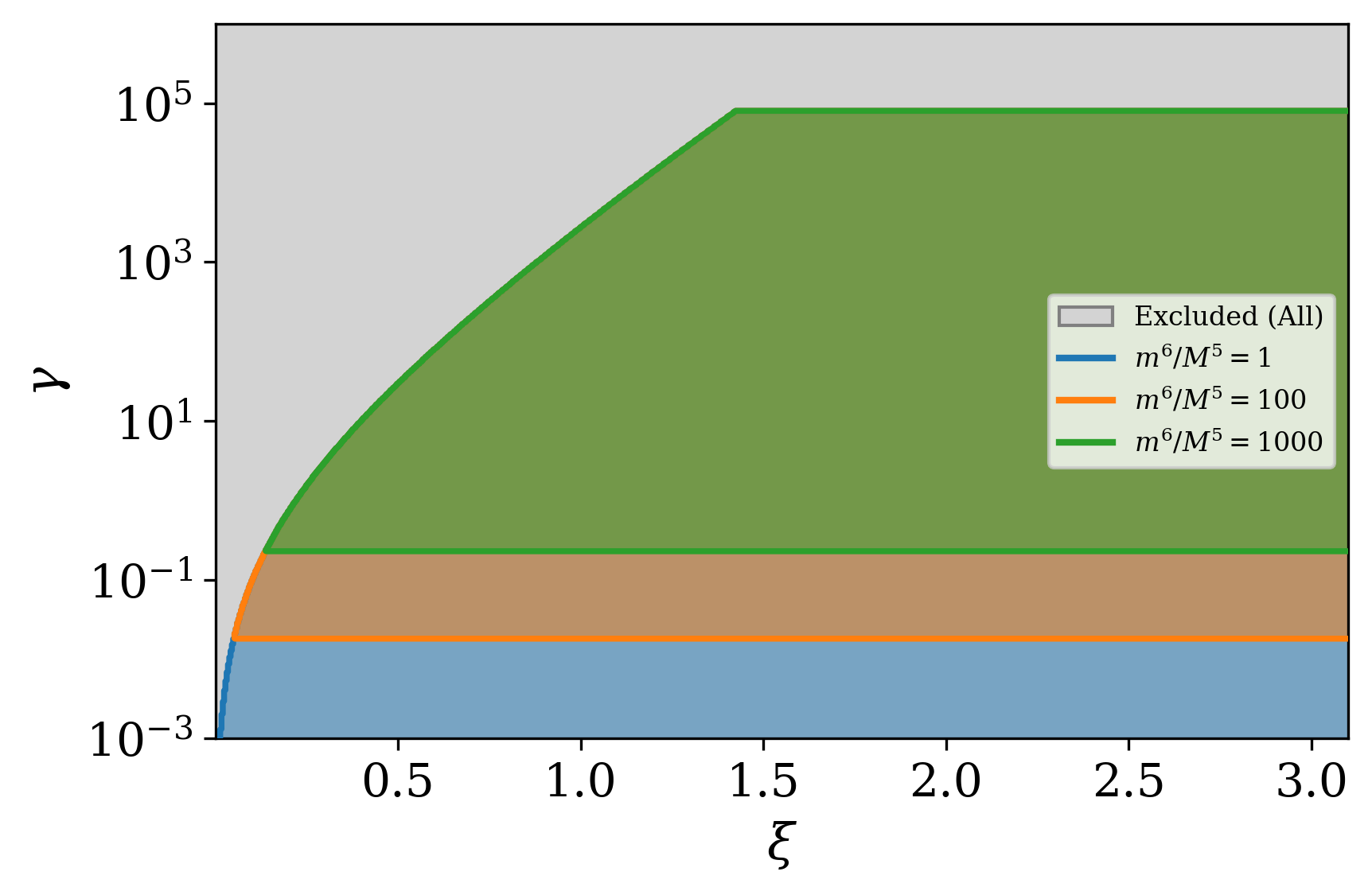}
        \caption{Allowed $|f_{\rm NL}|\sqrt{A_s} < 1$ regions in the $\gamma-\xi$ plane. Note that $\gamma$ is limited by $m^6/M^5$ as it enters $f_{\rm NL}^{(7)}$. Lower bound is mass-dependent, whereas the upper bound is saturated at $\gamma_{\rm max.  pert.} \approx 10^5$.}
        \label{fig:perturbativity}
    \end{subfigure}

    \vspace{0.5em}

    % ---------- Bottom row ----------
    \begin{subfigure}[t]{0.48\linewidth}
        \centering
        \panelbox{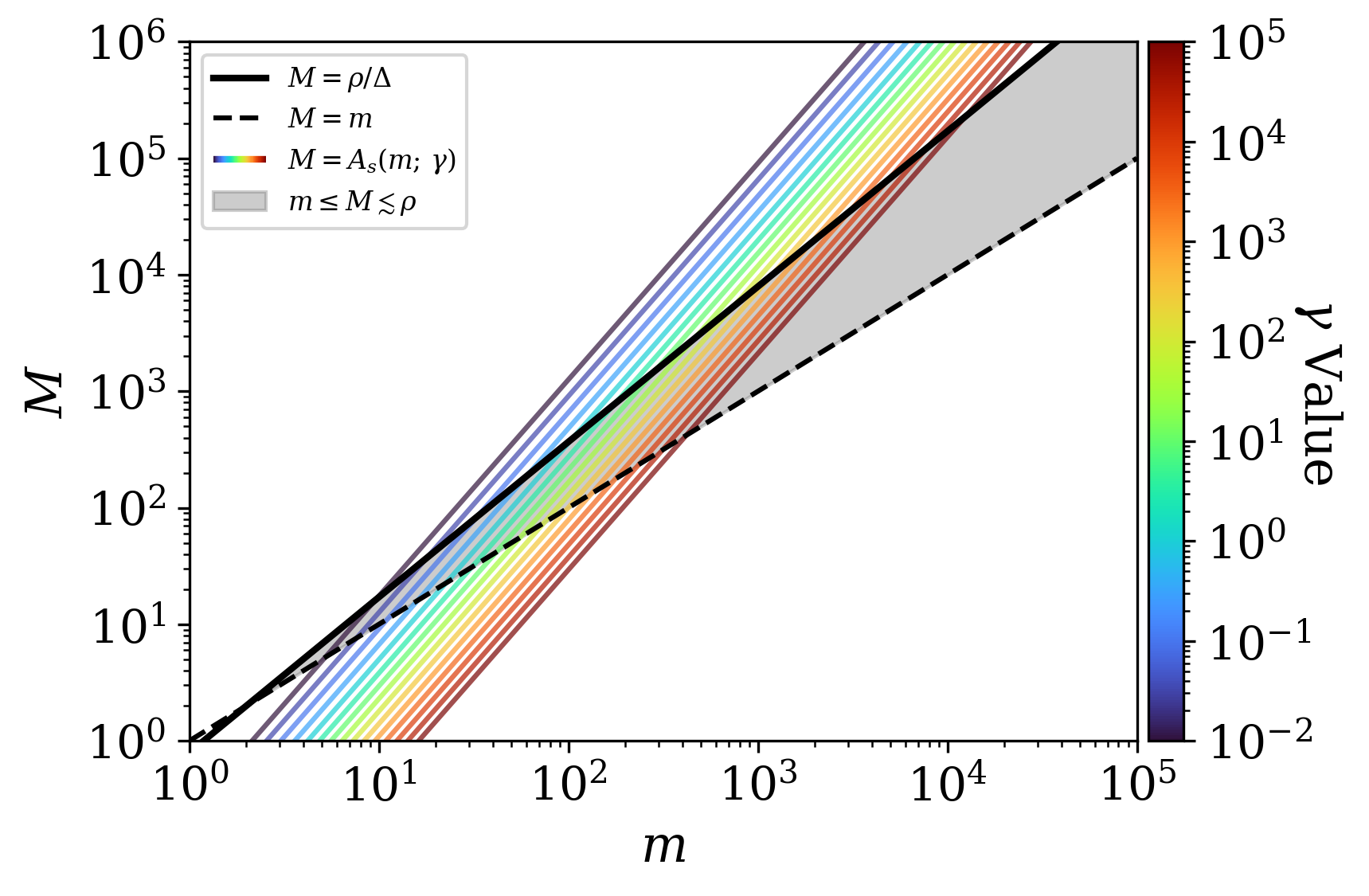}
        \caption{Lines of $M = A_s^{\rm best-fit}(m,\gamma)$ in the allowed $m\ll M \lesssim \rho$ region. Note that any values of $m \gtrsim 10^4$ would violate the hierarchy, thus providing an upper bound on this prior.}
        \label{fig:M_from_As}
    \end{subfigure}\hfill
    \begin{subfigure}[t]{0.48\linewidth}
        \centering
        \panelbox{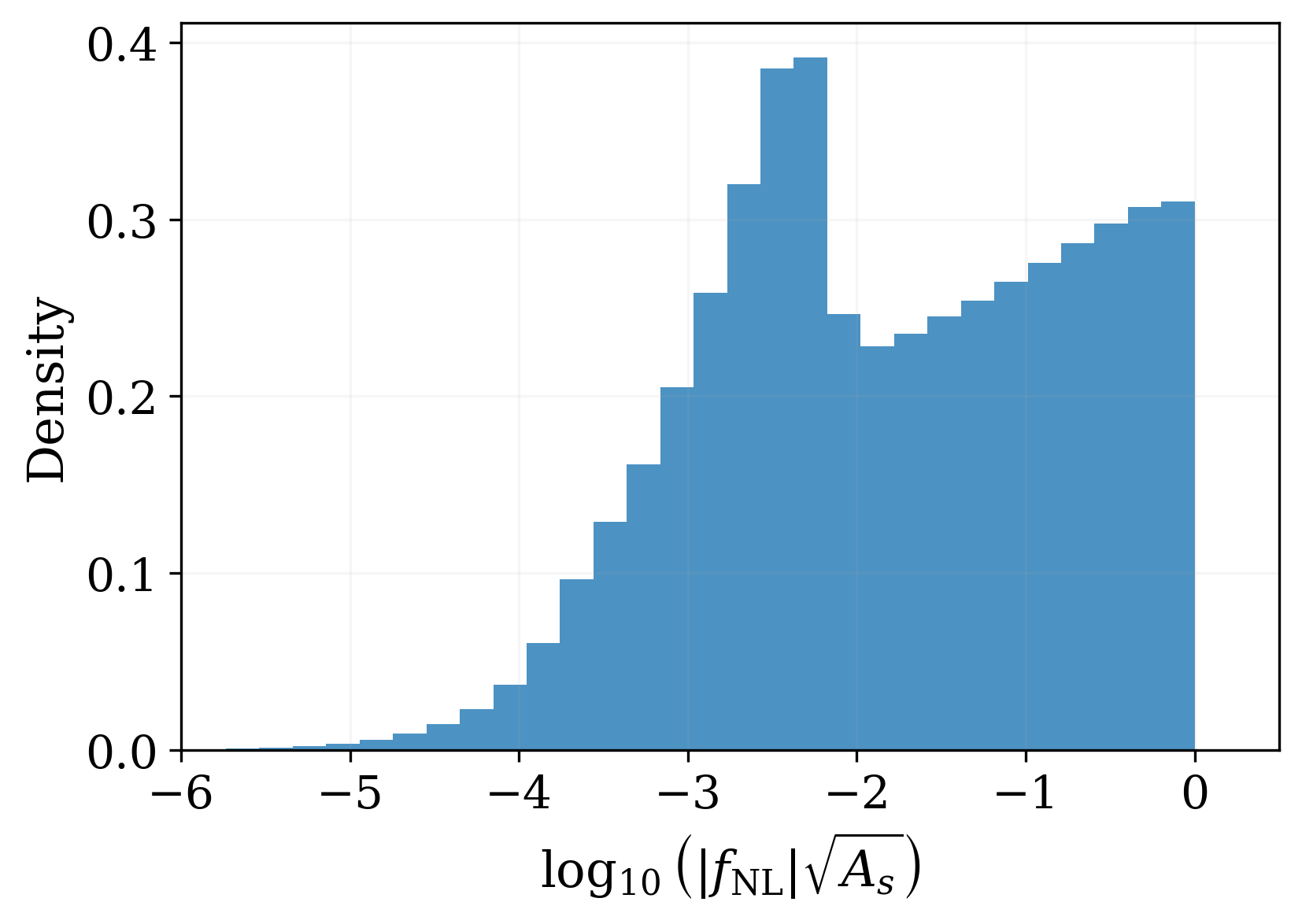}
        \caption{Distribution of all $|f_{\rm NL}^{\rm th.}| \sqrt{A_s}$ values collected from the parameter scanning run. We confirm that the perturbativity condition is satisfied. This clipping was necessary in constructing the valid prior.}
        \label{fig:perturbativity-hist}
    \end{subfigure}

    \caption{Steps used to develop priors for UV parameters. Figures a--d illustrate the constraints that motivate the setup. Figures e--f validate remaining choices of the prior which do not follow directly from the constraints. \textit{All gray areas correspond to $\Delta = 0.5$.}}
    \label{fig:combined_constraints}
\end{figure}

Instead, we employ a semi-computational approach by identifying a minimal set of parameters to reduce the dimensionality of the problem. We will call this UV-IR combination \textit{hybrid parameters}. We demonstrate that the power spectrum depends on three parameters in this basis, and the bispectrum depends on only one extra parameter. In the remainder of this subsection, we will show how in this hybrid parameter space $\left\{m,M,\gamma,\xi \right\}$ we can build up the hierarchy of scales $1 \ll m \ll M \lesssim \rho \ll f$ in a controlled, step-by-step manner, while also respecting the external constraints \eqref{eqn:conditions}.
The power spectrum can be minimally described by three parameters, where $\gamma$ carries the degeneracy between $f$ and $\rho$:
\begin{equation}\label{eq:As_th_mMgamma}
    A_s^{\rm th} = \dfrac{4}{\pi^2} \dfrac{M^7 \gamma^2}{m^{13}} G(\gamma),
\end{equation}
where 
\begin{align}
    G(\nu) = 2^{2\nu -3} \frac{\Gamma^2(\nu) \Gamma(\nu - 1)}{\Gamma \left(\nu - 1/2\right) \Gamma\left(2\nu - 1/2\right)}\,
\end{align}
and we often use $\nu = 3/2 + \gamma/2$ interchangeably. This removes the expensive 4-dimensional scan. Furthermore, in naive implementation, the chain parameters are entered into the power spectrum calculation using $\sim \exp(2 \pi\xi)$ terms. This effect further enhances the fact that, given the tight observational $A_s$ constraints (Fig.\ref{fig:logL(A_s)}), the vast majority of the prior parameter space ($\approx 99 \%$) falls very far from the central value. This hybrid 3D parameter scan removes exponentials, allowing for much better control over the parameter space.

Furthermore, the bispectrum calculation introduces only another parameter $\xi$, keeping the parameter space under control. All four bispectrum shape functions depend solely on $\gamma$, while the amplitudes are given by
\begin{equation}
\begin{aligned}
    f_{\rm NL}^{(1)} &= \pi \xi \gamma\,\mathcal F_1(\nu)\,,
    & f_{\rm NL}^{(2)} &= \gamma\,\mathcal F_2(\nu)\,,\\
    f_{\rm NL}^{(6)} &= -2 \pi \xi\,\mathcal F_6(\nu)\,,
    & f_{\rm NL}^{(7)} &= \frac{4 \pi}{3}
    \frac{m^6}{\gamma M^5}\,\mathcal F_7(\nu)\,.
\end{aligned}
\end{equation}\label{eq:fnl_hybrid_param}

\paragraph{Power spectrum and $1 \ll m \ll M \lesssim \rho$ hierarchy.}
The "$\gg$" condition is implemented numerically as a logarithmic inequality, so that $0 < \log m < \log M$. The $\rho \gtrsim M$ condition can be written equivalently as 
\begin{equation}
    \dfrac{m^4}{8 \xi M^2} \gtrsim M,
\end{equation}
and the "$\gtrsim$" relation can be controlled by the scaling parameter $\Delta \in \left[0.5, +\infty \right)$, so that
\begin{equation}\label{eq: M_gtrsim_rho}
    \log M \leq \dfrac{4}{3} \log m - \dfrac{1}{3}\log(8 \xi \Delta).
\end{equation}
As we can see from Fig.~\ref{fig:1_m_M_rho_ineq}, the allowed region lies between the line defined by \Eq{eq: M_gtrsim_rho}, and  the $\log M = \log m$ line. The $\xi \Delta$ combined together act as a vertical shift, opening up or closing down the allowed prior. We note that allowing for a small inversion of scales ($\Delta \sim 0.5$) accepts a larger prior, and vice versa. The same holds for $\xi$, while also noting that $\xi \gtrsim \mathcal O (1)$. Although we have found an analytical description of the allowed $M-m$ region, we need to investigate the allowed prior for $\xi$, as well as exploit the $M^7/m^{13}$ degeneracy in the power spectrum \eqref{eq:As_th_mMgamma}.

As shown in Fig.~\ref{fig:logL(A_s)}, the tight \textit{Planck}
constraint on $A_s$ confines the likelihood to a narrow region
in the $(M^7/m^{13},\gamma)$ plane. We exploit this observation
to simplify the parameter scan. For each pair $(m,\gamma)$,
we invert Eq.~\eqref{eq:As_th_mMgamma} to determine the value
of $M$ that reproduces the observed central value of the
scalar amplitude,
\begin{equation}
    M_0(m,\gamma)
    \equiv \left[
    \frac{\pi^2 A_s^{\rm obs}m^{13}}
    {4\gamma^2\mathcal{G}(\gamma)}
    \right]^{1/7}.
    \label{eq:M0_bestfit}
\end{equation}
Since $A_s\propto M^7$ at fixed $(m,\gamma)$, the corresponding
uncertainty on $\ln M$ is simply
$\sigma_{\ln M}=\sigma_{\ln A_s}/7$.
We therefore restrict the sampling of $M$ to a narrow interval
around $M_0(m,\gamma)$, reducing by an order of magnitude the
number of sampling points required to obtain stable likelihood
estimates.

\paragraph{Perturbativity and $\rho \ll f$.}
The final hierarchy condition which will impose constraining relations between $\xi$ and $\gamma$ is 
\begin{equation}
f \gg \rho \quad
\leftrightarrow \quad
\dfrac{\exp(\pi \xi) \sqrt{\xi} m^2}{\sqrt{\pi M \gamma}} \gg \dfrac{m^4}{8 M^2 \xi}    
\end{equation}
which can be expressed logarithmically via hybrid parameters as
\begin{equation}
\pi \xi + \dfrac{3}{2}\log \xi > \log \left(m^2 M^{-3/2}\right) + \dfrac{1}{2} \log \gamma + \log \left(\frac{\sqrt{\pi}}{8}\right).
\end{equation}
This inequality can be simplified using the inequality between $4\log m$ and $3\log M$ in \eqref{eq: M_gtrsim_rho}, which cancels the $M$ and $m$ dependencies, simplifying the final constraint as
\begin{equation}\label{eq:gamma-xi-inequality}
    \log \gamma <  2\pi \xi + \log \left( \dfrac{8 \xi^2}{\pi \Delta} \right).
\end{equation}
The exclusion zone (i.e. the inverse of the inequality \eqref{eq:gamma-xi-inequality}) is shown in Fig.~\ref{fig:rho_f_ineq}. We can see that the exclusion is a combination of numerical limitations in low dissipation, and high dissipation limitations from the hierarchy condition.

Finally, we show the perturbativity condition $|f_{\rm NL}^{\rm th}| \sqrt{A_s^{\rm th}} < 1 $ in Fig.~\ref{fig:perturbativity}. Since $f_{\rm NL}^{(7)}$ is the only mass-dependent source of non-Gaussianities, we investigate the effect of mass term $m^6/M^5$ in Eq.~\eqref{eq:fnl_hybrid_param}. All mass combinations saturate the upper bound on $\gamma \lesssim 10^5$, whereas the lower limit is mass-dependent. Since $f_{\rm NL}^{(7)}$ also scales on $1/\gamma$, these two effects counteract: light mass allows perturbative regime in low dissipation, whereas heavier masses start breaking the perturbativity at increasingly higher dissipation rates.

\paragraph{Parameter ranges and priors.}
Guided by the semi-analytical considerations above, we adopt
the sampling ranges and priors summarised in
Table~\ref{tab:UV_priors}, subject to the hierarchy of
scales~\eqref{eq:hierarchy} and the additional consistency
conditions~\eqref{eqn:conditions}.

\begin{table}[htbp]
    \centering
    \renewcommand{\arraystretch}{1.4}
    \begin{tabular}{ccc}
        \hline\hline
        Parameter & Sampling range & Prior \\
        \hline
        $\gamma$ & $(10^{-2},\,10^{6})$ & Log-uniform \\
        $m$      & $(1,\,10^{5})$       & Log-uniform \\
        $\xi$    & $(0.5,\,10)$         & Uniform \\
        $M$      & $\displaystyle
        \left|\ln\frac{M}{M_0(m,\gamma)}\right|
        < \frac{5}{7}\sigma_{\ln A_s}$ & Log-uniform \\
        \hline
        $\Delta$ & $0.5$ & Fixed \\
        \hline\hline
    \end{tabular}
    \caption{Sampling ranges and priors adopted for the joint
    power spectrum and bispectrum analysis of the scalar-production
    model. All dimensionful parameters are expressed in units of
    $H$. The central value $M_0(m,\gamma)$ is defined in
    Eq.~\eqref{eq:M0_bestfit}.}
    \label{tab:UV_priors}
\end{table}

For each pair $(m,\gamma)$, we sample $M$ within five standard
deviations of $M_0(m,\gamma)$ in logarithmic space, accounting
for the observational uncertainty on $A_s$. Since the allowed
range of $M$ is particularly narrow, this effectively reduces
the scan to three dimensions while retaining the four parameters
required to specify the model.
We adopt $\Delta=0.5$ as our fiducial value, allowing for a
moderate departure from the ordering $M \leq \rho$ while
retaining a sufficiently large volume of parameter space
(see Fig.~\ref{fig:1_m_M_rho_ineq}). To assess the robustness
of our results, we repeat the analysis for different values of
$\Delta$ in the range $(0.3,1.5)$ and find that the resulting
one-dimensional marginalised posteriors agree to within
approximately $0.5\,\sigma$.

Finally, although the scan is performed in the hybrid parameter
space $(m,M,\gamma,\xi)$, we map the resulting posterior
distributions back to the microscopic parameters $(m,M,\rho,f)$
using the matching relations given above. We present the
corresponding observational constraints in Sec.~\ref{sec:UV_results}.
\clearpage

\clearpage

%%%%%%%%%%%%%%%%%%%%%%%%%%%%%%%%%%%%%%%%%%%%%%%%%%%%%%%%%%%%%%%%%%%%%%%%%%%%%%%%%%%%%%%%%%%%%%%%%%%%%%%%%%%%%%%%%%%%%%%%%%%%%%%%

\subsection{Joint $2$pt $\times$ $3$pt analysis}\label{sec:UV_results}

\begin{figure}[h]
    \centering
    \includegraphics[width=0.9\linewidth]{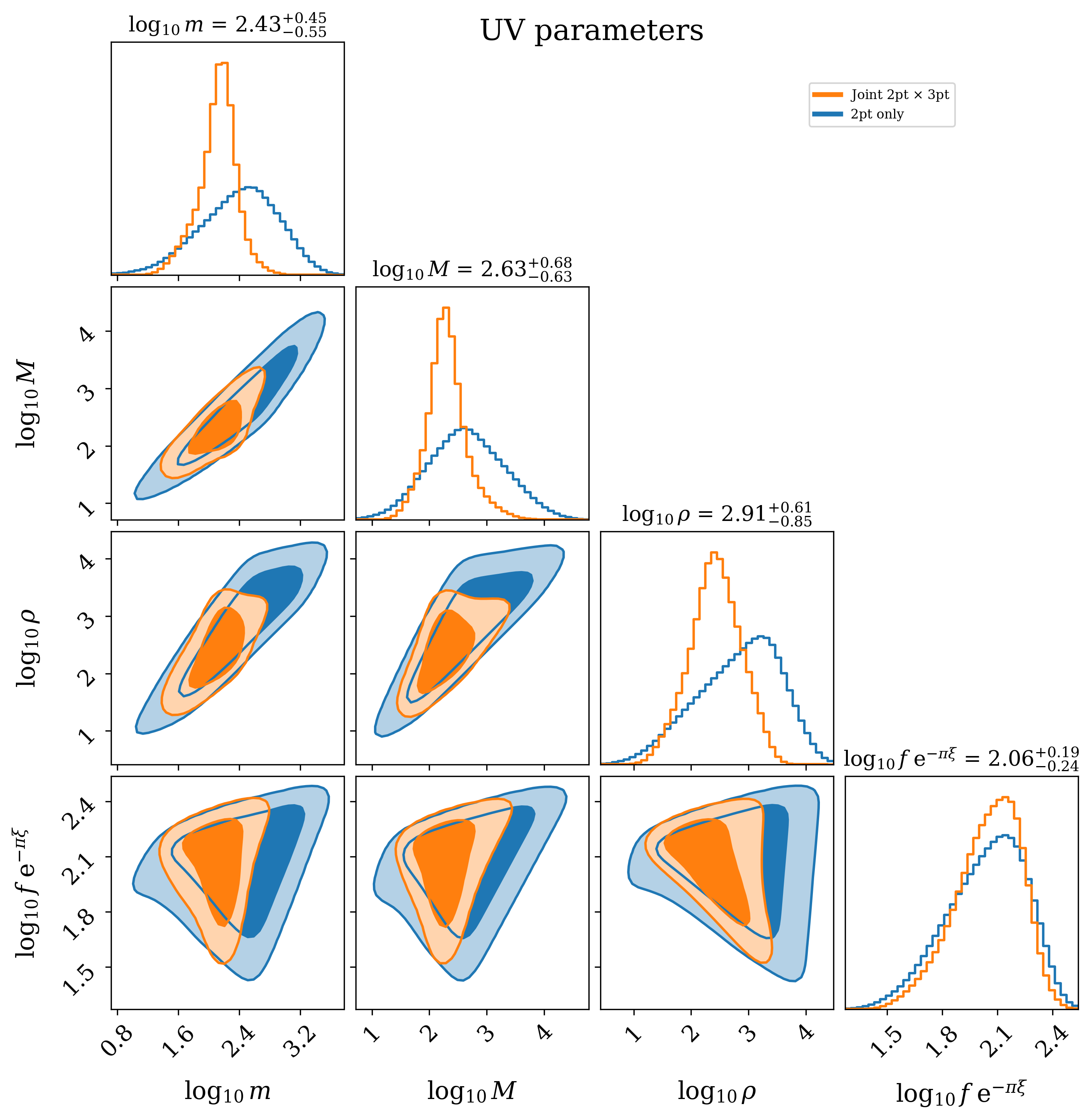}
    \caption{One- and two-dimensional marginalised posterior distributions
of the UV parameters $(m,M,\rho,f)$ of dissipative inflation via scalar
production, expressed in units of the Hubble scale $H$. Blue and orange
contours correspond to the constraints derived from the CMB power
spectrum only, and jointly with bispectrum, respectively. The correlations between
$m$, $M$ and $\rho$ reflect the degeneracies imposed by the scalar
amplitude $A_s$ and the hierarchy of scales required for the validity
of the model. Parameter $f$ is not an independent variable and its posteriors are prior-dependent. Instead, we plot the $f\, \text{e}^{-\pi \xi}$ variable, where $\xi = m^4/(8 \rho M^2)$, as a stable posterior result.}
    \label{fig:uv_both}
\end{figure}

We now present the observational constraints on dissipative
inflation via scalar production. Fig.~\ref{fig:uv_both}
compares the marginalised posterior distributions of the
microscopic parameters obtained from the CMB power spectrum
alone (blue) and from its combination with the bispectrum
(orange), assuming the priors summarised in
Table~\ref{tab:UV_priors}.

\paragraph{Power spectrum constraints.}
Despite the percent-level precision with which \textit{Planck}
measures the scalar amplitude $A_s$, the individual mass
scales of the model remain largely unconstrained, spanning
several orders of magnitude. This can be understood from
Eq.~\eqref{eq:As_th_mMgamma}. At fixed dissipation rate,
the power spectrum constrains only the combination
$M^7/m^{13}$, giving rise to the strong positive correlation
between $m$ and $M$ visible in Fig.~\ref{fig:uv_both}.
Varying $\gamma$ broadens this degeneracy into the region
illustrated in Fig.~\ref{fig:M_from_As}, whose boundaries
are set by the hierarchy of scales.

The correlations with $\rho$ follow from the same hierarchy
and the relation $\rho=m^4/(8\xi M^2)$. In particular,
since $A_s$ is independent of $\xi$ in our hybrid
parametrisation, the constraints on $\rho$ and
$f e^{-\pi\xi}$ remain sensitive to the choice of priors.

\paragraph{Bispectrum constraints.}
The inclusion of the bispectrum tightens the
constraints on $m$, $M$ and $\rho$. The most striking effect
in Fig.~\ref{fig:uv_both} is the suppression of the large-mass
region allowed by the power spectrum alone. Along the
degeneracy imposed by $A_s$, larger masses are associated
with stronger dissipation, which typically leads to an
overproduction of primordial non-Gaussianities.

Interestingly, the bispectrum also mildly disfavours the
smallest masses. This can be understood by considering
the full momentum dependence of the bispectrum. As found
in Ref.~\cite{Salcedo:2026sdn}, \textit{Planck} data exhibit
a mild preference for dissipative shapes with an enhanced
folded signal. In the scalar-production model, such shapes
can arise from cancellations between the different
contributions in Eq.~\eqref{eq:fnl_hybrid_param}. In
particular, the spatial self-interaction and the
non-Gaussian noise can partially cancel in the
equilateral configuration while enhancing the relative
signal in folded configurations.

Together, these effects lead to two-sided constraints on
the mass scales of the model, although substantial
correlations persist. In contrast, the marginalised
posterior of $f e^{-\pi\xi}$ remains remarkably similar
to that obtained from the power spectrum alone.

\begin{figure}[htbp]
    \centering
    \begin{minipage}[c]{0.60\linewidth}
        \centering
        \includegraphics[width=\linewidth,trim=38bp 44bp 30bp 76bp,clip]{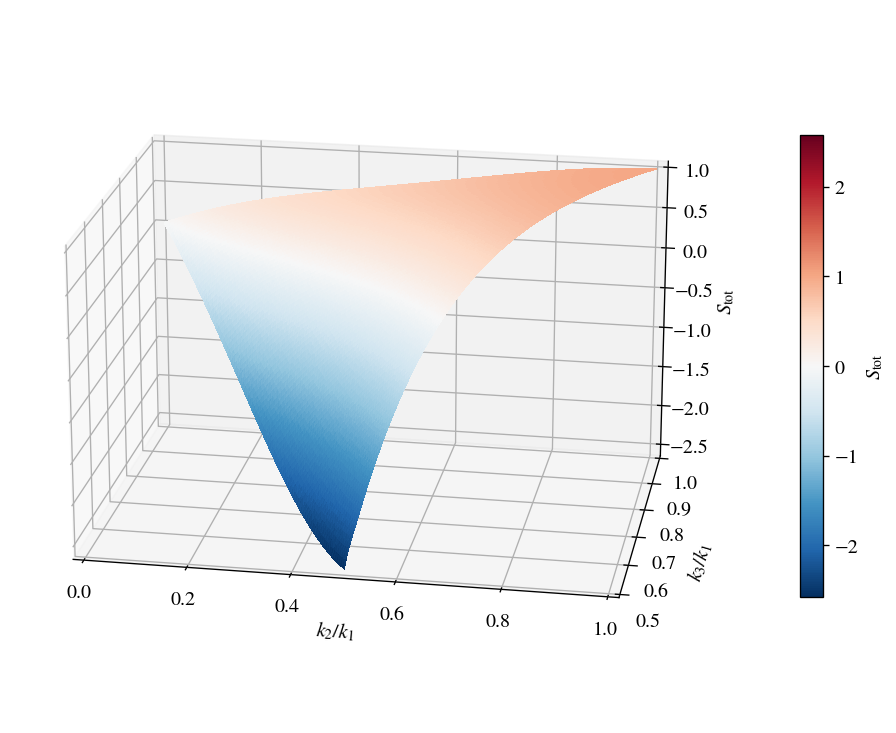}
    \end{minipage}\hfill
    \begin{minipage}[c]{0.37\linewidth}
        \centering
        \renewcommand{\arraystretch}{1.25}
        \begin{tabular}{@{}lr@{}}
            \toprule
            Parameter & Best fit \\
            \midrule
            $m/H$                 & $147$  \\
            $M/H$                 & $170$  \\
            $\rho/H$              & $259$  \\
            $f e^{-\pi\xi}/H$     & $94$   \\
            \midrule
            $\gamma/H$            & $780$  \\
            $\xi$                 & $7.86$ \\
            \bottomrule
        \end{tabular}
    \end{minipage}
    \caption{Best fit to the CMB bispectrum in the scalar-production
    model. The shape (\textit{Left}) is normalised to unity in the equilateral
    configuration and reaches approximately $-2.5$ in the folded
    configuration $k_2=k_3=k_1/2$. The corresponding parameter
    values are given on the right.}
    \label{fig:UV_bestfit}
\end{figure}

\paragraph{Best-fit point.}
Figure~\ref{fig:UV_bestfit} shows the bispectrum shape and model
parameters at the maximum of the bispectrum likelihood.
The two largest contributions to the equilateral amplitude,
$f_{\rm NL}^{(2)}\simeq-212$ and $f_{\rm NL}^{(7)}\simeq190$,
largely cancel. Including the remaining contributions gives
$f_{\rm NL}^{\rm th}\simeq-58$. For this shape, we measure
$f_{\rm NL}^{\rm obs}=-58.9\pm28.8$, corresponding to a local
significance of about $2\,\sigma$ before accounting for the
scan over shapes.

At fixed $m$ and $\gamma$, the intrinsic noise contribution
$f_{\rm NL}^{(7)}$ scales as $(m/M)^5$. A smaller separation
between the masses thus facilitates this cancellation.
At the best-fit point, $m/M\simeq0.87$. Although allowed by
our priors, this ratio calls into question the narrow-band
approximation underlying the local description of particle
production. 

%%%%%%%%%%%%%%%%%%%%%%%%%%%%%%%%%%%%%%%%%%%%%%%%%%%%%%%%%%%%%%%%%%%%%%%%%%%%%%%%%%%%%%%%%%%%%%%%%%%%%%%%%%%%%%%%%%%%%%%%%%%%%%%%%%%%%%%%%%%%%%%%%%%

\section{Conclusion}\label{sec:conclusions}

In this work, we have presented a systematic search for primordial
non-Gaussianities from dissipative inflation using
\textit{Planck 2018} data. By combining the Open EFT of Inflation
with efficient numerical methods, we have confronted the full
set of leading-order cubic interactions with observations.
We find no statistically significant evidence for dissipative
non-Gaussianities. At the level of the effective theory,
additional cubic interactions can partially compensate
for the enhancement of primordial non-Gaussianities at
large dissipation or small sound speed, relaxing the
corresponding observational constraints. In a concrete
model of dissipative inflation via scalar production,
however, the microscopic origin of these interactions
relates their amplitudes. We find that current bispectrum
measurements tighten the constraints on
the microscopic mass scales beyond those obtained from
the power spectrum alone.

\subsection{Summary}\label{subsec:summary}

Our main results can be summarised as follows.

\paragraph{Dissipative inflation, from UV models to EFT embedding.}
We have studied dissipative inflation from two complementary
perspectives, combining the generality of the Open EFT of Inflation \cite{Salcedo:2024smn}
with the microscopic description of dissipation through scalar
production \cite{Creminelli:2023aly}. The matching between the two illustrates how particle
production simultaneously generates nonlinear dissipation,
multiplicative noise and non-Gaussian noise, providing a concrete
realisation of the EFT beyond its minimal sector.

\paragraph{A fast evaluation of dissipative correlators.}
We have developed a numerical method to evaluate the tree-level
bispectra generated by all cubic operators of the Open EFT of
Inflation. By decomposing the Schwinger--Keldysh propagators into
definite-frequency components and deforming the corresponding
integration contours, we overcome the highly oscillatory behaviour
of the early-time integrands. This enables a precise evaluation of
the full momentum dependence of dissipative bispectra, including
the numerically challenging regime of weak dissipation.

\paragraph{Complementarity of shape and amplitude.}
We have characterised the dependence of the bispectrum on the
dissipation rate, the sound speed and the cubic Wilson coefficients.
While most shapes interpolate between a folded enhancement at weak
dissipation and an approximately equilateral signal at strong
dissipation, several noise operators exhibit a richer momentum
dependence. Together with the distinct scaling of their amplitudes,
these features provide complementary probes of the interactions
responsible for primordial non-Gaussianities.

\paragraph{A Modal search for dissipative non-Gaussianities.}
Using the \textit{Modal} estimator
\cite{Fergusson:2009nv,Fergusson:2010dm,Liguori:2010hx,Fergusson:2014gea},
we have confronted the full set of dissipative bispectra
with \textit{Planck 2018} data. Despite the diversity of the underlying interactions,
just three linear combinations of the fifteen cubic
operators capture most of the sensitivity of \textit{Planck}
to dissipative non-Gaussianities, accounting for more
than $99\%$ of the sum of the Fisher eigenvalues. As dissipation increases, the sensitivity of \textit{Planck}
becomes increasingly concentrated in the first principal
component, which closely resembles the equilateral template. The second captures the characteristic
folded enhancement, while the third exhibits the ridge-like
features generated by some purely advanced operators.
Interestingly, the folded component yields a higher
signal-to-noise ratio than the better-constrained equilateral
component. Together, these three shapes provide a compact
set of templates for observational searches for dissipative
non-Gaussianities. Their joint analysis reveals no compelling
evidence for a departure from primordial Gaussianity.

\paragraph{Beyond the minimal bispectrum.}
We have revisited the constraints on the dissipation rate
and sound speed obtained in Ref.~\cite{Salcedo:2026sdn}
by extending the minimal bispectrum with six additional
cubic interactions, considered one at a time. We find that
partial cancellations between different contributions to
the bispectrum can accommodate stronger dissipation and
smaller sound speeds. Nevertheless, the characteristic
degeneracy between these two parameters persists across
all six extensions. Interestingly, the largest improvements
in the fit arise from stochastic interactions, with
multiplicative noise yielding $\Delta\chi^2\simeq4$
relative to the best-fitting minimal bispectrum.
None of the extensions considered provides compelling
evidence for additional interactions. These results
illustrate the importance of accounting for stochastic
contributions when interpreting observational constraints
on dissipative inflation.

\paragraph{The constraining power of the CMB bispectrum.}
We have performed a joint analysis of the primordial power
spectrum and bispectrum in a model of dissipative inflation
via scalar production \cite{Creminelli:2023aly}. At fixed
dissipation, the scalar amplitude tightly constrains the
combination $M^7/m^{13}$, while leaving a broad range of
individual masses compatible with observations. The bispectrum
probes complementary combinations of the microscopic parameters
through nonlinear dissipation, multiplicative noise and
non-Gaussian noise. Including the \textit{Planck} bispectrum
substantially narrows the marginalised posterior distributions
of $m$, $M$ and $\rho$, particularly at large values of these
scales. The constraints on the combination $f\,e^{-\pi\xi}$
improve more modestly. Although significant correlations
persist, our results demonstrate that current bispectrum
measurements already partially lift the degeneracies inherited
from the power spectrum.

\subsection{Outlook}\label{subsec:outlook}

In Ref.~\cite{Salcedo:2026sdn}, we combined the non-linearly realised symmetries of inflation \cite{Cheung:2007st}, as implemented in the Open EFT of Inflation \cite{Salcedo:2024smn,Salcedo:2025ezu}, with the \textit{Modal} pipeline to constrain the dissipation rate and sound speed from the CMB bispectrum. Here we have extended this analysis to the full set of leading-order cubic interactions \cite{Salcedo:2024smn} and performed a joint power spectrum and bispectrum analysis of a microscopic model \cite{Creminelli:2023aly}. Two questions emerge. Which combinations of EFT coefficients can arise in a consistent microscopic theory? Which of these combinations can future observations distinguish?

\subsubsection{Exploring dissipation from a theory perspective} 

Two complementary approaches could help identify the signatures common to different models of dissipative inflation. Techniques inspired by scattering amplitudes \cite{Benincasa:2022gtd} can constrain the momentum dependence of primordial correlators, while the theory of open quantum systems \cite{Colas:2022hlq,Colas:2023wxa,Burgess:2024eng,
Colas:2025app,Pajer:2026fuo,Cespedes:2026fdp} provides a framework for relating dissipation and noise to the microscopic dynamics of the environment.

\paragraph{Analytic structure of dissipative correlators.} The study of the momentum dependence of primordial correlators \cite{Gangui:1993tt,Acquaviva:2002ud,Maldacena:2002vr, Arkani-Hamed:2026fev, Arkani-Hamed:2025mce, Arkani-Hamed:2024jbp} has led to powerful methods within the cosmological bootstrap \cite{Arkani-Hamed:2018kmz}. These methods exploit locality \cite{Jazayeri:2021fvk}, unitarity \cite{Goodhew:2020hob,Melville:2021lst,Melville:2023kgd,melville2024sitter} and causality \cite{Salcedo:2022aal,AguiSalcedo:2023nds} and have been applied to correlators involving massive spinning particles \cite{Arkani-Hamed:2015bza} and gravitons \cite{Bonifacio:2022vwa}. A first step would be to determine which of these constraints survive after tracing out the environment. In particular, tracking the singularities of dissipative correlators as the dissipation rate varies could clarify the origin of the folded enhancement. A related question is under which conditions the squeezed limit obeys the single-clock consistency relations \cite{Maldacena:2002vr}.

\paragraph{Bounds on EFT coefficients.}
Theoretical restrictions on the space of bispectra can sharpen the interpretation of CMB constraints, as illustrated by recent cosmological collider analyses \cite{Philcox:2026tjj,Philcox:2026rpn}. Standard positivity bounds \cite{Adams:2006sv} rely on assumptions that need to be reconsidered for dissipative systems, although extensions are possible in some settings \cite{Lee:2025kgs}. One promising direction is to investigate whether the R\'enyi entropies of the reduced state \cite{Aoude:2024xpx, Colas:2024xjy,Burgess:2024eng,Burgess:2024heo, Cheung:2018cwt, Fernandez-Sarmiento:2025tpy} can constrain the coefficients of the Open EFT of Inflation.\footnote{The R\'enyi entropies,
$S_n=(1-n)^{-1}\log\mathrm{Tr}(\rho^n)$, quantify the mixedness
of the reduced state $\rho$. Since these quantities can be
computed perturbatively in terms of the Wilson coefficients,
general properties of density matrices, such as positivity
and normalisation, can translate into bounds on the effective
interactions in dissipative theories. See Ref.~\cite{Colas:2024ysu} for a discussion
of their perturbative evaluation in curved spacetime.} Building on entropy bounds in unitary theories \cite{DuasoPueyo:2024usw,Ueda:2024cyf} and related approaches \cite{Cheung:2018cwt, Aoude:2024xpx}, one could ask whether these constraints complement those from microcausality \cite{Hui:2025aja, Heller:2022ejw, Creminelli:2025rxj,Pajer:2026qtt,Serantes:2026obz} and thereby restrict the priors on the coefficients entering the bispectrum likelihood.

\paragraph{Radiative corrections and EFT cutoff.} In the conservative EFT of Inflation, the dependence of the strong-coupling scale on the Wilson coefficients constrains the scale at which new physics may enter \cite{Baumann:2011su}. A first step towards extending perturbativity analyses \cite{Melville:2021lst,Jain:2025maa} to dissipative inflation would be to compare one-loop corrections to the power spectrum and bispectrum with their tree-level values across the parameter space explored here. Causality-based cutting rules \cite{AguiSalcedo:2023nds, Ema:2024hkj, Colipi-Marchant:2025oin} could help organise this calculation in the Schwinger--Keldysh formalism. The resulting perturbativity bounds would complement the conditions for a local description of the environment.

\paragraph{Matching to explicit models.}
The scalar-production model \cite{Creminelli:2023aly} provides one example of a microscopic origin for the coefficients constrained in this work. Its matching to the Open EFT of Inflation \cite{Salcedo:2024smn} builds on the original analysis of \cite{Creminelli:2023aly} in the framework of \cite{LopezNacir:2011kk}. Two natural extensions are warm inflation \cite{Berera:1995ie,Berera:1995wh,Berera:1996nv,Berera:1998px,Berera:1999ws,Taylor:2000ze,Gupta:2002kn,Berera:2002sp,Hall:2003zp,Berera:2008ar,BuenoSanchez:2008nc,Bastero-Gil:2009sdq,Bastero-Gil:2011rva,Bartrum:2013fia,Bastero-Gil:2014raa,Bastero-Gil:2016qru,Berghaus:2019whh,Qiu:2021ytc,Mirbabayi:2022cbt,Berghaus:2024zfg,Berghaus:2025dqi,Chung:2026vnt, Yu:2026lid} and axion inflation with gauge-field production \cite{Langlois:2009jp,Barnaby:2010vf,Barnaby:2011qe,Anber:2012du,Cook:2013xea,Namba:2015gja,Pearce:2016qtn,Peloso:2016gqs,Adshead:2018oaa,Papageorgiou:2019ecb,Peloso:2022ovc,Garcia-Bellido:2023ser,vonEckardstein:2023gwk,Caravano:2024xsb,Corba:2024tfz,Greco:2024ngr,Barbon:2025wjl,Corba:2025reo,Baker:2026xsd,Domcke:2026fjo,Kulkarni:2026hih}. In both cases, the first question is whether the environmental correlation lengths and memory times are short enough for the local, approximately Markovian description of \cite{Salcedo:2024smn} to apply. Recent work on warm inflation \cite{Bastero-Gil:2014raa,Mirbabayi:2022cbt,Berghaus:2024zfg,Berghaus:2025dqi, Creminelli:2026ahb} and axion inflation \cite{Baker:2026xsd} motivates a closer examination of this hierarchy. In the thermal case, implementing the dynamical KMS symmetry \cite{Kubo:1957mj,Martin:1959jp,Kubo:1966fyg,Crossley:2015evo,Glorioso:2017lcn,Glorioso:2017fpd,Hongo:2018ant,Liu:2018kfw,Landry:2022nog,Vardhan:2022wxz,Ota:2025rll,Delacretaz:2026owo} on an expanding background could relate non-linear dissipation to noise \cite{Yu:2026lid}. In axion inflation, one could ask which signatures of the spin and helicity of the produced gauge fields survive in the effective dynamics of the clock.

\paragraph{Primordial gravitational waves.}
Primordial tensor modes remain a major target of cosmological observations \cite{Seljak:1996gy,Carlstrom:2009um,Kamionkowski:2015yta,adePlanck2015Results2015a,Planck:2018jri,Caprini:2018mtu,BicepKeck:2021ybl,BICEPKeck:2022mhb,LiteBIRD:2022cnt,BICEPKeck:2024stm,Kogut:2024vbi,LiteBIRD:2024wix,Nemtinova:2026wfi}. In models where the environment enhances scalar fluctuations while tensor modes remain predominantly vacuum fluctuations, dissipation can suppress the tensor-to-scalar ratio $r$. How general is this suppression? An environment with fluctuating anisotropic stress can also source gravitational waves. Recent work on gauge invariance in dissipative theories \cite{Salcedo:2024nex,Salcedo:2025ezu,Christodoulidis:2025ymc,Christodoulidis:2025vxz, Salcedo:2026cqb, Colas:2026ltf, Christodoulidis:2026psz} motivates a systematic study of the constraints that diffeomorphism invariance imposes on the scalar, vector and tensor components of the stochastic stress tensor. Establishing which components remain independent would clarify what joint measurements of scalar and tensor perturbations can tell us about dissipative inflation.

\subsubsection{Further observational constraints}

Although our analysis reveals no statistically significant
evidence for dissipative non-Gaussianities, the sensitivity
of \textit{Planck} is already sufficient to restrict the
microscopic parameter space of dissipative inflation via
scalar production. Future observations could improve on these
constraints in two complementary ways. They could measure
the three dominant principal components identified in our
CMB analysis more precisely, or they could probe combinations
of cubic interactions to which \textit{Planck} is relatively
insensitive.

\paragraph{CMB polarisation.}
The temperature and polarisation maps from \textit{Planck} \cite{Planck:2018nkj} allow the contribution of polarisation to be assessed for both the bispectrum \cite{El-Haj:2025zbe} and the trispectrum \cite{Philcox:2025bvj,Philcox:2025lrr,Philcox:2025wts}. For dissipative inflation, comparing the principal components obtained from temperature alone with those from a joint temperature and $E$-mode analysis would reveal whether polarisation helps distinguish cubic interactions with similar temperature bispectra. A separate question is whether measurements of CMB phase coherence \cite{Haque:2026bby, Vareilles:2026erl} can constrain the origin of the fluctuations in dissipative models.

\paragraph{Primordial bispectrum estimators.}
The \textit{Modal} pipeline projects a basis of primordial shapes onto CMB multipoles. An alternative is to compare theoretical predictions directly with a reconstruction of the primordial bispectrum from CMB data \cite{Philcox:2025bbo,Philcox:2026njr}. Applying this approach to the shapes studied here and in Ref.~\cite{Salcedo:2026sdn} would provide a cross-check of the two methods on the same data. The folded enhancement at weak dissipation offers a particularly useful test of the momentum resolution required for the two methods to agree.

\paragraph{Small-scale CMB observations.}
Combining large-scale measurements from \textit{Planck} with the higher-resolution maps of the Atacama Cosmology Telescope (ACT) \cite{AtacamaCosmologyTelescope:2025blo} could improve sensitivity to the folded and equilateral configurations studied here. Forecasts for the Simons Observatory \cite{SimonsObservatory:2018koc} could quantify this gain as a function of the dissipation rate, accounting for foreground contamination and secondary bispectra on small angular scales. Extending the joint analysis to the trispectrum would also allow us to ask which degeneracies persist once two-, three- and four-point functions are combined.

\paragraph{Galaxy clustering and scale-dependent bias.}
Galaxy surveys provide complementary constraints on primordial non-Gaussianities \cite{Vasudevan:2019ewf,Darwish:2020prn,Cabass:2022wjy,Cabass:2022ymb,Cabass:2022oap,Cabass:2022epm,Cabass:2024wob,Ivanov:2024hgq,Bakx:2025pop,Sharma:2025xss,Chudaykin:2025vdh, Choudhury:2026yno}. On large and mildly nonlinear scales \cite{Colas:2019ret}, perturbative modelling of gravitational evolution and galaxy bias is essential to isolate the primordial contribution to the galaxy bispectrum \cite{Yang:2026mip}. A second observable is the scale dependence of galaxy bias induced by the coupling between long and short modes. The squeezed limits derived in Appendix~\ref{app:squeezed} could be used to identify which dissipative interactions produce a distinctive large-scale dependence and which are degenerate with standard bias terms. Simulations with non-Gaussian initial conditions could then calibrate the response of different tracers.

\paragraph{New tracers of primordial non-Gaussianities.}
Simulations with non-Gaussian initial conditions \cite{Anbajagane:2025xlt,Anbajagane:2025uro} offer a way to study how primordial correlations affect nonlinear observables such as weak lensing and galaxy cluster abundances. Cross-correlations between CMB and LSS observables \cite{Coulton:2019odk,Coulton:2022rir,McCarthy:2022agq,Giri:2023mpg} provide another avenue. In particular, combining measurements of the kinematic Sunyaev--Zel'dovich effect with galaxy surveys can probe the coupling between long and short modes \cite{Munchmeyer:2018eey,AnilKumar:2022flx,Lague:2024czc,Hotinli:2025tul,Thornton:2026jbv,Liang:2026kum}. Fast radio bursts and line intensity mapping offer further opportunities \cite{Bernal:2019jdo,Lu:2025qpo,Zebrowski:2026nsk,Karagiannis:2026yrg}. It would be useful to establish which of these probes are sensitive to the folded and equilateral configurations that dominate many of the bispectra studied here.\\

Overall, this work follows the quest to better understand the inflationary phase of our universe through the lenses of primordial non-Gaussianities. It contains the first fast algorithm to compute dissipative correlators and a detailed study of a concrete UV model of dissipative inflation, with a direct comparison to CMB data. It illustrates the role of non-Gaussianities to break degeneracies that the power spectrum cannot distinguish. While the main working horse has been the measurements of the Planck satellite, the tools developed in this work could be readily extended and our constraints improved with new CMB, LSS and cross correlation probes. 

\paragraph{Acknowledgments.} We thank Dhayaa Anbajagane, Juan García-Bellido, Mikhail M. Ivanov, Austin Joyce, Hayden Lee, Hong Liu, Enrico Pajer, Riccardo Penco, Oliver H.E. Philcox, Frank Qu, Sarunas Verner and Xi Tong for the insightful discussions. B.Z. acknowledges Xi Tong's helpful comments on the numerical calculation of open EFT bispectra, which constitute the foundation of this project. T.C. thanks Eren Firat's for his guidance on deriving the power-counting of Schwinger-Keldysh EFTs. S.A.S. thanks Instituto de Física Teórica and Juan García-Bellido during July 2026 for their hospitality. We are especially grateful to James Fergusson for sharing his expertise on Modal CMB bispectrum expertise and also PCA analysis.  We used Claude and ChatGPT to assist with calculations and proofreading and to improve the clarity, concision and structure of the text. We independently designed and fully implemented the numerical algorithm before making extensive use of ChatGPT-Astra to improve its accuracy and computational efficiency. The authors reviewed and verified all scientific content, factual claims and references, and take full responsibility for the research and the final manuscript. This work has been supported by STFC consolidated grants ST/P000673/1 and ST/X001113/1, and the STFC DiRAC HPC grants ST/P002307/1, ST/R002452/1 and ST/R00689X/1. J.F., P.S. and B.Z. are supported by STFC grant ST/X508287/1. S.A.S. was supported by a Harding Distinguished Postgraduate Scholarship. This work was supported by the Kavli Institute for Cosmological Physics at the University of Chicago, and the Kavli Foundation. This work was supported by the HERMES project, funded by the France 2030 programme through the IdEx Université Paris Cité (ANR-18-IDEX-0001).

\appendix

\section{Power counting of the Open EFT of Inflation}\label{app:powercounting}

In this Appendix, we develop a local power counting to organize the cubic operators in Eq.~\eqref{eq:canonormcub}. While useful to gain intuition about the radiative stability of the Open EFToI, it essentially follows from flat-space considerations and concerns fluctuations over time intervals short compared with the variation of the background coefficients. Consequently, it can be distinct from the late-time scaling of cosmological correlators.

A power counting assigns scaling weights to momenta, frequencies, fields, and couplings around a specified quadratic theory. It tells us which interactions become less important as we probe longer wavelengths, assuming their dimensionless coefficients are comparable at the scale where the EFT is defined \cite{Polchinski:1992ed}. Here we use it to compare the derivatives and the numbers of retarded and advanced fields appearing in the cubic operators. We first determine the scaling of the quadratic response and fluctuations, because the scaling weight of a cubic operator depends on the weights assigned to both fields. The resulting hierarchy is a guide to the local EFT; by itself it neither establishes radiative stability nor fixes the relative amplitudes of the inflationary bispectra.

In physical coordinates, Eq.~\eqref{eq:quadratic_open_efti_section_two} becomes
\begin{align}
 S_{\mathrm{eff}}^{(2)} =\int\mathrm{d}t\,\mathrm{d}^3x\,
 \left[\dot\pi_r\dot\pi_a-c_s^2\partial_i\pi_r\partial_i\pi_a
 -\gamma\dot\pi_r\pi_a+i\beta_1\pi_a^2\right].
 \label{eq:pc_local_quadratic}
\end{align}
In frequency space, the retarded kernel controlling the deterministic evolution and the corresponding retarded Green's function are
\begin{align}
 K_R(\omega,k)=-\omega^2+c_s^2k^2-i\gamma\omega,
 \qquad
 G_R(\omega,k)=\frac{1}{K_R(\omega,k)}.
\end{align}
To describe fluctuations, we introduce the statistical and spectral correlators,
\begin{align}
 F(x,y)&\equiv\frac12\langle\{\pi(x),\pi(y)\}\rangle,
 &
 \rho(x,y)&\equiv i\langle[\pi(x),\pi(y)]\rangle,
\end{align}
whose Fourier transforms are denoted by $F(\omega,k)$ and $\rho(\omega,k)$. The first measures the symmetrized fluctuations, whereas the second is related to the retarded response by $\rho\propto\operatorname{Im}G_R$, up to the convention for its sign and normalization. For fluctuations sourced by the local white-noise term in Eq.~\eqref{eq:pc_local_quadratic}, they take the schematic form
\begin{align}
 F(\omega,k)&\propto\frac{\beta_1}{|K_R(\omega,k)|^2},
 &
 \rho(\omega,k)&\propto\frac{\gamma\omega}{|K_R(\omega,k)|^2}.
 \label{eq:pc_spectral_statistical}
\end{align}
Their ratio compares the size of statistical fluctuations with the spectral response at a given frequency:
\begin{align}
 \frac{F(\omega,k)}{\rho(\omega,k)}
 \propto\frac{\beta_1}{\gamma\omega}.
 \label{eq:pc_statistical_spectral_ratio}
\end{align}
Its frequency dependence will fix the relative scaling of $\pi_r$ and $\pi_a$:
\begin{align}\label{eq:diff}
 [\pi_r] - [\pi_a] = \left[ \frac{\langle \langle \pi_r \pi_r \rangle \rangle}{\langle \langle \pi_r \pi_a \rangle \rangle}\right]  \propto \left[ \frac{F(\omega,k)}{\rho(\omega,k)}\right]\,
\end{align}
where $\langle \langle \cdots \rangle \rangle$ is the Schwinger-Keldysh path integral estimate.
This relation does not assume thermal equilibrium: a KMS condition would impose an additional relation between $\gamma$, $\beta_1$, and the temperature. It describes the noise-sourced contribution to $F$ and does not include a separately specified vacuum or initial-state contribution.

Let $[k]=1$ and $[\omega]=z$ denote scaling weights. The retarded kernel admits two dynamical regimes. At frequencies large compared with the damping rate, $\omega\gg\gamma$, its leading balance is $\omega^2\sim c_s^2k^2$, giving $z=1$. At frequencies small compared with the damping rate, $\omega\ll\gamma$, the leading balance is instead $\gamma\omega\sim c_s^2k^2$, giving $z=2$. These statements determine how frequency scales with momentum; they do not yet determine how either field scales. 

We determine the field weights by requiring the leading quadratic term to have the same weight as the integration measure, $[\mathrm{d}t\,\mathrm{d}^3x]=-(3+z)$. For $z=1$, the term $\dot\pi_r\dot\pi_a$ gives
\begin{align}
 [\pi_r]+[\pi_a]+2=4,
 \qquad\text{hence}\qquad
 [\pi_r]+[\pi_a]=2.
\end{align}
For $z=2$, the first-order time derivative gives
\begin{align}
 [\pi_r]+[\pi_a]+2=5,
 \qquad\text{hence}\qquad
 [\pi_r]+[\pi_a]=3.
\end{align}
An operator proportional to $\mathcal{O}(\pi_r \pi_a)$ only fixes the sum of the two field weights. To fix their difference, we use the noise-sourced correlators in Eq.~\eqref{eq:pc_statistical_spectral_ratio}. Their Fourier transforms carry the same measure factor, so $[F/\rho]=[\pi_r]-[\pi_a]$ as shown in \Eq{eq:diff}. Assigning zero scaling weight to $\beta_1/\gamma$, Eq.~\eqref{eq:pc_statistical_spectral_ratio} gives
\begin{align}
 [\pi_a]-[\pi_r]=z.
\end{align}
The two conditions together yield
\begin{align}
 \begin{array}{c|c|c|c}
 & [\pi_r]&[\pi_a]&[\pi_a]-[\pi_r]\\ \hline
 z=1&\frac12&\frac32&1\\
 z=2&\frac12&\frac52&2
 \end{array}.
 \label{eq:pc_field_weights}
\end{align}
These assignments describe the local theory with white noise as the statistical source under consideration. In particular, the $z=1$ assignment should not be applied unchanged to a regime whose fluctuations are dominated by a separately specified vacuum contribution.

The difference $[\pi_a]-[\pi_r]$ matters when comparing cubic operators. At fixed derivative structure, replacing one $\pi_r$ by one $\pi_a$ raises the weight of the operator by $z$ and lowers the weight of its coupling by the same amount. Thus operators with more advanced fields tend to be more irrelevant in the infrared when their other features are held fixed. This is known as the semiclassical expansion of the Schwinger-Keldysh EFT \cite{Radovskaya:2020lns}. In the actual cubic basis, however, operators also contain different numbers of spatial and temporal derivatives. Both features must be counted before drawing a comparison.

For a cubic operator with $n_r$ retarded and $n_a$ advanced fields, $n_s$ spatial and $n_t$ temporal derivatives, the scaling weight of its complete coefficient is
\begin{align}
 [g_{n_r,n_a;n_s,n_t}]
 =3+z-n_r[\pi_r]-n_a[\pi_a]-n_s-zn_t,
 \qquad n_r+n_a=3.
 \label{eq:pc_cubic_general}
\end{align}
A negative weight denotes an irrelevant perturbation of the corresponding Gaussian scaling theory. Table~\ref{tab:pc_cubic_weights} applies this formula to each operator in Eq.~\eqref{eq:canonormcub}, after converting conformal-time primes and powers of $a$ to physical derivatives. 

\begin{table}[ht]
\centering
\small
\begin{tabular}{@{}lcc@{}}
\hline
Cubic operator & $[g]_{z=1}$ & $[g]_{z=2}$\\
\hline
\multicolumn{3}{@{}l}{\(\mathcal{O}(\pi_r^2\pi_a)\): nonlinear response}\\[2pt]
$\dot\pi_r^2\dot\pi_a$                              & $-\frac32$ & $-\frac92$\\
$(\partial_i\pi_r)^2\dot\pi_a$                     & $-\frac32$ & $-\frac52$\\
$\dot\pi_r\partial_i\pi_r\partial_i\pi_a$         & $-\frac32$ & $-\frac52$\\
$\dot\pi_r^2\pi_a$                                 & $\textcolor{red}{-\frac12}$ & $-\frac52$\\
$(\partial_i\pi_r)^2\pi_a$                        & $\textcolor{red}{-\frac12}$ & $\textcolor{red}{-\frac12}$\\[4pt]
\hline
\multicolumn{3}{@{}l}{\(\mathcal{O}(\pi_r\pi_a^2)\): multiplicative noise}\\[2pt]
$\dot\pi_r\dot\pi_a\pi_a$                          & $-\frac32$ & $-\frac92$\\
$\partial_i\pi_r\partial_i\pi_a\pi_a$             & $-\frac32$ & $-\frac52$\\
$\dot\pi_r\dot\pi_a^2$                             & $-\frac52$ & $-\frac{13}{2}$\\
$\partial_i\pi_r\partial_i\pi_a\dot\pi_a$         & $-\frac52$ & $-\frac92$\\
$\dot\pi_r\pi_a^2$                                 & $\textcolor{red}{-\frac12}$ & $-\frac52$\\
$\dot\pi_r(\partial_i\pi_a)^2$                     & $-\frac52$ & $-\frac92$\\[4pt]
\hline
\multicolumn{3}{@{}l}{\(\mathcal{O}(\pi_a^3)\): non-Gaussian noise}\\[2pt]
$\pi_a^3$                                         & $\textcolor{red}{-\frac12}$ & $-\frac52$\\
$\dot\pi_a^2\pi_a$                                 & $-\frac52$ & $-\frac{13}{2}$\\
$(\partial_i\pi_a)^2\pi_a$                        & $-\frac52$ & $-\frac92$\\
$(\partial_i\pi_a)^2\dot\pi_a$                    & $-\frac72$ & $-\frac{13}{2}$\\
$\dot\pi_a^3$                                     & $-\frac72$ & $-\frac{17}{2}$\\
\hline
\end{tabular}
\caption{Scaling weights of the complete coefficients of the cubic operators in Eq.~\eqref{eq:canonormcub}. Red entries identify the least irrelevant weight within each dynamical regime. Each listed operator has at most one derivative per field.}
\label{tab:pc_cubic_weights}
\end{table}

The comparison depends on the dynamical regime. For $z=1$, four operators share the least irrelevant weight, $-1/2$, and they occur in all three SK sectors. There is therefore no ordering of the displayed sectors based solely on the number of advanced fields. For $z=2$, the spatial nonlinear-response operator $\pi_a(\partial_i\pi_r)^2$ has weight $-1/2$, while every other displayed cubic operator has weight at most $-5/2$. This separation reflects the greater cost of time derivatives in the overdamped count. It does not allow us to discard the other terms in a nonlinear symmetry completion of the action, or to compare bispectrum amplitudes without specifying their coefficients.

These parametric estimates assume slowly varying coefficients and do not replace the time integrals that determine the bispectrum. The table \ref{tab:pc_cubic_weights} organizes the local EFT, while the ordering of observational signals also depends on the Wilson coefficients, the sourced power spectrum, and the time evolution in the inflationary background. 

\paragraph{Classical vs quantum components in an inflationary universe.}
The local power counting developed above does not account for the cosmological evolution of fluctuations. In an expanding universe, the redshifting of physical momenta introduces an additional subtlety, as the relative importance of classical and quantum fluctuations must be assessed at the time of freeze-out. In the presence of dissipation, freeze-out can occur well inside the Hubble radius, leading to a parametric separation between the characteristic frequency and physical momentum of the fluctuations.

To illustrate how these considerations affect the classical limit, let us first consider the case of a thermal environment \cite{Yu:2026lid}. Applying the heuristic estimates developed in~\cite{Salcedo:2024smn} for the computation of primordial non-Gaussianities, we obtain
\begin{equation}
    \frac{\pi_r}{\pi_a}\sim\frac{\beta_1}{H(H+\gamma)}.
\end{equation}
The dynamical KMS relation establishes that $\beta_1\sim \gamma T$ at large enough temperature \cite{Akyuz:2023lsm} such that
\begin{equation}
    \frac{\pi_{r}}{\pi_{a}}\sim\frac{\gamma T}{H\left(H+\gamma\right)},
\end{equation}
which, at large dissipation, $\gamma\gg H$ gives
\begin{equation}
   \frac{\pi_{r}}{\pi_{a}}\sim\frac{T}{H}\,.
\end{equation}
From the heuristic rules in \cite{Salcedo:2024smn}, we know that the characteristic frequency of inflationary perturbations is $\omega\sim H$. In the large dissipation regime these perturbation freeze deep inside the horizon so we can approximate the characteristic frequency to be the approximate energy scale such that $\omega\sim E\sim H$. This means that the ratio of the classical to quantum components in a thermal environment is given by the inverse of  $\beta E$ where $\beta$ is the inverse temperature of the environment, with such ratio being parametrically small such that:
\begin{equation}
    \frac{\pi_{r}}{\pi_{a}}\sim\left(\beta H\right)^{-1}\gg1.
\end{equation}
 This means that the classical dominance in open systems coupled to a thermal environment where $T\gg\omega$ is also valid in cosmological settings such as warm inflation. This is an EFT derivation of this implicit assumption and justifies $\left(\beta H\right)^{-1}$ as the power counting parameter of an expansion in $\pi_{a}$ powers for such scenarios. 

\paragraph{Classical vs quantum components in dissipative inflation via scalar production.} 
Let us now examine how the hierarchy between classical and quantum fluctuations is realised in the concrete UV model of dissipative inflation via scalar production~\cite{Creminelli:2023aly}.
While the symmetry-breaking scale $\fpi$ is a free parameter in the bottom-up approach of~\cite{Salcedo:2024smn}, its value is determined by the background dynamics in concrete UV models. In the case of dissipative inflation via scalar production, it approximately satisfies the same relation as in the standard EFToI~\cite{Cheung:2007st}, namely
\begin{equation}
    \fpi^{4}=\left(\rho f\right)^{2} \approx \dot{\bar{\phi}}^{2} \sim  \epsilon H^{2}M_{\rm pl}^{2}.
\end{equation}
This can be seen from the second Friedmann equations
\begin{equation}
    \epsilon H^{2}M_{\rm pl}^{2} = \frac{1}{2}\fpi^{4}+\frac{e^{2\pi\xi}}{4\pi^{2}}M^{4},
\end{equation}
which can be rewritten as
\begin{equation}
    \frac{2\epsilon H^{2}M_{\rm pl}^{2}}{\fpi^{4}} = 1+\frac{4}{\pi}\left(\frac{M}{m}\right)^{7}\left(\frac{\gamma H}{m\rho}\right)\,
\end{equation}
The results from the $2$pt $\times$ $3$pt analysis in Sec.~\ref{sec:cmb_bispectrum} show we can drop the second term. The fact that the standard relation between $\fpi$ and $\epsilon$ remains approximately valid reflects a hierarchy of scales in the model of~\cite{Creminelli:2023aly}. The spontaneous breaking of time translations by the rolling inflaton occurs at a much higher scale than the production of scalar particles. As a result, scalar production can induce sizeable dissipation in the dynamics of perturbations while contributing negligibly to the background evolution. Using this relation, the ratio between the classical and quantum components becomes
\begin{equation}
    \frac{\pi_{r}}{\pi_{a}}\sim \left(\epsilon \Delta_{\zeta}^{2}\right)\frac{M_{\rm pl}^{2}}{H^{2}} \sqrt{\frac{H}{\gamma}},
\end{equation}
which implies that for the classical component to dominate the Hubble rate $H$ must be well below the Planck mass $M_{\rm pl}$,
\begin{equation}
    H\ll \sqrt{\epsilon} \Delta_{\zeta} M_{\rm pl}.
\end{equation}
This upper bound on the Hubble rate leaves sufficient room for the hierarchy of scales required in dissipative inflation via scalar production~\cite{Salcedo:2024smn}.

\paragraph{Classical vs quantum component in gravitational open EFTs.} So far, we have focused on concrete scenarios in which dissipative dynamics emerge at scales well below the symmetry-breaking scale of inflation. From a bottom-up EFT perspective, however, such a hierarchy is by no means guaranteed. In particular, how to consistently couple dissipative systems to gravity remains an active area of research~\cite{Salcedo:2025ezu,Christodoulidis:2025ymc,Christodoulidis:2025vxz,Salcedo:2026cqb,Nishii:2026mlo,Christodoulidis:2026psz}. The operator studied in~\cite{Christodoulidis:2025vxz,Salcedo:2026cqb}, for instance, induces dissipation at the same rate in the scalar and tensor sectors, precluding a direct identification with the scalar production scenario of~\cite{Creminelli:2023aly}. It is nevertheless instructive to investigate whether the classical component of scalar perturbations still dominates when dissipation also plays a significant role in the gravitational sector. To this end, we consider the decoupling limit of the influence functional derived in~\cite{Christodoulidis:2025vxz},
\begin{equation}
S_\pi[\pi,\pi_{\rm a}] = M_{\rm pl}^{2}\int \mathrm{d}^4x\, a^3 \theta\, \pi_{a} \left\{ \ddot{\pi}_{r} + \Big[ (3H+\gamma) + \frac{\dot{\theta}}{\theta} \Big] \dot{\pi}_{r} - \frac{\nabla^2 \pi}{a^2} + 3 \frac{1}{\theta} \Big[ \dot{H}^2 - H^2 \dot{\gamma} \Big] \pi \right\} ,
\end{equation}
where
\begin{equation}
\theta \equiv M^2 - H \gamma - \dot{H} = H^2 \left(\epsilon + \frac{\gamma}{H}\right)
\end{equation}
and we have set $c_{s}=1$ for simplicity and we have retained the Planck mass normalization from ~\cite{Christodoulidis:2025vxz}. The symmetry breaking scale is given by
\begin{equation}
    \fpi^{4}= 2H^2 \left(\epsilon + \frac{\gamma}{H}\right) \rightarrow \fpi^{4}=2\epsilon H^{2}M_{\rm pl}^{2}\left(1+\frac{\gamma}{\epsilon H}\right),
\end{equation}
where we have restored $M_{\rm pl}$ in the last step. We can insert this in the large-dissipation heuristic estimate to find
\begin{equation}
    \frac{\pi_{r}}{\pi_{a}}\sim \Delta_{\zeta}^{2}\frac{M_{\rm pl}^{2}}{H^{2}}\sqrt{\frac{\gamma}{H}}\gg1,
\end{equation}
where the hierarchy $H\ll \gamma\ll M_{\rm pl}$ ensures the dominance of the classical component. 

%%%%%%%%%%%%%%%%%%%%%%%%%%%%%%%%%%%%%%%%%%%%%%%%%%%%%%%%%%%%%%%%%%%%%%%%%%%%%%%%%%%%%%%%%%%%%%%%%%%%%%%%%%%%%%%%%%%%

\section{Derivation of the propagators and power spectrum}
\label{app:propagators}

In this appendix, we derive the free contractions used in
Sec.~\ref{subsec:propagators_power_spectrum} directly from the
Schwinger--Keldysh path integral, following Ref.~\cite{Salcedo:2024smn}.
For a complementary derivation based on the Langevin equation, see
Refs.~\cite{Hall:2003zp, LopezNacir:2011kk,Creminelli:2023aly}.
We first show how the causal structure of the propagators enters the
Gaussian integral. We then construct the retarded Green function and
use it to compute both the unequal-time fluctuations required for the
bispectrum and the late-time power spectrum.

\paragraph{Gaussian path integral.}
We start from the quadratic action in
Eq.~\eqref{eq:quadratic_open_efti_section_two}. Integrating by parts
and writing the two fields as a column vector gives
\begin{align}
    S_{\rm eff}^{(2)}
    &=-\frac12\int\mathrm{d}^4x\,
    \boldsymbol{\pi}^{\,T}\widehat{\mathbf D}\boldsymbol{\pi}\,,
    &
    \boldsymbol{\pi}
    &=\begin{pmatrix}\pi_r\\ \pi_a\end{pmatrix},
    &
    \widehat{\mathbf D}
    &=\begin{pmatrix}
        0 & \widehat D_A\\
        \widehat D_R & -2i\widehat D_K
    \end{pmatrix}.
\end{align}
We absorb all powers of the scale factor into the operators, so that
$\mathrm{d}^4x=\mathrm{d}\eta\,\mathrm{d}^3\mathbf{x}$. With this
choice of measure,
\begin{align}
    \widehat D_R
    &=\partial_\eta(a^2\partial_\eta)
      -a^2c_s^2\partial_i^2+a^3\gamma\partial_\eta\,,
    \nonumber\\
    \widehat D_A
    &=\partial_\eta(a^2\partial_\eta)
      -a^2c_s^2\partial_i^2-\partial_\eta(a^3\gamma\,\cdot)\,,
    &
    \widehat D_K&=a^4\beta_1\,.
\end{align}
In particular, $\widehat D_A=\widehat D_R^{\,T}$. The transpose acts
on the entire friction term, so that for constant $\gamma$ the
advanced operator contains the additional term $-3a^2a'\gamma$.

To compute the two-point functions, we introduce a source for each
field, $\mathbf J=(J_r,J_a)^T$, and define
\begin{align}
    \mathcal Z[\mathbf J]
    &=\int\mathcal D\boldsymbol{\pi}\,
    \exp\left[iS_{\rm eff}^{(2)}
    +\int\mathrm{d}^4x\,\mathbf J^T\boldsymbol{\pi}\right].
\end{align}
The path integral includes the initial density matrix and the trace
over the common final field configuration. In particular, at the end
of the contour we integrate over $\pi_r$ while imposing $\pi_a=0$.
With our source convention, the free contractions follow directly
by differentiation,
\begin{align}
    \langle\pi_I(x)\pi_J(y)\rangle
    &=\left.\frac{1}{\mathcal Z[0]}
    \frac{\delta^2\mathcal Z[\mathbf J]}
    {\delta J_I(x)\,\delta J_J(y)}\right|_{\mathbf J=0},
    \qquad I,J\in\{r,a\}\,.
\end{align}

Following the usual Gaussian construction, we shift the integration
variables by a term linear in the sources,
\begin{align}
    \boldsymbol{\pi}(x)
    &=\boldsymbol{\Pi}(x)+(\mathbf C\circ\mathbf J)(x)\,,
    &
    (\mathbf C\circ\mathbf J)(x)
    &\equiv\int\mathrm{d}^4y\,\mathbf C(x,y)\mathbf J(y)\,.
\end{align}
The shift must preserve the contour boundary conditions. In
particular, the shift of $\pi_a$ must vanish at the final time.
We use $\circ$ below to denote integration over any shared
spacetime argument. Since $\widehat{\mathbf D}$ is symmetric under
transposition and integration by parts, the terms linear in
$\boldsymbol{\Pi}$ combine into
\begin{align}
    \boldsymbol{\Pi}^{\,T}\circ
    \bigl(\mathbf 1-i\widehat{\mathbf D}\circ\mathbf C\bigr)
    \circ\mathbf J\,,
\end{align}
where $\mathbf 1(x,y)=\mathbf I_2\,\delta^{(4)}(x-y)$.
Requiring these terms to vanish fixes the kernel of the shift.
The remaining integral over $\boldsymbol{\Pi}$ cancels against
$\mathcal Z[0]$, leaving
\begin{align}
    \frac{\mathcal Z[\mathbf J]}{\mathcal Z[0]}
    &=\exp\left[\frac12\mathbf J^T\circ\mathbf C\circ\mathbf J\right],
    &
    \mathbf C
    &=-i\widehat{\mathbf D}^{-1}
    =\begin{pmatrix}
        G^K & -iG^R\\
        -iG^A & 0
    \end{pmatrix}.
\end{align}
Thus the kernel that completes the square is precisely the matrix
of contractions in Eq.~\eqref{eq:free_SK_contractions}.

\paragraph{Causal boundary conditions.}
The two branches of the contour can be joined at the latest insertion,
where the fields on the two branches coincide. A correlator therefore
vanishes if its latest insertion is the difference field $\pi_a$.
This explains the zero in the $aa$ entry of $\mathbf C$ and fixes
the causal support of the mixed contractions,
\begin{align}
    G^A(x,y)&=0\quad\text{for }\eta_x>\eta_y\,,
    &
    G^R(x,y)&=0\quad\text{for }\eta_x<\eta_y\,.
\end{align}
Moreover, symmetry of the source kernel implies $G^A(x,y)=G^R(y,x)$.
Writing out the three non-trivial components of
$\widehat{\mathbf D}\circ\mathbf C=-i\mathbf 1$ gives
\begin{align}
    \widehat D_R^x G^R(x,y)
    &=\widehat D_A^x G^A(x,y)=\delta^{(4)}(x-y)\,,
    \nonumber\\
    \widehat D_R^x G^K(x,y)
    &=2\widehat D_K^x G^A(x,y)\,.
    \label{eq:appB_green_equations}
\end{align}
The first line determines the response to a localised source.
The second shows how the noise kernel sources the fluctuations.

\paragraph{Retarded and advanced propagators.}
After a spatial Fourier transform, the retarded equation becomes
\begin{align}
    \left[\partial_\eta(a^2\partial_\eta)
    +a^3\gamma\partial_\eta+a^2c_s^2k^2\right]
    G_k^R(\eta,\eta')&=\delta(\eta-\eta')\,.
\end{align}
A discontinuity in $G_k^R$ would generate a derivative of the
delta function. Continuity therefore fixes its value at coincidence,
while integrating across the source fixes its first derivative,
\begin{align}
    G_k^R(\eta',\eta')&=0\,,
    &
    \left.\partial_\eta G_k^R(\eta,\eta')\right|_{\eta=\eta^{\prime+}}
    &=\frac{1}{a^2(\eta')}\,.
    \label{eq:coincident_retarded}
\end{align}
Let $f_k$ be a complex solution of the homogeneous equation such
that $f_k$ and $f_k^*$ are linearly independent. The imaginary part
of $f_k(\eta)f_k^*(\eta')$ vanishes at coincidence, so we can
satisfy both conditions in Eq.~\eqref{eq:coincident_retarded}
by writing
\begin{align}
    G_k^R(\eta,\eta')
    &=\frac{\operatorname{Im}[f_k(\eta)f_k^*(\eta')]}
    {a^2(\eta')\operatorname{Im}[f_k'(\eta')f_k^*(\eta')]}
    \,\theta(\eta-\eta')\,.
    \label{eq:appB_mode_response}
\end{align}
The denominator is proportional to the Wronskian evaluated at the
source time. Any overall normalisation of $f_k$ cancels in the ratio.

At leading order in slow roll, we take $a=-1/(H\eta)$ and treat
$H$, $c_s$, $\gamma$ and $\beta_1$ as constants. Introducing
$z=-c_sk\eta$, $z'=-c_sk\eta'$ and $\nu=3/2+\gamma/(2H)$, the
homogeneous equation reduces to
\begin{align}
    \left[\partial_z^2+\frac{1-2\nu}{z}\partial_z+1\right]f_k&=0\,.
\end{align}
We may therefore choose $f_k=z^\nu[J_\nu(z)+iY_\nu(z)]$.
Using $J_\nu Y_\nu'-J_\nu'Y_\nu=2/(\pi z)$, where the primes here
denote derivatives with respect to $z$, Eq.~\eqref{eq:appB_mode_response}
becomes
\begin{align}
    G_k^R(\eta,\eta')
    &=\frac{\pi H^2}{2c_s^3k^3}
    z^\nu (z')^{3-\nu}
    \left[J_\nu(z)Y_\nu(z')-Y_\nu(z)J_\nu(z')\right]
    \theta(\eta-\eta')\,.
    \label{eq:retarded_full}
\end{align}
As $z\to0$, $z^\nu J_\nu(z)$ vanishes while
$z^\nu Y_\nu(z)\to-2^\nu\Gamma(\nu)/\pi$, recovering the boundary
propagator in Eq.~\eqref{eq:retardedbdy}. Exchanging the two times
in Eq.~\eqref{eq:retarded_full} gives the advanced propagator.
Its derivative at coincidence is taken from the opposite side,
\begin{align}
    G_k^A(\eta',\eta')&=0\,,
    &
    \left.\partial_\eta G_k^A(\eta,\eta')\right|_{\eta=\eta^{\prime-}}
    &=-\frac{1}{a^2(\eta')}\,.
\end{align}

\paragraph{Keldysh propagator.}
We can now solve the second line of Eq.~\eqref{eq:appB_green_equations}
by applying the retarded Green function,
\begin{align}
    G^K&=G^K_{\rm in}+2G^R\circ\widehat D_K\circ G^A\,.
\end{align}
Here $G^K_{\rm in}$ propagates the initial fluctuations and solves
the homogeneous equation in each argument. As in the main text, we
assume that this contribution is negligible compared with the
fluctuations sourced by the environment. A noise fluctuation can
contribute to the correlator only if it precedes both insertions.
Using $G_k^A(\eta',\eta_2)=G_k^R(\eta_2,\eta')$ therefore gives
\begin{align}
    G_k^K(\eta_1,\eta_2)
    &=2\beta_1\int_{-\infty}^{\min(\eta_1,\eta_2)}
    \mathrm{d}\eta'\,a^4(\eta')\,
    G_k^R(\eta_1,\eta')G_k^R(\eta_2,\eta')\,.
    \label{eq:Keldysh_general_integral}
\end{align}
This form makes the symmetry under $\eta_1\leftrightarrow\eta_2$
manifest.

For the bispectrum, only one external time is taken to the
late-time boundary. Setting $\eta_1=0$ and $\eta_2=\eta<0$ gives
Eq.~\eqref{eq:Keldyshbdy}. Substituting Eqs.~\eqref{eq:retardedbdy}
and~\eqref{eq:retarded_full} and changing variables to $u=-c_sk\eta'$
then yields
\begin{align}
    G_k^K(0,\eta)
    &=\frac{2^{\nu-1}\pi\beta_1\Gamma(\nu)}{c_s^3k^3}\,z^\nu
    \int_z^\infty\mathrm{d}u\,u^{2-2\nu}J_\nu(u)
    \left[J_\nu(z)Y_\nu(u)-Y_\nu(z)J_\nu(u)\right].
    \label{eq:Keldysh_boundary_Bessel}
\end{align}
Separating the coefficients of $J_\nu(z)$ and $-Y_\nu(z)$
identifies the two integrals $B_\nu^{(1)}(z)$ and $A_\nu^{(1)}(z)$,
respectively, in Eq.~\eqref{eq:RRK_AB_integrals}. This gives the
representation used for the frequency decomposition in
Eq.~\eqref{eq:RRK_Keldysh_AB}.

\paragraph{Late-time power spectrum.}
For the power spectrum, we can take both external times to zero
directly in Eq.~\eqref{eq:Keldysh_general_integral}. Each retarded
propagator then reduces to Eq.~\eqref{eq:retardedbdy}. With the
same change of variables, $a(\eta')=c_sk/(Hu)$ and
$\mathrm{d}\eta'=-\mathrm{d}u/(c_sk)$, we obtain
\begin{align}
    G_k^K(0,0)
    &=\frac{2\beta_1}{c_s^3k^3}\,4^{\nu-1}\Gamma^2(\nu)
    \int_0^\infty\mathrm{d}u\,u^{2-2\nu}J_\nu^2(u)\,.
\end{align}
The integrand scales as $u^2$ near the origin and has an envelope
proportional to $u^{1-2\nu}$ at large $u$. The integral thus
converges for $\nu>1$, which includes the entire dissipative regime.
The Weber--Schafheitlin integral gives
\begin{align}
    \int_0^\infty\mathrm{d}u\,u^{2-2\nu}J_\nu^2(u)
    &=\frac{\Gamma(\nu-1)}
    {4\,\Gamma(\nu-\tfrac12)\Gamma(2\nu-\tfrac12)}\,.
\end{align}
Finally, using $\zeta=-H\pi_r/f_\pi^2$ and the normalisation of
Eq.~\eqref{eq:Pzeta}, we recover
\begin{align}
    A_s^{\rm th}
    &=\frac{P_\zeta}{2\pi^2}
    =\frac{H^2k^3}{2\pi^2 f_\pi^4}G_k^K(0,0)
    =\frac{\beta_1H^2}{2\pi^2c_s^3f_\pi^4}\,
    \mathcal G\left(\frac{\gamma}{H}\right).
\end{align}
All dependence on $k$ cancels, as expected for constant background
and EFT coefficients at this order in slow roll.

%%%%%%%%%%%%%%%%%%%%%%%%%%%%%%%%%%%%%%%%%%%%%%%%%%%%%%%%%%%%%%%%%%%%%%%%%%%%%%%%%%%%%%%%%%%%%%%%%%%%%%%%%%%%%%%%%%%%%

\section{Unitary limit of the Open EFT of Inflation}\label{app:unitary}

The unitary limit of an open system allows to verify the in-in calculations with results of other formalisms such as the wavefunction approach. In this appendix, we explain what limit one should take to recover the closed theory propagators. As illustrated in Sec.~\ref{subsec:feynman_bispectrum}, the perturbative computation of the bispectrum relies on the retarded and Keldysh propagators. Recovering their closed-system expressions is therefore a necessary first step towards verifying that the standard inflationary bispectrum is reproduced in the unitary limit. We start by considering the flat space case, where scale invariance does not play a pivotal role. There, we introduce an $+i\epsilon$ prescription, which we then apply to a de Sitter background in the second half of this appendix. 

\subsection{The role of the $+i\epsilon$ prescription}

The $+i\epsilon$ prescription in flat space QFT is used to implement the appropriate boundary conditions for the Feynman propagator
\begin{equation}
    \frac{1}{p^{2}-m^{2}}\rightarrow \frac{1}{p^{2}-m^{2}+i\epsilon},
\end{equation}
such that the residue of the (negative) positive energy pole is taken when the propagator is evaluated for (negative) positive time differences. This prescriptions allows to reproduce the form of the time ordered two-point function of field given by canonical quantization. In this short discussion, the $+i\epsilon$ prescription is used as a computational tool to reproduce results from canonical quantization without mentioning canonical quantization of the closed theory. We present $+i\epsilon$ prescriptions for the Schwinger-Keldysh formalism for a massless scalar field in half-Minkowski and in the flat patch of the de Sitter spacetime. We introduce a dimensionful $\epsilon$ parameter that appears in the equations of motion and Green's equation that define the retarded and the Keldysh propagator:
\begin{align}
    \hat{\mathcal{D}}_{R}^{\epsilon}\left(t\right)G^{R}_{k}\left(t,t';\epsilon\right)&=\delta\left(t-t'\right),\\
    \hat{\mathcal{D}}_{R}^{\epsilon}\left(t\right)G^{K}_{k}\left(t',t;\epsilon\right)&=2\beta\left(\bfk\right)G_{k}^{R}\left(t,t';\epsilon\right).
\end{align}
We compute the finite $\epsilon$ propagators. Only at the end of each calculation we take the $\epsilon\to0$ limit, reproducing the retarded and Keldysh propagator that we expect from placing a unitary theory in an in-in contour. Therefore, this $+i\epsilon$ prescription presented here are a way to smoothly take the limit from a dissipative theory to a unitary theory on an in-in contour. As we will see, the $+i\epsilon$ prescribes a concrete limit between the noise kernels $\beta\left(\bfk\right)$ of each scenario and the strength of the dissipation $\gamma$, such that both of them vanish as $\epsilon\to0$ but their ratio stays fixed:
\begin{equation}\label{eq:FDR_epsilon}
    \lim_{\epsilon\to0}\frac{\beta\left(\bfk\right)}{\gamma} = c_{s}k \,.
\end{equation}
This is a reflection of the fluctuation-dissipation relation. Finally, before we proceed, it is important to clarify the difference with respect to other smooth limits from dissipative theories to unitary theories. The approach taken in this work assumes locality in time for finite $\epsilon$ and is does not have thermal distribution for the environments $\beta\left(\bfk\right)$. This can be seen from the fact that the relation between \eqref{eq:FDR_epsilon} does not correspond to the Boltzmann distribution expected from the dynamical KMS relation \cite{Akyuz:2023lsm}. There, the locality in time is only guaranteed if $\beta\omega\ll1$, while the the whole limit is explicitly local in space. In the prescription discussed in this appendix the thermality from \cite{Akyuz:2023lsm} is dropped and  as a result the manifest locality in space is absent. As mentioned below the absence of manifest locality resides in trying to write a noise kernel with the momentum dependent profile \eqref{eq:FDR_epsilon} in the influence functional:
\begin{equation}
    \beta\left(\bfk\right)=c_{s}k\epsilon \rightarrow S_{\rm eff}^{\left(2\right)}=i\epsilon\int \phi_a\sqrt{-\nabla^{2}}\phi_a \,.
\end{equation}

\subsection{Minkowski spacetime}

Consider the equation of motion for a massless field in Minkowski subject to dissipation, in this case given by the parameter $\epsilon$
    \begin{equation}
        \Ddot{\phi}+2\epsilon\dot{\phi}+c_{s}^{2}\bfk^{2}\phi=0\,.
    \end{equation}
    The mode functions of the Bunch-Davies vacuum are given by
    \begin{equation}
        \phi_{\bfk}\left(t\right)=e^{-(\epsilon+i\sqrt{c_{s}^{2}k^{2}-\epsilon^{2}}) t}.
    \end{equation}
    The equation of motion for the retarded propagator then writes
    \begin{equation}
        \Ddot{G}_{R}(t,t')+2\epsilon\dot{G}_{R}(t,t')+\bfk^{2}G_{R}(t,t')=\delta(t-t'),
    \end{equation}
    where the retarded boundary conditions $G_{R}\left(t\leq t'\right)=0$ fix
    \begin{equation}
        G_{R}(t,t')=\frac{e^{-\epsilon(t-t')}}{\sqrt{c_{s}^{2}k^{2}-\epsilon^{2}}}\text{sin}\left[\sqrt{c_{s}^{2}k^{2}-\epsilon^{2}}\left(t-t'\right)\right]\theta(t-t').
    \end{equation}
    While the retarded propagator is entirely determined by the dissipative equation of motion and the retarded boundary conditions, reconstructing the Keldysh propagator also requires specifying the fluctuations of the system. To this end, we supplement the dissipative dynamics with a stochastic source $\xi$, whose amplitude will be fixed by requiring that we recover the vacuum fluctuations in the limit $\epsilon\to0$. The infinitesimal dissipation $\epsilon>0$ exponentially suppresses contributions from the distant past, ensuring the convergence of the time integrals. We therefore consider the Langevin equation
\begin{equation}
    \ddot{\phi}+2\epsilon\dot{\phi}+c_s^2\bfk^{2}\phi=\xi\,,
    \qquad
    \langle \xi_{\bfk}(t)\xi_{\bfk'}(t')\rangle
    =2\beta(\bfk)\delta(t-t')(2\pi)^{3}\delta(\bfk+\bfk').
\end{equation}
Solving this equation in terms of the retarded propagator and averaging over noise realisations yields
    \begin{equation}
       \frac{1}{2} \langle \left\{\phi(t_{1}),\phi(t_{2}) \right\}\rangle'=2\beta\left(\bfk\right)\int_{-\infty}^{\text{min}\left(t_{1},t_{2}\right)}dt'\,G_{R}(t_{1},t')G_{R}(t_{2},t'),
    \end{equation}
    we are going to consider the case $t_{1}>t_{2}$. This leaves:
    \begin{align}
        \frac{1}{2} \langle \left\{\phi(t_{1}),\phi(t_{2}) \right\}\rangle'=\beta\left(\bfk\right) e^{-\epsilon (t_{1}-t_{2})}\left\{-\frac{ \sin \left[\sqrt{c_{s}^{2}k^{2}-\epsilon^{2}} \left(t_{1}-t_{2}\right)\right]}{2 c^{2}_{s}k^{2} \sqrt{c_{s}^{2}k^{2}-\epsilon^{2}}}+\frac{ \cos \left[\sqrt{c_{s}^{2}k^{2}-\epsilon^{2}} \left(t_{1}-t_{2}\right)\right]}{2 \epsilon c^{2}_{s}k^{2}}\right\},
    \end{align}
    now we take the $\epsilon\to0^{+}$ limit to find:
    \begin{equation}
      \frac{1}{2}  \langle \left\{\phi(t_{1}),\phi(t_{2}) \right\}\rangle'=\frac{\beta\left(\bfk\right)}{2\epsilon c^{2}_{s}k^{2}}\cos \left[c_{s}k \left(t_{1}-t_{2}\right)\right]+\mathcal{O}\left(\beta\right).
    \end{equation}
    This recovers the expected Keldysh propagator. However, having a theory with a very small dissipation and not a similarly small noise goes against the fluctuation-dissipation relation. Therefore, as $\epsilon\to0^{+}$, we should also expect for the noise amplitude to become smaller and smaller, such that $\beta\to0^{+}$. If we consider the limit $\epsilon,\beta\to0^{+}$ to be that for the unitary theory then the power spectrum predicted in such limit must match the predicted power spectrum by the unitary theory:
    \begin{equation}
      \frac{1}{2}  \langle \left\{\phi(t_{1}),\phi(t_{2}) \right\}\rangle'=\frac{\beta\left(\bfk\right)}{2\epsilon c^{2}_{s}k^{2}}=\frac{1}{2c_{s}k}\rightarrow \beta\left(\bfk\right)=\epsilon c_{s}k.
    \end{equation}
    This means that $\beta=\epsilon c_{s}\sqrt{-\nabla^{2}}$. This reflects the nuanced of the locality of the unitary theory in the language of influence functionals. Upon performing this power spectrum matching we can compute the full Keldysh propagator and find that it matches the flat space result:
    \begin{equation}
      \frac{1}{2}  \langle\left\{\phi(t_{1}),\phi(t_{2}) \right\}\rangle'=\frac{\cos \left[c_{s}k \left(t_{1}-t_{2}\right)\right]}{2c_{s}k}.
    \end{equation}
    
    \subsection{de Sitter spacetime}

    We now extend the previous derivation to de Sitter space. A crucial difference is that we assign $\epsilon$ the same scaling dimension as a comoving momentum under dilatations. This distinguishes the infinitesimal dissipation introduced here from the physical dissipation rate appearing in the Open EFToI~\cite{Salcedo:2024smn}. With this prescription, the scale-invariant equation of motion reads
    \begin{equation}
        \pi''-\frac{2}{\eta}\left(1-\epsilon\eta\right)\pi'+c_{s}^{2}\bfk^{2}\pi=a^{2}\left(\eta\right)\xi_{\bfk}\left(\eta\right).
    \end{equation}
    In this case, the Bunch-Davies mode functions are
    \begin{equation}
        \pi\propto e^{-\epsilon\eta}(1-ic_{s}k\eta)e^{ic_{s}k\eta}.
    \end{equation}
    The retarded propagator has to satisfy
    \begin{equation}
       G_{R}''(\eta,\eta')-\frac{2}{\eta}\left(1-\epsilon\eta\right)G'_{R}(\eta,\eta')+c_{s}^{2}\bfk^{2}G_{R}(\eta,\eta')=H^{2}\eta^{2}\delta(\eta-\eta'),
    \end{equation}
    with retarded boundary conditions, such that
    \begin{equation}
        G_{R}(\eta,\eta')=\frac{H^{2}e^{-\epsilon(\eta-\eta')}}{c^{3}_{s}k^{3}}\text{Im}\left[e^{ic_{s}k\left(\eta_{1}-\eta_{2}\right)}\left(1-ic_{s}k\eta_{1}\right)\left(1+ic_{s}k\eta_{2}\right)\right]\theta\left(\eta-\eta'\right).
    \end{equation}

    The Keldysh propagator can be computed using the same approach as before. We introduce the same form for the noise as that introduced for the flat space example, but accounting for scale invariance, such that
    \begin{equation}
        \langle\xi_{\bfk}\left(\eta\right)\xi_{\bfk'}\left(\eta'\right)\rangle=\frac{2\epsilon c_{s}k}{a^{4}\left(\eta\right)}\delta(\eta-\eta')\left(2\pi\right)^{3}\delta\left(\bfk+\bfk'\right),
    \end{equation}
    leaving a time integral of the form
    \begin{align}
        \ex{\pi_r(t_{1})\pi_r(t_{2})}=&2\epsilon c_{s}k\int_{-\infty}^{\text{min}\left[\{\eta_{1},\eta_{2}\}\right]}\frac{d\eta}{H^{2}\eta^{2}}\,G_{R}(\eta_{1},\eta)G_{R}(\eta_{2},\eta).
    \end{align}
    Performing the integral and expanding in $\epsilon$, we obtain
    \begin{align}
        \lim_{\epsilon\to0^{+}}\ex{\pi_r(t_{1})\pi_r(t_{2})}&=\frac{H^{2}}{2c_{s}^{3}k^{3}}\text{Re}\left[e^{ic_{s}k\left(\eta_{1}-\eta_{2}\right)}\left(1-ic_{s}k\eta_{1}\right)\left(1+ic_{s}k\eta_{2}\right)\right]\nonumber\\
        &=\frac{1}{2}\langle\{\hat{\pi}(\eta_{1}),\hat{\pi}(\eta_{2})\}\rangle,
    \end{align}

    which matches the results from the closed theory of a massless field in de Sitter on an in-in contour.
%%%%%%%%%%%%%%%%%%%%%%%%%%%%%%%%%%%%%%%%%%%%%%%%%%%%%%%%%%%%%%%%%%%%%%%%%%%%%%%%%%%%%%%%%%%%%%%%%%%%%%%%%%%%%%%%%%%%%

\section{$\fnl$ in the Open EFToI}\label{app:fnl}

The predicted amplitude of each bispectrum vertex set which one is the dominant contribution to the overall signal. This work also differs from previous CMB bispectrum studies in that we work in a framework where \cite{Salcedo:2024smn} provides simultaneously the prediction of the overall amplitude and shape in terms of the same parameters. In this section of the appendix, we present a systematic approach to the computation of the predicted amplitude $\fnl^{a}$ associated to each individual vertex. We start by introducing reduced parametric forms for the retarded and Keldysh propagators. We then list all the integrals associated with each individual vertex in \eqref{eq:canonormcub}. Finally, we estimate the overall dependence of each amplitude on the dissipation $\gamma$ and compare it with the numerical results in Sec.~\ref{sec:comput}. 

\subsection{Reparametrization of propagators}

We start by the retarded propagator \eqref{eq:retardedbdy}, we definite the function $R_{\nu}\left(z\right)$
\begin{equation}\label{eq:R_nu_def}
    G_{k}^{R}(0,\eta)=2^{\nu-1}\times\frac{H^{2}}{k^{3}}\times \Gamma\left(\nu\right)z^{3-\nu}J_{\nu}\left(z\right)=2^{\nu-1}\times\frac{H^{2}}{c_{s}^{3}k^{3}}\times \Gamma\left(\nu\right)R_{\nu}\left(z\right),
\end{equation}
such that it contains all the explicit dependence on $z=-c_{s}k\eta$. The Keldysh propagator \eqref{eq:Keldyshbdy} can be simplified in a similar manner by considering the relation to the power spectrum amplitude $P_{\zeta}$:
\begin{equation}
    G_{k}^{K}\left(0,0\right)=\frac{\fpi^{4}}{H^{2}}\frac{P_{\zeta}}{k^{3}},
\end{equation}
so any $z$ dependence can be summed into a function $g_{\nu}\left(z\right)$ that is multiplied by the value of the Keldysh propagator as $z\to0^{+}$. It follows that the Keldysh propagator can be re-expressed as
\begin{equation}
    G_{k}^{K}\left(0,\eta\right)=\frac{\fpi^{4}}{H^{2}}\frac{P_{\zeta}}{k^{3}}g_{\nu}\left(z\right).
\end{equation}
This reparametrization of the propagators also means that time derivatives take compact form:
\begin{align}
    \partial_{\eta}G_{k}^{R}(0,\eta)&= -2^{\nu-1}\times\frac{H^{2}}{c_{s}^{2}k^{2}}\times \Gamma\left(\nu\right)R'_{\nu}\left(z\right)\,, \\
    \partial_{\eta}G_{k}^{K}(0,\eta)&= -\frac{c_{s}\fpi^{4}}{H^{2}}\frac{P_{\zeta}}{k^{2}}g'_{\nu}\left(z\right).
\end{align}

\subsection{Taxonomy of amplitude of dissipative bispectra}

Equipped with the reparametrization of the propagators discussed above we write down the associated integrals to the predicted amplitude for each operator in the cubic action \eqref{eq:canonormcub}. In particular, we will be able to see that all of them take the form:
\begin{equation}
    \fnl^{a}=c\times \lambda\left(c_{s}\right)\mathcal{F}\left(\frac{\gamma}{H}\right),
\end{equation}
where the dependence on the speed of sound $\lambda\left(c_{s}\right)$ will be at most a power law. It is important to discuss the kinematic configuration we find when we consider the equilateral configuration. The length of all momenta is the same, forming an equilateral triangle so the inner product between different vector is always the same:
\begin{equation}
    k_{a}=k\rightarrow \bfk_{a}\cdot\bfk_{b}\Big|_{a \neq b}= -\frac{1}{2}k^{2}.
\end{equation}

Besides this kinematic configuration is also important to consider an overall factor coming from the conversion between $\pi_{c}$ and the scalar curvature perturbation $\zeta$. This is because $\fnl$ is given by the amplitude of the latter's bispectrum but we write down the integrals in terms of the Feynman rules of the former. The relation between $\pi_{c}$ and $\zeta$ together with $\fnl$ definition imply at leading order
\begin{equation}
    \fnl=\frac{5}{18}\frac{k^{6}B_{\zeta}(k,k,k)}{P_{\zeta}^{2}}=-\frac{5}{18}\frac{k^{6}}{P_{\zeta}^{2}}\frac{H^{3}}{\fpi^{6}}\langle\pi_{c}^{3}\rangle'\Big|_{\rm eq}.
\end{equation}

We will start by considering purely advanced interactions, those in the last line of \eqref{eq:canonormcub}, as they will serve to illustrate some behaviours that we will find in more convoluted integrals later. We will then move on to single, those in the third and fourth lines of \eqref{eq:canonormcub}, and double Keldysh integrals in the first two lines of \eqref{eq:canonormcub}. In the next section we will compute heuristic estimates of the evolution of each of the bispectrum amplitudes using the same rules as those in \cite{Salcedo:2024smn}, in particular, we will make the dependence on $\beta_{1}$ explicit. Therefore, we will need to rewrite $P_{\zeta}$ in terms of $\beta_{1}$, which is expression \eqref{eq:Pzeta}. Finally, each of these vertices describe different physics, and are related to other orders in the influence functional via the non-linearly realised symmetries. This means that while some coefficients are independent for the bispectrum, they are related to vertices that generate higher order correlators, such as the trispectrum, which while less explored than the bispectrum, it has also been studied in other inflation scenarios \cite{Smith:2015uia,Philcox:2025bvj,Philcox:2025lrr,Philcox:2025wts,Tucci:2026wzg}.

\subsubsection{With three retarded propagators}

Consider the last line in \eqref{eq:canonormcub}, we find five different vertices:
\begin{equation}
    S^{\left(3\right)}_{\rm eff}\supset\frac{1}{\fpi^{2}}\int \dd^{4}x\,\left[\delta_1 a^4 \pia^3 + (\delta_5- \delta_2) a^2 \pia^{\prime2} \pia  + \delta_2 a^2 (\partial_i \pia)^2 \pia - \delta_4 a  (\partial_i \pia)^2 \pi'_a + (\delta_4-\delta_6) a \pia^{\prime3}\right].
\end{equation}
Let us illustrate the calculation with the $\pia^{3}$ operator. Using the
parametrization of the retarded propagator in Eq.~\eqref{eq:R_nu_def},
its contribution to the equilateral bispectrum reads
\begin{align}
    \langle\pi_{c}^{3}\rangle'\Big|_{\rm eq}
    &=\frac{6i\delta_1}{\fpi^{2}}
    \int_{-\infty}^{0}\frac{d\eta}{H^{4}\eta^{4}}
    \left[-i\frac{2^{\nu}H^{2}}{2c_{s}^{3}k^{3}}
    \Gamma(\nu)R_{\nu}(z)\right]^{3}
    =-8^{\nu}\Gamma^{3}(\nu)
    \frac{3H^{2}\delta_1}{4\fpi^{2}c_{s}^{6}k^{6}}
    \mathcal{I}_{\pia^{3}}(\nu),
\end{align}
where we have changed variables to $z=-c_sk\eta$ and defined
\begin{equation}
    \mathcal{I}_{\pia^{3}}(\nu)
    \equiv \int_{0}^{+\infty}\frac{dz}{z^{4}}R_{\nu}^{3}(z).
\end{equation}
Converting to the curvature perturbation and using the power spectrum
in Eq.~\eqref{eq:Pzeta}, we obtain
\begin{align}
    \fnl\Big|_{\pia^{3}}
    &=8^{\nu}\Gamma^{3}(\nu)
    \frac{5\delta_1 H^{5}}{24\fpi^{8}c_s^{6}P_{\zeta}^{2}}
    \mathcal{I}_{\pia^{3}}(\nu)
    =\frac{40}{3}\frac{\delta_1 H}{\beta_1^{2}}
    \frac{\Gamma^{2}(\nu-\frac12)\Gamma^{2}(2\nu-\frac12)}
    {2^{\nu}\Gamma(\nu)\Gamma^{2}(\nu-1)}
    \mathcal{I}_{\pia^{3}}(\nu).
    \label{eq:fnl_pia3}
\end{align}

The remaining four operators follow from the same procedure. Each time
derivative replaces a factor of $R_{\nu}(z)$ by $R'_{\nu}(z)$ in the
integrand, while spatial derivatives give rise to momentum contractions
that simplify in the equilateral configuration. The corresponding
dimensionless integrals are
\begin{align}
    \mathcal{I}_{\pia\dpia^{2}}(\nu)
    &\equiv \int_{0}^{+\infty}\frac{dz}{z^{2}}
    \left[R'_{\nu}(z)\right]^{2}R_{\nu}(z),
    \\
    \mathcal{I}_{\pia(\partial_i\pia)^{2}}(\nu)
    &\equiv \int_{0}^{+\infty}\frac{dz}{z^{2}}
    R_{\nu}^{3}(z),
    \\
    \mathcal{I}_{\dpia(\partial_i\pia)^{2}}(\nu)
    &\equiv \int_{0}^{+\infty}\frac{dz}{z}
    R'_{\nu}(z)R_{\nu}^{2}(z),
    \\
    \mathcal{I}_{\dpia^{3}}(\nu)
    &\equiv \int_{0}^{+\infty}\frac{dz}{z}
    \left[R'_{\nu}(z)\right]^{3}.
\end{align}
The associated non-Gaussian amplitudes share the same combination of
Gamma functions, inherited from the three retarded propagators and
the normalization by the power spectrum,
\begin{align}
    \fnl\Big|_{\pia\dpia^{2}}
    &=\frac{40}{3}\frac{(\delta_5-\delta_2)H^{3}}{\beta_1^{2}}
    \frac{\Gamma^{2}(\nu-\frac12)\Gamma^{2}(2\nu-\frac12)}
    {2^{\nu}\Gamma(\nu)\Gamma^{2}(\nu-1)}
    \mathcal{I}_{\pia\dpia^{2}}(\nu),
    \label{eq:fnl_piadtpia2}
    \\[6pt]
    \fnl\Big|_{\pia(\partial_i\pia)^{2}}
    &=\frac{20}{3}\frac{\delta_2 H^{3}}{c_s^{2}\beta_1^{2}}
    \frac{\Gamma^{2}(\nu-\frac12)\Gamma^{2}(2\nu-\frac12)}
    {2^{\nu}\Gamma(\nu)\Gamma^{2}(\nu-1)}
    \mathcal{I}_{\pia(\partial_i\pia)^{2}}(\nu),
    \label{eq:fnl_piadspia2}
    \\[6pt]
    \fnl\Big|_{\dpia(\partial_i\pia)^{2}}
    &=\frac{20}{3}\frac{\delta_4 H^{4}}{c_s^{2}\beta_1^{2}}
    \frac{\Gamma^{2}(\nu-\frac12)\Gamma^{2}(2\nu-\frac12)}
    {2^{\nu}\Gamma(\nu)\Gamma^{2}(\nu-1)}
    \mathcal{I}_{\dpia(\partial_i\pia)^{2}}(\nu),
    \label{eq:fnl_dtpiadspia2}
    \\[6pt]
    \fnl\Big|_{\dpia^{3}}
    &=-\frac{40}{3}\frac{(\delta_4-\delta_6)H^{4}}{\beta_1^{2}}
    \frac{\Gamma^{2}(\nu-\frac12)\Gamma^{2}(2\nu-\frac12)}
    {2^{\nu}\Gamma(\nu)\Gamma^{2}(\nu-1)}
    \mathcal{I}_{\dpia^{3}}(\nu).
    \label{eq:fnl_dtpia3}
\end{align}

These interactions exemplify the difference between those with spatial derivatives and those with time derivatives. The first have a $c^{-2}_{s}$ enhancement compared to the latter. This is something that will be carried into more complicated interactions, those involving Keldysh propagators. While the coefficients for these operators appear to be independent of the other parameters in the theory, this is only because in building \eqref{eq:canonormcub} we only considered non-linearly realised symmetries for $\pir$ \eqref{eq:diagonal_time_translations_section_two} while we left $\pia$ as only having linear transformations under symmetry transformations. However, it is expected that the coefficients that described the higher-point cumulative of the noise are related to the coefficients that control other aspects of dissipative dynamics, such as dissipation or system-noise coupling, for example in thermal states \cite{Yu:2026lid}.

\subsubsection{With two retarded propagators}

Consider the third and fourth lines of \eqref{eq:canonormcub}:
\begin{align}
    S^{\left(3\right)}_{\rm eff}\supset\frac{1}{\fpi^{2}}\int \dd^{4}x\,&i \Big[\left(2\beta_7-\beta_3\right) a^2 \pi'_{r} \pi'_{a} \pia + \beta_3 a^2 \partial_i \pir  \partial^i \pia \pia + 2(\beta_6 - \beta_8) a \pi'_{r} \pia^{\prime2} \Big. \nonumber \\
& \qquad \quad - 2\beta_5 a^3 \pir^{\prime} \pia^2  - 2 \beta_6 a \pir^{\prime} (\partial_i\pia)^2 \Big]  \Big.
\end{align}

Let us first consider the $\pi'_r\pi'_a\pia$ interaction. In the Langevin
picture, this operator generates a multiplicative noise coupling of the
form $\ddot{\pi}_r\xi$ through the noise operator $\pia^2$. Its contribution
to the equilateral bispectrum reads
\begin{align}
    \langle\pi_c^3\rangle'\Big|_{\rm eq}
    &=\frac{6(2\beta_7-\beta_3)}{\fpi^2}
    \int_{-\infty}^{0}\frac{d\eta}{H^2\eta^2}
    \left[\frac{\fpi^4}{H^2}\frac{c_sP_\zeta}{k^2}g'_\nu(z)\right]
    \times
    \left[\frac{4^\nu H^4}{4c_s^5k^5}
    \Gamma^2(\nu)R'_\nu(z)R_\nu(z)\right]
    \nonumber\\
    &=\frac{3}{2}(2\beta_7-\beta_3)
    \frac{4^\nu\fpi^2P_\zeta}{c_s^3k^6}
    \Gamma^2(\nu)\mathcal{I}_{\pi'_r\pi'_a\pia}(\nu),
\end{align}
where we have defined
\begin{equation}
    \mathcal{I}_{\pi'_r\pi'_a\pia}(\nu)
    \equiv\int_0^{+\infty}\frac{dz}{z^2}
    g'_\nu(z)R'_\nu(z)R_\nu(z).
\end{equation}
Using Eq.~\eqref{eq:Pzeta}, the corresponding non-Gaussian amplitude
is given by
\begin{equation}\label{eq:fnl_piadtpirdtpia}
    \fnl\Big|_{\pi'_r\pi'_a\pia}
    =-\frac{10}{3}\frac{(2\beta_7-\beta_3)H}{\beta_1}
    \frac{\Gamma(\nu-\frac12)\Gamma(2\nu-\frac12)}
    {\Gamma(\nu-1)}
    \mathcal{I}_{\pi'_r\pi'_a\pia}(\nu).
\end{equation}

The remaining interactions admit a similar interpretation in the
Langevin picture. The operators $\partial_i\pir\partial_i\pia\pia$
and $\dpir\pia^2$ generate multiplicative noise couplings of the form
$\nabla^2\pir\xi$ and $\dpir\xi$, respectively, through the same noise
operator $\pia^2$. The latter arises explicitly in the matching
performed in~\cite{Salcedo:2024smn} for the scalar production model
of~\cite{Creminelli:2023aly}. The operators $\dpir\dpia^2$ and
$\dpir(\partial_i\pia)^2$ also generate couplings of the form
$\dpir\xi$, but involve derivatives of the advanced fields. These
introduce a non-trivial frequency and momentum dependence, respectively,
in the noise two-point function~\cite{Salcedo:2024smn}.

Proceeding as above, we define the corresponding dimensionless integrals
\begin{align}
    \mathcal{I}_{\partial_i\pir\partial_i\pia\pia}(\nu)
    &\equiv\int_0^{+\infty}\frac{dz}{z^2}
    g_\nu(z)R_\nu^2(z),
    \\
    \mathcal{I}_{\dpir\dpia^2}(\nu)
    &\equiv\int_0^{+\infty}\frac{dz}{z}
    g'_\nu(z)\left[R'_\nu(z)\right]^2,
    \\
    \mathcal{I}_{\dpir\pia^2}(\nu)
    &\equiv\int_0^{+\infty}\frac{dz}{z^3}
    g'_\nu(z)R_\nu^2(z),
    \\
    \mathcal{I}_{\dpir(\partial_i\pia)^2}(\nu)
    &\equiv\int_0^{+\infty}\frac{dz}{z}
    g'_\nu(z)R_\nu^2(z).
\end{align}
The associated non-Gaussian amplitudes share a common dependence on
$\nu$ outside the integrals, reflecting the presence of two retarded
propagators and one Keldysh propagator in each diagram. Explicitly,
we find
\begin{align}
    \fnl\Big|_{\partial_i\pir\partial_i\pia\pia}
    &=-\frac{5}{3}\frac{\beta_3 H}{c_s^2\beta_1}
    \frac{\Gamma(\nu-\frac12)\Gamma(2\nu-\frac12)}
    {\Gamma(\nu-1)}
    \mathcal{I}_{\partial_i\pir\partial_i\pia\pia}(\nu),
    \label{eq:fnl_piadspirdspia}
    \\[6pt]
    \fnl\Big|_{\dpir\dpia^2}
    &=\frac{20}{3}\frac{(\beta_6-\beta_8)H^2}{\beta_1}
    \frac{\Gamma(\nu-\frac12)\Gamma(2\nu-\frac12)}
    {\Gamma(\nu-1)}
    \mathcal{I}_{\dpir\dpia^2}(\nu),
    \label{eq:fnl_dtpirdtpia2}
    \\[6pt]
    \fnl\Big|_{\dpir\pia^2}
    &=-\frac{20}{3}\frac{\beta_5}{\beta_1}
    \frac{\Gamma(\nu-\frac12)\Gamma(2\nu-\frac12)}
    {\Gamma(\nu-1)}
    \mathcal{I}_{\dpir\pia^2}(\nu),
    \label{eq:fnl_dtpirpia2}
    \\[6pt]
    \fnl\Big|_{\dpir(\partial_i\pia)^2}
    &=-\frac{10}{3}\frac{\beta_6 H^2}{c_s^2\beta_1}
    \frac{\Gamma(\nu-\frac12)\Gamma(2\nu-\frac12)}
    {\Gamma(\nu-1)}
    \mathcal{I}_{\dpir(\partial_i\pia)^2}(\nu).
    \label{eq:fnl_dtpirdspia2}
\end{align}

These operators have no counterpart in closed theories, even when accounting for the $\mathcal{O}(\pia^3)$ interactions that arise in their Schwinger--Keldysh formulation \cite{Salcedo:2024smn}. They encode genuinely open-system effects and arise in concrete realisations of dissipative inflation. As in the previous case, operators involving a pair of spatial derivatives exhibit a $c_s^{-2}$ enhancement relative to their counterparts involving time derivatives.

\subsubsection{With one retarded propagator}

We can finally move on to the first two lines of \eqref{eq:canonormcub}:
\begin{align}
S_{\mathrm{eff}}^{(3)}\supset\frac{1}{f_\pi^2}\int \mathrm{d}^4x \Big\{&\Big[4 \alpha_2 -  \frac{3}{2} (c^2_s-1) \Big]  a \pir^{\prime2} \pi'_{a} +\frac{1}{2} (c^2_s-1) a \left[\left(\partial_i \pir \right)^2 \pi'_a + 2 \pi'_{r}	\partial_i \pir  \partial^i \pia \right] \\
& \qquad \quad + \left(4 \gamma_2 - \frac{\gamma}{2}\right)  a^2\pir^{\prime2} \pia	+ \frac{\gamma}{2} a^2	\left(\partial_i \pir \right)^2 \pia \nonumber \Big\}
\end{align}
which are the same interaction as those studied in \cite{Salcedo:2026sdn}, where we set $\alpha_{2}$ and $\gamma_{2}$ to zero. This was done to derive the minimal set of expected non-Gaussianities from dissipative dynamics in inflation. 

The first three operators have direct counterparts in the standard
EFToI. In particular, $\dpir^2\dpia$ contributes to the Langevin
equation in the same way as the $\dot{\pi}^3$ interaction contributes
to the equation of motion in the EFToI. Similarly, the combination
of $(\partial_i\pir)^2\dpia$ and $\dpir\partial_i\pir\partial_i\pia$
reproduces the contribution associated with the
$\dot{\pi}(\partial_i\pi)^2$ interaction. This correspondence at the
level of the equations of motion does not, however, imply identical
bispectrum shapes. As discussed in~\cite{Salcedo:2024smn} and
App.~\ref{app:unitary}, recovering the unitary limit of the Open
EFToI requires more than simply taking $\gamma\to0$.

Let us illustrate the calculation with the $\dpir^2\dpia$ operator.
Its contribution to the equilateral bispectrum reads
\begin{align}
    \langle\pi_c^3\rangle'\Big|_{\rm eq}
    &=\frac{6\left[\frac32(c_s^2-1)-4\alpha_2\right]}{\fpi^2}
    \int_{-\infty}^{0}\frac{d\eta}{(-H\eta)}
    \left[\frac{\fpi^4c_s}{H^2}\frac{P_\zeta}{k^2}
    g'_\nu(z)\right]^2
    \times
    \left[\frac{2^\nu H^2}{2c_s^2k^2}
    \Gamma(\nu)R'_\nu(z)\right]
    \nonumber\\
    &=3\left[\frac32(c_s^2-1)-4\alpha_2\right]
    \frac{2^\nu\fpi^6P_\zeta^2}{H^3k^6}
    \Gamma(\nu)\mathcal{I}_{\dpir^2\dpia}(\nu),
\end{align}
where we have defined
\begin{equation}
    \mathcal{I}_{\dpir^2\dpia}(\nu)
    \equiv\int_0^{+\infty}\frac{dz}{z}
    \left[g'_\nu(z)\right]^2R'_\nu(z).
\end{equation}
Since each diagram contains two Keldysh propagators, the explicit
dependence on $P_\zeta^2$ cancels upon computing the non-Gaussian
amplitude, yielding
\begin{equation}\label{eq:fnl_dtpir2dtpia}
    \fnl\Big|_{\dpir^2\dpia}
    =2^\nu\Gamma(\nu)
    \frac{5\left[4\alpha_2-\frac32(c_s^2-1)\right]}{6}
    \mathcal{I}_{\dpir^2\dpia}(\nu).
\end{equation}

The remaining two operators, $\dpir^2\pia$ and $(\partial_i\pir)^2\pia$,
encode nonlinear dissipation. They generate contributions proportional
to $\dot{\pi}^2$ and $(\partial_i\pi)^2$, respectively, in the Langevin
equation, with no counterpart in the standard EFToI.

Proceeding as above, we define the dimensionless integrals associated
with the four remaining contributions,
\begin{align}
    \mathcal{I}_{(\partial_i\pir)^2\dpia}(\nu)
    &\equiv\int_0^{+\infty}\frac{dz}{z}
    g_\nu^2(z)R'_\nu(z),
    \\
    \mathcal{I}_{\dpir\partial_i\pir\partial_i\pia}(\nu)
    &\equiv\int_0^{+\infty}\frac{dz}{z}
    g_\nu(z)g'_\nu(z)R_\nu(z),
    \\
    \mathcal{I}_{\dpir^2\pia}(\nu)
    &\equiv\int_0^{+\infty}\frac{dz}{z^2}
    \left[g'_\nu(z)\right]^2R_\nu(z),
    \\
    \mathcal{I}_{(\partial_i\pir)^2\pia}(\nu)
    &\equiv\int_0^{+\infty}\frac{dz}{z^2}
    g_\nu^2(z)R_\nu(z).
\end{align}
The corresponding non-Gaussian amplitudes are
\begin{align}
    \fnl\Big|_{(\partial_i\pir)^2\dpia}
    &=2^\nu\Gamma(\nu)
    \frac{5(c_s^2-1)}{24c_s^2}
    \mathcal{I}_{(\partial_i\pir)^2\dpia}(\nu),
    \label{eq:fnl_dspir2dtpia}
    \\[6pt]
    \fnl\Big|_{\dpir\partial_i\pir\partial_i\pia}
    &=2^\nu\Gamma(\nu)
    \frac{5(c_s^2-1)}{12c_s^2}
    \mathcal{I}_{\dpir\partial_i\pir\partial_i\pia}(\nu),
    \label{eq:fnl_dtpirdspirdspia}
    \\[6pt]
    \fnl\Big|_{\dpir^2\pia}
    &=-2^\nu\Gamma(\nu)
    \frac{5(8\gamma_2-\gamma)}{12H}
    \mathcal{I}_{\dpir^2\pia}(\nu),
    \label{eq:fnl_dtpir2pia}
    \\[6pt]
    \fnl\Big|_{(\partial_i\pir)^2\pia}
    &=-2^\nu\Gamma(\nu)
    \frac{5\gamma}{24Hc_s^2}
    \mathcal{I}_{(\partial_i\pir)^2\pia}(\nu).
    \label{eq:fnl_dspir2pia}
\end{align}

A distinctive feature of this class of interactions is that the
non-Gaussian amplitudes are independent of both the noise amplitude
$\beta_1$ and the symmetry-breaking scale $\fpi$. This follows from
the presence of two Keldysh propagators, whose normalization cancels
against that of the squared power spectrum. As in the previous two
classes of interactions, each pair of spatial derivatives introduces
an explicit $c_s^{-2}$ enhancement relative to time derivatives.

\subsection{$\fnl$ evolution across $\gamma$}

In \cite{Salcedo:2024smn} there was a set of rules to carry out a heuristic estimation of each individual $\fnl$. Here we extend this analysis to all operators and compare them with the explicit calculations of all the integrals in the section above. These heuristic rules are
\begin{align}
    \pir\sim \frac{\fpi^{2}}{H}\Delta_{\zeta}  \,&,\quad \frac{k}{a_{\ast}}\sim \frac{H}{c_{s}}\sqrt{\frac{H+\gamma}{H}} \,,\quad
    \dot{\pi}_{r,a}\sim H\pi_{r,a} \,,\quad \frac{\pir}{\pia}\sim \frac{\beta_{1}}{H\left(H+\gamma\right)}.
\end{align}
The heuristic estimates for the non-Gaussian amplitudes follow from
comparing the cubic and quadratic Lagrangians at freeze-out,
\begin{equation}
    \fnl\Delta_\zeta
    \sim \frac{\mathcal{L}^{(3)}}{\mathcal{L}^{(2)}}
    \sim \frac{\mathcal{L}^{(3)}}{\beta_1\pia^2},
\end{equation}
where we have expressed the Lagrangian densities in physical coordinates.
As an illustration, consider the $\pia(\partial_i\pia)^2$ operator.
Using the freeze-out estimates derived above, we obtain
\begin{equation}
    \fnl\Big|_{\pia(\partial_i\pia)^2}\Delta_\zeta
    \sim
    \frac{\delta_2\pia(\partial_i\pia)^2}
    {\fpi^2\beta_1\pia^2}
    \qquad\Longrightarrow\qquad
    \fnl\Big|_{\pia(\partial_i\pia)^2}
    \sim\frac{\delta_2 H(\gamma+H)^2}{\beta_1^2c_s^2}.
\end{equation}
Applying the same prescription to all cubic operators in
Eq.~\eqref{eq:canonormcub} yields the estimates collected in
Table~\ref{tab:fnl_estimates}.

\begin{table}[htbp]
\centering
\renewcommand{\arraystretch}{1.65}
\setlength{\tabcolsep}{18pt}
\begin{tabular}{@{}lcc@{}}
\hline\hline
Operator $\mathcal{O}$ &
Coefficient $C_{\mathcal{O}}$ &
$\fnl\big|_{\mathcal{O}}/C_{\mathcal{O}}$
\\
\hline
\multicolumn{3}{@{}l}{
\textit{With three retarded propagators} $(\pia^3)$}
\\
\hline
$\pia^3$
& $\delta_1$
& $\displaystyle\frac{\gamma+H}{\beta_1^2}$
\\
$\pia\dpia^2$
& $\delta_5-\delta_2$
& $\displaystyle\frac{H^2(\gamma+H)}{\beta_1^2}$
\\
$\pia(\partial_i\pia)^2$
& $\delta_2$
& $\displaystyle\frac{H(\gamma+H)^2}{\beta_1^2c_s^2}$
\\
$\dpia(\partial_i\pia)^2$
& $\delta_4$
& $\displaystyle\frac{H^2(\gamma+H)^2}{\beta_1^2c_s^2}$
\\
$\dpia^3$
& $\delta_4-\delta_6$
& $\displaystyle\frac{H^3(\gamma+H)}{\beta_1^2}$
\\
\hline
\multicolumn{3}{@{}l}{
\textit{With two retarded propagators} $(\pir\pia^2)$}
\\
\hline
$\dpir\dpia\pia$
& $2\beta_7-\beta_3$
& $\displaystyle\frac{H}{\beta_1}$
\\
$\partial_i\pir\partial^i\pia\pia$
& $\beta_3$
& $\displaystyle\frac{\gamma+H}{\beta_1c_s^2}$
\\
$\dpir\dpia^2$
& $\beta_6-\beta_8$
& $\displaystyle\frac{H^2}{\beta_1}$
% \\
% $\partial_i\pir\partial^i\pia\dpia$
% & $\beta_4$
% & $\displaystyle\frac{H(\gamma+H)}{\beta_1c_s^2}$
\\
$\dpir\pia^2$
& $\beta_5$
& $\displaystyle\frac{1}{\beta_1}$
\\
$\dpir(\partial_i\pia)^2$
& $\beta_6$
& $\displaystyle\frac{H(\gamma+H)}{\beta_1c_s^2}$
\\
\hline
\multicolumn{3}{@{}l}{
\textit{With one retarded propagator} $(\pir^2\pia)$}
\\
\hline
$\dpir^2\dpia$
& $4\alpha_2-\frac32(c_s^2-1)$
& $\displaystyle\frac{H}{\gamma+H}$
\\
$(\partial_i\pir)^2\dpia$
& $c_s^2-1$
& $\displaystyle\frac{1}{c_s^2}$
\\
$\dpir\partial_i\pir\partial_i\pia$
& $c_s^2-1$
& $\displaystyle\frac{1}{c_s^2}$
\\
$\dpir^2\pia$
& $8\gamma_2-\gamma$
& $\displaystyle\frac{1}{\gamma+H}$
\\
$(\partial_i\pir)^2\pia$
& $\gamma$
& $\displaystyle\frac{1}{Hc_s^2}$
\\
\hline\hline
\end{tabular}
\caption{Parametric estimates of the non-Gaussian amplitudes
generated by the cubic operators of the Open EFToI, organised
according to the number of Keldysh propagators entering the
bispectrum. The second column gives the relevant combination of
Wilson coefficients, while the third gives the corresponding
parametric scaling after factoring out this combination.
Numerical factors of order unity and overall signs are omitted.}
\label{tab:fnl_estimates}
\end{table}

Several general features emerge from Table~\ref{tab:fnl_estimates}.
First, each additional advanced field introduces an extra inverse
power of the noise amplitude $\beta_1$ at fixed Wilson coefficients.
Second, replacing two time derivatives by two spatial derivatives
enhances the estimated amplitude by a factor
$(1+\gamma/H)/c_s^2$, reflecting the separation between the
characteristic frequency and physical momentum at freeze-out.
Finally, the symmetry-breaking scale $\fpi$ drops out of all
the estimates, consistently with the explicit calculations
presented above.

These estimations, and the integrals in the section above, are written in terms of the Wilson coefficient $\beta_1$. However, observationally we do not measure $\beta_1$, rather, we measure $P_{\zeta}$, which is a function of many other parameters. Therefore, when we plot $\fnl$ as a function of dissipation holding $\beta_{1}$ and $c_{s}$ constant these other parameters are changing to ensure that $P_{\zeta}$ is fixed as we change $\gamma$. In particular, we choose to vary $\fpi$, which does not appear in the integrals not in the heuristic estimates. This is in contrast to the study of the UV model carried out in Sec.~\ref{sec:pheno}, where the same parameters predicting the two-point function are the same as those entering the three-point function and hence there is not enough freedom to maintain fixed all the parameters that enter $\fnl$ but the dissipation, while maintaining fixed the amplitude of the two-point function. 

%%%%%%%%%%%%%%%%%%%%%%%%%%%%%%%%%%%%%%%%%%%%%%%%%%%%%%%%%%%%%%%%%%%%%%%%%%%%%%%%%%%%%%%%%%%%%%%%%%%%%%%%%%%%%%%%%%%

\section{Numerical evaluation of integrals}\label{app:numerics}

In this Appendix, we provide the technical details underlying the numerical evaluation of the bispectrum integrals introduced in Sec.~\ref{sec:comput}. The main challenge lies in the highly oscillatory behaviour of the propagators at early times and the cancellation of individually large contributions at late times. We explain how to overcome these difficulties by decomposing the integrands according to their early-time frequencies and deforming the integration contours in the complex time plane. We organise the discussion according to the number of retarded propagators, progressively introducing the additional complications associated with Keldysh propagators. Throughout, we describe the numerical cutoffs and convergence checks used to ensure the accuracy of the results.

\subsection{With three retarded propagators}
\label{app:RRR_numerics}

We give the implementation details for the $G^{\rm R}G^{\rm R}G^{\rm R}$ sector, retaining $c_s$ explicitly and writing
\begin{align}
    z=-c_sk\eta\,,
    \qquad
    \nu\equiv\nu_\gamma
    =\frac{3}{2}+\frac{\gamma}{2H}\,.
\end{align}
After extracting the vertex coefficients, spatial-momentum factors, and Wick multiplicities, the time integrals take the form
\begin{align}
    \mathcal I^{RRR}(k_1,k_2,k_3)
    &=
    \int_{-\infty}^{0}
    \mathrm{d}\eta\,a^{4-n_{\rm d}}(\eta)
    \prod_{i=1}^{3}
    \left[
        \partial_\eta^{p_i}G^{\rm R}(k_i,0,\eta)
    \right]\,,
    \label{eqn: NIntegral_RRR}
\end{align}
where $n_{\rm d}$ counts all derivatives in the vertex and $p_i\in\{0,1\}$ specifies whether a conformal-time derivative acts on the $i$th propagator.

\paragraph{Hankel decomposition.}
Using $J_\nu=(H_\nu^{(1)}+H_\nu^{(2)})/2$, we decompose the retarded propagator and its time derivative as
\begin{align}
    G^{\rm R}(k,0,\eta)
    &=
    G^{\rm R}_1(k,\eta)+G^{\rm R}_2(k,\eta)\,,
    \\
    \partial_\eta G^{\rm R}(k,0,\eta)
    &=
    \partial_\eta G^{\rm R}_1(k,\eta)
    +\partial_\eta G^{\rm R}_2(k,\eta)\,.
\end{align}
The two components are
\begin{align}
    G^{\rm R}_1(k,\eta)
    &=
    \frac{H^2}{4c_s^3k^3}\,
    z^3\left(\frac{z}{2}\right)^{-\nu}
    \Gamma(\nu)H_\nu^{(1)}(z)\,,
    \label{eqn: GRh1}\\
    G^{\rm R}_2(k,\eta)
    &=
    \frac{H^2}{4c_s^3k^3}\,
    z^3\left(\frac{z}{2}\right)^{-\nu}
    \Gamma(\nu)H_\nu^{(2)}(z)\,,
    \label{eqn: GRh2}
\end{align}
and their derivatives are
\begin{align}
    \partial_\eta G^{\rm R}_1(k,\eta)
    &=
    -\frac{H^2}{4c_s^2k^2}\,
    z^2\left(\frac{z}{2}\right)^{-\nu}
    \Gamma(\nu)
    \left[
        zH_{\nu-1}^{(1)}(z)
        -(2\nu-3)H_\nu^{(1)}(z)
    \right]\,,
    \label{eqn: dGRh1}\\
    \partial_\eta G^{\rm R}_2(k,\eta)
    &=
    -\frac{H^2}{4c_s^2k^2}\,
    z^2\left(\frac{z}{2}\right)^{-\nu}
    \Gamma(\nu)
    \left[
        zH_{\nu-1}^{(2)}(z)
        -(2\nu-3)H_\nu^{(2)}(z)
    \right]\,.
    \label{eqn: dGRh2}
\end{align}
Each time derivative includes the factor $-c_sk$ from differentiating $z$. This factor is necessary for the correct momentum scaling. Setting $c_s=1$ recovers the corresponding expressions with $z=-k\eta$.

\paragraph{Late-time cancellations.}
For $\nu>0$, the small-argument expansions imply
\begin{align}
    G^{\rm R}(k,0,\eta)
    &\propto
    z^{3-\nu}J_\nu(z)
    \propto z^3\,,
    \\
    G^{\rm R}_{1,2}(k,\eta)
    &\propto
    z^{3-\nu}H_\nu^{(1,2)}(z)
    \propto z^{3-2\nu}\,.
\end{align}
The singular terms in the Hankel components cancel in their sum. For example, the complete integrand associated with $\pi_a^3$ behaves as
\begin{align}
    a^4(\eta)
    \prod_{i=1}^{3}G^{\rm R}(k_i,0,\eta)
    &\propto(-\eta)^5\,,
\end{align}
whereas each separated Hankel product generically behaves as $(-\eta)^{5-6\nu}$. The separated terms therefore cannot be integrated individually to the late-time boundary.

We introduce a matching time $\eta_0<0$ and define the frequency components only on the early-time interval:
\begin{align}
    \mathcal I_{h_1h_2h_3}^{RRR,<}
    &=
    \int_{-\infty}^{\eta_0}
    \mathrm{d}\eta\,a^{4-n_{\rm d}}(\eta)
    \prod_{i=1}^{3}
    \left[
        \partial_\eta^{p_i}
        G^{\rm R}_{h_i}(k_i,\eta)
    \right]\,,
    \qquad h_i\in\{1,2\}\,.
    \label{eqn: IRRR}
\end{align}
On the late-time interval, we retain the full propagators:
\begin{align}
    \mathcal I^{RRR,>}
    &=
    \int_{\eta_0}^{0}
    \mathrm{d}\eta\,a^{4-n_{\rm d}}(\eta)
    \prod_{i=1}^{3}
    \left[
        \partial_\eta^{p_i}
        G^{\rm R}(k_i,0,\eta)
    \right]\,.
\end{align}

\paragraph{Frequency assignments and contours.}
The large-argument behaviour
\begin{align}
    H_\nu^{(1,2)}(z)
    &\sim
    \sqrt{\frac{2}{\pi z}}\,
    e^{\pm i(z-\pi\nu/2-\pi/4)}
\end{align}
shows that each early-time component has a phase $e^{i\Omega\eta}$, with
\begin{align}
    \Omega
    &=
    c_s\left(
        s_{h_1}k_1+s_{h_2}k_2+s_{h_3}k_3
    \right)\,,
    &
    s_1&=-1\,,
    \qquad s_2=1\,.
\end{align}
For nondegenerate momentum triangles, the components $111$, $112$, $121$, and $211$ have $\Omega<0$, by the triangle inequalities. They are evaluated along the lower contour
\begin{align}
    \eta&=\eta_0-i\varepsilon\,,
    \qquad \varepsilon\geq0\,,
\end{align}
which converts the phase into
$e^{i\Omega\eta_0}e^{-|\Omega|\varepsilon}$.
Accounting for the contour orientation gives
\begin{align}
    \mathcal I_{h_1h_2h_3}^{RRR,<}
    &=
    i\int_0^\infty
    \mathrm{d}\varepsilon\,
    a^{4-n_{\rm d}}(\eta_0-i\varepsilon)
    \prod_{i=1}^{3}
    \left[
        \partial_\eta^{p_i}
        G^{\rm R}_{h_i}(k_i,\eta)
    \right]_{\eta=\eta_0-i\varepsilon}\,,
    \label{eq:RRR_lower_contour}
\end{align}
for these four components. Powers and special functions are analytically continued from the original real-time contour without crossing singularities or branch cuts.

For real $\nu$, exchanging all Hankel indices $1\leftrightarrow2$ complex conjugates the component integral, with the conjugate contour taken in the upper half-plane:
\begin{align}
    \mathcal I_{222}^{RRR,<}
    &=
    \left(\mathcal I_{111}^{RRR,<}\right)^*\,,
    &
    \mathcal I_{221}^{RRR,<}
    &=
    \left(\mathcal I_{112}^{RRR,<}\right)^*\,,
    \\
    \mathcal I_{212}^{RRR,<}
    &=
    \left(\mathcal I_{121}^{RRR,<}\right)^*\,,
    &
    \mathcal I_{122}^{RRR,<}
    &=
    \left(\mathcal I_{211}^{RRR,<}\right)^*\,.
\end{align}
The complete integral is therefore
\begin{align}
    \mathcal I^{RRR}
    &=
    2\,\operatorname{Re}
    \left[
        \mathcal I_{111}^{RRR,<}
        +\mathcal I_{112}^{RRR,<}
        +\mathcal I_{121}^{RRR,<}
        +\mathcal I_{211}^{RRR,<}
    \right]
    +\mathcal I^{RRR,>}\,.
    \label{IRRR_sum}
\end{align}

\paragraph{Numerical cutoffs and folded configurations.}
For a nonzero frequency, exponential damping suggests the initial cutoff estimate
\begin{align}
    \varepsilon_{\max}
    &\simeq\frac{\Lambda}{|\Omega|}\,.
\end{align}
In particular,
\begin{align}
    \varepsilon_{\max}^{111}
    &\simeq
    \frac{\Lambda}{c_s(k_1+k_2+k_3)}\,,
    &
    \varepsilon_{\max}^{112}
    &\simeq
    \frac{\Lambda}{c_s(k_1+k_2-k_3)}\,,
\end{align}
with analogous expressions for $121$ and $211$.

The parameter $\Lambda$ controls the exponential damping at the endpoint. The algebraic factors in the integrand must also be included when assessing the truncation error. The cutoff must therefore be increased until the result is stable at the required accuracy, using an asymptotic tail estimate when necessary. Independence of the result under variations of $\eta_0$ provides a separate check of the early- and late-time decomposition.

A replacement such as
\begin{align}
    \varepsilon_{\max}^{112}
    &\simeq
    \frac{\Lambda}
    {c_s(k_1+k_2-k_3)+\epsilon_{\rm num}}
\end{align}
caps the integration range at $\Lambda/\epsilon_{\rm num}$. Its adequacy must be established by varying $\epsilon_{\rm num}$ and checking the omitted tail; the cap alone supplies neither a convergence prescription nor an error estimate.

At exactly folded configurations, some frequency combinations vanish. The corresponding components then receive no exponential suppression, and their convergence must be assessed from the early-time power-law expansion. For a generic component with a nonzero leading coefficient,
\begin{align}
    a^{4-n_{\rm d}}(\eta)
    \prod_{i=1}^{3}
    \left[
        \partial_\eta^{p_i}
        G^{\rm R}_{h_i}(k_i,\eta)
    \right]
    &\propto
    (-\eta)^{7/2-3\nu+n_{\rm d}}
    e^{i\Omega\eta}\,.
\end{align}
When $\Omega=0$, termwise absolute convergence requires $7/2-3\nu+n_{\rm d}<-1$. If this condition fails, possible cancellations between components must be examined before integrating the asymptotic tail, or an additional, physically justified early-time prescription must be specified. A finite numerical cutoff alone does not establish the existence of the infinite-past limit.

\paragraph{Momentum scaling.}
Before numerical truncation, Eq.~\eqref{eqn: NIntegral_RRR} satisfies
\begin{align}
    \mathcal I^{RRR}(\lambda k_1,\lambda k_2,\lambda k_3)
    &=
    \lambda^{-6-n_{\rm sd}}
    \mathcal I^{RRR}(k_1,k_2,k_3)\,,
    &
    n_{\rm sd}
    &=n_{\rm d}-\sum_{i=1}^{3}p_i\,.
\end{align}
The spatial-momentum factors from the vertex supply $\lambda^{n_{\rm sd}}$, giving the expected $\lambda^{-6}$ scaling of the complete bispectrum in the scale-invariant approximation. This relation provides a check on the derivative factors and the numerical implementation.

\subsection{With two retarded propagators}
\label{app:RRK_numerics}

We use the statistical-propagator convention
$\langle\pi_r\pi_r\rangle'=G^K$, so that $G^K$ is real for real times and momenta. All normalization factors below follow from the noise convolution in Eq.~\eqref{eq:Keldyshbdy}. We retain $c_s$ explicitly and write
\begin{align}
    z=-c_sk\eta\,,
    \qquad
    \nu\equiv\nu_\gamma
    =\frac{3}{2}+\frac{\gamma}{2H}\,.
\end{align}

\paragraph{Bessel and Hankel integral representations.}
The functions $A_\nu^{(1)}$ and $B_\nu^{(1)}$ are defined in Eq.~\eqref{eq:RRK_AB_integrals}. For completeness, we also define
\begin{align}
    C_\nu^{(1)}(z)
    &=
    \int_z^\infty
    \mathrm{d}u\,u^{2-2\nu}Y_\nu^2(u)\,.
\end{align}
Only $A_\nu^{(1)}$ and $B_\nu^{(1)}$ enter the boundary Keldysh propagator, but $C_\nu^{(1)}$ is useful for relating the Bessel and Hankel representations. Their hypergeometric closed forms are given in Appendix B of Ref.~\cite{Salcedo:2024smn}. The defining integrals fix their normalization and analytic continuation.

The corresponding Hankel integrals are
\begin{align}
    h_\nu^{11}(z)
    &=
    \frac{1}{4}
    \int_z^\infty
    \mathrm{d}u\,u^{2-2\nu}
    \left[H_\nu^{(1)}(u)\right]^2\,,
    \label{h11_int}\\
    h_\nu^{12}(z)
    &=
    \frac{1}{4}
    \int_z^\infty
    \mathrm{d}u\,u^{2-2\nu}
    H_\nu^{(1)}(u)H_\nu^{(2)}(u)\,,
    \label{h12_int}\\
    h_\nu^{22}(z)
    &=
    \frac{1}{4}
    \int_z^\infty
    \mathrm{d}u\,u^{2-2\nu}
    \left[H_\nu^{(2)}(u)\right]^2\,.
    \label{h22_int}
\end{align}
For positive real $z$, these integrals converge at infinity for $\nu>1$, which includes the dissipative regime considered here. The exact relations are
\begin{align}
    A_\nu^{(1)}
    &=h_\nu^{11}+2h_\nu^{12}+h_\nu^{22}\,,
    \label{A_to_h}\\
    B_\nu^{(1)}
    &=-ih_\nu^{11}+ih_\nu^{22}\,,
    \label{eqn:B_to_h}\\
    C_\nu^{(1)}
    &=-h_\nu^{11}+2h_\nu^{12}-h_\nu^{22}\,,
    \label{eqn:C_to_h}
\end{align}
and conversely
\begin{align}
    h_\nu^{11}
    &=
    \frac{1}{4}
    \left[
        A_\nu^{(1)}+2iB_\nu^{(1)}-C_\nu^{(1)}
    \right]\,,
    \label{eqn: h11_close}\\
    h_\nu^{12}
    &=
    \frac{1}{4}
    \left[
        A_\nu^{(1)}+C_\nu^{(1)}
    \right]\,,
    \label{eqn: h12_close}\\
    h_\nu^{22}
    &=
    \frac{1}{4}
    \left[
        A_\nu^{(1)}-2iB_\nu^{(1)}-C_\nu^{(1)}
    \right]\,.
    \label{eqn: h22_close}
\end{align}
All functions in these identities have the same argument.

\paragraph{Outer Hankel components.}
To connect with the separate $A$ and $B$ decomposition, write
\begin{align}
    G^K(k,0,\eta)
    &=
    \left[G_{A,1}^K(k,\eta)+G_{A,2}^K(k,\eta)\right]
    A_\nu^{(1)}(z)
    +
    \left[G_{B,1}^K(k,\eta)+G_{B,2}^K(k,\eta)\right]
    B_\nu^{(1)}(z)\,,
    \label{eqn: GK_split}
\end{align}
where, in the statistical convention used here,
\begin{align}
    G_{A,1}^K(k,\eta)
    &=
    \frac{i\pi\beta_1\Gamma(\nu)}{4c_s^3k^3}
    (2z)^\nu H_\nu^{(1)}(z)\,,
    \label{eqn: GKA1}\\
    G_{A,2}^K(k,\eta)
    &=
    -\frac{i\pi\beta_1\Gamma(\nu)}{4c_s^3k^3}
    (2z)^\nu H_\nu^{(2)}(z)\,,
    \label{eqn: GKA2}\\
    G_{B,1}^K(k,\eta)
    &=
    \frac{\pi\beta_1\Gamma(\nu)}{4c_s^3k^3}
    (2z)^\nu H_\nu^{(1)}(z)\,,
    \label{eqn: GKB1}\\
    G_{B,2}^K(k,\eta)
    &=
    \frac{\pi\beta_1\Gamma(\nu)}{4c_s^3k^3}
    (2z)^\nu H_\nu^{(2)}(z)\,.
    \label{eqn: GKB2}
\end{align}
These coefficients reproduce Eq.~\eqref{eq:RRK_Keldysh_AB}.

\paragraph{Regrouping by early-time frequency.}
Choosing contours separately for all terms in the $A$ and $B$ sectors obscures cancellations that can be performed exactly. In particular,
\begin{align}
    J_\nu B_\nu^{(1)}-Y_\nu A_\nu^{(1)}
    &=
    i\left[
        H_\nu^{(1)}h_\nu^{22}
        -H_\nu^{(2)}h_\nu^{11}
        +\left(H_\nu^{(1)}-H_\nu^{(2)}\right)h_\nu^{12}
    \right]\,.
    \label{eq:RRK_exact_regrouping}
\end{align}
The products $H_\nu^{(1)}h_\nu^{11}$ and
$H_\nu^{(2)}h_\nu^{22}$ cancel between the $A$ and $B$ contributions. These are precisely the products that would carry phases $e^{3iz}$ and $e^{-3iz}$.

An exact decomposition of the complete propagator is therefore
\begin{align}
    G_1^K(k,\eta)
    &=
    \frac{i\pi\beta_1\Gamma(\nu)}{2c_s^3k^3}
    (2z)^\nu
    \left[
        H_\nu^{(1)}(z)h_\nu^{12}(z)
        -H_\nu^{(2)}(z)h_\nu^{11}(z)
    \right]\,,
    \label{eq:RRK_GK1}\\
    G_2^K(k,\eta)
    &=
    \frac{i\pi\beta_1\Gamma(\nu)}{2c_s^3k^3}
    (2z)^\nu
    \left[
        H_\nu^{(1)}(z)h_\nu^{22}(z)
        -H_\nu^{(2)}(z)h_\nu^{12}(z)
    \right]\,.
    \label{eq:RRK_GK2}
\end{align}
Their sum is $G^K(k,0,\eta)$. For real positive $z$ and real $\nu$,
\begin{align}
    G_2^K(k,\eta)
    &=\left[G_1^K(k,\eta)\right]^*\,.
\end{align}

The large-argument expansions of the tail integrals are
\begin{align}
    h_\nu^{11}(z)
    &\sim
    \frac{i}{4\pi}
    z^{1-2\nu}e^{2i(z-\varphi_\nu)}
    \left[1+\mathcal O(z^{-1})\right]\,,
    \\
    h_\nu^{22}(z)
    &\sim
    -\frac{i}{4\pi}
    z^{1-2\nu}e^{-2i(z-\varphi_\nu)}
    \left[1+\mathcal O(z^{-1})\right]\,,
    \\
    h_\nu^{12}(z)
    &\sim
    \frac{z^{2-2\nu}}{4\pi(\nu-1)}
    \left[1+\mathcal O(z^{-2})\right]\,,
\end{align}
where $\varphi_\nu=\pi\nu/2+\pi/4$. Consequently, both terms in $G_1^K$ have phase $e^{iz}=e^{-ic_sk\eta}$, while both terms in $G_2^K$ have phase $e^{-iz}=e^{ic_sk\eta}$. The absence of an inner oscillatory exponential in $h_\nu^{12}$ does not remove the phase of the outer Hankel function multiplying it.

\paragraph{Time derivatives.}
Differentiating the defining integrals gives
\begin{align}
    \frac{\mathrm{d}A_\nu^{(1)}}{\mathrm{d}z}
    &=-z^{2-2\nu}J_\nu^2(z)\,,
    &
    \frac{\mathrm{d}B_\nu^{(1)}}{\mathrm{d}z}
    &=-z^{2-2\nu}J_\nu(z)Y_\nu(z)\,,
\end{align}
so that
\begin{align}
    J_\nu(z)\frac{\mathrm{d}B_\nu^{(1)}}{\mathrm{d}z}
    -Y_\nu(z)\frac{\mathrm{d}A_\nu^{(1)}}{\mathrm{d}z}
    &=0\,.
\end{align}
The derivatives of the inner integrals thus cancel in the derivative of the complete Keldysh propagator. Using
$\mathrm{d}[z^\nu H_\nu^{(a)}]/\mathrm{d}z
=z^\nu H_{\nu-1}^{(a)}$, one obtains
\begin{align}
    \partial_\eta G^K(k,0,\eta)
    &=
    -\frac{\pi\beta_1\Gamma(\nu)}{2c_s^2k^2}
    (2z)^\nu
    \left[
        J_{\nu-1}(z)B_\nu^{(1)}(z)
        -Y_{\nu-1}(z)A_\nu^{(1)}(z)
    \right]\,.
    \label{eqn: dGK_split}
\end{align}
For the regrouped components, the inner-integral derivatives cancel within each component separately:
\begin{align}
    \partial_\eta G_1^K(k,\eta)
    &=
    -\frac{i\pi\beta_1\Gamma(\nu)}{2c_s^2k^2}
    (2z)^\nu
    \left[
        H_{\nu-1}^{(1)}(z)h_\nu^{12}(z)
        -H_{\nu-1}^{(2)}(z)h_\nu^{11}(z)
    \right]\,,
    \label{eq:RRK_dGK1}\\
    \partial_\eta G_2^K(k,\eta)
    &=
    -\frac{i\pi\beta_1\Gamma(\nu)}{2c_s^2k^2}
    (2z)^\nu
    \left[
        H_{\nu-1}^{(1)}(z)h_\nu^{22}(z)
        -H_{\nu-1}^{(2)}(z)h_\nu^{12}(z)
    \right]\,.
    \label{eq:RRK_dGK2}
\end{align}
They retain the same early-time frequency assignments as the undifferentiated components.

\paragraph{Outer integration contours.}
On the early-time interval, define
\begin{align}
    \mathcal I_{h_1h_2h_3}^{RRK,<}
    &=
    \int_{-\infty}^{\eta_0}
    \mathrm{d}\eta\,a^{4-n_{\rm d}}(\eta)
    \left[
        \partial_\eta^{p_1}G_{h_1}^R(k_1,\eta)
    \right]
    \left[
        \partial_\eta^{p_2}G_{h_2}^R(k_2,\eta)
    \right]
    \left[
        \partial_\eta^{p_3}G_{h_3}^K(k_3,\eta)
    \right]\,,
\end{align}
where each $h_i$ is $1$ or $2$. The retarded components are defined in Appendix~\ref{app:RRR_numerics}, and the Keldysh components are given above.

Each component labelled $1$ contributes an early-time phase $e^{-ic_sk_i\eta}$, while each component labelled $2$ contributes $e^{ic_sk_i\eta}$. The four components $111$, $112$, $121$, and $211$ therefore have phases
\begin{align}
    111:\quad &e^{-ic_s(k_1+k_2+k_3)\eta}\,,
    &
    112:\quad &e^{-ic_s(k_1+k_2-k_3)\eta}\,,
    \\
    121:\quad &e^{-ic_s(k_1-k_2+k_3)\eta}\,,
    &
    211:\quad &e^{-ic_s(-k_1+k_2+k_3)\eta}\,.
\end{align}
For nondegenerate momentum triangles, every momentum combination in parentheses is positive. All four components are therefore exponentially damped along the lower contour $\eta=\eta_0-i\varepsilon$, with $\varepsilon\geq0$. For these components,
\begin{align}
    \mathcal I_{h_1h_2h_3}^{RRK,<}
    &=
    i\int_0^\infty
    \mathrm{d}\varepsilon\,
    a^{4-n_{\rm d}}(\eta_0-i\varepsilon)
    \Big[
        \left(\partial_\eta^{p_1}G_{h_1}^R(k_1,\eta)\right)
        \left(\partial_\eta^{p_2}G_{h_2}^R(k_2,\eta)\right)
        \left(\partial_\eta^{p_3}G_{h_3}^K(k_3,\eta)\right)
    \Big]_{\eta=\eta_0-i\varepsilon}\,.
\end{align}
The remaining components are their complex conjugates. The late-time contribution is
\begin{align}
    \mathcal I^{RRK,>}
    &=
    \int_{\eta_0}^{0}
    \mathrm{d}\eta\,a^{4-n_{\rm d}}(\eta)
    \left[\partial_\eta^{p_1}G^R(k_1,0,\eta)\right]
    \left[\partial_\eta^{p_2}G^R(k_2,0,\eta)\right]
    \left[\partial_\eta^{p_3}G^K(k_3,0,\eta)\right]\,,
\end{align}
which yields Eq.~\eqref{eq:RRK_reconstruction}.

This regrouping eliminates the need to distinguish the regions
$k_1+k_2>3k_3$ and $k_1+k_2<3k_3$. That boundary arises from separately expanded $A$ and $B$ terms whose contributions cancel in the complete propagator.

\paragraph{Stable evaluation of the inner integrals.}
Closed hypergeometric expressions may lose precision when evaluated at complex arguments because their individual terms can be much larger than the required result. The integral representations provide an alternative. In the right half-plane, one may use
\begin{align}
    h_\nu^{11}(z)
    &=
    \frac{i}{4}
    \int_0^\infty
    \mathrm{d}v\,
    (z+iv)^{2-2\nu}
    \left[H_\nu^{(1)}(z+iv)\right]^2\,,
    \\
    h_\nu^{22}(z)
    &=
    -\frac{i}{4}
    \int_0^\infty
    \mathrm{d}v\,
    (z-iv)^{2-2\nu}
    \left[H_\nu^{(2)}(z-iv)\right]^2\,,
    \\
    h_\nu^{12}(z)
    &=
    \frac{1}{4}
    \int_0^\infty
    \mathrm{d}v\,
    (z+v)^{2-2\nu}
    H_\nu^{(1)}(z+v)H_\nu^{(2)}(z+v)\,.
\end{align}
The first two contours produce exponential damping of the inner Hankel products; the third has an algebraically convergent tail. All powers and special functions are continued from positive real $z$ without crossing their branch cuts.

The boundary condition inherited from the defining tail integrals fixes any constants appearing in antiderivative representations. In particular, constant terms in exponential-integral formulas must be combined with the remaining terms before their asymptotic behaviour is inferred.

For fixed $\nu$, the required functions can be evaluated at the relevant complex arguments and cached or interpolated. To avoid overflow or underflow in products of growing and decaying factors, it is useful to extract the known exponentials, for example by working with
$e^{-2iz}h_\nu^{11}(z)$ and
$e^{2iz}h_\nu^{22}(z)$ together with appropriately scaled outer Hankel functions. Interpolation accuracy must be checked against direct evaluations of the defining integrals.

\paragraph{Cutoffs and convergence checks.}
For a nonzero total frequency, a starting estimate for the outer cutoff is
\begin{align}
    \varepsilon_{\max}
    &\simeq\frac{\Lambda}{|\Omega|}\,.
\end{align}
Its adequacy must be assessed using the complete integrand, including algebraic prefactors. Near folded triangles, the relevant frequency can approach zero, and the asymptotic tail requires a longer numerical range or a separate analytic treatment. A parameter that caps $\varepsilon_{\max}$ supplies no error estimate by itself.

The inner integrals, their interpolation, and the outer integration each introduce numerical errors that must be controlled separately. The final result should be stable under increased cutoffs, improved interpolation accuracy, and changes of the matching time $\eta_0$.

\subsection{With one retarded propagator}
\label{app:RKK_numerics}

We describe the implementation of Eq.~\eqref{eq:RKK-integral}, using the retarded components from Appendix~\ref{app:RRR_numerics} and the regrouped Keldysh components from Appendix~\ref{app:RRK_numerics}. All expressions retain $c_s$ explicitly, with
\begin{align}
    z_i=-c_sk_i\eta\,,
    \qquad
    \nu\equiv\nu_\gamma
    =\frac{3}{2}+\frac{\gamma}{2H}\,.
\end{align}

\paragraph{Component integrals.}
On the early-time interval, define
\begin{align}
    \mathcal I_{h_1h_2h_3}^{RKK,<}
    &=
    \int_{-\infty}^{\eta_0}
    \mathrm{d}\eta\,a^{4-n_{\rm d}}(\eta)
    \left[
        \partial_\eta^{p_1}G_{h_1}^R(k_1,\eta)
    \right]
    \left[
        \partial_\eta^{p_2}G_{h_2}^K(k_2,\eta)
    \right]
    \left[
        \partial_\eta^{p_3}G_{h_3}^K(k_3,\eta)
    \right]\,,
    \qquad h_i\in\{1,2\}\,.
    \label{eq:RKK-component}
\end{align}
The time derivatives of the complete frequency components are given in Eqs.~\eqref{eqn: dGRh1}--\eqref{eqn: dGRh2} and \eqref{eq:RRK_dGK1}--\eqref{eq:RRK_dGK2}.

Each Keldysh component contains two products of an outer Hankel function and an inner integral. For example, the product $G_1^K(k_2,\eta)G_2^K(k_3,\eta)$ is proportional to
\begin{align}
    &(2z_2)^\nu(2z_3)^\nu
    \left[
        H_\nu^{(1)}(z_2)h_\nu^{12}(z_2)
        -H_\nu^{(2)}(z_2)h_\nu^{11}(z_2)
    \right]
    \nonumber\\
    &\qquad\times
    \left[
        H_\nu^{(1)}(z_3)h_\nu^{22}(z_3)
        -H_\nu^{(2)}(z_3)h_\nu^{12}(z_3)
    \right]\,.
\end{align}
All four products obtained by expanding these brackets have the same early-time phase $e^{-ic_s(k_2-k_3)\eta}$. They can therefore remain grouped when selecting the outer contour.

This regrouping replaces the separate $AA$, $AB$, $BA$, and $BB$ frequency classification. The products carrying phases $e^{\pm3iz_j}$ cancel within each complete Keldysh propagator, as shown in Eq.~\eqref{eq:RRK_exact_regrouping}. Consequently, surfaces involving combinations such as $k_1+3k_2-3k_3$ do not require separate contour prescriptions in this representation.

\paragraph{Outer contours and complex conjugation.}
For the components $111$, $112$, $121$, and $211$, the total frequency is negative for nondegenerate momentum triangles. Their early-time contributions are
\begin{align}
    \mathcal I_{h_1h_2h_3}^{RKK,<}
    &=
    i\int_0^\infty
    \mathrm{d}\varepsilon\,
    a^{4-n_{\rm d}}(\eta_0-i\varepsilon)
    \Big[
        \left(\partial_\eta^{p_1}G_{h_1}^R(k_1,\eta)\right)
        \left(\partial_\eta^{p_2}G_{h_2}^K(k_2,\eta)\right)
        \left(\partial_\eta^{p_3}G_{h_3}^K(k_3,\eta)\right)
    \Big]_{\eta=\eta_0-i\varepsilon}\,.
    \label{eq:RKK-rotated-general}
\end{align}
The prefactor $i$ follows from the orientation of the contour from $\eta_0-i\infty$ to $\eta_0$. Along it, the phase $e^{i\Omega\eta}$ becomes
$e^{i\Omega\eta_0}e^{-|\Omega|\varepsilon}$.

For real $\nu$ and real coefficients, exchanging all indices $1\leftrightarrow2$ complex conjugates the component integral:
\begin{align}
    \mathcal I_{222}^{RKK,<}
    &=
    \left(\mathcal I_{111}^{RKK,<}\right)^*\,,
    &
    \mathcal I_{221}^{RKK,<}
    &=
    \left(\mathcal I_{112}^{RKK,<}\right)^*\,,
    \\
    \mathcal I_{212}^{RKK,<}
    &=
    \left(\mathcal I_{121}^{RKK,<}\right)^*\,,
    &
    \mathcal I_{122}^{RKK,<}
    &=
    \left(\mathcal I_{211}^{RKK,<}\right)^*\,.
\end{align}
These conjugate components use the upper contour.

The late-time contribution is evaluated without frequency decomposition:
\begin{align}
    \mathcal I^{RKK,>}
    &=
    \int_{\eta_0}^{0}
    \mathrm{d}\eta\,a^{4-n_{\rm d}}(\eta)
    \left[\partial_\eta^{p_1}G^R(k_1,0,\eta)\right]
    \left[\partial_\eta^{p_2}G^K(k_2,0,\eta)\right]
    \left[\partial_\eta^{p_3}G^K(k_3,0,\eta)\right]\,.
\end{align}
Combining these expressions gives Eq.~\eqref{eq:RKK-assembled}.

\paragraph{Representation and interpolation of the inner functions.}
At fixed $\nu$, the functions $h_\nu^{11}$, $h_\nu^{12}$, and $h_\nu^{22}$ depend only on their complex argument. The same tabulation can therefore be used for both Keldysh legs and reused across momentum configurations. Their integral representations and analytic continuation are specified in Appendix~\ref{app:RRK_numerics}.

The choice between closed and integral representations is numerical. In a closed hypergeometric expression, individual terms can grow exponentially with the imaginary part of the argument even when their sum is small. Subtracting these terms can then remove significant digits. This loss of precision depends on $\nu$, the argument, and the working precision.

The heuristic criterion
\begin{align}
    c_sk_j\varepsilon_{\max}\lesssim5
    \label{eq:RKK-closed-form-criterion}
\end{align}
can be used as an initial rule for retaining a closed expression on the $j$th leg. It measures the imaginary excursion of its argument. The numerical threshold is not an accuracy bound: it must be checked against direct integral evaluations over the relevant range of $\nu$ and varied in convergence tests.

For longer contours, the inner integrals can be evaluated directly and interpolated at the required complex arguments. Known exponential factors should be extracted before interpolation and multiplication by the outer Hankel functions. For example, a growing outer Hankel function can multiply an exponentially small inner integral to give a moderate result; evaluating the two factors without scaling can cause overflow or underflow. The scaled combinations described in Appendix~\ref{app:RRK_numerics} avoid this difficulty.

The two Keldysh legs need not use the same representation. One may be evaluated from a closed expression and the other from an interpolated integral, provided that their normalization, branch choices, and boundary conditions agree.

\paragraph{Common matching time and bridge contributions.}
We use a common matching time $\eta_0$ when assembling the complete integral. One possible choice is
\begin{align}
    \eta_0
    &=
    -\frac{\bar z}{c_s\max(k_2,k_3)}\,,
    \label{eq:RKK-matching-time}
\end{align}
where $\bar z>0$ is a matching parameter. Its variation tests the independence of the result from the separation between deformed early-time integration and real late-time integration.
A tabulated inner function may instead be constructed on a contour with endpoint
\begin{align}
    \eta_{0,j}
    &=
    -\frac{\bar z}{c_sk_j}\,,
    \qquad j=2,3\,,
    \label{eq:RKK-individual-endpoints}
\end{align}
so that its argument has a fixed real part $\bar z$. In that case, its tabulated contour does not necessarily end at the common $\eta_0$.

For any fixed frequency component, the required early-time integral is restored by
\begin{align}
    \mathcal I_{h_1h_2h_3}^{RKK,<}(\eta_0)
    &=
    \mathcal I_{h_1h_2h_3}^{RKK,<}(\eta_{0,j})
    +\mathcal I_{h_1h_2h_3}^{RKK,\mathrm{bridge}}\,,
    \\
    \mathcal I_{h_1h_2h_3}^{RKK,\mathrm{bridge}}
    &=
    \int_{\eta_{0,j}}^{\eta_0}
    \mathrm{d}\eta\,a^{4-n_{\rm d}}(\eta)
    \left[\partial_\eta^{p_1}G_{h_1}^R(k_1,\eta)\right]
    \left[\partial_\eta^{p_2}G_{h_2}^K(k_2,\eta)\right]
    \left[\partial_\eta^{p_3}G_{h_3}^K(k_3,\eta)\right]\,.
    \label{eq:RKK-bridge}
\end{align}
This identity includes the orientation of the finite real-axis interval. The bridge uses the same component integrand as the associated early-time contour. The full late-time integral starts only at the common $\eta_0$, preventing gaps or double counting.

\paragraph{Outer cutoffs and error control.}
For a nonzero frequency, exponential damping suggests the estimate
\begin{align}
    \varepsilon_{\max}
    &\simeq
    \frac{\Lambda}{|\Omega|}\,.
\end{align}
If a capped implementation is used,
\begin{align}
    \varepsilon_{\max}
    &=
    \frac{\Lambda}{|\Omega|+\epsilon_{\rm num}}
    +\varepsilon_{\rm buf}\,,
    \label{eq:RKK-xmax}
\end{align}
then $\epsilon_{\rm num}$ limits the integration range near a vanishing-frequency configuration, while $\varepsilon_{\rm buf}$ adds a finite buffer. Before nondimensionalization, $\epsilon_{\rm num}$ has dimensions of frequency and $\varepsilon_{\rm buf}$ has dimensions of conformal time.

These parameters specify a numerical truncation, not an error estimate. Its adequacy must be established by increasing the range and assessing the omitted asymptotic tail. At an exactly vanishing frequency, convergence is governed by the remaining algebraic behaviour and must be checked separately.

The inner quadratures, interpolation, outer cutoff, and matching procedure introduce distinct numerical errors. The final result must be stable under improvements of each, including changes of the switching threshold in Eq.~\eqref{eq:RKK-closed-form-criterion}.

\paragraph{Example and symmetrization.}
For the $\pi_a\pi_r^{\prime2}$ interaction,
$p_1=0$, $p_2=p_3=1$, and $n_{\rm d}=2$. The corresponding primitive integral is
\begin{align}
    \mathcal I(k_1;k_2,k_3)
    &=
    \int_{-\infty}^{0}
    \mathrm{d}\eta\,a^2(\eta)\,
    G^R(k_1,0,\eta)
    \left[\partial_\eta G^K(k_2,0,\eta)\right]
    \left[\partial_\eta G^K(k_3,0,\eta)\right]\,.
    \label{eq:RKK-piapi2-specialisation}
\end{align}
When the two Keldysh legs have the same derivative structure, exchanging them leaves this integral unchanged. Including their Wick multiplicity and the three assignments of the retarded leg gives
\begin{align}
    \mathcal I_{\rm sym}(k_1,k_2,k_3)
    &=
    2\left[
        \mathcal I(k_1;k_2,k_3)
        +\mathcal I(k_2;k_3,k_1)
        +\mathcal I(k_3;k_1,k_2)
    \right]\,.
    \label{eq:RKK-symmetric-sum}
\end{align}
The contribution to the canonically normalized bispectrum is then
\begin{align}
    B_\pi^{(t)}
    &=
    \frac{1}{f_\pi^2}
    \left(4\gamma_2-\frac{\gamma}{2}\right)
    \mathcal I_{\rm sym}\,,
\end{align}
in agreement with Eq.~\eqref{eq:bispectrum_time_response}. The factor of two is already included in $\mathcal I_{\rm sym}$ and must not be applied again when restoring the vertex coefficient.

\section{The squeezed limit of dissipative bispectra}\label{app:squeezed}

The squeezed limit analysis in Sec.~\ref{subsec:squeezed} focused on the operators relevant for the predictions of \cite{Creminelli:2023aly}. In this appendix we extend it to the full extent of the operators appearing in \Eq{eq:canonormcub} coming from \cite{Salcedo:2024smn}, including those related to the speed of sound, that were put to test in \cite{Salcedo:2026sdn}. We derive five pieces of information for each operator in \Eq{eq:canonormcub}:
\begin{itemize}
    \item Convergence of the early-time contribution: This is the value of $\nu$ such that the early-time contribution, given by the $z\gg1$ limit of the integrands, decays faster than $z^{-1}$.
    \item Squeezed limit of the early-time contribution: This is the power of $x$ from the $z\gg1$ limit of the integrands.
    \item Convergence of the late-time contribution: This is the value of $\nu$ such that the late-time contribution, given by the $z\ll1$ limit of the integrands, decays faster than $z^{-1}$.
    \item Squeezed limit of the late-time contribution: This is the power of $x$ from the $z\ll1$ limit of the integrands.
    \item Dissipation threshold: This corresponds to the dissipation value, which we give by specifying the value of the dimensionless parameter $\nu_{\ast}$, at which the squeezed limit goes from being set by the early-time contribution to be dominated by the late-time contribution.  
\end{itemize}

We have summarised the results of this exhaustive analysis in Tables \ref{tab:squeezed_pia3}, \ref{tab:squeezed_pirpia2} and \ref{tab:squeezed_pir2pia}. This analysis will also shed light on the convergence region of the different operators. In particular, a necessary condition for the existence of the shape is the convergence of its squeezed limit. There may be shapes whose squeezed limit may (conditionally) converge while other configurations may still diverge. The most stringiest convergence condition will come from the early-time contribution to the squeezed limit. This is because the early-times oscillatory tails on converge as long as there is a damping\footnote{In particular, conditional convergence takes place for $1>\alpha>0$, while the integrals absolutely converge if $\alpha\geq1$. There may be a conditional convergence threshold that does not extend to the full shape. This is why the convergence thresholds discussed here are necessary but may not be sufficient for a particular shape to exist.} $z^{-\alpha}$ with $\alpha>0$. We will use this damping criteria for early-time contributions to establish the convergence threshold of the squeezed limit at early times. A similar condition can be applied to the late-time contributions. However, as we shall see, all late time contributions are convergent for any value of the dissipation under consideration. A comprehensive study of the convergence away from the squeezed limit can be found in App.~\ref{app:bispectrum_convergence}

\subsection{With three retarded propagators}

We start by consider the last line in \eqref{eq:canonormcub}, we find five different vertices:
\begin{equation}
    S^{\left(3\right)}_{\rm eff}\supset\frac{1}{\fpi^{2}}\int \dd^{4}x\,\left[\delta_1 a^4 \pia^3 + (\delta_5- \delta_2) a^2 \pia^{\prime2} \pia  + \delta_2 a^2 (\partial_i \pia)^2 \pia - \delta_4 a  (\partial_i \pia)^2 \pi'_a + (\delta_4-\delta_6) a \pia^{\prime3}\right].
\end{equation}
To study these bispectra, we consider the simplified normalization of the retarded propagator, such that we work with the scale invariant function $R_{\nu}\left(z\right)$ \eqref{eq:R_nu_def} and its derivative. Therefore, we only need to know four different limits:
\begin{align}
    R_{\nu}\left(z\right)&\sim z^{\frac{5}{2}-\nu} \cos\left(z-\nu\frac{\pi}{2}-\frac{\pi}{4}\right) ,\quad \text{for} \quad z\gg1, \\
    R'_{\nu}\left(z\right)&\sim z^{\frac{5}{2}-\nu}\sin\left(z-\nu\frac{\pi}{2}-\frac{\pi}{4}\right) ,\quad \text{for} \quad z\gg1,
\end{align}
and
\begin{align}
     R_{\nu}\left(z\right)&\sim z^{3},\quad \text{for} \quad z\ll1, \\
    R'_{\nu}\left(z\right)&\sim z^{2} ,\quad \text{for} \quad z\ll1.
\end{align}

\paragraph{Two time derivatives.} The shape function for the operator $\dpia^{2}\pia$ is given by
\begin{equation}
    S\left(x_{1},x_{2}\right) \sim \frac{1}{x_{1}}\mathcal{I}^{\left(5\right)}_{\nu}\left(x_{1};x_{2},1\right)+\frac{1}{x_{2}}\mathcal{I}^{\left(5\right)}_{\nu}\left(x_{2};1,x_{1}\right)+\mathcal{I}^{\left(5\right)}_{\nu}\left(1;x_{1},x_{2}\right),
\end{equation}
with
\begin{equation}
    \mathcal{I}^{\left(5\right)}_{\nu}\left(y_{a};y_{b},y_{c}\right) = \int_{0}^{+\infty}\frac{dz}{z^{2}}R_{\nu}\left(y_{a}z\right)R'_{\nu}\left(y_{b}z\right)R'_{\nu}\left(y_{c}z\right).
\end{equation}
The isosceles shape is given by the combination
\begin{equation}
    S\left(x,1\right)\sim\frac{1}{x}\mathcal{I}^{\left(5\right)}_{\nu}\left(x;1,1\right)+2\mathcal{I}^{\left(5\right)}_{\nu}\left(1;x,1\right)\,,
\end{equation}
which can be expanded at late and early times as
\begin{table}[ht]
  \centering
  \renewcommand{\arraystretch}{1.6}
  \begin{tabular}{|c|c|c|}
    \hline
     & $\mathcal{I}^{\left(5\right)}_{\nu}\left(x;1,1\right)$ & $\mathcal{I}^{\left(5\right)}_{\nu}\left(1;x,1\right)$ \\
    \hline
     $z\gg1$ & $x^{2\nu-4}\int dz \left[z^{\frac{11}{2}-3\nu}\cos(z)\right]$ & $x^{2\nu-4}\int dz \left[z^{\frac{11}{2}-3\nu}\sin(z)\right]$  \\ \hline
     $z\ll1$ & $x^{3}\int dz\, z^{5}$ & $x^{2}\int dz\, z^{5}$ \\ \hline
  \end{tabular}
\end{table}\\
This shows that the early time is only convergent for $\nu\geq\frac{11}{6}$. Similarly, we can see that the squeezed limit at dissipation $\frac{11}{6}\leq\nu\leq\frac{7}{2}$ is given by $x^{2\nu-5}$ and for $\nu\geq\frac{7}{2}$ is given by $x^{2}$.

\paragraph{Two spatial derivatives.} The shape function for the vertex $\left(\partial_{i}\pia\right)^{2}\pia$ is given by
\begin{equation}
    S\left(x_{1},x_{2}\right)\sim\frac{x_{1}^{2}+x_{2}^{2}+1}{x_{1}x_{2}}\mathcal{I}_{\nu}^{\left(6\right)}\left(x_{1},x_{2},1\right),
\end{equation}
with the integral
\begin{equation}\label{eq:squeezed_I6}
    \mathcal{I}_{\nu}^{\left(6\right)}\left(y_{a},y_{b},y_{c}\right)=\int_{0}^{+\infty}\frac{dz}{z^{2}}R_{\nu}\left(y_{a}z\right)R_{\nu}\left(y_{b}z\right)R_{\nu}\left(y_{c}z\right).
\end{equation}
In the isosceles configuration the shape simplifies to
\begin{equation}
    S\left(x,1\right)\sim\frac{x^{2}+2}{x}\mathcal{I}_{\nu}^{\left(6\right)}\left(x,1,1\right),
\end{equation}
such that
\begin{table}[ht]
  \centering
  \renewcommand{\arraystretch}{1.6}
  \begin{tabular}{|c|c|}
    \hline
     & $\mathcal{I}^{\left(6\right)}_{\nu}\left(x,1,1\right)$ \\
    \hline
     $z\gg1$ & $x^{2\nu-4}\int dz \left[z^{\frac{11}{2}-3\nu}\cos(z)\right]$  \\ \hline
     $z\ll1$ & $x^{3}\int dz\, z^{7}$ \\ \hline
  \end{tabular}
\end{table}\\
Here, we can see that the early time contribution only converges for $\nu\geq\frac{11}{6}$ while the late time contribution is always convergent. Furthermore, we find that the squeezed limit is given again by $x^{2\nu-5}$ for $\frac{11}{6}\leq\nu\leq\frac{7}{2}$ and by $x^{2}$ for $\nu\geq\frac{7}{2}$. 

\paragraph{Three time derivatives.} The operator $\dpia^{3}$ has a simple shape integral
\begin{equation}
    S\left(x_{1},x_{2}\right)\sim\mathcal{I}_{\nu}^{\left(7\right)}\left(x_{1},x_{2},1\right),
\end{equation}
with the integral
\begin{equation}
    \mathcal{I}_{\nu}^{\left(7\right)}\left(y_{a},y_{b},y_{c}\right)=\int_{0}^{+\infty}\frac{dz}{z}R'_{\nu}\left(y_{a}z\right)R'_{\nu}\left(y_{b}z\right)R'_{\nu}\left(y_{c}z\right).
\end{equation}
The isosceles configuration is particularly simple
\begin{equation}
    S\left(x,1\right)\sim\mathcal{I}_{\nu}^{\left(7\right)}\left(x,1,1\right),
\end{equation}
where the early-time and late-time contributions are
\begin{table}[ht]
  \centering
  \renewcommand{\arraystretch}{1.6}
  \begin{tabular}{|c|c|}
    \hline
     & $\mathcal{I}^{\left(7\right)}_{\nu}\left(x,1,1\right)$ \\
    \hline
     $z\gg1$ & $x^{2\nu-5}\int dz \left[z^{\frac{13}{2}-3\nu}\sin(z)\right]$  \\ \hline
     $z\ll1$ & $x^{2}\int dz\, z^{5}$ \\ \hline
  \end{tabular}
\end{table}\\
Here, we can see that the early time contribution only converges for $\nu\geq\frac{13}{6}$ while the late time contribution is always convergent. We find that the squeezed limit is given by $x^{2\nu-5}$ for $\frac{13}{6}\leq\nu\leq\frac{7}{2}$ and by $x^{2}$ for $\nu\geq\frac{7}{2}$. 

\paragraph{One time derivative and two spatial derivatives.} At alst, we consider the final operator with only advanced fields $\dpia\left(\partial_{i}\pia\right)^{2}$. In this case the shape is given by
\begin{align}
    S\left(x_{1},x_{2}\right)\sim&\frac{x_{1}^{2}-x_{2}^{2}-1}{x_{2}}\mathcal{I}^{\left(8\right)}\left(x_{1};x_{2},1\right)+\frac{x_{2}^{2}-1-x_{1}^{2}}{x_{1}}\mathcal{I}^{\left(8\right)}\left(x_{2};1,x_{1}\right)\nonumber\\
    &+\frac{1-x_{1}^{2}-x_{2}^{2}}{x_{1}x_{2}}\mathcal{I}^{\left(8\right)}\left(1;x_{1},x_{2}\right)
\end{align}
with the integral
\begin{equation}
    \mathcal{I}^{\left(8\right)}\left(y_{a};y_{b},y_{c}\right)=\int_{0}^{+\infty}\frac{dz}{z}R'_{\nu}\left(y_{a}z\right)R_{\nu}\left(y_{b}z\right)R_{\nu}\left(y_{c}z\right).
\end{equation}
The isosceles configuration simplifies to
\begin{equation}
    S\left(x_{1},x_{2}\right)\sim\left(x^{2}-2\right)\mathcal{I}_{\nu}^{\left(8\right)}\left(x;1,1\right)-2x\mathcal{I}_{\nu}^{\left(8\right)}\left(1;1,x\right).
\end{equation}
The early-time and late-time contributions can be summarised as
\begin{table}[ht]
  \centering
  \renewcommand{\arraystretch}{1.6}
  \begin{tabular}{|c|c|c|}
    \hline
     & $\mathcal{I}^{\left(8\right)}_{\nu}\left(x;1,1\right)$ & $\mathcal{I}^{\left(8\right)}_{\nu}\left(1;x,1\right)$ \\
    \hline
     $z\gg1$ & $x^{2\nu-5}\int dz \left[z^{\frac{13}{2}-3\nu}\sin(z)\right]$ & $x^{2\nu-5}\int dz \left[z^{\frac{13}{2}-3\nu}\cos(z)\right]$  \\ \hline
     $z\ll1$ & $x^{2}\int dz\, z^{7}$ & $x^{3}\int dz\, z^{7}$ \\ \hline
  \end{tabular}
\end{table}\\
We can again see that the early time contribution only converges for $\nu\geq\frac{13}{6}$ while the late time contribution is always convergent. We find that the squeezed limit is given by $x^{2\nu-5}$ for $\frac{13}{6}\leq\nu\leq\frac{7}{2}$ and by $x^{2}$ for $\nu\geq\frac{7}{2}$. 

\paragraph{Summary.}
Table~\ref{tab:squeezed_pia3} summarises the convergence properties
and squeezed-limit behaviour of the purely advanced vertices.
While the late-time contribution converges for all $\nu\geq3/2$,
the convergence of the early-time contribution depends on the
number of derivatives, irrespective of their spatial or temporal
nature. In particular, the two- and three-derivative operators
require $\nu\geq11/6$ and $\nu\geq13/6$, respectively. Interestingly,
all four derivative operators exhibit the same squeezed-limit
scaling and share the same dissipation threshold $\nu_\ast=7/2$.

These convergence conditions apply to generic linear combinations
of the operators within each pair. Special cancellations arise,
however, for the combinations
\begin{equation}
    \pia\partial_\mu\pia\partial^\mu\pia
    \qquad\text{and}\qquad
    \dpia\partial_\mu\pia\partial^\mu\pia.
\end{equation}
In both cases, the leading divergent contributions cancel, leaving
a contribution proportional to that of the $\pia^3$ operator, with
a coefficient controlled by the dissipation rate $\gamma$.
Consequently, both combinations converge for all $\nu\geq3/2$.
Modulo contributions proportional to $\pia^3$, the four derivative
operators therefore reduce to two independent combinations.

\begin{table}[htbp]
    \centering
    \renewcommand{\arraystretch}{1.6}
    \setlength{\tabcolsep}{10pt}
    \begin{tabular}{@{}lccccc@{}}
        \toprule
        & \multicolumn{2}{c}{Early times ($z\gg1$)}
        & & \multicolumn{2}{c}{Late times ($z\ll1$)}
        \\
        \cmidrule(lr){2-3}\cmidrule(lr){5-6}
        Operator
        & Convergence & Scaling
        & $\nu_\ast$
        & Convergence & Scaling
        \\
        \midrule
        $\pia^3$
        & $\nu\geq\frac32$
        & $x^{\frac{\gamma}{H}}$
        & $\frac52$
        & $\nu\geq\frac32$
        & $x^2$
        \\[4pt]
        $\pia\dpia^2,\quad \pia(\partial_i\pia)^2$
        & $\nu\geq\frac{11}{6}$
        & $x^{\frac{\gamma}{H}-2}$
        & $\frac72$
        & $\nu\geq\frac32$
        & $x^2$
        \\[4pt]
        $\dpia^3,\quad \dpia(\partial_i\pia)^2$
        & $\nu\geq\frac{13}{6}$
        & $x^{\frac{\gamma}{H}-2}$
        & $\frac72$
        & $\nu\geq\frac32$
        & $x^2$
        \\
        \bottomrule
    \end{tabular}
    \caption{Convergence conditions and squeezed-limit scaling of
    the bispectrum shapes generated by purely advanced vertices.
    The parameter $\nu_\ast$ denotes the dissipation threshold
    above which the late-time contribution dominates the squeezed
    limit. Operators with identical convergence properties and
    squeezed-limit scaling are grouped together. The convergence
    conditions assume generic Wilson coefficients.}
    \label{tab:squeezed_pia3}
\end{table}

\subsection{With two retarded propagators}

We now consider the third and fourth lines of \eqref{eq:canonormcub}:
\begin{align}
    S^{\left(3\right)}_{\rm eff}\supset\frac{1}{\fpi^{2}}\int \dd^{4}x\,&i \Big[\left(2\beta_7-\beta_3\right) a^2 \pi'_{r} \pi'_{a} \pia + \beta_3 a^2 \partial_i \pir  \partial^i \pia \pia + 2( \beta_6 - \beta_8) a \pi'_{r} \pia^{\prime2} \Big. \nonumber \\
& \qquad \quad  - 2\beta_5 a^3 \pir^{\prime} \pia^2  - 2 \beta_6 a \pir^{\prime} (\partial_i\pia)^2 \Big]  \Big. \,.
\end{align}
To study these bispectra, and those involving two Keldysh propagators, we leverage the expansions developed for the function $g_{\nu}\left(z\right)$ in \eqref{eq:keldysh_late} and \eqref{eq:keldysh_early} and its derivatives in \eqref{eq:dkeldysh_late} and \eqref{eq:dkeldysh_early}. 

\paragraph{Two time derivatives.} The first operator to consider is $\dpir\dpia\pia$, whose shape function is given by the sum
\begin{equation}
    S\left(x_{1},x_{2}\right)\sim \mathcal{I}_{\nu}^{\left(9\right)}\left(x_{1};x_{2};1\right)+\frac{1}{x_{1}}\mathcal{I}_{\nu}^{\left(9\right)}\left(x_{2};1;x_{1}\right)+\frac{1}{x_{2}}\mathcal{I}_{\nu}^{\left(9\right)}\left(1;x_{1};x_{2}\right),
\end{equation}
where the integral $\mathcal{I}_{\nu}^{\left(9\right)}$ is given by
\begin{equation}
    \mathcal{I}_{\nu}^{\left(9\right)}\left(y_{a};y_{b};y_{x}\right)=\int_{0}^{+\infty}\frac{dz}{z^{2}}g'_{\nu}\left(y_{a}z\right)R'_{\nu}\left(y_{b}z\right)R_{\nu}\left(y_{c}z\right).
    \label{eq:I9}
\end{equation}
The shape in the isosceles configuration is given by
\begin{equation}
    S\left(x,1\right)\sim \mathcal{I}_{\nu}^{\left(9\right)}\left(x;1;1\right)+\frac{1}{x}\mathcal{I}_{\nu}^{\left(9\right)}\left(1;1;x\right)+\mathcal{I}_{\nu}^{\left(9\right)}\left(1;x;1\right).
\end{equation}
We can expand the integrals at early and late times to find 
\begin{table}[ht]
  \centering
  \renewcommand{\arraystretch}{1.6}
  \begin{tabular}{|c|c|c|c|}
    \hline
     & $\mathcal{I}^{\left(9\right)}_{\nu}\left(x;1;1\right)$ & $\mathcal{I}^{\left(9\right)}_{\nu}\left(1;x;1\right)$ & $\mathcal{I}^{\left(9\right)}_{\nu}\left(1;1;x\right)$\\
    \hline
     $z\gg1$ & $x^{2\nu-4}\int dz \left[z^{\frac{9}{2}-3\nu}\cos(z)\right]$ & $x^{2\nu-3}\int dz \left[z^{\frac{9}{2}-3\nu}\sin(z)\right]$ & $x^{2\nu-3}\int dz \left[z^{\frac{9}{2}-3\nu}\sin(z)\right]$  \\ \hline
     $z\ll1$ & $x\int dz\, z^{4}$ & $x^{2}\int dz\, z^{4}$ & $x^{3}\int dz\, z^{4}$ \\ \hline
  \end{tabular}
\end{table}\\
where we can see that the contribution from the early-time limit converges for $\nu\geq\frac{3}{2}$. The squeezed limit is dominated by the early-time contribution for $\frac{5}{2}\geq\nu\geq\frac{3}{2}$ with a power law set by $x^{2\nu-4}$. For $\nu\geq \frac{5}{2}$ the integral is dominated by the late-time contributions, with a squeezed limit that goes as $x$.

\paragraph{Two spatial derivatives.} The second two-derivative operator is $\partial_{i}\pir\partial_{i}\pia\pia$. This leaves a shape function of the form
\begin{align}
    S\left(x_{1},x_{2}\right)\sim&\frac{1-x_{1}^{2}-x_{2}^{2}}{x_{1}x_{2}}\mathcal{I}_{\nu}^{\left(10\right)}\left(x_{1};x_{2},1\right)+\frac{x_{1}^{2}-x_{2}^{2}-1}{x_{1}x_{2}}\mathcal{I}_{\nu}^{\left(10\right)}\left(x_{2};1,x_{1}\right)\nonumber\\
    &+\frac{x_{2}^{2}-1-x_{1}^{2}}{x_{1}x_{2}}\mathcal{I}_{\nu}^{\left(10\right)}\left(1;x_{1},x_{2}\right),
\end{align}
with the integral
\begin{equation}
    \mathcal{I}_{\nu}^{\left(10\right)}\left(y_{a};y_{b},y_{c}\right) = \int_{0}^{+\infty}\frac{dz}{z^{2}}g_{\nu}\left(y_{a}z\right)R_{\nu}\left(y_{a}z\right)R_{\nu}\left(y_{a}z\right).
\end{equation}
The isosceles configuration of this shape is given by
\begin{equation}
    S\left(x_{1},x_{2}\right)\sim-2x\mathcal{I}_{\nu}^{\left(10\right)}\left(x;1,1\right)+\frac{x^{2}-2}{x}\mathcal{I}_{\nu}^{\left(10\right)}\left(1;1,x\right).
\end{equation}
We can expand the contributing integrals at early and late times.
\begin{table}[ht]
  \centering
  \renewcommand{\arraystretch}{1.6}
  \begin{tabular}{|c|c|c|}
    \hline
     & $\mathcal{I}^{\left(10\right)}_{\nu}\left(x;1,1\right)$ & $\mathcal{I}^{\left(10\right)}_{\nu}\left(1;1,x\right)$ \\
    \hline
     $z\gg1$ & $x^{2\nu-4}\int dz \left[z^{\frac{9}{2}-3\nu}\sin(z)\right]$ & $x^{2\nu-3}\int dz \left[z^{\frac{9}{2}-3\nu}\cos(z)\right]$  \\ \hline
     $z\ll1$ & $\int dz\, z^{4}$ & $x^{3}\int dz\, z^{4}$ \\ \hline
  \end{tabular}
\end{table}\\
We can see again that the contribution from the early-time limit only converges for $\nu\geq\frac{3}{2}$. The squeezed limit is dominated by the early-time contribution for $\frac{5}{2}\geq\nu\geq\frac{3}{2}$ with a power law set by $x^{2\nu-4}$. For $\nu\geq \frac{5}{2}$ the integral is dominated by the late-time contributions, with a squeezed limit that goes as $x$.

\paragraph{Three time derivatives.} The first three-derivative operator under consideration is $\dpir\dpia^{2}$, whose shape function is given by the integrals
\begin{equation}
    S\left(x_{1},x_{2}\right)\sim \mathcal{I}_{\nu}^{\left(11\right)}\left(x_{1};x_{2},1\right)+\mathcal{I}_{\nu}^{\left(11\right)}\left(x_{2};1,x_{1}\right)+\mathcal{I}_{\nu}^{\left(11\right)}\left(1;x_{1},x_{2}\right),
\end{equation}
with the integral
\begin{equation}
    \mathcal{I}_{\nu}^{\left(11\right)}\left(y_{a};y_{b},y_{c}\right) = \int_{0}^{+\infty}\frac{dz}{z}g'_{\nu}\left(y_{a}z\right)R'_{\nu}\left(y_{b}z\right)R'_{\nu}\left(y_{c}z\right).
\end{equation}
In the isosceles configuration, the shape takes the form
\begin{equation}
    S\left(x_{1},x_{2}\right)\sim \mathcal{I}_{\nu}^{\left(11\right)}\left(x;1,1\right)+2\mathcal{I}_{\nu}^{\left(11\right)}\left(1;1,x\right),
\end{equation}
where we can expand at early and late times.
\begin{table}[ht]
  \centering
  \renewcommand{\arraystretch}{1.6}
  \begin{tabular}{|c|c|c|}
    \hline
     & $\mathcal{I}^{\left(11\right)}_{\nu}\left(x;1,1\right)$ & $\mathcal{I}^{\left(11\right)}_{\nu}\left(1;1,x\right)$ \\
    \hline
     $z\gg1$ & $x^{2\nu-5}\int dz \left[z^{\frac{11}{2}-3\nu}\sin(z)\right]$ & $x^{2\nu-4}\int dz \left[z^{\frac{11}{2}-3\nu}\cos(z)\right]$  \\ \hline
     $z\ll1$ & $x\int dz\, z^{6}$ & $x^{3}\int dz\, z^{6}$ \\ \hline
  \end{tabular}
\end{table}\\
We find that the contribution from the early-time limit only converges for $\nu\geq\frac{11}{6}$. The squeezed limit is dominated by the early-time contribution for $3\geq\nu\geq\frac{11}{6}$ with a power law set by $x^{2\nu-5}$. For $\nu\geq 3$ the integral is dominated by the late-time contributions, with a squeezed limit that goes as $x$.

\paragraph{One time derivative and two spatial derivatives.} As discussed in Sec.~\ref{subsec:open_efti} there is only one single-Keldysh operator with one time derivative and two spatial derivatives, $\dpir\left(\partial_{i}\pia\right)^{2}$
\begin{align}
    S\left(x_{1},x_{2}\right)\sim & \frac{x_{1}^{2}-x_{2}^{2}-1}{x_{2}}\mathcal{I}_{\nu}^{\left(12\right)}\left(x_{1};x_{2},1\right) + \frac{x_{2}^{2}-1-x_{1}^{2}}{x_{1}}\mathcal{I}_{\nu}^{\left(12\right)}\left(x_{2};1,x_{1}\right)\nonumber\\
    &+\frac{1-x_{1}^{2}-x_{2}^{2}}{x_{1}x_{2}}\mathcal{I}_{\nu}^{\left(12\right)}\left(1;x_{1},x_{2}\right),
\end{align}
with the integral
\begin{equation}
    \mathcal{I}_{\nu}^{\left(12\right)}\left(y_{a};y_{b},y_{c}\right) = \int_{0}^{+
    \infty}\frac{dz}{z}g'_{\nu}\left(y_{a}\right)R_{\nu}\left(y_{b}\right)R_{\nu}\left(y_{c}\right).
\end{equation}
The isosceles configurations are given by
\begin{equation}
    S\left(x_{1},x_{2}\right)\sim 2\left(x^{2}-2\right)\mathcal{I}_{\nu}^{\left(12\right)}\left(x;1,1\right) -2x\mathcal{I}_{\nu}^{\left(12\right)}\left(1;1,x\right),
\end{equation}
where we can expand the integrals at $z\gg1$ and $z\ll1$.
\begin{table}[ht]
  \centering
  \renewcommand{\arraystretch}{1.6}
  \begin{tabular}{|c|c|c|}
    \hline
     & $\mathcal{I}^{\left(12\right)}_{\nu}\left(x;1,1\right)$ & $\mathcal{I}^{\left(12\right)}_{\nu}\left(1;1,x\right)$ \\
    \hline
     $z\gg1$ & $x^{2\nu-5}\int dz \left[z^{\frac{11}{2}-3\nu}\sin(z)\right]$ & $x^{2\nu-4}\int dz \left[z^{\frac{11}{2}-3\nu}\cos(z)\right]$  \\ \hline
     $z\ll1$ & $x\int dz\, z^{6}$ & $x^{3}\int dz\, z^{6}$ \\ \hline
  \end{tabular}
\end{table}\\
We find again that the contribution from the early-time limit only converges for $\nu\geq\frac{11}{6}$. The squeezed limit is dominated by the early-time contribution for $3\geq\nu\geq\frac{11}{6}$ with a power law set by $x^{2\nu-5}$. For $\nu\geq 3$ the integral is dominated by the late-time contributions, with a squeezed limit that goes as $x$.

\paragraph{Summary.}
Table~\ref{tab:squeezed_pirpia2} summarises the convergence properties
and squeezed-limit behaviour of the single-Keldysh vertices.
As for the purely advanced vertices in Table~\ref{tab:squeezed_pia3}, the late-time contribution
converges for all $\nu\geq3/2$, while the early-time convergence
conditions become more restrictive as the number of derivatives
acting on the advanced fields increases. In particular, operators
with at most one derivative acting on the advanced fields converge
for all $\nu\geq3/2$, whereas those with two derivatives require
$\nu\geq11/6$.

A simple pattern also emerges in the squeezed limit. Each additional
derivative acting on an advanced field decreases the power of $x$
in the early-time contribution by one, irrespective of whether the
derivative is spatial or temporal. Since the late-time contribution
universally scales as $x$, the corresponding dissipation threshold
$\nu_\ast$ increases by $1/2$ for each additional derivative.

As in the purely advanced sector, these convergence conditions apply
to generic linear combinations of operators. Additional symmetries,
which we have not imposed in this analysis, may enforce cancellations
between the leading divergent contributions and thereby relax the
convergence conditions inferred from the individual operators.

\begin{table}[htbp]
    \centering
    \renewcommand{\arraystretch}{1.6}
    \setlength{\tabcolsep}{10pt}
    \begin{tabular}{@{}lccccc@{}}
        \toprule
        & \multicolumn{2}{c}{Early times ($z\gg1$)}
        & & \multicolumn{2}{c}{Late times ($z\ll1$)}
        \\
        \cmidrule(lr){2-3}\cmidrule(lr){5-6}
        Operator
        & Convergence & Scaling
        & $\nu_\ast$
        & Convergence & Scaling
        \\
        \midrule
        $\dpir\pia^2$
        & $\nu\geq\frac32$
        & $x^{\frac{\gamma}{H}}$
        & $2$
        & $\nu\geq\frac32$
        & $x$
        \\[4pt]
        $\dpir\dpia\pia,\quad \partial_i\pir\partial_i\pia\pia$
        & $\nu\geq\frac32$
        & $x^{\frac{\gamma}{H}-1}$
        & $\frac52$
        & $\nu\geq\frac32$
        & $x$
        \\[4pt]
        $\dpir\dpia^2,\quad \dpir(\partial_i\pia)^2$
        & $\nu\geq\frac{11}{6}$
        & $x^{\frac{\gamma}{H}-2}$
        & $3$
        & $\nu\geq\frac32$
        & $x$
        \\
        \bottomrule
    \end{tabular}
    \caption{Convergence conditions and squeezed-limit scaling of
    the bispectrum shapes generated by single-Keldysh vertices.
    The parameter $\nu_\ast$ denotes the dissipation threshold
    above which the late-time contribution dominates the squeezed
    limit. Operators with identical convergence properties and
    squeezed-limit scaling are grouped together. The convergence
    conditions assume generic Wilson coefficients.}
    \label{tab:squeezed_pirpia2}
\end{table}

\subsection{With one retarded propagator}

We finally move on to the first two lines of \Eq{eq:canonormcub}:
\begin{align}
S_{\mathrm{eff}}^{(3)}\supset\frac{1}{f_\pi^2}\int \mathrm{d}^4x \Big\{&\Big[4 \alpha_2 -  \frac{3}{2} (c^2_s-1) \Big]  a \pir^{\prime2} \pi'_{a} +\frac{1}{2} (c^2_s-1) a \left[\left(\partial_i \pir \right)^2 \pi'_a + 2 \pi'_{r}	\partial_i \pir  \partial^i \pia \right] \\
& \qquad \quad + \left(4 \gamma_2 - \frac{\gamma}{2}\right)  a^2\pir^{\prime2} \pia	+ \frac{\gamma}{2} a^2	\left(\partial_i \pir \right)^2 \pia \nonumber \Big\}
\end{align}

\paragraph{Three time derivatives.} The first three derivative operator's shape under consideration is given by
\begin{equation}
    S\left(x_{1},x_{2}\right)=\mathcal{I}_{\nu}^{\left(13\right)}\left(x_{1},x_{2};1\right)+\mathcal{I}_{\nu}^{\left(13\right)}\left(x_{2},1;x_{1}\right)+\mathcal{I}_{\nu}^{\left(13\right)}\left(1,x_{1};x_{2}\right),
\end{equation}
with the integral
\begin{equation}
    \mathcal{I}_{\nu}^{\left(13\right)}\left(y_{a},y_{b};y_{c}\right) = \int_{0}^{+\infty}\frac{dz}{z}g_{\nu}'\left(y_{a}z\right)g_{\nu}'\left(y_{b}z\right)R_{\nu}'\left(y_{c}z\right).
\end{equation}
The isosceles configuration is given by the sum
\begin{equation}
    S\left(x,1\right)=2\mathcal{I}_{\nu}^{\left(13\right)}\left(x,1;1\right)+\mathcal{I}_{\nu}^{\left(13\right)}\left(1,1;x\right).
\end{equation}
Expanding at early and late times we find
\begin{table}[ht]
  \centering
  \renewcommand{\arraystretch}{1.6}
  \begin{tabular}{|c|c|c|}
    \hline
     & $\mathcal{I}^{\left(13\right)}_{\nu}\left(x;1,1\right)$ & $\mathcal{I}^{\left(13\right)}_{\nu}\left(1;1,x\right)$ \\
    \hline
     $z\gg1$ & $x^{2\nu-4}\int dz \left[z^{\frac{9}{2}-3\nu}\sin(z)\right]$ & $x^{2\nu-3}\int dz \left[z^{\frac{9}{2}-3\nu}\cos(z)\right]$  \\ \hline
     $z\ll1$ & $x\int dz\, z^{3}$ & $x^{2}\int dz\, z^{6}$ \\ \hline
  \end{tabular}
\end{table}\\
such that the contribution from the early-time limit only converges for $\nu\geq\frac{3}{2}$. The squeezed limit is dominated by the early-time contribution for $\frac{5}{2}\geq\nu\geq\frac{3}{2}$ with a power law set by $x^{2\nu-4}$. For $\nu\geq \frac{5}{2}$ the integral is dominated by the late-time contributions, with a squeezed limit that goes as $x$.

\paragraph{One time derivative and two spatial derivatives (case I).} The second three-derivative operator's shape is given by
\begin{align}
    S\left(x_{1},x_{2}\right)\sim& \frac{1-x_{1}^{2}-x_{2}^{2}}{x_{1}x_{2}}\mathcal{I}^{\left(14\right)}_{\nu}\left(x_{1},x_{2};1\right)+\frac{x_{1}^{2}-x_{2}^{2}-1}{x_{2}}\mathcal{I}^{\left(14\right)}_{\nu}\left(x_{2},1;x_{1}\right)
    \nonumber\\
    &+\frac{x_{2}^{2}-1-x_{1}^{2}}{x_{1}}\mathcal{I}^{\left(14\right)}_{\nu}\left(1,x_{1};1\right),
\end{align}
with the integral
\begin{equation}
    \mathcal{I}^{\left(14\right)}_{\nu}\left(y_{a},y_{b};y_{c}\right) = \int_{0}^{+\infty}\frac{dz}{z}g_{\nu}\left(y_{a}z\right)g_{\nu}\left(y_{b}z\right)R'_{\nu}\left(y_{c}z\right).
    \label{eq:I14}
\end{equation}
The isosceles configuration is given by the sum
\begin{align}
    S\left(x_{1},x_{2}\right)\sim& -2x\mathcal{I}^{\left(14\right)}_{\nu}\left(x,1;1\right)+\left(x^{2}-2\right)\mathcal{I}^{\left(14\right)}_{\nu}\left(1,1;x\right),
\end{align}
from which we can expand the $z\gg1$ and $z\ll1$ asymptotic behaviour.
\begin{table}[ht]
  \centering
  \renewcommand{\arraystretch}{1.6}
  \begin{tabular}{|c|c|c|}
    \hline
     & $\mathcal{I}^{\left(14\right)}_{\nu}\left(x;1,1\right)$ & $\mathcal{I}^{\left(14\right)}_{\nu}\left(1;1,x\right)$ \\
    \hline
     $z\gg1$ & $x^{2\nu-4}\int dz \left[z^{\frac{9}{2}-3\nu}\sin(z)\right]$ & $x^{2\nu-3}\int dz \left[z^{\frac{9}{2}-3\nu}\cos(z)\right]$  \\ \hline
     $z\ll1$ & $\int dz\, z$ & $x^{2}\int dz\, z$ \\ \hline
  \end{tabular}
\end{table}\\
We can see that the contribution from the early-time limit only converges for $\nu\geq\frac{3}{2}$. The squeezed limit is dominated by the early-time contribution for $2\geq\nu\geq\frac{3}{2}$ with a power law set by $x^{2\nu-3}$. For $\nu\geq 2$ the integral is dominated by the late-time contributions, with a squeezed limit that goes as $x$.

\paragraph{One time derivative and two spatial derivatives (case II).} The third three-derivative operator's shape is given by
\begin{align}
    S\left(x_{1},x_{2}\right)\sim& \frac{x_{1}^{2}-x_{2}^{2}-1}{x_{2}}\left[\mathcal{I}^{\left(15\right)}_{\nu}\left(x_{1};x_{2};1\right)+\mathcal{I}^{\left(15\right)}_{\nu}\left(x_{1};1;x_{2}\right)\right]\\
    &+\frac{x_{2}^{2}-1-x_{1}^{2}}{x_{1}}\left[\mathcal{I}^{\left(15\right)}_{\nu}\left(x_{2};1;x_{1}\right)+\mathcal{I}^{\left(15\right)}_{\nu}\left(x_{2};x_{1};1\right)\right]\nonumber\\
    &+\frac{1-x_{1}^{2}-x_{2}^{2}}{x_{1}x_{2}}\left[\mathcal{I}^{\left(15\right)}_{\nu}\left(1;x_{1};x_{2}\right)+\mathcal{I}^{\left(15\right)}_{\nu}\left(1;x_{2};x_{1}\right)\right]\nonumber
\end{align}
with the integral
\begin{equation}
    \mathcal{I}^{\left(14\right)}_{\nu}\left(y_{a},y_{b};y_{c}\right) = \int_{0}^{+\infty}\frac{dz}{z}g'_{\nu}\left(y_{a}z\right)g_{\nu}\left(y_{b}z\right)R_{\nu}\left(y_{c}z\right).
\end{equation}
In the isosceles configuration this takes the form
\begin{equation}
    S\left(x,1\right)\sim 2\left(x^{2}-2\right)\mathcal{I}^{\left(15\right)}_{\nu}\left(x;1;1\right)
    -2x\left[\mathcal{I}^{\left(15\right)}_{\nu}\left(1;x;1\right)+\mathcal{I}^{\left(15\right)}_{\nu}\left(1;1;x\right)\right].
\end{equation}
We then expand the $z\gg1$ and $z\ll1$ asymptotic behaviour.
\begin{table}[ht]
  \centering
  \renewcommand{\arraystretch}{1.6}
  \begin{tabular}{|c|c|c|c|}
    \hline
     & $\mathcal{I}^{\left(14\right)}_{\nu}\left(x;1;1\right)$ & $\mathcal{I}^{\left(14\right)}_{\nu}\left(1;x;1\right)$ & $\mathcal{I}^{\left(14\right)}_{\nu}\left(1;1;x\right)$ \\
    \hline
     $z\gg1$ & $x^{2\nu-4}\int dz \left[z^{\frac{9}{2}-3\nu}\sin(z)\right]$ & $x^{2\nu-4}\int dz \left[z^{\frac{9}{2}-3\nu}\cos(z)\right]$ & $x^{2\nu-3}\int dz \left[z^{\frac{9}{2}-3\nu}\cos(z)\right]$ \\ \hline
     $z\ll1$ & $ x \int dz\, z^{3}$ & $\int dz\, z^{3}$ & $x^{3}\int dz\, z^{3}$ \\ \hline
  \end{tabular}
\end{table}\\
We find again that the contribution from the early-time limit only converges for $\nu\geq\frac{3}{2}$. The squeezed limit is dominated by the early-time contribution for $\frac{5}{2}\geq\nu\geq\frac{3}{2}$ with a power law set by $x^{2\nu-4}$. For $\nu\geq \frac{5}{2}$ the integral is dominated by the late-time contributions, with a squeezed limit that goes as $x$.

\paragraph{Summary.}
Table~\ref{tab:squeezed_pir2pia} summarises the convergence properties
and squeezed-limit behaviour of the double-Keldysh vertices. These
operators constitute the building blocks of the minimal bispectrum
studied in~\cite{Salcedo:2026sdn} and discussed in
Sec.~\ref{subsec:mininal+extensions}.

Unlike the purely advanced and single-Keldysh sectors, all five
operators yield convergent early- and late-time contributions over
the entire physical range of dissipation, $\nu\geq3/2$. Furthermore,
while the late-time contribution universally scales as $x$, the
early-time contribution exhibits only two distinct scalings,
$x^{\gamma/H}$ and $x^{\gamma/H-1}$, corresponding to dissipation
thresholds of $\nu_\ast=2$ and $\nu_\ast=5/2$, respectively.
Consequently, for $\gamma>2H$, the squeezed limit of all five
individual contributions is dominated by the late-time behaviour
and scales linearly with $x$.

\begin{table}[htbp]
    \centering
    \renewcommand{\arraystretch}{1.6}
    \setlength{\tabcolsep}{9pt}
    \begin{tabular}{@{}lccccc@{}}
        \toprule
        & \multicolumn{2}{c}{Early times ($z\gg1$)}
        & & \multicolumn{2}{c}{Late times ($z\ll1$)}
        \\
        \cmidrule(lr){2-3}\cmidrule(lr){5-6}
        Operator
        & Convergence & Scaling
        & $\nu_\ast$
        & Convergence & Scaling
        \\
        \midrule
        $\dpir^2\pia,\quad (\partial_i\pir)^2\pia,
        \quad (\partial_i\pir)^2\dpia$
        & $\nu\geq\frac32$
        & $x^{\frac{\gamma}{H}}$
        & $2$
        & $\nu\geq\frac32$
        & $x$
        \\[4pt]
        $\dpir^2\dpia,\quad \dpir\partial_i\pir\partial^i\pia$
        & $\nu\geq\frac32$
        & $x^{\frac{\gamma}{H}-1}$
        & $\frac52$
        & $\nu\geq\frac32$
        & $x$
        \\
        \bottomrule
    \end{tabular}
    \caption{Convergence conditions and squeezed-limit scaling of
    the bispectrum shapes generated by double-Keldysh vertices.
    The parameter $\nu_\ast$ denotes the dissipation threshold
    above which the late-time contribution dominates the squeezed
    limit. Operators with identical convergence properties and
    squeezed-limit scaling are grouped together.}
    \label{tab:squeezed_pir2pia}
\end{table}

%%%%%%%%%%%%%%%%%%%%%%%%%%%%%%%%%%%%%%%%%%%%%%%%%%%%%%%%%%%%%%%%%%%%%%%%%%%%%%%%%%%%%%%%%%%%%%%%%%%%%%%%%%%%%%%%%%%%%%%

\section{Convergence of the dissipative bispectrum integrals}
\label{app:bispectrum_convergence}

In Appendix~\ref{app:squeezed} we studied the behaviour of the dissipative bispectra
as one of the external momenta becomes soft. We now keep all three
momenta fixed and determine for which values of $\nu$ the time integral
of each vertex in Eq.~\eqref{eq:canonormcub} converges. We take
$0<k_1\leq k_2\leq k_3$ and distinguish triangles in the interior,
$k_1+k_2>k_3$, from those on the folded boundary, $k_1+k_2=k_3$.
The distinction matters because one of the early-time phases stops
oscillating on this boundary.

We assume $\nu=3/2+\gamma/(2H)>3/2$. Throughout this
appendix, convergence means that the original time integral has a finite limit as the initial time is taken to $-\infty$. An integral that has only an Abel value under the prescription of Eq.~\eqref{eq:abel_definition} does not satisfy this criterion. We sum the Wick contractions of each vertex before taking the limit. The convergence conditions derived in this appendix are generally more restrictive than those obtained in App.~\ref{app:squeezed}. This difference arises from the range of momentum configurations under consideration. While the analysis in App.~\ref{app:squeezed} focuses on the squeezed limit, here we require the time integrals to converge throughout the kinematic triangle~\eqref{eq:kinematic_triangle} conditionally, for all non-zero external momenta. In particular, oscillatory cancellations that guarantee convergence in the interior of the triangle may cease to operate on the folded boundary, where one of the frequency combinations
vanishes. Whenever the corresponding non-oscillatory contribution survives the sum over Wick contractions, absolute convergence requires a sufficiently rapid decay of the early-time envelope, leading to a stronger constraint on the dissipation rate. 

\paragraph{Early- and late-time behaviour.}

We use the propagators in Eq.~\eqref{eq:fnl_reduced_propagators_main} with $z=-c_s k_3\eta$.
At late times,
\begin{equation}
    R_\nu(z)=O(z^3),\qquad
    R'_\nu(z)=O(z^2),\qquad
    g_\nu(z)=1+O(z^2),\qquad
    g'_\nu(z)=O(z).
\end{equation}
After including the scale factor of each vertex, the least suppressed integrand is that of $(\partial_i\pi_r)^2\pi_a$, which scales as $z$. All the integrals therefore converge at $z=0$.

At early times, Eqs.~\eqref{eq:GR_uv_leading}--\eqref{eq:dGK_uv_leading} show that each retarded propagator contributes a power $z^{5/2-\nu}$ and each Keldysh propagator a power $z^{3/2-\nu}$. A conformal-time derivative acting
on the phase preserves this leading power. Expanding the oscillatory factors into exponentials reduces the early-time contribution to a sum of integrals of the form
\begin{equation}
    \int_{z_\star}^{\infty}\mathrm{d}z\,z^p e^{i\omega z},
    \qquad
    \omega=\pm \frac{k_1}{k_3}\pm \frac{k_2}{k_3}\pm1 \equiv \pm x_1 \pm x_2 \pm 1,
\end{equation}
where $x_1z_\star\gg1$. Each $\pi_r$ at the vertex gives one of the
$n_K$ Keldysh propagators. Including the factor
$a^{4-n_{\rm d}}$ for a vertex with $n_{\rm d}$ derivatives gives
\begin{equation}
    p=n_{\rm d}-4
    +(3-n_K)\left(\frac52-\nu\right)
    +n_K\left(\frac32-\nu\right)
    =\frac72+n_{\rm d}-n_K-3\nu.
\end{equation}

\paragraph{Interior and folded triangles.}

In the interior, all frequencies are nonzero. Integrating by parts gives
\begin{equation}
    \int_{z_\star}^{Z}\mathrm{d}z\,z^p e^{i\omega z}
    =
    \left.\frac{z^p e^{i\omega z}}{i\omega}\right|_{z_\star}^{Z}
    -\frac{p}{i\omega}
    \int_{z_\star}^{Z}\mathrm{d}z\,z^{p-1}e^{i\omega z}.
    \label{eq:G_osc}
\end{equation}
For $p<0$ the upper boundary term vanishes as $Z\to\infty$ and the
remaining integral converges absolutely. The original oscillatory
integral therefore converges conditionally for $-1\leq p<0$ and
absolutely for $p<-1$.

At exact folding, the frequency $x_1+x_2-1$ and its negative vanish.
If the corresponding terms survive the sum over Wick contractions,
the integral reduces to $\int_{z_\star}^{\infty}\mathrm{d}z\,z^p$ and
requires $p<-1$. At $p=-1$ the divergence is logarithmic.
If the leading non-oscillatory term cancels, the first possible
contribution is of order $z^{p-1}$, for which $p<0$ suffices.

The tables give the leading integral for a generic frequency, omitting
all time-independent prefactors. The folded bounds account for
cancellations in the sum over contractions of each vertex.

\subsection{With three retarded propagators}
\label{sec:G_aaa}

\paragraph{Two spatial derivatives.}

For $(\partial_i\pi_a)^2\pi_a$, the three retarded propagators in
Eq.~\eqref{eq:squeezed_I6} contribute $z^{15/2-3\nu}$ at early times. The factor
$a^2\propto z^{-2}$ then gives
\begin{equation}
    \int_{z_\star}^{\infty}\frac{\mathrm{d}z}{z^2}\,
    R_\nu(x_1z)R_\nu(x_2z)R_\nu(z)
    \quad\longrightarrow\quad
    \int_{z_\star}^{\infty}\mathrm{d}z\,
    z^{11/2-3\nu}e^{i\omega z}
\end{equation}
for each frequency. In the interior, Eq.~\eqref{eq:G_osc} requires
$11/2-3\nu<0$, or $\nu>11/6$. At exact folding the non-oscillatory
term survives, and convergence requires
\begin{equation}
    \int_{z_\star}^{\infty}\mathrm{d}z\,z^{11/2-3\nu}<\infty
    \quad\Longleftrightarrow\quad
    \frac{11}{2}-3\nu<-1
    \quad\Longleftrightarrow\quad
    \nu>\frac{13}{6}.
\end{equation}
Thus for $11/6<\nu\leq13/6$ the integral converges at every fixed
interior triangle, however close to the folded boundary, and diverges
on the boundary itself.

\begin{table}[!htbp]
    \centering
    \small
    \renewcommand{\arraystretch}{1.76}
    \setlength{\tabcolsep}{11pt}
    \begin{tabular}{|c|c|c|c|}
    \hline
    Operator
    & Reduced leading integral
    & Interior triangle
    & Exact fold \\
    \hline
    $\pi_a^3$
    & $\int_{z_\star}^{\infty}\mathrm{d}z\,
       z^{7/2-3\nu}e^{i\omega z}$
    & $\nu>3/2$
    & $\nu>3/2$ \\
    \hline
    $\dot{\pi}_a^2\pi_a$
    & $\int_{z_\star}^{\infty}\mathrm{d}z\,
       z^{11/2-3\nu}e^{i\omega z}$
    & $\nu>11/6$
    & $\nu>13/6$ \\
    \hline
    $(\partial_i\pi_a)^2\pi_a$
    & $\int_{z_\star}^{\infty}\mathrm{d}z\,
       z^{11/2-3\nu}e^{i\omega z}$
    & $\nu>11/6$
    & $\nu>13/6$ \\
    \hline
    $\dot{\pi}_a^3$
    & $\int_{z_\star}^{\infty}\mathrm{d}z\,
       z^{13/2-3\nu}e^{i\omega z}$
    & $\nu>13/6$
    & $\nu>5/2$ \\
    \hline
    $(\partial_i\pi_a)^2\dot{\pi}_a$
    & $\int_{z_\star}^{\infty}\mathrm{d}z\,
       z^{13/2-3\nu}e^{i\omega z}$
    & $\nu>13/6$
    & $\nu>5/2$ \\
    \hline
    \end{tabular}
    \caption{Convergence of the purely advanced vertices. Exact folding
    raises the lower bound on $\nu$ by $1/3$ for each derivative vertex.
    For $\pi_a^3$, $p=-1-3\gamma/(2H)<-1$ at any positive dissipation.}
    \label{tab:G_aaa}
\end{table}

\subsection{With two retarded propagators}
\label{sec:G_aar}

\paragraph{Two time derivatives.}

For $\dot{\pi}_r\dot{\pi}_a\pi_a$, replacing one retarded propagator
by a Keldysh propagator lowers the leading power by one. The integral
in Eq.~\eqref{eq:I9} reduces at early times to
\begin{equation}
    \int_{z_\star}^{\infty}\frac{\mathrm{d}z}{z^2}\,
    g'_\nu(x_1z)R'_\nu(x_2z)R_\nu(z)
    \quad\longrightarrow\quad
    \int_{z_\star}^{\infty}\mathrm{d}z\,
    z^{9/2-3\nu}e^{i\omega z}.
\end{equation}
The oscillatory terms converge for $9/2-3\nu<0$, or $\nu>3/2$.

At exact folding, summing over the three choices of the differentiated
retarded leg gives a factor $x_1+x_2-1=0$ in the non-oscillatory term.
At the next order, convergence follows from
\begin{equation}
    \int_{z_\star}^{\infty}\mathrm{d}z\,z^{7/2-3\nu}<\infty
    \quad\Longleftrightarrow\quad
    \nu>\frac32.
\end{equation}
Momentum conservation gives the same cancellation for
$\partial_i\pi_r\partial_i\pi_a\pi_a$. For the three-derivative
vertices the leading folded term survives, raising the bound from
$\nu>11/6$ to $\nu>13/6$.

\begin{table}[!htbp]
    \centering
    \small
    \renewcommand{\arraystretch}{1.76}
    \setlength{\tabcolsep}{11pt}
    \begin{tabular}{|c|c|c|c|}
    \hline
    Operator
    & Reduced leading integral
    & Interior triangle
    & Exact fold \\
    \hline
    $\dot{\pi}_r\pi_a^2$
    & $\int_{z_\star}^{\infty}\mathrm{d}z\,
       z^{7/2-3\nu}e^{i\omega z}$
    & $\nu>3/2$
    & $\nu>3/2$ \\
    \hline
    $\dot{\pi}_r\dot{\pi}_a\pi_a$
    & $\int_{z_\star}^{\infty}\mathrm{d}z\,
       z^{9/2-3\nu}e^{i\omega z}$
    & $\nu>3/2$
    & $\nu>3/2$ \\
    \hline
    $\partial_i\pi_r\partial_i\pi_a\pi_a$
    & $\int_{z_\star}^{\infty}\mathrm{d}z\,
       z^{9/2-3\nu}e^{i\omega z}$
    & $\nu>3/2$
    & $\nu>3/2$ \\
    \hline
    $\dot{\pi}_r\dot{\pi}_a^2$
    & $\int_{z_\star}^{\infty}\mathrm{d}z\,
       z^{11/2-3\nu}e^{i\omega z}$
    & $\nu>11/6$
    & $\nu>13/6$ \\
    \hline
    $\dot{\pi}_r(\partial_i\pi_a)^2$
    & $\int_{z_\star}^{\infty}\mathrm{d}z\,
       z^{11/2-3\nu}e^{i\omega z}$
    & $\nu>11/6$
    & $\nu>13/6$ \\
    \hline
    $\partial_i\pi_r\partial_i\pi_a\dot{\pi}_a\,{}^\dagger$
    & $\int_{z_\star}^{\infty}\mathrm{d}z\,
       z^{11/2-3\nu}e^{i\omega z}$
    & $\nu>11/6$
    & $\nu>13/6$ \\
    \hline
    \end{tabular}
    \caption{Convergence of the single Keldysh vertices for the same
    quadratic noise kernel. The dagger marks the vertex of Ref.~\cite{Salcedo:2024smn}
    omitted from Eq.~\eqref{eq:canonormcub}.}
    \label{tab:G_aar}
\end{table}

\subsection{With one retarded propagator}
\label{sec:G_arr}

\paragraph{One time derivative and two spatial derivatives.}

For $(\partial_i\pi_r)^2\dot{\pi}_a$, the two Keldysh propagators,
the differentiated retarded propagator and the factor $a\propto z^{-1}$
in Eq.~\eqref{eq:I14} give
\begin{equation}
    \int_{z_\star}^{\infty}\frac{\mathrm{d}z}{z}\,
    g_\nu(x_1z)g_\nu(x_2z)R'_\nu(z)
    \quad\longrightarrow\quad
    \int_{z_\star}^{\infty}\mathrm{d}z\,
    z^{9/2-3\nu}e^{i\omega z}.
\end{equation}
In the interior the integral converges for $\nu>3/2$. At exact folding,
the momenta are collinear. Summing over the three choices of the retarded
leg gives a factor $x_1+x_2-1=0$ for every frequency. The remaining
terms decay at least as fast as $z^{7/2-3\nu}$.

For $\dot{\pi}_r^2\dot{\pi}_a$ and
$\dot{\pi}_r\partial_i\pi_r\partial_i\pi_a$, only the leading
zero-frequency term cancels. The surviving oscillatory terms still
converge for $\nu>3/2$. Both two-derivative vertices already have
$7/2-3\nu<-1$ for any positive dissipation and converge absolutely
throughout the triangle.

\begin{table}[!htbp]
    \centering
    \small
    \renewcommand{\arraystretch}{1.76}
    \setlength{\tabcolsep}{11pt}
    \begin{tabular}{|c|c|c|c|}
    \hline
    Operator
    & Reduced leading integral
    & Interior triangle
    & Exact fold \\
    \hline
    $\dot{\pi}_r^2\dot{\pi}_a$
    & $\int_{z_\star}^{\infty}\mathrm{d}z\,
       z^{9/2-3\nu}e^{i\omega z}$
    & $\nu>3/2$
    & $\nu>3/2$ \\
    \hline
    $(\partial_i\pi_r)^2\dot{\pi}_a$
    & $\int_{z_\star}^{\infty}\mathrm{d}z\,
       z^{9/2-3\nu}e^{i\omega z}$
    & $\nu>3/2$
    & $\nu>3/2$ \\
    \hline
    $\dot{\pi}_r\partial_i\pi_r\partial_i\pi_a$
    & $\int_{z_\star}^{\infty}\mathrm{d}z\,
       z^{9/2-3\nu}e^{i\omega z}$
    & $\nu>3/2$
    & $\nu>3/2$ \\
    \hline
    $\dot{\pi}_r^2\pi_a$
    & $\int_{z_\star}^{\infty}\mathrm{d}z\,
       z^{7/2-3\nu}e^{i\omega z}$
    & $\nu>3/2$
    & $\nu>3/2$ \\
    \hline
    $(\partial_i\pi_r)^2\pi_a$
    & $\int_{z_\star}^{\infty}\mathrm{d}z\,
       z^{7/2-3\nu}e^{i\omega z}$
    & $\nu>3/2$
    & $\nu>3/2$ \\
    \hline
    \end{tabular}
    \caption{Convergence of the double Keldysh vertices after summing
    over permutations.}
    \label{tab:G_arr}
\end{table}

%%%%%%%%%%%%%%%%%%%%%%%%%%%%%%%%%%%%%%%%%%%%%%%%%%%%%%%%%%%%%%%%%%%%%%%%%%%%%%%%%%%%%%%%%%%%%%%%%%%%%%%%%%%%%%%%%%%%%
    \newpage
	\bibliographystyle{JHEP}
	\bibliography{biblio}
%%%%%%%%%%%%%%%%%%%%%%%%%%%%%%%%%%%%%%%%%%%%%%%%%%%%%%%%%%%%%%%%%%%%%%%%%%%%%%%%%%%%%%%%%%%%%%%%%%%%%%%%%%%%%%%%%%%%%%%%%%%%%%%%%%%%
	
\end{document}